\documentclass[submission,LectureNotes]{SciPost}

\usepackage{amsmath,amssymb,graphicx,booktabs,xcolor,array}

\newcommand{\ud}{\mathrm{d}}
\newcommand{\ri}{\mathrm{i}}
\newcommand{\ch}{\cosh}
\newcommand{\EC}{E_C}
\newcommand{\psig}{\psi^{(1)}}
\newcommand{\Rnm}{R_{\alpha,M}}

\begin{document}

\begin{center}{\Large \textbf{
Universal scaling functions for quantum transport\\
through single-site and double-site charge Kondo circuits
}}\end{center}

\begin{center}
M.N. Kiselev$^\star$
\end{center}

\begin{center}
The Abdus Salam International Centre for Theoretical Physics, Strada Costiera 11, I-34151, Trieste, Italy
\\[\baselineskip]
$\star$ \href{mailto:mkiselev@ictp.it}{\small mkiselev@ictp.it}
\end{center}

\begin{center}
\today
\end{center}

\section*{Abstract}
{\bf
We derive scaling functions for single-site and double-site charge Kondo circuits that describe the universal
behaviour of Coulomb oscillations of the linear-response charge, heat and thermoelectric coefficients in the
vicinity of the non-Fermi-liquid intermediate-coupling fixed point.
The functions are non-perturbative in the width of the Majorana resonance $\Gamma/T$ and are exact to leading order in the
reflection amplitude of the quantum point contacts and for temperatures far below the charging energy.
We present a detailed derivation and analysis of the scaling functions for charge Kondo circuits of different
types connected by a tunnel barrier. The scaling functions give access to charge and heat transport in the whole
range of temperatures below the charging energy. We also derive the charge, heat and mixed noise (shot noise and $\Delta T$ noise) of the lead--circuit contact and of the contact between two circuits in terms of a set of new universal noise scaling functions, which for the Fermi-liquid--non-Fermi-liquid contact are closed forms in polygamma functions. As an application we study the Wiedemann--Franz law and show that universal
oscillations of the Lorenz ratio, as a function of the gate voltage, take place between the ``magic'' values predicted by the
bosonization approach.
}

\vspace{\baselineskip}
\noindent\rule{\textwidth}{1pt}
\tableofcontents
\noindent\rule{\textwidth}{1pt}
\vspace{\baselineskip}

%=====================================================================
\section{Introduction}
\label{sec:intro}
%=====================================================================
These Lecture Notes collect, in one place and in a unified notation, the universal scaling functions that describe charge, heat and thermoelectric transport, and the associated current noise, in single-site and double-site charge Kondo circuits. Before turning to the calculations, this section recalls the physical ideas behind the charge Kondo effect, the regimes in which it can be observed, and the reasons why thermal transport and noise are natural probes of its non-Fermi-liquid fixed points. Readers who are familiar with this material can go directly to Sec.~\ref{sec:model}.

\subsection{Kondo effect and multichannel Kondo physics}
\label{sec:intro:kondo}
The Kondo effect, the screening of a local degree of freedom by conduction electrons, is a paradigm of strongly correlated physics~\cite{Hewson,Kondo64}. In its simplest form a localised spin $S=\frac12$ is coupled antiferromagnetically to a single band (``channel'') of conduction electrons. The coupling grows logarithmically as the temperature is lowered. Below the Kondo temperature $T_K$ the spin is bound into a singlet with the conduction electrons, and the low-energy physics is that of a local Fermi liquid: the electrons acquire a phase shift $\pi/2$ at the Fermi level, and all corrections are analytic in $T/T_K$.

In the multichannel Kondo model $M$ degenerate channels couple to the same spin. When $M>2S$ the channels compete to screen the spin, and the impurity is \emph{overscreened}. The strong-coupling fixed point is then unstable, and the system flows to an intermediate-coupling fixed point with non-Fermi-liquid (NFL) properties~\cite{NozieresBlandin,TsvelikWiegmann,AndreiFuruyaLowenstein,AndreiDestri,AffleckLudwig,KarkiK21}. Two features distinguish this fixed point from a Fermi liquid. First, observables have anomalous power laws: in the two-channel Kondo (2CK) model the specific heat coefficient and the susceptibility diverge as $\ln(1/T)$, and the conductance approaches its fixed-point value as $\sqrt T$. Second, the impurity carries a fractional residual entropy. For $S=\frac12$ and $M$ channels,
\begin{equation}
S_{\rm imp}=k_B\ln d_M,\qquad d_M=2\cos\frac{\pi}{M+2},
\label{intro:Simp}
\end{equation}
so that $d_1=1$ (no residual entropy, Fermi liquid), $d_2=\sqrt2$ and $d_3=\frac{1+\sqrt5}{2}$, the golden ratio. A non-integer $d_M$ cannot be the degeneracy of any set of local states; it is the quantum dimension of a non-Abelian anyon (Sec.~\ref{sec:intro:anyons}).

Such states are difficult to realise with the spin of electrons in a quantum dot~\cite{GoldhaberGordon98,Cronenwett98,PustilnikG04}, because the channels must be exactly degenerate. Channel asymmetry is a relevant perturbation: it drives the system back to a Fermi liquid below a crossover temperature that grows with the asymmetry~\cite{AffleckLPC92,FabrizioGogolinNozieres95}. In the first observation of the 2CK effect in a quantum dot~\cite{Potok07}, following the proposal of Oreg and Goldhaber-Gordon~\cite{OregGG03,PustilnikBGvD04}, the second channel was provided by a large dot whose charge was frozen by the Coulomb blockade, which prevented the two channels from mixing. In the charge Kondo circuits considered here the two channels are the two spin projections of the electrons in a quantum point contact, so their degeneracy is protected by time-reversal symmetry and the 2CK behaviour is robust at zero magnetic field. An in-plane magnetic field breaks this protection: the Zeeman splitting shifts the Fermi momenta of the two spin species and makes their reflection amplitudes different, $|r_\uparrow|\neq|r_\downarrow|$. Since the reflection amplitudes play the role of the Kondo couplings, this asymmetry is a relevant perturbation that drives the circuit towards the single-channel Kondo Fermi liquid and stabilises the Fermi-liquid state at low temperatures~\cite{NKK10,LeHur01,LeHurSeelig02}.

\subsection{Coulomb blockade and the charge Kondo effect}
\label{sec:intro:charge}
\paragraph{Coulomb blockade.} A metallic island of capacitance $C$ has the charging energy $\EC=e^2/2C$. The electrostatic energy of $n$ excess electrons on the island is $\EC(n-N)^2$, where the dimensionless gate voltage $N=CV_g/e$ is set by a gate electrode. If the island is connected to leads by tunnel junctions of small conductance and $T\ll\EC$, its charge is quantised~\cite{KulikShekhter75}. In the \emph{Coulomb valleys} (integer $N$) a single charge state minimises the energy. At the \emph{Coulomb peaks} (half-integer $N$) two charge states, $n$ and $n+1$, are degenerate, and only there can electrons tunnel through the island at low temperature. The charge then follows a staircase as a function of $N$, and the conductance shows a periodic sequence of Coulomb-blockade peaks. As the tunnel conductance is increased, quantum fluctuations of the charge round the staircase and reduce the effective charging energy~\cite{GlazmanMatveev90,Matveev91}.

\paragraph{Weak tunnelling: the charge Kondo effect.} In his seminal paper~\cite{Matveev91}, Matveev showed that close to a charge-degeneracy point the island can be truncated to the two degenerate charge states $n$ and $n+1$, provided that tunnelling is weak enough for all other charge states to be separated by an energy of order $\EC$. The two charge states then form a \emph{pseudospin} $\frac12$. Tunnelling of an electron into the island raises the pseudospin, tunnelling out lowers it, and the detuning $\EC(N-n-\frac12)$ of the gate voltage from the degeneracy point acts as a magnetic field on it. The conduction electrons in the lead and in the island play the role of the two spin states of the Kondo problem. The quantum number conserved in tunnelling, for instance the physical spin of the electron, labels the screening channels. The result is an anisotropic multichannel Kondo model, in which the transverse exchange is set by the tunnelling amplitude~\cite{Matveev91,Matveev94}. For spin-degenerate tunnelling the model is the 2CK model, and the degeneracy of the two channels is protected by spin symmetry rather than by fine tuning. This is the charge Kondo effect in the strict sense. It relies on charge quantisation and on the truncation to two charge states, and therefore holds for weak contacts and, more loosely, up to intermediate transmissions, where the Kondo temperature becomes comparable to $\EC$.

\paragraph{Almost transparent contacts.} The opposite limit of almost transparent quantum point contacts (QPCs), with reflection amplitude $|r|\ll1$ (adiabatic, almost reflectionless single-mode channels~\cite{GlazmanLKS88}), was solved by bosonization~\cite{Flensberg93,Matveev95,FurusakiMatveev95,FurusakiMatveev95PRL}. Here the physics is different. At $|r|=0$ the charge of the island is not quantised, all charge states take part in the transport, and the Coulomb blockade is completely destroyed. Weak backscattering in the QPC restores Coulomb-blockade oscillations as functions of $N$, but only with an amplitude $\propto|r|$~\cite{Matveev95}. In a quantum dot with a finite level spacing the interference of electrons inside the dot preserves the oscillations, with a period of one electron charge, even at perfect transmission. This is the \emph{mesoscopic Coulomb blockade}~\cite{AleinerGlazman98,AleinerBG02,BrouwerAleiner99}, described by the universal interaction Hamiltonian of chaotic dots~\cite{KurlandAA00}, whose theory was extended to dots with two open contacts in Refs.~\cite{BrouwerLF05,BrouwerLF05b}. The suppression of charge quantisation by quantum fluctuations was measured in Refs.~\cite{Molenkamp95,Berman99,Jezouin16}. Mesoscopic Coulomb blockade was observed in one-channel quantum dots~\cite{CronenwettMPM98,Maurer99} and in a dot with two fully transmitting contacts~\cite{Amasha11}; in an open dot with almost transparent single-mode junctions the charge discreteness is lost while the spin remains quantised, and the Kondo effect survives (spin--charge separation)~\cite{GlazmanHL99}; mesoscopic fluctuations of the conductance of Kondo-correlated dots were studied in Refs.~\cite{CamjayiA12,CamjayiA13}. In this regime there is no two-level pseudospin, and the Kondo mapping of the previous paragraph does not apply literally. Nevertheless, for a spin-degenerate QPC the low-energy theory of the nearly open island has the structure of the 2CK model close to its NFL fixed point. Matveev found the logarithmic divergence of the capacitance at the charge-degeneracy points, which is the counterpart of the $\ln(1/T)$ susceptibility of the 2CK model~\cite{Matveev95}. In the vicinity of a Coulomb peak the problem reduces to a Majorana resonant level of width $\Gamma(N)\propto|r|^2\EC\cos^2(\pi N)$, i.e.\ to the Emery--Kivelson form of the 2CK model~\cite{EmeryKivelson92,FurusakiMatveev95}. The conductance of an island coupled to two leads in this regime was obtained in Ref.~\cite{FurusakiMatveev95PRL}, and Andreev and Matveev extended the theory to thermoelectric transport. They showed that the gate-voltage dependence of the thermopower of open dots is governed by a particle--hole asymmetry that enters at order $|r|^2$~\cite{AndreevMatveev01}. These oscillations were measured in the thermopower of a nearly open quantum dot as a function of the reflection coefficient of its contact~\cite{MollerBGM98}; in the weak-tunnelling regime the sawtooth-like Coulomb-blockade oscillations of the thermopower had been predicted and observed earlier~\cite{BeenakkerStaring92,Staring93}.

\paragraph{What ``charge Kondo'' means in these Lecture Notes.} The weak-tunnelling and the almost-transparent descriptions approach the same intermediate-coupling NFL fixed point from opposite sides. The first starts from weak coupling and the Kondo model in the strict sense; the second starts from the open island and treats backscattering as a perturbation. All scaling functions of these Lecture Notes are derived in the second regime, $|r|\ll1$ and $T\ll\EC$. In this regime the solution is non-perturbative in $\Gamma/T$ and exact to leading order in $|r|$. When we speak of a ``charge Kondo circuit'' for an almost transparent QPC, we therefore refer to the NFL fixed point and its universality class, not to a pseudospin built from two charge states. In the same spirit, we call the region $\Gamma\ll T$ near the Coulomb peaks the NFL regime of the Majorana resonance and the region $\Gamma\gg T$ its Fermi-liquid regime. The extension of the scaling functions to intermediate and weak transmission, where the pseudospin picture becomes literal, requires different methods and is not addressed here.

Thermoelectric and heat transport in Kondo-correlated nanostructures have been studied extensively~\cite{Manaparambil25,KarkiK19b,BoeseFazio01,LeHurSeelig02,Molenkamp92,Scheibner05,Scheibner07,Scheibner08,Thierschmann13,Thierschmann15,NKK10,NK15,NK18,KarkiKiselev17,KarkiK19,KarkiK20c,NK20,NK20CiP,NK22CiP,Karki20a,Karki20b,ParafiloNK22,ParafiloN23,NguyenPNK23,NHK24,NK26}. Full counting statistics and transport through multilevel and two-stage Kondo impurities were studied in Refs.~\cite{KarkiMvDK18,KarkiK18}.

\subsection{Experiments with charge Kondo circuits}
\label{sec:intro:exp}
The experimental breakthrough came with Refs.~\cite{Iftikhar15,Iftikhar18}. In these experiments a metallic island is connected to two-dimensional electron gases in GaAs/AlGaAs heterostructures through QPCs whose transmissions are tuned by gates. The devices are operated in the integer quantum Hall regime. Each QPC then transmits a single spin-polarised edge channel, so that the number of Kondo channels equals the number of QPCs attached to the island. With two and three QPCs the experiments realised the 2CK and three-channel Kondo (3CK) fixed points. They demonstrated the universal renormalization flow of the conductance over a wide range of transmissions, including the flow towards the NFL fixed points. The two-site circuit of Ref.~\cite{Pouse21} combined two such islands coupled through a QPC. It reached an exotic quantum critical point at which the Kondo screening of the two islands is frustrated.

Theory has developed in parallel. It includes:
\begin{itemize}
\item universality, scaling and charge fractionalisation in the charge 2CK device~\cite{MitchellLFS16,LandauCS18}, and the three-channel model at high transparency~\cite{ParisDM26};
\item SO(5) non-Fermi liquids in Coulomb-box devices~\cite{MitchellLSA21,LibermanMAS21};
\item the double charge Kondo model and coupled islands~\cite{Karki23,KarkiBM22,Karki25};
\item Luttinger-liquid, fractional quantum Hall and heat-Coulomb-blockade effects in one- and two-site circuits~\cite{ParafiloNK22,NguyenPNK23,Parafilo23PRR,ParafiloKS23,Parafilo24,Parafilo26}.
\end{itemize}
More recent work has extended charge Kondo circuits to coupled hybrid metal--semiconductor islands, multi-site quantum Hall circuits and arrays of metallic islands~\cite{KarkiPRB24,Karki26,KarkiM26,HurvitzFS26}. It has also proposed a localization transition in a modified charge Kondo circuit~\cite{MaHPS26} and an interferometric probe of single-electron scattering through a non-Fermi-liquid charge Kondo device~\cite{SelaGAPO23}. Further proposals concern superconducting islands and a Cooper-pair version of the charge Kondo effect~\cite{FangGS22,GonfiantiniMB26}, and a chiral Majorana charge Kondo critical point~\cite{Xiao26}. Multichannel Kondo screening has also been related to entanglement in the multichannel Kondo cloud~\cite{KimSS21,ShimKS23}, whose single-channel counterpart, the Kondo screening cloud, has been observed directly~\cite{Borzenets20}, to the multichannel topological Kondo effect~\cite{LiOV23} and to two-channel Kondo physics in molecular junctions~\cite{SenM24}.

\subsection{Non-Abelian anyons and fractional entropy}
\label{sec:intro:anyons}
A second motivation comes from topological quantum matter. The residual entropy (\ref{intro:Simp}) is $k_B\ln d_M$, where $d_M=2\cos[\pi/(M+2)]$ is the quantum dimension of the spin-$\frac12$ anyon of the SU(2)$_M$ theory. The emergent zero-energy degree of freedom of the $M$-channel fixed point is therefore a non-Abelian ``Kondo anyon''~\cite{LopesAS20,Komijani20,GabayHLAS22,LotemSG22}:
\begin{itemize}
\item for $M=2$, $d_2=\sqrt2$, and the anyon is a Majorana zero mode (Ising anyon). This is why the 2CK fixed point can be written as a Majorana resonant level~\cite{EmeryKivelson92,GNT}, and why the width $\Gamma$ of this resonance controls the crossover studied in these Lecture Notes;
\item for $M=3$, $d_3=\frac{1+\sqrt5}{2}$, and the anyon is a Fibonacci anyon, the simplest anyon whose braiding is universal for quantum computation.
\end{itemize}
The 3CK fixed point does not host a $\mathbb Z_3$ parafermion zero mode, although parafermions are sometimes loosely invoked in this context, including in earlier work of ours~\cite{NK20}. A $\mathbb Z_M$ parafermion zero mode has quantum dimension $\sqrt M$ and entropy $k_B\ln\sqrt M$. For $M=2$ this coincides with $d_2$, but for every $M>2$ it differs from $d_M$; for $M=3$, $\ln\sqrt3\simeq0.55$ whereas $\ln d_3\simeq0.48$. Every Majorana is a $\mathbb Z_2$ parafermion, but the Fibonacci anyon of the 3CK point is not a $\mathbb Z_3$ parafermion. Genuine $\mathbb Z_3$ parafermions do arise in charge Kondo circuits, but in a different geometry. One example is the critical point of the two-site circuit~\cite{Pouse21}, where three charge configurations are degenerate and the residual entropy is $\frac12k_B\ln3$~\cite{Karki23}. Another is a triangular three-island circuit, in which geometric frustration produces a $\mathbb Z_3$ parafermion that can be moved between pairs of islands by gate voltages~\cite{KarkiM26b}. Karki and Mitchell have also shown that the Kondo anyons of two coupled two-channel critical islands combine into robust NFL phases~\cite{KarkiM26}.

The fractional entropy is the most direct thermodynamic fingerprint of these anyons. It can be accessed through charge, conductance and thermodynamic measurements~\cite{SelaOPHLF19,HanEtAl22,Child22,Piquard23}. Mesoscopic entropy measurements rely on the Maxwell relation
\begin{equation}
\left(\frac{\partial\mu}{\partial T}\right)_N=-\left(\frac{\partial S}{\partial N}\right)_T,
\label{intro:Maxwell}
\end{equation}
which turns the temperature dependence of the charge of a quantum dot into an entropy change. The method was pioneered for the spin entropy of a single electron in a GaAs dot~\cite{Hartman18}. It was later complemented by a thermoelectric route~\cite{Kleeorin19} and extended to strongly coupled dots~\cite{Child22,Child22b}, to the suppression of entropy by Kondo screening~\cite{Drayne26} and to the entropy of a whole coupled-dot system~\cite{Sheekey26}. In charge Kondo circuits the fractional entropies $k_B\ln\sqrt2$ and $k_B\ln\frac{1+\sqrt5}{2}$ of the 2CK and 3CK fixed points were first extracted from conductance--charge relations~\cite{HanEtAl22}. They have recently been measured from the island charge~\cite{Piquard26}. The value found for three channels is close to the logarithm of the golden ratio predicted for a Fibonacci anyon, and not to the value $\ln\sqrt3$ of a $\mathbb Z_3$ parafermion.

\subsection{Why thermoelectric transport and noise?}
\label{sec:intro:why}
Quantum heat transport in condensed-matter systems is reviewed in Refs.~\cite{GiazottoHLSP06,Pekola15,PekolaKarimi21,Arrachea23,ArracheaBBLLY25}; heat transport through interacting quantum dots, quantum Hall and quantum spin Hall edges, and its thermoelectric applications were studied in Refs.~\cite{AligiaPDAR20,RouraBasAF18a,RouraBasAF18b,GrestaRA19,RealGRWT20,ErdmanMBBFT17}. The conductance $G$ measures the transmission of the circuit at the Fermi level, averaged over the thermal window of width $T$. Thermoelectric and heat transport measure the higher energy moments of the same transmission:
\begin{itemize}
\item the thermoelectric coefficient $G_T$ is odd in energy and therefore measures the particle--hole asymmetry. It vanishes at the centres of the Coulomb peaks and valleys and changes sign between them;
\item the heat conductance $G_H$ is controlled by the second moment.
\end{itemize}
Ratios of these coefficients are sensitive to the energy dependence of the tunnelling density of states. At the NFL fixed point this dependence is set by the orthogonality catastrophe~\cite{Anderson67,Mahan67,MatveevLarkin92,AleinerWM97} (a related interaction-induced suppression of the tunnelling density of states is the zero-bias anomaly of disordered conductors~\cite{AltshulerAronov79,AltshulerAL80}), which makes such ratios diagnostics of the fixed point itself. Two classic examples are:
\begin{itemize}
\item the Lorenz ratio $R_L=K/(\mathcal L_0 GT)$, with $K$ the thermal conductance, which equals one for a Fermi liquid (Wiedemann--Franz law, $\mathcal L_0=\pi^2k_B^2/3e^2$);
\item the thermopower $S=-G_T/G$, whose relation to the energy derivative of the conductance is the Cutler--Mott formula~\cite{CutlerMott69,MottJones36}.
\end{itemize}
In a charge Kondo circuit both are universal functions of $\Gamma/T$, and they oscillate with the gate voltage between values fixed by the numbers of channels~\cite{Kiselev23,vanDalum20,PK26}. Heat and thermoelectric transport are also expected to carry signatures of the fractional entropy~\cite{Kleeorin19}: the thermopower measures the entropy per carrier in correlated metals~\cite{MravljeGeorges16} and in Sachdev--Ye--Kitaev islands~\cite{Kruchkov20}. This makes them useful probes of the anyons of Sec.~\ref{sec:intro:anyons}.

Current fluctuations probe the same density of states. Besides the equilibrium (Johnson--Nyquist) noise and the shot noise under a voltage bias, a temperature difference between the leads produces the so-called $\Delta T$ noise. It has been measured in atomic-scale junctions~\cite{Lumbroso18} and in quantum circuits~\cite{Sivre19,Larocque20}, and studied theoretically for a wide range of systems~\cite{Rech20,Rebora22,Zhang22,Popoff22,Hasegawa21,Iyer23,Acciai25}. Universal relations connect it to the thermoelectric coefficients~\cite{PK26}.

\subsection{Goals and scope of these Lecture Notes}
\label{sec:intro:goals}
These Lecture Notes have two goals. First, we derive the scaling functions of the linear-response charge conductance $G$, thermoelectric coefficient $G_T$ and heat coefficient $G_H$ for three geometries (Fig.~\ref{fig:setups}):
\begin{itemize}
\item a normal lead tunnel-coupled to a single-site charge Kondo circuit (SSCK);
\item a lead coupled to an SSCK with spin--orbit interaction (SOI);
\item two charge Kondo circuits coupled through a tunnel contact (double-site circuit, DSCK).
\end{itemize}
All coefficients reduce to one- or two-dimensional integrals over the dimensionless Majorana widths $p=\Gamma/T$ and $q$ (the second width divided by $T$: $\Gamma_m/T$ for the interband mode of Sec.~\ref{sec:SOI}, $\Gamma_2/T$ for the second circuit of Sec.~\ref{sec:DSCK}). We evaluate them in closed form where possible, in terms of trigamma and Lerch functions. Second, we use the scaling functions to study the Wiedemann--Franz law and its generalisations~\cite{Kiselev23,vanDalum20,PK26}. The Lorenz ratio is a universal function of $p$ (and $q$). As the gate voltage sweeps through Coulomb valleys and peaks, it oscillates between the ``magic'' values $R_{N,M}$ of the bosonization approach. We also derive the charge, heat and mixed noises of the circuits, including the $\Delta T$ noise, and generalised Cutler--Mott relations between the thermopower and the gate-voltage derivative of the conductance.

The calculations assume almost transparent QPCs ($|r|\ll1$), $T\ll\EC$ and a weak tunnel contact between the lead and the circuit or between two circuits, all in linear response (Sec.~\ref{sec:intro:charge}). The effects of electron--electron interactions in the quantum point contacts, which turn the contacts into Luttinger liquids~\cite{NK20CiP,NK26CiP,ParafiloNK22,NguyenPNK23,ParafiloKS23,Parafilo24,Nguyen2027a,ArracheaNS08,JezouinAPAGCSP13}, where a single backscatterer becomes a relevant perturbation for repulsive interactions, as established by the Kane--Fisher theory of an impurity in a Luttinger liquid~\cite{KaneFisher92a,KaneFisher92b,KaneFisher92c,FurusakiNagaosa93,MatveevYG93,YueGM94,FendleyLS95a,FendleyLS95b}, and the scaling functions they generate are beyond the scope of these Lecture Notes and deserve a separate investigation.

I began drafting this manuscript in 2024, while working on projects that analyse the relation between quantum noise and thermoelectric transport in quantum circuits. It then became clear to me that a systematic description of the scaling functions of the charge Kondo effect was timely, and that it could serve the community as a dictionary of these functions. Presenting the results in the form of Lecture Notes serves this purpose.

\subsection{Outline}
\label{sec:intro:outline}
Section~\ref{sec:model} recalls the charge Kondo effect and the model, and Sec.~\ref{sec:currents} introduces the charge and heat currents in linear response and defines the
transport integrals. Sections~\ref{sec:SSCK}--\ref{sec:DSCK} treat SSCK, SSCK with SOI and DSCK, Sec.~\ref{sec:noise} derives the charge, heat and mixed noise, Sec.~\ref{sec:noiseSOI} extends them to the circuit with spin--orbit interaction, Sec.~\ref{sec:noiseNN} gives the noise across a tunnel contact between two circuits and its scaling functions (Secs.~\ref{sec:nnsf}, \ref{sec:flnflnoise}), and Sec.~\ref{sec:DSSOI} treats the contact between two circuits with spin--orbit interaction; the scaling functions are summarised in Table~\ref{tab:summary}.
Section~\ref{sec:lorenz} discusses the Lorenz ratio, including the generalised Wiedemann--Franz laws and universal noise relations (Sec.~\ref{sec:genWF}), Sec.~\ref{sec:CM} formulates generalised Cutler--Mott relations between the thermopower and the gate-voltage derivative of the conductance, and Sec.~\ref{sec:concl} concludes. The resonant level model, whose scaling functions are the parent of those of the Majorana circuit, is discussed in Sec.~\ref{sec:RLM}.
The dual (Laplace-transform) representation used to evaluate the scaling functions is described in Appendix~\ref{app:G}. Derivations are in Appendices~\ref{app:A}--\ref{app:F}; Appendix~\ref{app:E} gives exact single-integral and series representations of the two-width functions. The special functions used throughout are collected in Appendix~\ref{app:H}.

A reader new to the subject may follow a shorter path: Secs.~\ref{sec:model}--\ref{sec:SSCK} contain the model, the transport integrals and the simplest (single-site) scaling functions, Sec.~\ref{sec:RLM} compares them with the non-interacting resonant level, and Secs.~\ref{sec:lorenz} and \ref{sec:CM} show how the scaling functions are used. The remaining sections and the appendices can be consulted as a reference.

%=====================================================================
\section{Charge Kondo effect and the model}
\label{sec:model}
%=====================================================================
\begin{figure}[!ht]
\centering
\includegraphics[height=19mm]{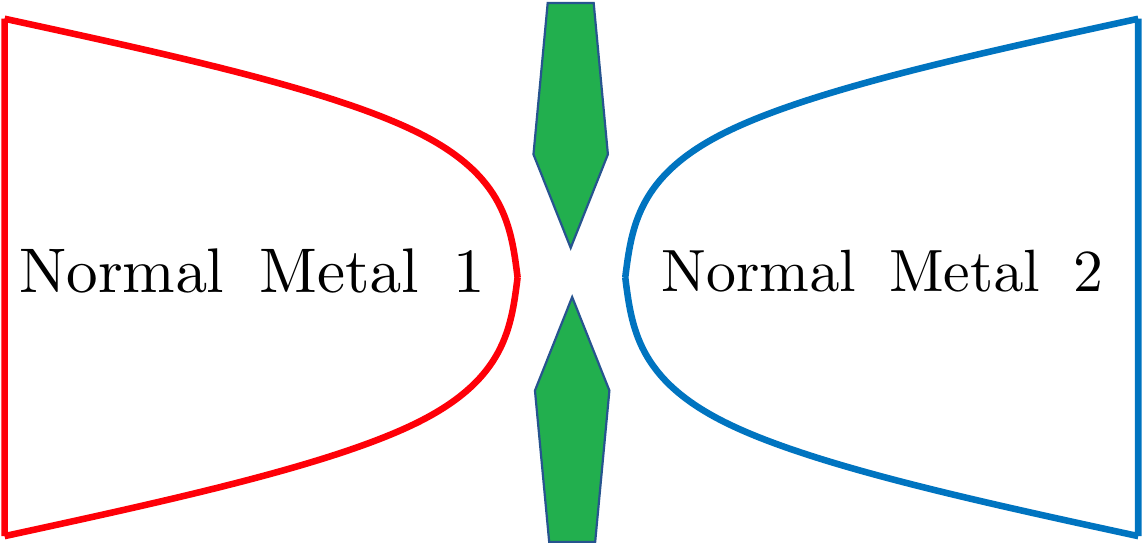}\;\;\;\;\;
\includegraphics[height=19mm]{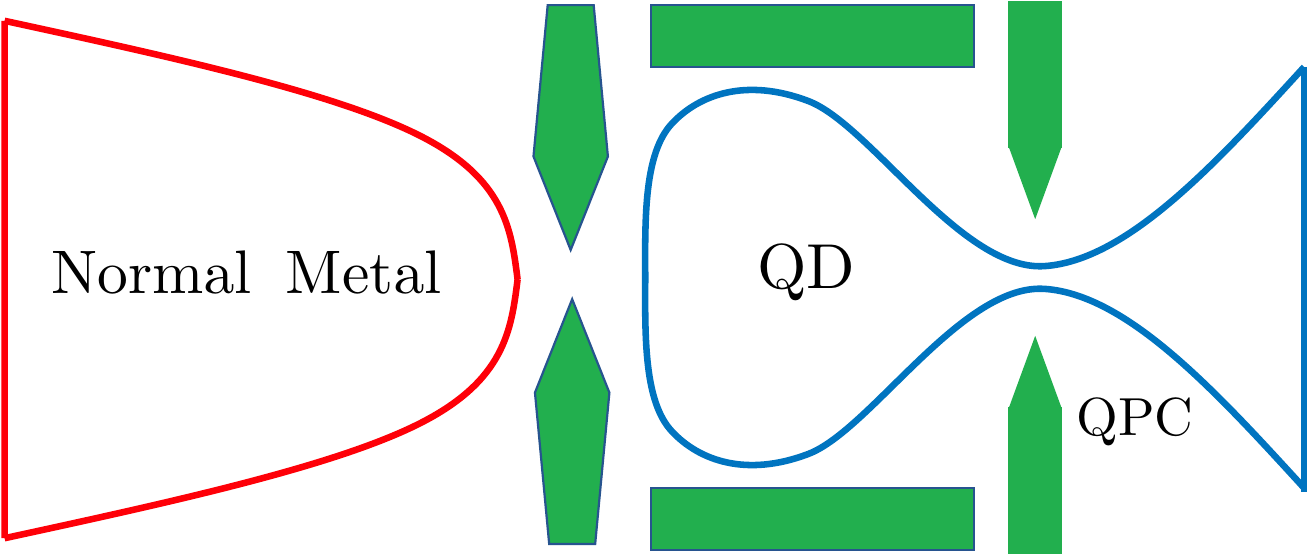}\;\;\;\;\;
\includegraphics[height=19mm]{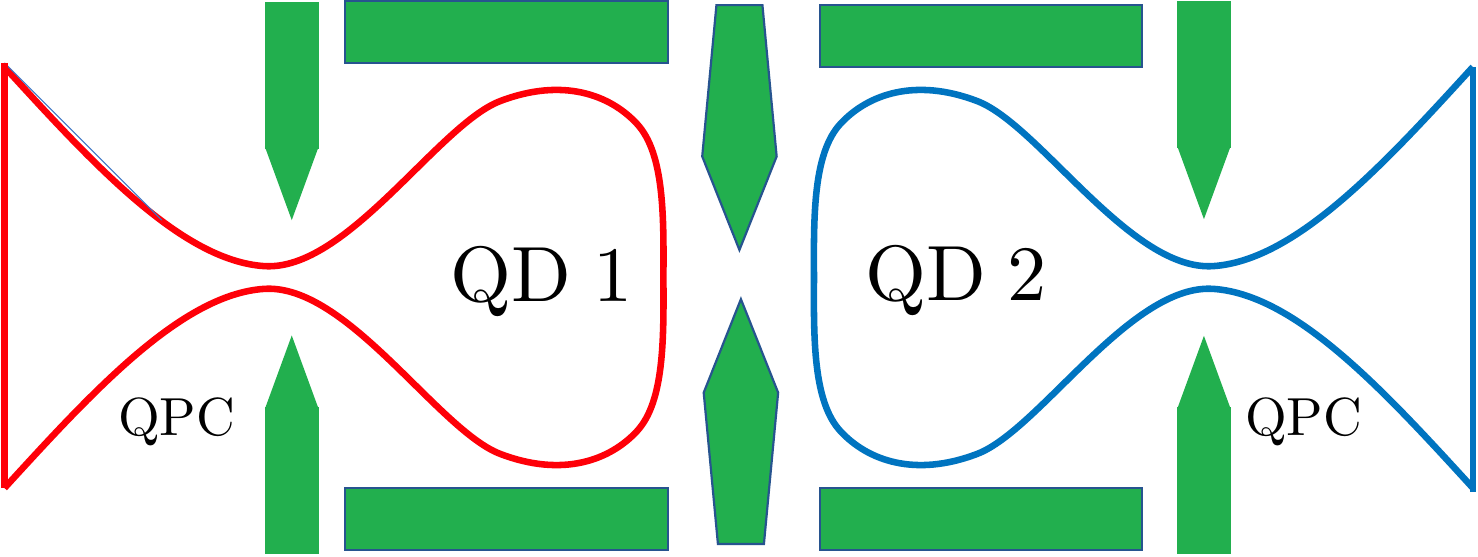}
\caption{Cartoons of three setups discussed in the paper. Left: tunnel contact between two normal metals.
Center: Tunnel contact between a normal metal and charge Kondo circuit. Right: tunnel contact between
two charge Kondo circuits. }
\label{fig:setups}
\end{figure}

This section recalls the physics of the charge Kondo effect and the model used in the rest of the paper. It follows the Matveev--Andreev
theory~\cite{Flensberg93,Matveev95,FurusakiMatveev95,AndreevMatveev01,MatveevAndreev02} and its non-perturbative solution as used in Refs.~\cite{NHK24,NRMK26}; the notation is that of Ref.~\cite{NRMK26}.

\subsection{Charge Kondo effect}
The building block of a charge Kondo circuit is a large metallic island (``quantum dot'', QD) coupled to a lead through one or several single-mode
quantum point contacts (QPCs). Its mean charge is set by the dimensionless gate voltage $N(V_g)=CV_g/e$ and the charging energy $E_C=e^2/2C$ ($C$ is the capacitance). For weak tunnelling the charge is quantised: for integer $N$ (Coulomb valleys) it is
well defined, whereas for half-integer $N$ (Coulomb peaks) two charge states $n$ and $n+1$ are degenerate. In this regime the Kondo mapping of Ref.~\cite{Matveev91} identifies:
\begin{itemize}
\item the location of an electron (in or out of the island) with an \emph{isospin} (pseudospin) $\tfrac12$, whose two states are the two degenerate charge states at a Coulomb peak,
\item the electron spin projections $\uparrow,\downarrow$ (for a spin-degenerate point contact), or equivalently the number of QPCs in the quantum Hall realisation, with the \emph{screening channels}.
\end{itemize}
No magnetic degree of freedom is required, the gate voltage plays the role of the magnetic field acting on the pseudospin, and the channel degeneracy is controlled by the
transmissions of the QPCs. This mapping requires charge quantisation and holds for weak to intermediate transmissions. In this paper we work instead with almost transparent QPCs, $|r|\ll1$~\cite{Flensberg93,Matveev95,FurusakiMatveev95}. There the island is in the \emph{mesoscopic Coulomb blockade} regime~\cite{AleinerGlazman98,AleinerBG02}: the charge is not quantised, all charge states contribute, and Coulomb-blockade oscillations survive only with an amplitude $\propto|r|$. There is no two-level pseudospin. However, the low-energy theory has the structure of the same NFL fixed point, which near a Coulomb peak takes the form of a Majorana resonant level (Sec.~\ref{sec:intro:charge}). The term ``charge Kondo'' then refers to this fixed point. Two spin projections give the two-channel Kondo (2CK) model~\cite{Matveev95,FurusakiMatveev95}, and a magnetic field or any asymmetry between the channels
lifts the degeneracy and drives a crossover to the single-channel Kondo (1CK) regime~\cite{NKK10,LeHur01,LeHurSeelig02}. For a spin-degenerate QPC the asymmetry of the reflection coefficients, $|r_\uparrow|\neq|r_\downarrow|$, induced by the Zeeman field is the main effect of a weak field. It gaps the Majorana width at all gate voltages and restores the Fermi-liquid behaviour below a temperature $T_{\min}\propto(B/B_C)^2$, where $B_C$ is the field that fully polarises the QPC (Sec.~\ref{sec:scales}). In the integer quantum Hall regime, $M$ QPCs attached to the island realise an $M$-channel
Kondo model~\cite{Iftikhar15,Iftikhar18}, which for $M>2S$ is overscreened and described by a non-Fermi-liquid (NFL) fixed point~\cite{NozieresBlandin,AffleckLudwig} with residual entropy $k_B\ln[2\cos\frac{\pi}{M+2}]$ (Eq.~(\ref{intro:Simp})).
Its zero mode is a Majorana fermion for $M=2$~\cite{EmeryKivelson92,GNT} and a Fibonacci anyon for $M=3$~\cite{LopesAS20,HanEtAl22,Piquard26}; the three-channel circuit was mapped onto quantum Brownian motion in Ref.~\cite{YiKane98}, and its thermoelectric transport was studied in Ref.~\cite{NK20}. These fixed points are unstable against channel asymmetry~\cite{FabrizioGogolinNozieres95,NKK10},
so that the NFL regime is observed only above the crossover temperature $T^*\sim|r|^2E_C$ set by the reflection amplitude $|r|$ of the QPCs. Charge Kondo circuits with two coupled islands~\cite{Pouse21}, in which the charge degeneracy involves three configurations, have realised a critical point that hosts a $\mathbb{Z}_3$ parafermion with residual entropy $\frac12k_B\ln3$~\cite{Karki23}.

\subsection{Device and Hamiltonian}
We consider a lead weakly coupled through a tunnel barrier to a charge Kondo circuit (Fig.~\ref{fig:setups}, centre; single-site circuit, SSCK) or a tunnel contact between two such circuits (double-site circuit, DSCK, Fig.~\ref{fig:setups}, right).
The SSCK is described by $H=H_L+H_R+H_T$, where $H_L=\sum_{\mathbf k\alpha}\epsilon_{\mathbf k\alpha}c^\dagger_{\mathbf k\alpha}c_{\mathbf k\alpha}$ describes the non-interacting lead ($c$ are the lead electrons, $\alpha=\uparrow,\downarrow$),
$H_R$ the interacting island strongly coupled to its own lead through the QPC, and the weak link is
\begin{equation}
H_T=\sum_{\mathbf k,\alpha}t_{\mathbf k\alpha}\,c^\dagger_{\mathbf k\alpha}d_\alpha+\mathrm{h.c.},\qquad |t_{\mathbf k\alpha}|/D\ll1,
\label{model:HT}
\end{equation}
with $d_\alpha$ the island electron operators and $D$ the bandwidth. The QD--QPC structure is described in the bosonised form~\cite{GNT,Thierry,Senechal04,KaneBoulder05}
\begin{equation}
\begin{split}
H_R={}&\sum_\alpha\epsilon_\alpha d^\dagger_\alpha d_\alpha+\sum_\alpha\frac{v_F}{2\pi}\!\int\!\ud x\big\{[\Pi_\alpha(x)]^2+[\partial_x\phi_\alpha(x)]^2\big\}\\
&+E_C\Big[\hat n+\frac1\pi\sum_\alpha\phi_\alpha(0)-N(V_g)\Big]^2-\frac D\pi\sum_\alpha|r_\alpha|\cos[2\phi_\alpha(0)],
\end{split}
\label{model:HR}
\end{equation}
where $\phi_\alpha$ is the bosonic displacement field of the QPC with $[\phi_\alpha(x),\Pi_{\alpha'}(x')]=\ri\pi\delta(x-x')\delta_{\alpha\alpha'}$ ($\Pi_\alpha$ is the conjugate momentum), $v_F$ is the Fermi velocity, $\hat n$ counts the
electrons that entered the island through the weak link, and $\frac1\pi\sum_\alpha\phi_\alpha(0)$ counts those that entered through the QPC. The last term describes backscattering at the QPC with small reflection amplitudes, $|r_\alpha|\ll1$ (see also \cite{Kis2027a} for discussion of the finite size tunnelling area effects). Without the charging term, this is the Kane--Fisher problem of a single impurity in a one-channel Luttinger liquid~\cite{KaneFisher92a,KaneFisher92b,KaneFisher92c,FurusakiNagaosa93} (for a resonant level side-coupled to a Luttinger liquid see Ref.~\cite{LernerYY08}; a quantum circuit simulation of a Tomonaga--Luttinger liquid with an impurity was realised in Ref.~\cite{AnthoreIBPCOGP18}), here at the non-interacting point; the charging energy pins the total charge field and turns the weak backscattering into the relevant perturbation that drives the charge Kondo physics~\cite{Matveev95,FurusakiMatveev95}. For the symmetric 2CK circuit
$|r_\uparrow|=|r_\downarrow|=|r|$. The model is valid for $T\ll E_C$, $|r|\ll1$ and, since the voltage and the temperature drop at the weak link, to linear order in the bias.

\subsection{Correlation function and density of states}
Following Matveev and Andreev~\cite{AndreevMatveev01,MatveevAndreev02} (see also the tunnelling spectroscopy of quantum charge fluctuations in Ref.~\cite{MatveevGB96a}), the interaction effects are absorbed by replacing $d_\alpha\to d_\alpha\hat F$ in Eq.~(\ref{model:HT}), where $\hat F$ lowers the island charge, $[\hat F,\hat n]=\hat F$. The tunnelling density of states of the island at the weak link is then
\begin{equation}
\nu_D(T,\epsilon)=\nu_{D,0}\,T\cosh\frac{\epsilon}{2T}\int_{-\infty}^{\infty}\!\ud t\,e^{\ri\epsilon t}\,\frac{K\big(\frac1{2T}+\ri t\big)}{\cosh(\pi Tt)},
\label{model:dos}
\end{equation}
where $\nu_{D,0}$ is the density of states that is not renormalised by the interaction, and the interaction is contained in the correlation function
$K(\tau)=\langle T_\tau\hat F(\tau)\hat F^\dagger(0)\rangle=Z(\tau)/Z(0)$, a ratio of bosonic functional integrals with the Coulomb term evaluated for the charge history $n_\tau(t)=\theta(t)\theta(\tau-t)$,
$S_C=E_C\int\!\ud t\,[n_\tau(t)+\frac1\pi\sum_\alpha\phi_\alpha(0,t)-N]^2$. Equation~(\ref{model:dos}) is the starting point of Sec.~\ref{sec:currents}: the transport integrals $L_n$ and the transmission coefficient depend on the circuit only through $K$.
With the charge and spin fields $\phi_{\rho,\sigma}=(\phi_\uparrow\pm\phi_\downarrow)/\sqrt2$, charge and spin decouple,
\begin{equation}
K(\tau)=K_\rho(\tau)\,K_\sigma(\tau),\qquad K_\rho(\tau)=\frac{\pi^2T}{2\gamma E_C}\frac{1}{|\sin\pi T\tau|},
\label{model:K}
\end{equation}
with $\gamma=e^{C_E}\simeq1.78$ ($C_E\simeq0.577$ is Euler's constant); $K_\rho$ is obtained for $T\ll E_C$, $\tau\gg E_C^{-1}$. Any finite $|r|$ is negligible for the charge mode, which is blocked by the Coulomb interaction, whereas it changes dramatically the dynamics of the unblocked spin mode, whose correlator $K_\sigma$ is non-trivial.
For the circuit tuned to the 1CK state (one QPC closed) the same procedure gives a Fermi-liquid kernel, which is accessible perturbatively,
\begin{equation}
K(\tau)=\Big(\frac{\pi^2T}{\gamma E_C}\Big)^2\frac{1}{\sin^2\pi T\tau}\Big[1-2\gamma\xi|r|\cos2\pi N+4\pi^2\xi\gamma|r|\frac{T}{E_C}\sin2\pi N\cot\pi T\tau\Big],
\label{model:K1CK}
\end{equation}
with $\xi\simeq1.59$, whose density of states is $\nu/\nu_{D,0}\propto\epsilon^2+(\pi T)^2$.

\subsection{Non-perturbative solution: Majorana resonant level}
To obtain $K_\sigma$ beyond perturbation theory in $|r|$, the backscattering term
\[
H_{\rm BS}=-\frac{2D}\pi|r|\cos\sqrt2\phi_\rho\cos\sqrt2\phi_\sigma
\]
is simplified by replacing $\cos\sqrt2\phi_\rho$ by its mean value over the fast charge fluctuations,
$\frac{2\gamma E_C}{\pi D}\cos[\pi N-\delta\chi_\tau(t)]$, with
\[
\delta\chi_\tau(t)\simeq\frac{\pi^2T}{2E_C}\big\{\cot[\pi T(t-\tau)]-\cot\pi Tt\big\}.
\] The effective action of the spin mode is that of a boundary sine-Gordon model with the time-dependent coupling
$\tilde\lambda_\tau(t)=\Lambda(-1)^{n_\tau(t)}\cos[\pi N-\delta\chi_\tau(t)]$, $\Lambda=|r|\sqrt{2\gamma v_FE_C/\pi D}$. Refermionisation maps it to a resonant-level (Anderson-type) model,
\begin{equation}
H^{\rm eff}_\tau(t)=\int\!\ud k\Big[v_Fk\,c^\dagger_kc_k-\tilde\lambda_\tau(t)\,(c+c^\dagger)(c_k-c_k^\dagger)\Big],
\label{model:Heff}
\end{equation}
in which chiral fermions $c_k$ hybridise with the Majorana fermion $\eta=(c+c^\dagger)/\sqrt2$ of the impurity ($\mathbb Z_2$ rather than $\mathrm U(1)$ symmetry, the origin of the NFL behaviour). The model is solved exactly for the time-independent part $H^{\rm eff}_0=H^{\rm eff}_{\tau=0}$,
and the time dependence generates a correction $H'_\tau(t)=2\Lambda\{\cos\pi N-\cos[\pi N-\delta\chi_\tau(t)]\}\eta\zeta$ ($\zeta=\int\!\ud k\,(c_k-c_k^\dagger)/\sqrt2$ is the Majorana fermion of the lead) which is taken into account to first order.
The solution is non-perturbative in $|r|$ and produces the Majorana (Kondo-resonance) width
\begin{equation}
\Gamma(N)=\frac{8\gamma E_C}{\pi^2}|r|^2\cos^2(\pi N)=\Gamma_{\max}\cos^2(\pi N),
\label{model:Gamma}
\end{equation}
which vanishes at the Coulomb peaks ($N=\frac12$) and is largest in the valleys. The spin correlator has an even and an odd part in energy,
\begin{align}
K^{(0)}\Big(\frac1{2T}+\ri t\Big)&=\frac{\pi T\Gamma}{\gamma E_C}\frac{1}{\cosh\pi Tt}\int_{-\infty}^{\infty}\!\ud\omega\,\frac{e^{\omega(\frac1{2T}+\ri t)}}{(\omega^2+\Gamma^2)(1+e^{\omega/T})},\label{model:K0}\\
K^{(1)}\Big(\frac1{2T}+\ri t\Big)&=-\frac{4T}{E_C}\frac{|r|^2\sin2\pi N}{\cosh\pi Tt}\ln\frac{E_C}{T+\Gamma}\int_{-\infty}^{\infty}\!\ud\omega\,\frac{\omega\,e^{\omega(\frac1{2T}+\ri t)}}{(\omega^2+\Gamma^2)(1+e^{\omega/T})},\label{model:K1}
\end{align}
with $K=K^{(0)}+K^{(1)}$. Since $e^{\omega/2T}/(1+e^{\omega/T})=1/[2\cosh(\omega/2T)]$, Eqs.~(\ref{model:K0}), (\ref{model:K1}) are exactly the kernel (\ref{Kernel}) of Sec.~\ref{sec:SSCK} written in the dimensionless variables $z=\pi Tt$, $p=\Gamma/T$:
$K^{(0)}=\frac{\pi T}{2\gamma E_C}J_0(p,z)/\cosh z$ and $K^{(1)}=-\ri\frac{2T}{E_Cp}|r|^2\sin2\pi N\ln\frac{E_C}{T(1+p)}J_1(p,z)/\cosh z$. The parity of $K^{(0)}$ and $K^{(1)}$ in time determines which transport coefficients they
control: $K^{(0)}$ is even in time and gives a particle--hole symmetric density of states, hence it alone determines $G$ and $G_H$, whereas $K^{(1)}$ is odd (proportional to the particle--hole symmetry breaking parameter $|r|^2\sin2\pi N$) and is required for $G_T$ and the Seebeck coefficient.

\subsection{Energy scales and regimes}
\label{sec:scales}
Besides the charging energy $E_C$, which sets the Kondo temperature $T_K\sim E_C$, and the temperature $T$, the model contains the Majorana width $\Gamma(N)$ of Eq.~(\ref{model:Gamma}), with maximum $\Gamma_{\max}=8\gamma E_C|r|^2/\pi^2\sim T^*$. The ratio $p=\Gamma/T$ is the only parameter that controls the crossover, and all scaling functions of this paper depend on it.
\begin{table}[h]
\centering
\begin{tabular}{>{\raggedright\arraybackslash}p{0.21\textwidth}>{\raggedright\arraybackslash}p{0.24\textwidth}>{\raggedright\arraybackslash}p{0.43\textwidth}}
\toprule
Regime & Condition & Behaviour\\
\midrule
perturbative (weak NFL) & $|r|^2E_C\ll T\ll E_C$ or $\Gamma\ll T$ & logarithms $\ln(E_C/T)$ in $G_T$ and the noises, density of states $\propto|\epsilon|$\\
non-perturbative (``giant'' FL) & $T\ll\Gamma$ & Fermi liquid, analytic density of states; enhanced prefactors inherited from the NFL fixed point\\
asymmetry-stabilised FL & $T\ll T_{\min}=\Gamma_{\min}$ & Fermi liquid at all gate voltages, peaks included; $S\propto T$, non-sinusoidal in $N$\\
1CK & one QPC closed & Fermi liquid, perturbative in $|r|$, $\nu\propto\epsilon^2+(\pi T)^2$\\
\bottomrule
\end{tabular}
\caption{Regimes of the charge Kondo circuit (see also Table~I of Ref.~\cite{NRMK26}).}
\label{tab:regimes}
\end{table}
Near a Coulomb peak $\Gamma=\Gamma_{\max}\cos^2\pi N\simeq\Gamma_{\max}\pi^2\delta N^2$ with $\delta N=N-\frac12$, so that the temperature range $\Gamma<T$ extends over $|\delta N|\lesssim\delta N^*\simeq\frac{1}{|r|\sqrt{8\gamma}}\sqrt{T/E_C}$~\cite{AndreevMatveev01}. The NFL logarithms are therefore visible only close to the peaks and for $T\gg|r|^2E_C$, while at lower temperatures the Fermi-liquid regime with strongly renormalised prefactors is reached.
The predictions below require $|r|\ll1$ for the validity of the model itself, but not for the expansion in $\Gamma/T$.

\paragraph{Asymmetric reflection amplitudes and stabilisation of the Fermi liquid.} For $|r_\uparrow|\neq|r_\downarrow|$ we use the symmetric and antisymmetric combinations $s=|r_\uparrow|+|r_\downarrow|$ and $a=|r_\downarrow|-|r_\uparrow|$. For a Zeeman field $a\propto|r_0|B/B_C$ grows linearly with $B$, where $r_0$ is the reflection amplitude at $B=0$. The channel asymmetry contributes to the Majorana width away from the peaks~\cite{NKK10},
\begin{equation}
\Gamma(N)=\frac{2\gamma\EC}{\pi^2}\big(s^2\cos^2\pi N+a^2\sin^2\pi N\big),
\label{model:Gammaasym}
\end{equation}
which reduces to Eq.~(\ref{model:Gamma}) for $a=0$, $s=2|r|$. Two temperature scales follow: $T_{\max}=\Gamma_{\max}=2\gamma\EC s^2/\pi^2$, which is $T^*$ of the symmetric circuit, and the gap $T_{\min}=\Gamma_{\min}=2\gamma\EC a^2/\pi^2\propto|r_0|^2\EC(B/B_C)^2$. They separate three regimes: a perturbative (``weak NFL'') regime $T_{\max}\ll T\ll\EC$; the proximity of the strong-coupling 2CK fixed point for $T_{\min}\ll T\ll T_{\max}$ near the Coulomb peaks; and a Fermi-liquid regime $T\ll T_{\min}$. At $B=0$ the Fermi liquid is reached only away from the peaks, $|\delta N|\gg\delta N^*$. For $a\neq0$, $\Gamma\geq\Gamma_{\min}$ at all $N$, and the Fermi-liquid state is stabilised at every gate voltage. The 2CK fixed point is thus unstable against $a$, and for $|r_\downarrow|\to1$ (one spin channel fully reflected) the circuit becomes a 1CK circuit. Because all scaling functions depend on $\Gamma/T$ only, they remain valid with $\Gamma(N)$ of Eq.~(\ref{model:Gammaasym}). The particle--hole odd part of the kernel then carries $|r_\uparrow r_\downarrow|=(s^2-a^2)/4$ instead of $|r|^2$ (Sec.~\ref{sec:SSCK}).

\subsection{Weak link between two circuits; asymmetry and spin--orbit interaction}
For a tunnel contact between two circuits $j=1,2$ (each with its own $E_{C,j}$, $N_j$, $|r_j|$ and kernel $K_j$) the transport integrals involve $K_1(\frac1{2T}+\ri t)K_2(\frac1{2T}-\ri t)$, Eqs.~(\ref{L0DS})--(\ref{L2DS}) below, and each circuit can be in a 1CK (FL, kernel (\ref{model:K1CK})) or a 2CK (NFL, kernel (\ref{model:K0}), (\ref{model:K1})) state; $G_C=2\pi e^2\nu_{0,1}\nu_{0,2}|t|^2$ is the conductance of the central barrier for non-interacting islands.
The three combinations FL--NFL, NFL--NFL and (for a normal lead) lead--NFL are the setups of Fig.~\ref{fig:setups}. The strong-coupling limit, with the tunnel barrier replaced by an almost transparent QPC, is described by emergent $\mathbb Z_{M+N+1}$ symmetry for $M$ ($N$) QPCs on the left (right)
and requires a different (Kubo/Luttinger-field) treatment~\cite{NHK24,KarkiM26}; for two dots coupled by a point contact see Ref.~\cite{MatveevGB96b}; for the heat current across capacitively coupled dots, including an orbital Kondo regime, see Ref.~\cite{AligiaPDAR20}. We recall that Eq.~(13) of Ref.~\cite{NK18} misses a factor $2\pi$, which multiplies all $G_T$ and $S$ derived from it~\cite{NHK24}.
Two generalisations of the symmetric kernel are used below. A channel asymmetry (or a Zeeman field) lifts the channel degeneracy and replaces the width by $\Gamma=\Gamma_{\max}\cos^2\pi N+\Gamma_{\min}\sin^2\pi N$ (Eq.~(\ref{Gamma})), which is finite at all $N$ and defines the lower temperature scale $T_{\min}=\Gamma_{\min}\sim a^2E_C<T^*$ below which the Fermi liquid is stabilised (Sec.~\ref{sec:scales})~\cite{NKK10,NRMK26}.
A Rashba spin--orbit interaction in the QPC produces four reflection amplitudes and two Majorana widths $\Gamma,\Gamma_m$~\cite{NK15}, treated in Sec.~\ref{sec:SOI}.

%=====================================================================
\section{Quantum charge and heat transport across a tunnel contact: linear response regime}
\label{sec:currents}
%=====================================================================
\subsection{Charge and heat tunnel currents}
\label{sec:tunnelcurrents}
We use units $\hbar=k_B=1$ and keep the electron charge $e$ explicit. The tunnel currents between two contacts with densities of states $\nu_{1,2}(\epsilon)$ and tunnel matrix element $t_{12}$ are
\begin{align}
I_e &= -2\pi e|t_{12}|^2\int_{-\infty}^{\infty}\!\ud\epsilon\,\nu_1(\epsilon)\nu_2(\epsilon)\,[f_1(\epsilon)-f_2(\epsilon)],\label{Ie}\\
I_h &= 2\pi|t_{12}|^2\int_{-\infty}^{\infty}\!\ud\epsilon\,\epsilon\,\nu_1(\epsilon)\nu_2(\epsilon)\,[f_1(\epsilon)-f_2(\epsilon)],\label{Ih}
\end{align}
with $f_1(\epsilon)=f(\epsilon+e\Delta V,T+\Delta T)$ and $f_2(\epsilon)=f(\epsilon,T)$. In linear response~\cite{Onsager31a,Onsager31b},
\begin{equation}
\begin{pmatrix} I_e\\ I_h\end{pmatrix}=\begin{pmatrix} L_{11}&L_{12}\\ L_{21}&L_{22}\end{pmatrix}\begin{pmatrix}\Delta V\\ \Delta T\end{pmatrix},
\label{Lmatrix}
\end{equation}
where we use
\begin{equation}
\frac{\partial f}{\partial\epsilon}=-\frac{1}{4T\ch^2\frac{\epsilon}{2T}},\qquad
\frac{\partial f}{\partial T}=\frac{\epsilon}{4T^2\ch^2\frac{\epsilon}{2T}}.
\end{equation}
The electric conductance, the thermoelectric coefficient and the heat coefficient are
\begin{align}
G&=\left.\frac{\partial I_e}{\partial\Delta V}\right|_{\Delta T=0}=\frac{\pi e^2|t_{12}|^2}{2T}\int\!\ud\epsilon\,\frac{\nu_1\nu_2}{\ch^2\frac{\epsilon}{2T}},\label{G}\\
G_T&=\left.\frac{\partial I_e}{\partial\Delta T}\right|_{\Delta V=0}=\frac1T\left.\frac{\partial I_h}{\partial\Delta V}\right|_{\Delta T=0}=-\frac{\pi e|t_{12}|^2}{2T^2}\int\!\ud\epsilon\,\frac{\epsilon\,\nu_1\nu_2}{\ch^2\frac{\epsilon}{2T}},\label{GT}\\
G_H&=\left.\frac{\partial I_h}{\partial\Delta T}\right|_{\Delta V=0}=\frac{\pi|t_{12}|^2}{2T^2}\int\!\ud\epsilon\,\frac{\epsilon^2\,\nu_1\nu_2}{\ch^2\frac{\epsilon}{2T}}.\label{GH}
\end{align}
The thermopower and the thermal conductance are defined at zero charge current,
\begin{align}
S&=-\frac{\Delta V}{\Delta T}\Big|_{I_e=0}=\frac{G_T}{G},\label{S}\\
K&=\frac{\partial I_h}{\partial\Delta T}\Big|_{I_e=0}=G_H-\frac{G_T^2T}{G}=G\,T\left[\frac{G_H}{G\,T}-S^2\right].\label{K}
\end{align}

\subsection{Transport integrals and transmission coefficient}
\label{sec:transport}
We define the transport integrals
\begin{equation}
L_n(T)=\frac{1}{4T}\int_{-\infty}^{\infty}\!\ud\epsilon\,\frac{\epsilon^n}{\ch^2(\epsilon/2T)}\,\mathcal T(T,\epsilon),\qquad
\mathcal T(T,\epsilon)=2\pi|t_{12}|^2\nu_1(\epsilon,T)\nu_2(\epsilon,T),
\label{Ln}
\end{equation}
where the densities of states may depend on energy and temperature through interactions. Then $L_{11}=e^2L_0$, $L_{12}=-eL_1/T$, $L_{21}=-eL_1$, $L_{22}=L_2/T$, so that $G=e^2L_0$, $G_T=-eL_1/T$, $G_H=L_2/T$, and
\begin{equation}
S=-\frac{L_1}{e\,T\,L_0},\qquad K=\frac{\det L}{L_{11}}=\frac1T\left[L_2-\frac{L_1^2}{L_0}\right].
\label{SK}
\end{equation}
(The sign of $S$ depends on the convention for the sign of $e$; the Lorenz ratio does not.)

%=====================================================================
\section{Tunnel contact between a normal metal and a charge Kondo circuit}
\label{sec:SSCK}
%=====================================================================
\subsection{Density of states and transport integrals}
The normal lead has a constant density of states $\nu_{01}$. The density of states of the circuit follows from the exact
imaginary-time Green function $G_2(\tau)=-\nu_{02}\pi T\,K(\tau)/\sin(\pi T\tau)$ as
\begin{equation}
\begin{split}
\nu_2(\epsilon)&=-\frac1\pi\ch\!\Big(\frac{\epsilon}{2T}\Big)\!\int_{-\infty}^{\infty}\!G_2\Big(\frac{1}{2T}+\ri t\Big)e^{\ri\epsilon t}\ud t\\
&=\nu_{02}\,T\ch\!\Big(\frac{\epsilon}{2T}\Big)\!\int_{-\infty}^{\infty}\!\frac{K(\frac1{2T}+\ri t)\,e^{\ri\epsilon t}}{\ch(\pi Tt)}\ud t .
\end{split}
\label{DoS}
\end{equation}
With $g_L e^2=2\pi e^2\nu_{01}\nu_{02}|t_{12}|^2$ and $z=\pi Tt$ the transport integrals are
\begin{align}
L_0&=\frac{g_L}{2}\int\!\ud z\,\frac{K(z)}{\ch^2 z},\label{L0K}\\
L_1&=\ri\,\pi T\,\frac{g_L}{2}\int\!\ud z\,K(z)\frac{\sinh z}{\ch^3 z},\label{L1K}\\
L_2&=(\pi T)^2\frac{g_L}{2}\int\!\ud z\,K(z)\frac{2-\ch^2 z}{\ch^4 z},\label{L2K}
\end{align}
where $K(z)\equiv K(\frac{1}{2T}+\ri t)$. For $K\equiv1$ these give $L_2=(\pi T)^2g_L/3$ and a Lorenz ratio equal to one (Fermi liquid with constant density of states).
Equations (\ref{L0K})--(\ref{L2K}) are the single-site limits of the double-site expressions derived in Sec.~\ref{sec:DSCK}.

\subsection{Interaction kernel}
The setup is a quantum dot connected by two almost transmitting QPCs with small reflection amplitudes $|r_1|=|r_2|=|r|$, operated in the
mesoscopic Coulomb blockade regime~\cite{Flensberg93,Matveev95,FurusakiMatveev95,AndreevMatveev01,MatveevAndreev02}. The gate voltage $N(V_g)$ scans
Coulomb valleys (integer $N$) and Coulomb peaks (half-integer $N$) where the Kondo physics occurs. We write the kernel in terms of
a dimensionless time $z=\pi Tt$ and a dimensionless width $p=\Gamma/T$:
\begin{equation}
K(z)=\frac{\pi T}{2\gamma\EC}\frac{J_0(p,z)}{\ch z}-\ri\,\frac{2T}{\EC\,p}\,|r|^2\sin(2\pi N)\ln\!\Big[\frac{\EC}{T(1+p)}\Big]\frac{J_1(p,z)}{\ch z},
\label{Kernel}
\end{equation}
with $\gamma=e^{C_E}$ ($C_E\simeq0.577$ is Euler's constant) and the Majorana width
\begin{equation}
\begin{split}
&\Gamma=\Gamma_{\max}\cos^2(\pi N)=\frac{8\gamma\EC}{\pi^2}|r|^2\cos^2(\pi N),\\
&\Gamma=\Gamma_{\max}\cos^2(\pi N)+\Gamma_{\min}\sin^2(\pi N)\quad(\text{channel asymmetry}).
\end{split}
\label{Gamma}
\end{equation}
The second line describes asymmetric reflection amplitudes $|r_\uparrow|\neq|r_\downarrow|$, with $\Gamma_{\max}=2\gamma\EC s^2/\pi^2$ and $\Gamma_{\min}=2\gamma\EC a^2/\pi^2$ (Eq.~(\ref{model:Gammaasym})). In this case $|r|^2$ in the odd part of Eq.~(\ref{Kernel}) and in Eqs.~(\ref{L1res}) and (\ref{Sres}) below is replaced by $|r_\uparrow r_\downarrow|=(s^2-a^2)/4$~\cite{NKK10}.
The integrals
\begin{equation}
\begin{split}
J_0(p,z)&=\int_{-\infty}^{\infty}\!\ud y\,\frac{p}{y^2+p^2}\frac{\cos(zy/\pi)}{\ch(y/2)},\\
J_1(p,z)&=\int_{-\infty}^{\infty}\!\ud y\,\frac{p\,y}{y^2+p^2}\frac{\sin(zy/\pi)}{\ch(y/2)}=-\pi\frac{\partial J_0}{\partial z}
\end{split}
\label{J0J1}
\end{equation}
are even and odd in $z$-parity, respectively; $J_0$ (even in the gate voltage, particle--hole symmetric) and $J_1$ (odd in $N-\tfrac12$, $\propto\sin2\pi N$) encode the effect of particle--hole asymmetry of order $|r|^2$.

The kernel function and its first two derivatives have closed forms (Appendix~\ref{app:C}). With $a=(p+\pi)/2\pi$ and
$\mathcal F_\pm(p,z)={}_2F_1\big(1,a;a+1;-e^{\pm2z}\big)$ \cite{Abramovitz, Gradstein},
\begin{equation}
\begin{split}
J_0(p,z)&=\frac{2\pi}{p+\pi}\Big[e^{-z}\mathcal F_-(p,z)+e^{z}\mathcal F_+(p,z)\Big],\\
\partial_zJ_0(p,z)&=\frac{2p}{p+\pi}\Big[e^{-z}\mathcal F_-(p,z)-e^{z}\mathcal F_+(p,z)\Big],\\
\partial_z^2J_0(p,z)&=\frac{2p}{\pi}\Big[\frac{p}{2\pi}J_0(p,z)-\frac{1}{\ch z}\Big].
\end{split}
\label{J0hyp}
\end{equation}
We verified that the odd part of the kernel (\ref{Kernel}) reproduces Eq.~(\ref{L1res}) below: the first energy moment of the resulting density of states agrees with $\mathcal M_1$ of Sec.~\ref{sec:noiseSOI} to $10^{-13}$.

\subsection{Scaling functions}
Inserting (\ref{Kernel}) into (\ref{L0K})--(\ref{L2K}) and doing the time integrals with
$\int\!\ud z\,e^{\ri uz/\pi}/\ch^3z=(u^2+\pi^2)/(2\pi\ch\frac u2)$ and its analogues gives
\begin{align}
L_0&=\frac{g_LT}{8\gamma\EC}\,P_0\!\Big(\frac\Gamma T\Big),\label{L0res}\\
L_1&=\frac{g_LT^2}{6\pi\EC}|r|^2\sin(2\pi N)\ln\!\Big(\frac{\EC}{\Gamma+T}\Big)P_1\!\Big(\frac\Gamma T\Big),\label{L1res}\\
L_2&=\frac{g_LT^3}{48\gamma\EC}\,P_2\!\Big(\frac\Gamma T\Big),\qquad \frac{L_2}{L_0}=\frac{T^2}{6}\frac{P_2}{P_0},\label{L2res}
\end{align}
with the universal functions of $x=\Gamma/T$~(see also Ref.~\cite{Aristov07}, where similar integrals were considered for Luttinger-liquid problems)
\begin{align}
P_0(x)&=\int\!\ud z\,\frac{x}{\ch^2\frac z2}\frac{\pi^2+z^2}{x^2+z^2}=4x+2\pi\Big(1-\frac{x^2}{\pi^2}\Big)\psig\!\Big(\frac12+\frac{x}{2\pi}\Big),\label{P0}\\
P_1(x)&=\int\!\ud z\,\frac{1}{\ch^2\frac z2}\frac{z^2(\pi^2+z^2)}{x^2+z^2}=\Big(\frac{2x^3}{\pi}-2\pi x\Big)\psig\!\Big(\frac{x+\pi}{2\pi}\Big)-4x^2+\frac{16\pi^2}{3},\label{P1}\\
P_2(x)&=\int\!\ud z\,\frac{x}{\ch^2\frac z2}\frac{(z^2+\pi^2)(z^2+3\pi^2)}{x^2+z^2}\nonumber\\
&=\frac{52\pi^2x}{3}-4x^3+\Big(\frac{2x^4}{\pi}-8\pi x^2+6\pi^3\Big)\psig\!\Big(\frac12+\frac{x}{2\pi}\Big).\label{P2}
\end{align}
Here $\psig(z)=\sum_{n\ge0}(n+z)^{-2}$ is the trigamma function (derivation in Appendix~\ref{app:A}); we checked Eqs.~(\ref{P0})--(\ref{P2}) against direct numerical integration. Limits:
\begin{align}
&x\ll1:\quad P_0\to\pi^3,\quad P_1\to\tfrac{16\pi^2}{3},\quad P_2\to3\pi^5,\\
&x\gg1:\quad P_0\to\tfrac{16\pi^2}{3x},\quad P_1\to\tfrac{16\pi^4}{5x^2},\quad P_2\to\tfrac{96\pi^4}{5x}.
\end{align}
Near the Coulomb peaks $x\ll1$ if $T\gg\Gamma$, whereas in the valleys $x\gg1$ at $T\ll\Gamma$.
The thermopower is
\begin{equation}
S=-\frac{1}{e}\frac{4\gamma}{3\pi}|r|^2\sin(2\pi N)\ln\!\Big(\frac{\EC}{T+\Gamma}\Big)\frac{P_1}{P_0}.
\label{Sres}
\end{equation}
Unlike $L_0$ and $L_2$, where the temperature prefactor does not depend on gate voltage or on the particle--hole breaking parameter $|r|$, the thermopower carries the factor $\sin(2\pi N)$ and a logarithm.

\paragraph{Thermopower of asymmetric channels: restoration of the Fermi liquid.}
\label{sec:asymS}
In the Fermi-liquid limit $x\gg1$, $P_1/P_0\to3\pi^2/(5x)$, and Eq.~(\ref{Sres}) becomes
\begin{equation}
S\simeq-\frac1e\,\frac{4\pi\gamma}{5}\,|r_\uparrow r_\downarrow|\,\sin(2\pi N)\,\frac{T}{\Gamma}\,\ln\frac{\EC}{\Gamma}\qquad(T\ll\Gamma).
\label{Sasym}
\end{equation}
For symmetric channels this holds only in the valleys. Near a peak $\Gamma\to0$, and the maximum over $N$, reached at $|\delta N|\sim\delta N^*$, is $S_{\max}\simeq\frac2e|r|\sqrt{T/\EC}\,\ln(\EC/T)$~\cite{AndreevMatveev01}, so that $S_{\max}/T$ diverges as $T\to0$. For asymmetric channels $\Gamma\geq\Gamma_{\min}$, and for $T\ll T_{\min}$ Eq.~(\ref{Sasym}) holds at all gate voltages~\cite{NKK10}. For $a\ll s$ the thermopower is then not sinusoidal in $N$. To logarithmic accuracy its extrema lie at $N\simeq\frac12\pm a/(\pi s)$, where $\Gamma=2\Gamma_{\min}$, and
\begin{equation}
S_{\max}\simeq\frac1e\,\frac{\pi^3}{10}\,\frac{T}{\EC}\,\frac{s}{a}\,\ln\frac{\EC}{2\Gamma_{\min}}\equiv\frac1e\frac{T}{E_0},\qquad
E_0=\frac{10}{\pi^3}\,\EC\,\frac{a}{s}\,\ln^{-1}\frac{\EC}{2\Gamma_{\min}} .
\label{Smaxasym}
\end{equation}
The linear-in-$T$ Fermi-liquid law is thus restored. The role of the Fermi energy is played by $E_0\propto\EC(B/B_C)$, up to a logarithm, which vanishes as $B\to0$: a ``giant'' Fermi liquid stabilised by the magnetic field~\cite{NKK10}. We checked Eq.~(\ref{Smaxasym}) against the full expression (\ref{Sres}) with the width (\ref{model:Gammaasym}); the agreement is within $0.5\%$ for $T/\Gamma_{\min}\lesssim10^{-3}$. The crossover temperature $T_{\min}$ appears as the temperature below which $S_{\max}/T$ saturates, and as a maximum of $\partial S_{\max}/\partial B$ at the field where $T_{\min}(B)\sim T$~\cite{NKK10}.

A dual (Laplace-transform) representation of these functions, which gives their expansions and a fast numerical evaluation, is described in Appendix~\ref{app:G}.

\subsection{Resonant level model: scaling functions}
\label{sec:RLM}
The simplest system in which the crossover between narrow and wide spectral features is controlled by a single width is the non-interacting resonant level model (RLM)~\cite{Anderson61,StoneLee85,Buttiker88}: a level at the Fermi energy hybridised with a reservoir with width $\Gamma$. The tunnelling density of states of the level, and therefore the transmission coefficient of the tunnel contact, are Lorentzians, $\mathcal T_{\rm RLM}(\epsilon)\propto\Gamma^2/(\epsilon^2+\Gamma^2)$~\cite{MeirWingreen92,JauhoWM94}; the shot noise of resonant-tunnelling structures is reviewed in Ref.~\cite{BlanterButtiker00}. The RLM is one of the reference models used in Ref.~\cite{PK26} to test the universality of the generalised Wiedemann--Franz law and of the noise relations of Sec.~\ref{sec:genWF} (together with the two-stage Kondo model; the corresponding analysis is in the Supplemental Material of Ref.~\cite{PK26}). It is also the parent of the Majorana scaling functions of this paper: the functions $P_n$ are Lorentzian integrals with additional polynomial weights, which stem from the Coulomb-blockade factor $1/\cosh z$ in the kernel $K$, while the RLM functions are the pure Lorentzian integrals $\mathcal M_k$ of Appendix~\ref{app:A}.

A contact (Coulomb) interaction $U$ between the level and the conduction electrons turns the RLM into the interacting resonant level model (IRLM)~\cite{WiegmannFinkelstein78,Schlottmann80}, which is integrable, equivalent to the anisotropic Kondo model, and has a hybridisation width renormalised to an interaction-dependent power law; its equilibrium and non-equilibrium transport have been obtained by Bethe ansatz, boundary conformal field theory, numerical and functional renormalisation group methods~\cite{MehtaAndrei06,Doyon07,BordaVZ07,BoulatSS08,KarraschPBM10,KennesMeden13,FretonBoulat14}. The interaction replaces the Lorentzian transmission by a non-Lorentzian one, so the IRLM scaling functions depend on an additional parameter and interpolate between the non-interacting RLM and the strongly correlated regime of the charge Kondo circuit; their thermoelectric and noise counterparts are beyond the scope of these Lecture Notes.
We give the RLM scaling functions in the notation of this paper; they follow from the dual representation of Appendix~\ref{app:G} (by the same Laplace-transform steps) and were checked numerically.

With $p=\Gamma/T$ and the bare moments $\mathcal M_0=\frac{2}{\pi p}\psig$, $\mathcal M_1=4-p^2\mathcal M_0$, and $\int\ud x\,\frac{x\tanh\frac x2}{(x^2+p^2)\cosh^2\frac x2}=-\partial_p(p\mathcal M_0)=-\psi^{(2)}/\pi^2$ (all $\psi^{(n)}$ at $\frac12+\frac p{2\pi}$), the expressions (\ref{G})--(\ref{GH}) with $\nu_d=\nu_{d,0}\Gamma^2/(\epsilon^2+\Gamma^2)$ give, for a level at the Fermi energy (particle--hole symmetric, so $G_T=0$),
\begin{align}
G&=G_L\,\frac{p}{2\pi}\,\psig,&
G_H&=\frac{G_LT}{e^2}\,p^2\Big[1-\frac{p}{2\pi}\psig\Big],\label{rlm:GGH}\\
\Delta\mathcal S_{\Delta T}&=-\Delta T\,G_L\,\frac{p^2}{2\pi^2}\,\psi^{(2)},&
\Delta\mathcal S_{Q,\Delta T}&=\Delta T\,\frac{G_LT^2}{2e^2}\,p^2\Big[4+\frac{p^2}{\pi^2}\psi^{(2)}\Big].\label{rlm:noise}
\end{align}
The three universal ratios of the generalised Wiedemann--Franz law and of the $\Delta T$ noise are therefore (the Lorenz ratio $R_L=L_2/(L_0\,\pi^2T^2/3)$, and the ratios $\rho_S,\rho_Q$ of Eq.~(\ref{ns:ratios}))
\begin{align}
R_L^{\rm RLM}(p)&=\frac{3p}{\pi^2}\Big[\frac{2\pi}{\psig}-p\Big],\label{rlm:RL}\\
\rho_S^{\rm RLM}(p)&\equiv\frac{\Delta\mathcal S_{\Delta T}}{G\,\Delta T}=-\frac{p\,\psi^{(2)}}{\pi\,\psig},\label{rlm:rhoS}\\
\rho_Q^{\rm RLM}(p)&\equiv\frac{\Delta\mathcal S_{Q,\Delta T}}{T\,G_H\,\Delta T}=\frac{2\,(4\pi^2+p^2\psi^{(2)})}{4\pi^2-2\pi p\,\psig},\label{rlm:rhoQ}
\end{align}
with the limits
\begin{equation}
\begin{split}
&p\gg1:\quad (R_L,\rho_S,\rho_Q)\to(1,2,6),\\
&p\ll1:\quad R_L\simeq\frac{12p}{\pi^3},\qquad\rho_S\simeq\frac{28\zeta(3)}{\pi^3}p,\qquad\rho_Q\to2 .
\end{split}
\end{equation}
For a wide resonance ($\Gamma\gg T$) the transmission coefficient is constant on the scale of $T$ and the Fermi-liquid values are recovered. For a narrow resonance ($\Gamma\ll T$) the Lorenz ratio vanishes linearly in $\Gamma/T$, because the thermal window of width $T$ is much wider than the resonance. A narrow resonance is, in turn, the known optimum of thermoelectric conversion~\cite{MahanSofo96,EspositoLVdB09,ErdmanMBBFT17,GrestaRA19}. Since the RLM has two energy scales, the generalised Wiedemann--Franz law does not hold as a constant over a range of temperatures except in the two limits; this is the prototype of the violation of universality by an additional energy scale discussed in Ref.~\cite{PK26} (Sec.~\ref{sec:genWF}).
\begin{table}[h]
\centering
\begin{tabular}{lcccccc}
\toprule
 & \multicolumn{2}{c}{$R_L$} & \multicolumn{2}{c}{$\rho_S$} & \multicolumn{2}{c}{$\rho_Q$}\\
 & $p\ll1$ & $p\gg1$ & $p\ll1$ & $p\gg1$ & $p\ll1$ & $p\gg1$\\
\midrule
RLM (non-interacting) & $0$ & $1$ & $0$ & $2$ & $2$ & $6$\\
Majorana circuit (lead--SSCK) & $\frac32$ & $\frac95$ & $\frac83$ & $3$ & $\frac{112}{15}$ & $\frac{25}{3}$\\
\bottomrule
\end{tabular}
\caption{Limits of the universal ratios as functions of $p=\Gamma/T$ for the resonant level model and for the Majorana (charge Kondo) circuit. The strong correlations of the Coulomb-blockaded island (kernel $\propto1/\cosh z$) boost all ratios above the non-interacting values, and the Majorana-circuit limits are the plateau values of Sec.~\ref{sec:genWF}.}
\label{tab:RLMvsM}
\end{table}

%=====================================================================
\section{Single-site charge Kondo circuit with spin--orbit interaction}
\label{sec:SOI}
%=====================================================================
In a single-mode QPC with Rashba spin--orbit interaction (SOI) and an in-plane Zeeman field the spin is not conserved, and electrons are
labelled by the sub-band index $\mu=\pm$~\cite{NK15}. The backscattering potential then produces \emph{four} reflection amplitudes: two
intraband, $|r_+|,|r_-|$, and two interband, $|r_\pm|\equiv|r_{+-}|$, $|r_\mp|\equiv|r_{-+}|$. After bosonization~\cite{GNT,Thierry,Senechal04,KaneBoulder05} and refermionisation the circuit is described by
two local Majorana modes $\eta_1,\eta_2$, each hybridised with a pair of chiral fermions, i.e.\ by two copies of the two-channel Kondo model~\cite{NK15}.
Their resonance widths $\Gamma$ (intraband, $\Gamma_B$ in Ref.~\cite{NK15}) and $\Gamma_m$ (interband, $\Gamma_A$ in Ref.~\cite{NK15}) replace the single width of Sec.~\ref{sec:SSCK}.
This section gives the kernel, the transport integrals and the scaling functions of this circuit, and the resulting Lorenz ratio.

\subsection{Reflection amplitudes and Majorana widths}
Define the combinations
\begin{equation}
s=\big||r_+|+|r_-|\big|,\quad a=\big||r_+|-|r_-|\big|,\quad m_s=\big||r_\pm|+|r_\mp|\big|,\quad m_a=\big||r_\pm|-|r_\mp|\big|,
\end{equation}
so that $r_p^2\equiv|r_+r_-|=\frac14|s^2-a^2|$ and $r_q^2\equiv|r_\pm r_\mp|=\frac14|m_s^2-m_a^2|$. The two widths are
\begin{align}
\Gamma&=\Gamma_s+\Gamma_a=\frac{2\gamma\EC}{\pi^2}\big(s^2\cos^2\pi N+a^2\sin^2\pi N\big),\label{soi:Gamma}\\
\Gamma_m&=\Gamma_{ms}+\Gamma_{ma}=\frac{2\gamma\EC}{\pi^2}\big(m_s^2\cos^2\pi N+m_a^2\sin^2\pi N\big),\label{soi:Gammam}
\end{align}
with $\gamma=e^{C_E}$. We write $p=\Gamma/T$, $q=\Gamma_m/T$ and
\begin{equation}
\ell_p\equiv\ln\frac{\EC}{T+\Gamma},\qquad \ell_q\equiv\ln\frac{\EC}{T+\Gamma_m}.
\end{equation}
For vanishing interband scattering ($m_s=m_a=0$) one has $\Gamma_m=0$ and Eq.~(\ref{soi:Gamma}) reduces to the channel-asymmetric width
(\ref{Gamma}) of Sec.~\ref{sec:SSCK}, with $\Gamma_{\max}=2\gamma\EC s^2/\pi^2$ and $\Gamma_{\min}=2\gamma\EC a^2/\pi^2$; for $a=0$, $s=2|r|$ it is the symmetric width $8\gamma\EC|r|^2\cos^2\pi N/\pi^2$.
The ``spin-orbit protected'' non-Fermi-liquid regime of Ref.~\cite{NK15} corresponds to $\Gamma_m\ll T$ (interband scattering unaffected by the Zeeman field) with $\Gamma$ either small or large.

\subsection{Interaction kernel}
The kernel factorises, $K=K_cK_s$, into the charge part $K_c(\tau)=\pi^2T/[2\gamma\EC|\sin\pi T\tau|]$ and the spin part, which is expanded to first order in the particle--hole-symmetry-breaking
terms, $K=K^{(0)}_{\rm SOI}+K^{(1)}_{\rm SOI}$. The even and odd parts are
\begin{align}
K^{(0)}_{\rm SOI}\Big(\frac1{2T}+\ri t\Big)&=\frac{\pi^2T}{2\gamma\EC}\,\frac{1}{\cosh\pi Tt}\,\frac{\Gamma\Gamma_m}{\pi^2}\notag\\
&\quad\times\!\int\!\!\int\!\ud\omega\,\ud\omega'\,
\frac{e^{\ri(\omega+\omega')t}}{(\omega^2+\Gamma^2)(\omega'^2+\Gamma_m^2)}\frac{1}{\cosh\frac{\omega}{2T}\cosh\frac{\omega'}{2T}},\label{soi:K0}\\
K^{(1)}_{\rm SOI}\Big(\frac1{2T}+\ri t\Big)&=\frac{1}{\cosh\pi Tt}\,\frac{\Gamma\Gamma_m}{4\pi^2}\notag\\
&\quad\times\!\int\!\!\int\!\ud\omega\,\ud\omega'\,
\frac{(A\,\omega+B\,\omega')\,e^{\ri(\omega+\omega')t}}{(\omega^2+\Gamma^2)(\omega'^2+\Gamma_m^2)}\frac{1}{\cosh\frac{\omega}{2T}\cosh\frac{\omega'}{2T}},\label{soi:K1}
\end{align}
\begin{equation}
A=-\frac{8\pi T}{\EC\Gamma}\,r_p^2\,\sin(2\pi N)\,\ell_p,\qquad
B=-\frac{8\pi T}{\EC\Gamma_m}\,r_q^2\,\sin(2\pi N)\,\ell_q .\label{soi:AB}
\end{equation}
The normalisation $\Gamma\Gamma_m/\pi^2$ in Eq.~(\ref{soi:K0}) differs from the factor $\Gamma\Gamma_m/4\pi^2$ of Eq.~(34) of Ref.~\cite{NK15}; the latter makes $G$ a factor 4 smaller than the single-site result for $\Gamma_m\to0$ (the factor $1/32$ of Eq.~(34) of Ref.~\cite{NK15} versus $1/8$ in Eq.~(\ref{soi:L0})). Here it is fixed by the $\Gamma_m\to0$ limit; the odd part (\ref{soi:K1}) is unaffected.
Two consistency conditions fix the normalisation: (i) for $\Gamma_m\to0$ the Majorana $\eta_2$ decouples, $\Gamma_m/(\omega'^2+\Gamma_m^2)\to\pi\delta(\omega')$,
and $K_{\rm SOI}\to K$ of Eq.~(\ref{Kernel}) (with $r^2\to r_p^2$); (ii) for $\Gamma=\Gamma_m=0$ the SOI and non-SOI results coincide.
In the dimensionless time $z=\pi Tt$, with $J_0$ of Eq.~(\ref{J0J1}), the kernels are
\begin{align}
K^{(0)}_{\rm SOI}&=\frac{T}{2\gamma\EC}\,\frac{J_0(p,z)\,J_0(q,z)}{\cosh z},\label{soi:K0z}\\
K^{(1)}_{\rm SOI}&=\frac{2\ri T\sin2\pi N}{\EC\cosh z}\Big[\frac{r_p^2\,\ell_p}{p}\,\partial_zJ_0(p,z)\,J_0(q,z)+\frac{r_q^2\,\ell_q}{q}\,J_0(p,z)\,\partial_zJ_0(q,z)\Big],\label{soi:K1z}
\end{align}
which reduce for $q\to0$ ($J_0(0,z)=\pi$) to the single-site kernel (\ref{Kernel}). The density of states generated by $K_{\rm SOI}$ is analysed in Appendix~\ref{app:D}: exact one-dimensional representation, closed forms for $q\to0$, $q\gg1$ and $p,q\gg1$. Equations (\ref{soi:K0z}), (\ref{soi:K1z}) follow from $\int\!\!\int\ud u\,\ud v\,e^{\ri(u+v)z/\pi}\mathcal L_p(u)\mathcal L_q(v)=J_0(p,z)J_0(q,z)$ with $\mathcal L_p(u)=p/[(p^2+u^2)\cosh\frac u2]$, and $\int\!\!\int(\alpha u+\beta v)e^{\ri(u+v)z/\pi}\mathcal L_p\mathcal L_q=-\ri\pi\,\partial_z\!\big[\alpha J_0'(p)J_0(q)+\beta J_0(p)J_0'(q)\big]$.

\subsection{Transport integrals}
Eqs.~(\ref{L0K})--(\ref{L2K}) hold with $K\to K_{\rm SOI}$. The even kernel $K^{(0)}$ determines $L_0$ and $L_2$ and the odd kernel $K^{(1)}$ determines $L_1$. The $t$-integrals needed are
\begin{align}
\int\!\ud t\,\frac{e^{\ri\Omega t}}{\cosh^3\pi Tt}&=\frac{\Omega^2+(\pi T)^2}{2\pi^2T^3\cosh\frac{\Omega}{2T}},\;\;
\int\!\ud t\,\frac{e^{\ri\Omega t}}{\cosh^5\pi Tt}=\frac{(\pi^2T^2+\Omega^2)(9\pi^2T^2+\Omega^2)}{24\pi^4T^5\cosh\frac{\Omega}{2T}},\\
\int\!\ud t\,\frac{e^{\ri\Omega t}\sinh\pi Tt}{\cosh^4\pi Tt}&=\frac{\ri\Omega\,(\pi^2T^2+\Omega^2)}{6\pi^3T^4\cosh\frac{\Omega}{2T}},\;\;
\int\!\ud t\,\Big[\frac{2}{\cosh^5}-\frac{1}{\cosh^3}\Big]e^{\ri\Omega t}\\
&=\frac{(\pi^2T^2+\Omega^2)(3\pi^2T^2+\Omega^2)}{12\pi^4T^5\cosh\frac{\Omega}{2T}},
\end{align}
with $\Omega=\omega+\omega'$. For arbitrary constants $A,B$ in $K^{(1)}$ one finds
\begin{equation}
\int\!\ud t\,K^{(1)}_{\rm SOI}\Big(\frac1{2T}+\ri t\Big)\frac{\sinh\pi Tt}{\cosh^3\pi Tt}=\frac{\ri}{24\pi^5}\big[A\,\mathcal X_{1L}(p,q)+B\,\mathcal X_{1R}(p,q)\big],\label{soi:K1int}
\end{equation}
and therefore
\begin{align}
L_0&=\frac{g_LT}{8\gamma\pi\EC}\,\mathcal X_0(p,q),&G&=e^2L_0,\label{soi:L0}\\
L_1&=\frac{g_LT^2}{6\pi^2\EC}\sin(2\pi N)\Big[\frac{r_p^2\,\ell_p}{p}\mathcal X_{1L}(p,q)+\frac{r_q^2\,\ell_q}{q}\mathcal X_{1R}(p,q)\Big],&G_T&=-\frac{eL_1}{T},\label{soi:L1}\\
L_2&=\frac{g_LT^3}{48\gamma\pi\EC}\,\mathcal X_2(p,q),&G_H&=\frac{L_2}{T}.\label{soi:L2}
\end{align}
The thermopower is
\begin{equation}
S=-\frac{L_1}{eTL_0}=-\frac{1}{e}\frac{4\gamma}{3\pi}\sin(2\pi N)\,\frac{(r_p^2\ell_p/p)\,\mathcal X_{1L}+(r_q^2\ell_q/q)\,\mathcal X_{1R}}{\mathcal X_0}.\label{soi:S}
\end{equation}
For $\Gamma_m\to0$ Eqs.~(\ref{soi:L0})--(\ref{soi:S}) reduce to (\ref{L0res})--(\ref{Sres}) because $\mathcal X_0(p,0)=\pi P_0$, $\mathcal X_{1L}(p,0)=\pi pP_1$, $\mathcal X_2(p,0)=\pi P_2$ and $\mathcal X_{1R}(p,0)=0$.

\subsection{Scaling functions}
The three-parameter family of Sec.~\ref{sec:SSCK} is replaced by four two-variable scaling functions of $p=\Gamma/T$ and $q=\Gamma_m/T$,
\begin{align}
\mathcal X_0&=\!\int\!\!\int\!\ud u\,\ud v\,\frac{(u+v)^2+\pi^2}{\cosh\frac{u+v}{2}}\,\mathcal L_p(u)\mathcal L_q(v),\\
\mathcal X_{1L}&=\!\int\!\!\int\!\ud u\,\ud v\,\frac{u(u+v)\big[(u+v)^2+\pi^2\big]}{\cosh\frac{u+v}{2}}\,\mathcal L_p(u)\mathcal L_q(v),\;\;
\mathcal X_{1R}(p,q)=\mathcal X_{1L}(q,p),\\
\mathcal X_2&=\!\int\!\!\int\!\ud u\,\ud v\,\frac{\big[(u+v)^2+\pi^2\big]\big[(u+v)^2+3\pi^2\big]}{\cosh\frac{u+v}{2}}\,\mathcal L_p(u)\mathcal L_q(v).
\end{align}
They have the exact single-integral representations (Appendix~\ref{app:E}, Eqs.~(\ref{X0z}), (\ref{X2z}))
\begin{align}
\mathcal X_0&=2\pi\!\int\!\ud z\,\frac{J_0(p,z)J_0(q,z)}{\cosh^3z},\\
\mathcal X_2&=12\pi^3\!\int\!\ud z\,J_0(p,z)J_0(q,z)\Big[\frac{2}{\cosh^5z}-\frac1{\cosh^3z}\Big],\\
\mathcal X_{1L}&=-6\pi^3\!\int\!\ud z\,\frac{\sinh z}{\cosh^4z}\,\partial_zJ_0(p,z)\,J_0(q,z),\\
\mathcal X_{1R}&=-6\pi^3\!\int\!\ud z\,\frac{\sinh z}{\cosh^4z}\,J_0(p,z)\,\partial_zJ_0(q,z),
\end{align}
and, through the pole series (\ref{J0series}) for $J_0$, exact double-series representations. We checked these forms against the double integrals (e.g.\ $\mathcal X_0(1,2)=35.866$, $\mathcal X_{1L}(1,2)=46.910$, $\mathcal X_{1R}(1,2)=83.835$ from both).
Special cases and limits:
\begin{table}[h]
\centering
\begin{tabular}{ll}
\toprule
 & Value\\
\midrule
$q=0$ & $\mathcal X_0=\pi P_0(p)$, $\mathcal X_{1L}=\pi pP_1(p)$, $\mathcal X_{1R}=0$, $\mathcal X_2=\pi P_2(p)$\\
$p,q\to0$ & $\mathcal X_0=\pi^4$, $\mathcal X_2=3\pi^6$, $\mathcal X_{1L}=\mathcal X_{1R}=0$\\
$p,q\ll1$ & $\mathcal X_0\simeq\pi^4+\pi[4+\psi^{(2)}(\tfrac12)](p+q)$, \ $\mathcal X_{1L}\simeq\frac{16\pi^3}{3}p$, \ $\mathcal X_{1R}\simeq\frac{16\pi^3}{3}q$,\\
 & $\mathcal X_2\simeq3\pi^6+\pi\big[\frac{52\pi^2}{3}+3\pi^2\psi^{(2)}(\tfrac12)\big](p+q)$\\
$q\gg1$ & $\mathcal X_0\to\frac{4}{3q}N_0(p)$, \ $\mathcal X_2\to\frac{4}{5q}N_{X2}(p)$\\
$p,q\gg1$ & $\mathcal X_0\to\frac{3\pi^4}{pq}$, \ $\mathcal X_{1L}=\mathcal X_{1R}\to\frac{3\pi^6}{2pq}$, \ $\mathcal X_2\to\frac{12\pi^6}{pq}$\\
\bottomrule
\end{tabular}
\caption{Limits of the SOI scaling functions. $N_0$ is the Lerch-function expression of Appendix~\ref{app:B}, $N_{X2}(p)=\int\!\ud u\,\frac{p}{p^2+u^2}\frac{u}{\sinh u}(u^2+4\pi^2)(u^2+6\pi^2)$, and $\psi^{(2)}(\frac12)=-14\zeta(3)$.}
\end{table}
The $p,q\gg1$ coefficients were confirmed numerically ($\mathcal X_0pq/\pi^4=2.96$ and $\mathcal X_{1L}pq/\pi^6=1.45$ at $p=q=30$, approaching 3 and 1.5 with $O(1/p^2)$ corrections).
In the limit $q\gg1$, $p\ll1$ one finds $\mathcal X_0\to16\pi^3/3q$, $\mathcal X_2\to96\pi^5/5q$, i.e.\ the same ratio as for $p\gg1$, $q\ll1$, as required by the symmetry $p\leftrightarrow q$ of $\mathcal X_{0,2}$.

\subsection{Thermopower}
For $p,q\ll1$ (both Majorana modes at the NFL fixed point, $T\gg\Gamma,\Gamma_m$) Eq.~(\ref{soi:S}) gives the logarithmic NFL enhancement
\begin{equation}
S\simeq-\frac1e\frac{64\gamma}{9\pi^2}\sin(2\pi N)\big[r_p^2\ell_p+r_q^2\ell_q\big],
\end{equation}
and for $p,q\gg1$ (both resonances wide, Fermi-liquid regime) the logarithms are cut by the widths and $S$ becomes linear in $T$,
\begin{equation}
S\simeq-\frac1e\frac{2\pi\gamma}{3}\sin(2\pi N)\Big[\frac{r_p^2\ell_p}{p}+\frac{r_q^2\ell_q}{q}\Big],\qquad \frac1p=\frac T\Gamma,\ \frac1q=\frac T{\Gamma_m}.
\end{equation}
These are the regimes (A) and (D) of Ref.~\cite{NK15}. In the intermediate regimes the mixed limits $\mathcal X_0\to\frac{16\pi^3}{3q}$, $\mathcal X_{1L}\to\frac{9\pi^4p}{4q}$, $\mathcal X_{1R}\to\frac{16\pi^5}{5q}$ for $p\ll1\ll q$ (and $\mathcal X_0\to\frac{16\pi^3}{3p}$, $\mathcal X_{1L}\to\frac{16\pi^5}{5p}$, $\mathcal X_{1R}\to\frac{9\pi^4q}{4p}$ for $q\ll1\ll p$), confirmed numerically (to $1\%$ at $q=60$), give
\begin{align}
S_{\rm B}&\simeq-\frac\gamma e\sin2\pi N\Big[\frac{9}{16}\,r_p^2\ell_p+\frac{4\pi}{5}\,r_q^2\ell_q\,\frac{T}{\Gamma_m}\Big]\qquad(\Gamma\ll T\ll\Gamma_m),\\
S_{\rm C}&\simeq-\frac\gamma e\sin2\pi N\Big[\frac{4\pi}{5}\,r_p^2\ell_p\,\frac{T}{\Gamma}+\frac{9}{16}\,r_q^2\ell_q\Big]\qquad(\Gamma_m\ll T\ll\Gamma).
\end{align}
The thermopower keeps the logarithmic NFL term of the ungapped Majorana mode and acquires a term linear in $T$ from the gapped one, which is the structure of the regimes (B) and (C) of Ref.~\cite{NK15} (Eqs.~(42), (43) there).

\subsection{Lorenz ratio}
Because the odd kernel does not contribute to $L_0$ and $L_2$, the Lorenz ratio is
\begin{equation}
R=\frac{3}{(\pi T)^2}\Big[\frac{L_2}{L_0}-\Big(\frac{L_1}{L_0}\Big)^2\Big]=\frac{1}{2\pi^2}\frac{\mathcal X_2(p,q)}{\mathcal X_0(p,q)}-\frac{3}{\pi^2}S^2 .
\end{equation}
Neglecting the thermopower term it takes three universal values:
\begin{center}
\begin{tabular}{cccc}
\toprule
widths & kernel $K^{(0)}\propto$ & $\alpha$ in $R_{\alpha,\infty}$ & $R$\\
\midrule
$p,q\ll1$ & $1/\cosh z$ & $2$ & $3/2$\\
one of $p,q\gg1$ & $1/\cosh^2z$ & $1$ & $9/5$\\
$p,q\gg1$ & $1/\cosh^3z$ & $2/3$ & $2$\\
\bottomrule
\end{tabular}
\end{center}
This follows from $J_0(0,z)=\pi$ and $J_0(p\gg1,z)\simeq2\pi/(p\cosh z)$ in Eq.~(\ref{soi:K0z}): every gapped Majorana mode adds one power of $1/\cosh z$, so that $2/\alpha=1+n_{\rm gapped}$. Since $K\propto\cosh^{-2/\alpha}z$ gives $R_{\alpha,\infty}=3(\alpha+2)/(3\alpha+2)$ (Sec.~\ref{sec:lorenz}),
$R=3/2$, $9/5$ and $2$ for $\alpha=2,\,1,\,2/3$; the last value, $R_{2/3,\infty}=2$, was previously not identified with a member of the sequence. We confirmed the limits numerically ($R=1.995$ at $p=q=40$).
The first two values coincide with the single-site circuit of Sec.~\ref{sec:SSCK}, which is recovered for $\Gamma_m\to0$. The values $3/2\to9/5\to2$ show that the interband width provides a second tuning knob of the Lorenz ratio: for $p\gg1$ and $q$ varied from $0$ to $\infty$, $R$ rises from $9/5$ to $2$.

%=====================================================================
\section{Tunnel contact between two charge Kondo circuits}
\label{sec:DSCK}
%=====================================================================
\subsection{Derivation of the transport integrals}
Let both densities of states be given by (\ref{DoS}) with kernels $K_{1,2}$ and write $g_C=2\pi\nu_{01}\nu_{02}|t_{12}|^2$ ($G_C=e^2g_C$). In the dimensionless variables $z=\pi Tt$, $\varepsilon=\epsilon/T$,
\begin{equation}
\begin{split}
&\nu_j(\varepsilon)=\frac{\nu_{0j}}{\pi}\ch\frac\varepsilon2\,W_j(\varepsilon),\qquad
W_j(\varepsilon)=\int\!\ud z\,\frac{e^{\ri\varepsilon z/\pi}K_j(z)}{\ch z},\\
&L_n=\frac{T^ng_C}{4\pi^2}\int\!\ud\varepsilon\,\varepsilon^nW_1(\varepsilon)W_2(\varepsilon).
\end{split}
\label{LnW}
\end{equation}
Performing the $\varepsilon$ integral gives a delta-function identity. With $t_1+t_2=2t$, $t_1-t_2=2\tau$ (Jacobian 2) and $K_j^\pm$ denoting the kernels evaluated at $\tfrac{1}{2T}\pm\ri\tau$, we obtain
\begin{align}
L_0&=\frac{g_C}{2}\int\!\ud z\,\frac{K_1^+(z)K_2^-(z)}{\ch^2z},\label{L0DS}\\
L_1&=-\ri\pi T\frac{g_C}{4}\int\!\ud z\,\frac{W[K_1^+,K_2^-]}{\ch^2z},\qquad
W[K_1^+,K_2^-]=\begin{vmatrix}K_1^+&K_2^-\\ \partial_zK_1^+&\partial_zK_2^-\end{vmatrix},\label{L1DS}\\
L_2&=(\pi T)^2\frac{g_C}{2}\int\!\ud z\,\frac{(2-\ch^2z)K_1^+K_2^-+\ch^2z\,\partial_zK_1^+\partial_zK_2^-}{\ch^4z}.\label{L2DS}
\end{align}
The mixed $t$-derivative of $1/[\ch(\pi T(t+\tau))\ch(\pi T(t-\tau))]$ vanishes at $t=0$, which is why the denominators are not differentiated; the second derivative at $t=0$ equals $-2\pi^2T^2/\ch^4(\pi T\tau)$. Only the even combination of the Wronskian contributes to $L_1$. Setting $K_2=1$ (or $K_1=1$) recovers Eqs.~(\ref{L0K})--(\ref{L2K}); the overall sign of Eq.~(\ref{L1DS}) is the one for which this limit reproduces Eq.~(\ref{L1K}) (it follows from $G_T=-eL_1/T$ and Eq.~(\ref{GT}) for the double-site case).
Kernels: $K_j^\pm=K_j'\pm\ri K_j''$ with even part $K'_j$ and odd part $K''_j$ as in (\ref{Kernel}), and for the Fermi-liquid ($M=1$) circuit $K^0(z)=(\pi^2T/\gamma\EC)^2/\ch^2z$.

\subsection{FL--NFL contact}
Using $\int\!\ud z\,e^{\ri uz/\pi}/\ch^5z=(u^2+\pi^2)(u^2+9\pi^2)/(24\pi^3\ch\frac u2)$ and the analogous identities for the odd and heat integrals we find
\begin{align}
L_0^{1\text{--}2}&=\frac{\pi^2g_C\,T^3}{96\gamma^3E_{C1}^{2}E_{C2}}\,Q_0(p),\label{L0FLNFL}\\
L_1^{1\text{--}2}&=\frac{\pi g_C}{40\gamma^2}\frac{T^4}{E_{C1}^{2}E_{C2}}|r_2|^2\sin(2\pi N_2)\ln\!\frac{E_{C2}}{T(1+p)}\,Q_1(p),\label{L1FLNFL}\\
L_2^{1\text{--}2}&=\frac{\pi^2g_C\,T^5}{480\gamma^3E_{C1}^{2}E_{C2}}\,Q_2(p),\label{L2FLNFL}
\end{align}
where
\begin{align}
Q_0(p)&=\int\!\ud x\,\frac{p}{x^2+p^2}\frac{(x^2+\pi^2)(x^2+9\pi^2)}{\ch^2\frac x2}\nonumber\\&=-4p^3+\frac2\pi(p^4-10\pi^2p^2+9\pi^4)\psig\!\Big(\frac{p+\pi}{2\pi}\Big)+\frac{124\pi^2p}{3},\\
Q_1(p)&=\int\!\ud x\,\frac{x^2(x^2+\pi^2)(x^2+9\pi^2)}{(x^2+p^2)\ch^2\frac x2}\nonumber\\
&=4p^4-\frac{124\pi^2p^2}{3}-\frac2\pi(p^5-10\pi^2p^3+9\pi^4p)\psig\!\Big(\frac{p+\pi}{2\pi}\Big)+\frac{256\pi^4}{5},\\
Q_2(p)&=\int\!\ud x\,\frac{p}{x^2+p^2}\frac{(x^2+\pi^2)(x^2+9\pi^2)(2x^2+5\pi^2)}{\ch^2\frac x2}\nonumber\\
&=8p^5-\frac{308\pi^2p^3}{3}+\frac{4636\pi^4p}{15}\nonumber\\
&\quad+\Big(-\frac{4p^6}{\pi}+50\pi p^4-136\pi^3p^2+90\pi^5\Big)\psig\!\Big(\frac{p+\pi}{2\pi}\Big).
\end{align}
Limits: $Q_0(0)=9\pi^5$, $Q_1(0)=\frac{256\pi^4}{5}$, $Q_2(0)=45\pi^7$ and, for $p\gg1$, $Q_0\to\frac{256\pi^4}{5p}$, $Q_2\to\frac{2304\pi^6}{7p}$ (all verified numerically).

\subsection{NFL--NFL contact}
With $p=\Gamma_1/T$, $q=\Gamma_2/T$,
\begin{equation}
L_0=\frac{g_CT^2}{24\gamma^2E_{C1}E_{C2}}F_0(p,q),\qquad
L_2=\frac{g_CT^4}{480\gamma^2E_{C1}E_{C2}}\tilde F_2(p,q),\quad \tilde F_2=120\pi^4F_2,
\end{equation}
\begin{equation}
\begin{split}
L_1=\frac{g_CT^3}{6\gamma\pi E_{C1}E_{C2}}\Big[&\frac{|r_1|^2}{p}\ln\frac{E_{C1}}{T(1+p)}\sin(2\pi N_1)F_{1L}(p,q)\\
&+\frac{|r_2|^2}{q}\ln\frac{E_{C2}}{T(1+q)}\sin(2\pi N_2)F_{1R}(p,q)\Big],
\end{split}
\end{equation}
with the scaling functions
\begin{align}
F_0&=\frac12\int\!\!\int\!\ud u\,\ud v\,\frac{[(u-v)^2+4\pi^2](u-v)}{\sinh\frac{u-v}{2}}\,\mathcal L_p(u)\mathcal L_q(v),\\
F_{1L}&=\frac14\int\!\!\int\!\ud u\,\ud v\,u(u+v)\,\frac{[(u-v)^2+4\pi^2](u-v)}{\sinh\frac{u-v}{2}}\,\mathcal L_p(u)\mathcal L_q(v),\\
F_2&=\frac12\int\!\!\int\!\ud u\,\ud v\,\big[B(w)+uv\,C(w)+w\,D(w)\big]\,\mathcal L_p(u)\mathcal L_q(v),\qquad w=u-v,
\end{align}
$F_{1R}(p,q)=F_{1L}(q,p)$ and $\mathcal L_p(u)=\dfrac{p}{p^2+u^2}\dfrac1{\ch(u/2)}$,
\begin{align}
B(w)&=\frac{(w^4+20\pi^2w^2+64\pi^4)\,w}{120\pi^4\sinh\frac w2},&
C(w)&=\frac{(w^2+4\pi^2)\,w}{6\pi^4\sinh\frac w2},\notag\\
D(w)&=\frac{(w^2+4\pi^2)\,w^2}{24\pi^4\sinh\frac w2}.
\end{align}
(Here $B(0)=16/15$, $C(0)=4/(3\pi^2)$, $D(0)=0$.) Hence $F_0(0,0)=4\pi^4$, $F_2(0,0)=8\pi^2/15$ ($\tilde F_2(0,0)=64\pi^6$), $F_{1L}(0,0)=F_{1R}(0,0)=0$.
At a Coulomb peak of one circuit:
\begin{equation}
F_0(p,0)=\pi N_0(p),\quad F_{1L}(p,0)=\frac{\pi p}2N_1(p),\quad \tilde F_2(p,0)=\pi N_2(p),
\end{equation}
\begin{align}
N_0(x)&=\pi\Big[(4\pi^2-x^2)\Big(1-\frac{2x}\pi\Phi\big(-1,1,1+\tfrac x\pi\big)\Big)+\frac{\pi x}{2}\Big],\\
N_1(x)&=(8\pi^2x^2-2x^4)\Phi\big(-1,1,\tfrac{x+\pi}{\pi}\big)+\frac\pi4\big(4x^3-2\pi x^2-16\pi^2x+9\pi^3\big),\\
N_2(x)&=-4(3x^5-20\pi^2x^3+32\pi^4x)\Phi\big(-1,1,\tfrac{x+\pi}{\pi}\big)\notag\\
&\quad+6\pi x^4-3\pi^2x^3-40\pi^3x^2+\frac{43\pi^4x}{2}+64\pi^5,
\end{align}
where $\Phi(r,s,z)=\sum_{n\ge0}r^n/(n+z)^s$ is the Lerch function (Appendix~\ref{app:B}). Small-argument expansions:
\begin{equation}
\begin{split}
F_0(p,q\ll1)&=4\pi^4-\frac{\pi^3}{2}(16\ln2-1)(p+q),\\
\tilde F_2(p,q\ll1)&=64\pi^6-\pi^5\Big(128\ln2-\frac{43}{2}\Big)(p+q).
\end{split}
\end{equation}
The prefactors of Eqs.~(\ref{L0FLNFL})--(\ref{L2FLNFL}) and of $L_{0,1,2}$ of the NFL--NFL contact were verified numerically against the $z$-space integrals (\ref{L0DS})--(\ref{L2DS}) with the kernels of Sec.~\ref{sec:SSCK} (agreement to $10^{-5}$, the discretisation error), including the two-dimensional-integral definition of $F_{1L}$ ($F_{1L}(1,2)=121.54$ from both). Away from the peak of circuit 2 ($q\gg1$) all $F$'s reduce to the $Q$-functions:
\begin{align}
F_0&\to\frac{Q_0(p)}{4q},& \tilde F_2&\to\frac{Q_2(p)}{q},& F_{1L}&\to\frac{3p}{20q}Q_1(p),& F_{1R}&\to\frac{Q_2(p)}{60q},
\end{align}
and when both $p,q\gg1$: $F_0\to\frac{64\pi^4}{5pq}$, $F_{1L}=F_{1R}\to\frac{192\pi^6}{35pq}$, $\tilde F_2\to\frac{2304\pi^6}{7pq}$.

%=====================================================================
\section{Current and heat noise: noise scaling functions}
\label{sec:noise}
%=====================================================================
The transport coefficients of the previous sections describe the \emph{average} charge and heat currents. The same
density of states also determines their fluctuations, which are directly accessible in charge-Kondo circuits through
shot noise and through the noise generated by a temperature difference across the tunnel barrier ($\Delta T$ noise)~\cite{Lumbroso18,Sivre19,Larocque20}. Shot noise is a standard probe of mesoscopic conductors~\cite{Martin05} and of Kondo correlations in quantum dots~\cite{MeirGolub02,Zarchin08,Yamauchi11,Ferrier16,Mora09,Mora15}. In the conventional (spin) Kondo effect the residual Fermi-liquid interaction makes two-quasiparticle backscattering contribute to the shot noise. The effective charge extracted from the Fano factor of the backscattering current then takes the universal value $e^*/e=5/3$~\cite{SelaOvOK06,GogolinKomnik06,Golub06}. This result was generalised to SU($N$) Kondo dots~\cite{VitushinskyCL08,MoraLR08,Mora09}, and the enhanced effective charge was observed experimentally~\cite{Zarchin08,Yamauchi11,Ferrier16}. The $\Delta T$ noise probes quantum effects that are not accessible through shot noise~\cite{Rech20,Rebora22,Zhang22,Iyer23,Acciai25,Schiller22,Ebisu22}; for the Kondo regime see Ref.~\cite{Hasegawa21}, and for mixed charge--heat noise Refs.~\cite{Sanchez13,CrepieuxMichelini14,Eymeoud16}. Charge and heat transport through Coulomb-blockaded metallic islands (Ohmic contacts) coupled to quantum Hall edge channels, the heat Coulomb blockade and the associated current fluctuations were analysed in Refs.~\cite{JezouinPAGCJP13,SivreAPCGOJP18,MeschkeGP06,SairaMGSMP07,FeshchenkoKP14,DuttaMTLCW20,ArracheaFradkin11,AitaANF13,SlobodeniukLS13,IdrisovLS18,IdrisovLS22,BhandariCEFT18,StaeblerS23,Staebler23,SpanslattSSS24,StaeblerGS25,MoraLeHur10,Duprez21,Morel22,Parafilo26}. In this section we derive the zero-frequency charge, heat and mixed noise of the lead--SSCK
contact (Fig.~\ref{fig:setups}, centre) to lowest order in the tunnelling and to linear order in the bias, and show that they are
controlled by a small set of new universal functions $\Xi_n(p)$, $p=\Gamma/T$, that are, like $P_{0,1,2}$, closed forms in
$\psig$ and $\psi^{(2)}$. The charge, heat and mixed noises of the lead--SSCK contact were derived in Ref.~\cite{NRMK26}; here we recast them in terms of scaling functions, within the framework of Ref.~\cite{PK26}, which relates all noises to the thermoelectric coefficients (Sec.~\ref{sec:genWF}).
All closed forms and limits quoted below were re-checked numerically.

\subsection{General expressions}
The lead has temperature $T_L$ and chemical potential $\mu_L$; the dot and its lead have $T_R=T$ and $\mu_R$. We define the bias
by $\mu_R-\mu_L=eV$ and $\Delta T=T_L-T_R$. (The sign convention of $V$ differs from Sec.~\ref{sec:currents}; terms odd in $V$ must be compared with care.)
The tunnelling Hamiltonian is $H_T=\sum_{\mathbf k,\alpha}t_{\alpha}c^\dagger_{\mathbf k\alpha}d_\alpha+\mathrm{h.c.}$, the charge current
operator is $I=\ri e[H_T,N_L]$ and the heat current operator is $I_Q=\frac{\ud}{\ud t}(H_L-\mu_LN_L)$. A Keldysh expansion to second order in $t_\alpha$
(Appendix~\ref{app:F}) gives, with $\bar\nu(\epsilon)=\nu_2(\epsilon)/\nu_{02}$ and $G_L=2\pi e^2\nu_{01}\nu_{02}\sum_\alpha|t_\alpha|^2$,
\begin{align}
\langle I\rangle&=-\frac{G_L}{e}\int\!\ud\epsilon\,\bar\nu\,[f_L-f_R],&
\langle I_Q\rangle&=-\frac{G_L}{e^2}\int\!\ud\epsilon\,(\epsilon-\mu_L)\,\bar\nu\,[f_L-f_R],\label{noise:avg}\\
\mathcal S&=2G_L\int\!\ud\epsilon\,\bar\nu\,\Phi,&
\mathcal S_Q&=\frac{2G_L}{e^2}\int\!\ud\epsilon\,(\epsilon-\mu_L)^2\bar\nu\,\Phi,\label{noise:S}\\
\mathcal S_M&=\frac{2G_L}{e}\int\!\ud\epsilon\,(\epsilon-\mu_L)\,\bar\nu\,\Phi,&
\Phi&\equiv f_L+f_R-2f_Lf_R .\label{noise:SM}
\end{align}
Here $\mathcal S,\mathcal S_Q,\mathcal S_M$ are the symmetrised zero-frequency charge, heat and mixed noises,
\begin{equation*}
\mathcal S_X=2\int\!\ud\tau\,\langle\delta X(\tau)\delta X(0)\rangle .
\end{equation*}
(We write $\mathcal S$ for noise to avoid confusion with the thermopower $S$.) The average current reproduces Eq.~(\ref{Ie}). In equilibrium
$\Phi=2f(1-f)$ and Eqs.~(\ref{noise:S})--(\ref{noise:SM}) give the fluctuation--dissipation relations
\begin{equation}
\mathcal S^{\rm eq}=4TG,\qquad \mathcal S_Q^{\rm eq}=4T^2G_H,\qquad \mathcal S_M^{\rm eq}=-4T^2G_T,
\label{noise:eq}
\end{equation}
which provide a check of the formulas and of the normalisation of $\bar\nu$. Below only the excess noise $\Delta\mathcal S_X=\mathcal S_X-\mathcal S_X^{\rm eq}$ is considered.

\subsection{Density of states in reduced variables}
With $\varepsilon=\epsilon/T$, $p=\Gamma/T$, the kernel (\ref{Kernel}) and Eq.~(\ref{DoS}) give $\bar\nu=\bar\nu_{\rm even}+\bar\nu_{\rm odd}$,
\begin{equation}
\bar\nu(\epsilon)=\frac{\ch\frac\varepsilon2}{\pi}\Big[\frac{\pi T}{2\gamma\EC}A_p(\varepsilon)-\frac{2T}{\EC}\kappa_N\,B_p(\varepsilon)\Big],\qquad
\kappa_N\equiv|r|^2\sin(2\pi N)\ln\frac{\EC}{T(1+p)},
\label{noise:dos}
\end{equation}
\begin{equation}
\begin{Bmatrix}A_p(\varepsilon)\\ B_p(\varepsilon)\end{Bmatrix}=\int\!\ud x\,\frac{1}{\ch\frac x2}\begin{Bmatrix}\dfrac{p}{x^2+p^2}\\[2mm] \dfrac{x}{x^2+p^2}\end{Bmatrix}\frac{x+\varepsilon}{\sinh\frac{x+\varepsilon}2}.
\end{equation}
$A_p$ is even in $\varepsilon$ (particle--hole symmetric part) and $B_p$ is odd-in-$N-\frac12$ and contributes an energy-odd part to $\bar\nu$. Both integrals can be done in closed form in terms of the digamma function, Eqs.~(\ref{D:A}), (\ref{D:B}) of Appendix~\ref{app:D}; in particular $\bar\nu_{\rm even}$ and $\bar\nu_{\rm odd}$ are explicit analytic functions of $\epsilon$ and $\Gamma$, Eqs.~(\ref{D:nue}), (\ref{D:nuo}). This
parity decides which part of the density of states contributes to which quantity: $\varepsilon$-odd weights (shot noise, Peltier heat current, $\mathcal S_M$ for $\Delta T$) probe $\bar\nu_{\rm odd}$ and are
$\propto\kappa_N$, while $\varepsilon$-even weights probe $\bar\nu_{\rm even}$ and are independent of the particle--hole asymmetry.

\subsection{Noise scaling functions}
Besides $P_0,P_1$ and $P_2$ (Eqs.~(\ref{P0})--(\ref{P2})), the noise requires four new functions of $x=p=\Gamma/T$:
\begin{align}
\Xi_0(p)&=\int\!\ud x\,\frac{x}{x^2+p^2}\,\frac{4x-(\pi^2+x^2)\tanh\frac x2}{\ch^2\frac x2},\label{Xi0}\\
\Xi_1(p)&=\int\!\ud x\,\frac{p}{x^2+p^2}\,\frac{4\pi^2+x(\pi^2+x^2)\tanh\frac x2}{\ch^2\frac x2},\label{Xi1}\\
\Xi_2(p)&=\int\!\ud x\,\frac{x}{x^2+p^2}\,\frac{8\pi^2x-(3\pi^4+4\pi^2x^2+x^4)\tanh\frac x2}{\ch^2\frac x2},\label{Xi2}\\
\Xi_3(p)&=\int\!\ud x\,\frac{p}{x^2+p^2}\,\frac{56\pi^4+x(17\pi^4+20\pi^2x^2+3x^4)\tanh\frac x2}{\ch^2\frac x2}.\label{Xi3}
\end{align}
With $\psig$ and $\psi^{(2)}$ evaluated at $\frac12+\frac{p}{2\pi}$, they are, in closed form,
\begin{align}
\Xi_0&=12-\frac{8p}{\pi}\psig+\Big(1-\frac{p^2}{\pi^2}\Big)\psi^{(2)},\label{Xi0c}\\
\Xi_1&=4p+8\pi\,\psig-p\Big(1-\frac{p^2}{\pi^2}\Big)\psi^{(2)},\label{Xi1c}\\
\Xi_2&=12\pi^2+4p^2-16\pi p\,\psig+\Big(3\pi^2-4p^2+\frac{p^4}{\pi^2}\Big)\psi^{(2)},\label{Xi2c}\\
\Xi_3&=112\pi^3\psig-p\Big(17\pi^2-20p^2+\frac{3p^4}{\pi^2}\Big)\psi^{(2)}+92\pi^2p-12p^3.\label{Xi3c}
\end{align}
They follow from the recursions of Appendix~\ref{app:F} and were verified against direct quadrature (relative error $<10^{-16}$). Limits, with $\psi^{(2)}(\tfrac12)=-14\zeta(3)$:
\begin{table}[h]
\centering
\begin{tabular}{lcc}
\toprule
 & $p\ll1$ (Coulomb peak) & $p\gg1$ (valley)\\
\midrule
$\Xi_0$ & $12-14\zeta(3)\simeq-4.829$ & $-\dfrac{8\pi^2}{3p^2}$\\[2mm]
$\Xi_1$ & $4\pi^3$ & $\dfrac{24\pi^2}{p}$\\[2mm]
$\Xi_2$ & $3\pi^2\big[4-14\zeta(3)\big]\simeq-379.85$ & $-\dfrac{80\pi^4}{3p^2}$\\[2mm]
$\Xi_3$ & $56\pi^5$ & $\dfrac{400\pi^4}{p}$\\
\bottomrule
\end{tabular}
\caption{Limits of the noise scaling functions. For comparison $P_0\to\pi^3$, $P_1\to16\pi^2/3$, $P_2\to3\pi^5$ for $p\ll1$ and $P_0\to16\pi^2/3p$, $P_1\to16\pi^4/5p^2$, $P_2\to96\pi^4/5p$ for $p\gg1$.}
\label{tab:xi}
\end{table}

\subsection{Voltage bias}
For $T_L=T_R=T$ and $eV\ll T$, $f_L-f_R=-\frac{1}{2\ch^2(\epsilon/2T)}\frac{eV}{2T}$ and $\Phi=\frac{1}{2\ch^2(\epsilon/2T)}[1-\frac{eV}{2T}\tanh\frac{\epsilon}{2T}]$. Using the eight integrals
$\mathcal J_{1,\dots,8}$ of Appendix~\ref{app:F} one finds, besides $G=\frac{g_LT}{8\gamma\EC}e^2P_0$,
\begin{align}
\Delta\mathcal S&=eV\,\frac{G_LT}{\pi\EC}\,\kappa_N\,\Xi_0(p),\label{noise:SV}\\
\langle I_Q\rangle&=eV\,\frac{G_LT^2}{6\pi e^2\EC}\,\kappa_N\,P_1(p),\label{noise:IQV}\\
\Delta\mathcal S_Q&=\Delta\mathcal S_Q^{(a)}+\Delta\mathcal S_Q^{(b)}=eV\,\frac{G_LT^3}{6\pi e^2\EC}\,\kappa_N\,\big[8P_1(p)+\Xi_2(p)\big],\label{noise:SQV}\\
\Delta\mathcal S_M&=\Delta\mathcal S_M^{(a)}+\Delta\mathcal S_M^{(b)}=eV\,\frac{G_LT^2}{e\,\gamma\EC}\Big[\frac{P_0(p)}{2}-\frac{\Xi_1(p)}{12}\Big].\label{noise:SMV}
\end{align}
The superscripts distinguish contributions from the $O(eV)$ shift of $\epsilon-\mu_L$ (a) and from the Fermi functions (b). Eq.~(\ref{noise:SV}) is the
excess charge noise \emph{linear} in $V$: it vanishes for a particle--hole symmetric dot ($\kappa_N\propto\sin2\pi N=0$), where the leading excess noise is the
usual shot-noise term of order $V^2$ outside the linear-response expansion. In the same way, $\langle I_Q\rangle$ is the Peltier heat current, $\langle I_Q\rangle=eL_1V$ with $L_1$ of Eq.~(\ref{L1res}) (up to the sign convention for $e$).
The mixed noise $\Delta\mathcal S_M$ under voltage bias is controlled by the particle--hole symmetric part of the density of states ($P_0$ and $\Xi_1$), since its weights are even in $\epsilon$.

\subsection{Temperature bias ($\Delta T$ noise)}
For $\mu_L=\mu_R$, $T_L=T+\Delta T$, $\Delta T\ll T$: $f_L-f_R=\frac{1}{2\ch^2(\epsilon/2T)}\frac{\epsilon\Delta T}{2T^2}$, $\Phi=\frac{1}{2\ch^2(\epsilon/2T)}[1+\frac{\epsilon\Delta T}{2T^2}\tanh\frac\epsilon{2T}]$, and
\begin{align}
\langle I\rangle&=-\Delta T\,\frac{G_LT}{6\pi e\EC}\,\kappa_N\,P_1(p)=G_T\Delta T,\label{noise:IdT}\\
\langle I_Q\rangle&=-\Delta T\,\frac{G_LT^2}{48e^2\gamma\EC}\,P_2(p)=-G_H\,\Delta T,\label{noise:IQdT}\\
\Delta\mathcal S&=\Delta T\,\frac{G_LT}{12\gamma\EC}\,\Xi_1(p),\label{noise:SdT}\\
\Delta\mathcal S_Q&=\Delta T\,\frac{G_LT^3}{120e^2\gamma\EC}\,\Xi_3(p),\label{noise:SQdT}\\
\Delta\mathcal S_M&=-\Delta T\,\frac{G_LT^2}{6\pi e\EC}\,\kappa_N\,\Xi_2(p).\label{noise:SMdT}
\end{align}
Eqs.~(\ref{noise:IdT}) and (\ref{noise:IQdT}) reproduce $G_T$ and $G_H=L_2/T$ of Sec.~\ref{sec:SSCK}. The $\Delta T$ noise
(\ref{noise:SdT}) and $\Delta\mathcal S_Q$ are independent of the particle--hole asymmetry; $\Delta\mathcal S_M$ is proportional to $\kappa_N$.

\subsection{Fano factors and universal ratios}
Defining $F=\Delta\mathcal S/(2e\langle I\rangle)$ for charge and $F_Q=\Delta\mathcal S_Q/(T\langle I_Q\rangle)$ for heat (signed, so that $F_Q(\Delta T)<0$ because $\langle I_Q\rangle=-G_H\Delta T$), the prefactors cancel and
\begin{align}
F(V)&=\frac{4\gamma}{\pi}\,\kappa_N\,\frac{\Xi_0}{P_0},\qquad
F(\Delta T)=-\frac{\pi}{4\gamma\,\kappa_N}\,\frac{\Xi_1}{P_1},\label{noise:F}\\
F_Q^{(a)}(V)&=8,\qquad F_Q^{(b)}(V)=\frac{\Xi_2}{P_1},\qquad F_Q(V)=8+\frac{\Xi_2}{P_1},\qquad F_Q(\Delta T)=-\frac25\frac{\Xi_3}{P_2}.\label{noise:FQ}
\end{align}
Because $\kappa_N\propto\sin(2\pi N)$, the charge Fano factors vanish ($F(V)$) or diverge ($F(\Delta T)$) at the Coulomb peaks and valleys, but their product is independent of $|r|$ and $N$ and depends only on $p$:
\begin{equation}
F(V)\,F(\Delta T)=-\frac{\Xi_0(p)\,\Xi_1(p)}{P_0(p)\,P_1(p)}\ \longrightarrow\
\begin{cases}\dfrac{3\,[14\zeta(3)-12]}{4\pi^2}\simeq0.367,&p\ll1,\\[3mm]
\dfrac{15}{4\pi^2}+\dfrac{4}{21p^2}\simeq0.380,&p\gg1.\end{cases}
\label{noise:FF}
\end{equation}
Numerically the product varies by less than 4\% over the whole crossover ($0.3669$ at $p=10^{-4}$, $0.3758$ at $p=2$, $0.3805$ at $p=10$, $0.3800$ at $p=100$), so it is an almost gate-independent, parameter-free number.
Heat Fano factors ($p\to0$, $p\to\infty$):
\begin{align}
F_Q^{(b)}(V)&\to\frac94+\frac{9}{16}\psi^{(2)}(\tfrac12)=\frac94-\frac{63}{8}\zeta(3)\simeq-7.216,\quad
\to-\frac{25}{3}+\frac{24\pi^2}{7p^2},\\
F_Q(V)&\to8+\frac94-\frac{63}8\zeta(3)\simeq0.784,\qquad\ \ \to-\frac13+\frac{24\pi^2}{7p^2},\\
F_Q(\Delta T)&\to-\frac{112}{15}\simeq-7.467,\quad\to-\frac{25}{3}+\frac{40\pi^2}{21p^2}.
\end{align}
(The $1/p^2$ corrections were confirmed numerically.) Two further parameter-free ratios follow from (\ref{noise:SdT}) and (\ref{noise:SQdT}) together with $G=\frac{G_LT}{8\gamma\EC}P_0$ and $G_H=\frac{G_LT^2}{48e^2\gamma\EC}P_2$:
\begin{align}
\frac{\Delta\mathcal S(\Delta T)}{G\,\Delta T}&=\frac23\frac{\Xi_1}{P_0}:&&\frac83\ (p\ll1)\ \to\ 3\ (p\gg1),\\
\frac{\Delta\mathcal S_Q(\Delta T)}{T\,G_H\,\Delta T}&=\frac25\frac{\Xi_3}{P_2}:&&\frac{112}{15}\ (p\ll1)\ \to\ \frac{25}{3}\ (p\gg1).
\end{align}
For a non-interacting dot with constant density of states the same ratios are $2$ and $6$, respectively.
These Fano factors differ in nature from those of the conventional Kondo effect. There the universal effective charge $e^*/e=5/3$ of the backscattering current is a property of the Fermi-liquid fixed point and arises from two-quasiparticle scattering~\cite{SelaOvOK06,GogolinKomnik06,Golub06,VitushinskyCL08,MoraLR08}; for an impurity in a Luttinger liquid the shot noise of the backscattering current instead measures the fractional charge of the Luttinger-liquid excitations~\cite{KaneFisher94,FendleyLS95b}, and in Majorana nanowire--dot devices conductance and noise together characterise the zero modes~\cite{GruneiroAYA23}; current--current correlations also define an effective noise temperature of driven conductors~\cite{CasoAL12}. In the charge Kondo circuit the Fano factors are controlled by the Majorana width, and the parameter-free product (\ref{noise:FF}) interpolates between the non-Fermi-liquid ($p\ll1$) and Fermi-liquid ($p\gg1$) regimes.

\subsection{Discussion}
(i) The noise functions have the same structure as $P_n$: the integrals reduce to $\psig$ and $\psi^{(2)}$ at argument $\frac12+\frac{p}{2\pi}$, i.e.\ the Coulomb-peak/valley crossover is governed by the single parameter $\Gamma/T$.
(ii) $\Xi_{1,3}$ (and $P_{0,2}$) do not require particle--hole asymmetry; they characterise the NFL density of states at the peak (linear in energy, $\nu\propto\epsilon\coth\frac{\epsilon}{2T}$, Appendix~\ref{app:D}) and the Fermi-liquid one in the valley. The ratios above (8/3 vs.\ 3 and 112/15 vs.\ 25/3) are the noise analogues of the magic Lorenz ratios of Sec.~\ref{sec:lorenz} and differ from the non-interacting values $2$ and $6$.
(iii) $\kappa_N$-controlled quantities ($\Delta\mathcal S(V)$, Peltier $\langle I_Q\rangle$, $\Delta\mathcal S_M(\Delta T)$) vanish at $\sin2\pi N=0$ and are largest between peak and valley, where $\Gamma\sim T$.
(iv) The results hold for $eV,\Delta T\ll T$, lowest order in the tunnelling between the lead and the dot, $|r|^2\ll1$ and $T,\Gamma\ll\EC$, and share the validity limits of Sec.~\ref{sec:valid}. The $V^2$ excess noise and the nonlinear $\Delta T$ regime are not covered.
(v) For asymmetric reflection amplitudes the noise functions keep their form with the width (\ref{model:Gammaasym}) and the odd prefactor $|r_\uparrow r_\downarrow|$. For $T\ll T_{\min}$ the Fermi-liquid (valley) values $3$ and $25/3$ of the $\Delta T$-noise ratios then hold at all gate voltages.

%=====================================================================
\section{Current and heat noise in the spin--orbit circuit}
\label{sec:noiseSOI}
%=====================================================================
In this section the noise formalism of Sec.~\ref{sec:noise} is applied to the circuit with spin--orbit interaction of Sec.~\ref{sec:SOI}. The general expressions
(\ref{noise:avg})--(\ref{noise:SM}) and the definition of the bias (voltage $V$ with $\mu_R-\mu_L=eV$, or temperature difference $\Delta T=T_L-T_R$, both to linear order) are unchanged; only the density of states $\bar\nu=\nu_2/\nu_{02}$ is replaced by that generated by the kernel $K_{\rm SOI}=K^{(0)}_{\rm SOI}+K^{(1)}_{\rm SOI}$ of Eqs.~(\ref{soi:K0z}), (\ref{soi:K1z}), which depends on the two widths $p=\Gamma/T$ and $q=\Gamma_m/T$.
The even kernel $K^{(0)}$ generates the particle--hole symmetric part $\bar\nu_{\rm even}$ and the odd kernel $K^{(1)}$ the energy-odd part $\bar\nu_{\rm odd}$.

\subsection{Reduction to six moments of the density of states}
With $\varepsilon=\epsilon/T$, every quantity of Sec.~\ref{sec:noise} reduces to the moments
\begin{equation}
\mathcal M_k=\int\!\ud\varepsilon\,\frac{\varepsilon^k\,\bar\nu(\varepsilon)}{\cosh^2\frac\varepsilon2},\qquad
\mathcal N_k=\int\!\ud\varepsilon\,\frac{\varepsilon^k\tanh\frac\varepsilon2\,\bar\nu(\varepsilon)}{\cosh^2\frac\varepsilon2}.
\label{ns:moments}
\end{equation}
Collecting the expansions of Sec.~\ref{sec:noise} (to first order in $V$ or $\Delta T$):
\begin{align}
G&=\tfrac{G_L}{4}\mathcal M_0, & \langle I_Q\rangle_V&=\tfrac{G_LeVT}{4e^2}\mathcal M_1, & \Delta\mathcal S_V&=-\tfrac{G_LeV}{2}\mathcal N_0,\nonumber\\
\Delta\mathcal S_{Q,V}&=\tfrac{G_LeVT^2}{e^2}\Big[2\mathcal M_1-\tfrac12\mathcal N_2\Big], & \Delta\mathcal S_{M,V}&=\tfrac{G_LeVT}{e}\Big[\mathcal M_0-\tfrac12\mathcal N_1\Big],\label{ns:V}\\
\langle I\rangle_{\Delta T}&=-\tfrac{G_L\Delta T}{4e}\mathcal M_1, & \langle I_Q\rangle_{\Delta T}&=-\tfrac{G_L\Delta TT}{4e^2}\mathcal M_2, & \Delta\mathcal S_{\Delta T}&=\tfrac{G_L\Delta T}{2}\mathcal N_1,\nonumber\\
\Delta\mathcal S_{Q,\Delta T}&=\tfrac{G_L\Delta TT^2}{2e^2}\mathcal N_3, & \Delta\mathcal S_{M,\Delta T}&=\tfrac{G_L\Delta TT}{2e}\mathcal N_2.\label{ns:dT}
\end{align}
By parity, $\bar\nu_{\rm even}$ contributes to $\mathcal M_{0,2}$ and $\mathcal N_{1,3}$, and $\bar\nu_{\rm odd}$ to $\mathcal M_1$ and $\mathcal N_{0,2}$.

\subsection{Moments in the time domain}
Writing $\bar\nu(\varepsilon)=\frac{\cosh(\varepsilon/2)}{\pi}\int\!\ud z\,e^{\ri\varepsilon z/\pi}K(z)/\cosh z$ and using
\begin{equation*}
\int\!\ud\varepsilon\,\frac{e^{\ri\varepsilon z/\pi}}{\cosh\frac\varepsilon2}=\frac{2\pi}{\cosh z},\qquad
\int\!\ud\varepsilon\,\frac{e^{\ri\varepsilon z/\pi}\tanh\frac\varepsilon2}{\cosh\frac\varepsilon2}=\frac{4\ri z}{\cosh z}
\end{equation*}
(powers of $\varepsilon$ become $(-\ri\pi\partial_z)^k$),
all moments become single $z$-integrals over the products of $J_0$ functions of Sec.~\ref{sec:SOI}. With $s=1/\cosh z$, $t=\tanh z$, $\mathcal J\equiv J_0(p,z)J_0(q,z)$, $U_L=\partial_zJ_0(p,z)\,J_0(q,z)$, $U_R=J_0(p,z)\,\partial_zJ_0(q,z)$, $a_p=r_p^2\ell_p/p$, $a_q=r_q^2\ell_q/q$ and $\mathsf s\equiv\sin2\pi N$:
\begin{align}
\mathcal M_0&=\frac{T}{\gamma\EC}\!\int\!\ud z\,\mathcal J s^3, \\
\mathcal M_2&=\frac{\pi^2T}{\gamma\EC}\!\int\!\ud z\,\mathcal J\,s^3(2s^2-1),\\
\mathcal N_1&=\frac{2T}{\gamma\EC}\!\int\!\ud z\,\mathcal J s^3(1-zt),\\
\mathcal N_3&=-\frac{2\pi^2T}{\gamma\EC}\!\int\!\ud z\,\mathcal J s^3\big[3(2t^2-1)+zt(5-6t^2)\big],\\
\mathcal M_1&=-\frac{4\pi T\mathsf s}{\EC}\!\int\!\ud z\,s^3t\,(a_pU_L+a_qU_R),\\
\mathcal N_0&=-\frac{8T\mathsf s}{\pi\EC}\!\int\!\ud z\,z\,s^3(a_pU_L+a_qU_R),\\
\mathcal N_2&=\frac{8\pi T\mathsf s}{\EC}\!\int\!\ud z\,s^3(a_pU_L+a_qU_R)\big[z(2t^2-1)-2t\big].
\end{align}
We verified each of these seven expressions against direct integration of the moments over energy (with $\bar\nu$ built from $K_{\rm SOI}$ at $p=1$, $q=2$): agreement to $10^{-13}$.

\subsection{Noise scaling functions of the SOI circuit}
The first (even) group contains $\mathcal X_0,\mathcal X_2$ of Sec.~\ref{sec:SOI} and two new functions,
\begin{align}
\Xi^{S}_1(p,q)&=12\pi\!\int\!\ud z\,J_0(p,z)J_0(q,z)\,\frac{1-z\tanh z}{\cosh^3z},\label{ns:Xi1S}\\
\Xi^{S}_3(p,q)&=120\pi^3\!\int\!\ud z\,J_0(p,z)J_0(q,z)\,\frac{3(1-2\tanh^2z)-z\tanh z\,(5-6\tanh^2z)}{\cosh^3z}.\label{ns:Xi3S}
\end{align}
The second (odd) group is, as for $\mathcal X_{1L,1R}$, a pair of functions related by $F_R(p,q)=F_L(q,p)$:
\begin{align}
\Xi^{L}_0(p,q)&=4\pi\!\int\!\ud z\,\frac{z}{\cosh^3z}\,\partial_zJ_0(p,z)\,J_0(q,z),\label{ns:Xi0L}\\
\Xi^{L}_2(p,q)&=24\pi^3\!\int\!\ud z\,\frac{2\tanh z+z\,(1-2\tanh^2z)}{\cosh^3z}\,\partial_zJ_0(p,z)\,J_0(q,z).\label{ns:Xi2L}
\end{align}
By construction they reduce to the single-site functions of Sec.~\ref{sec:noise},
\begin{equation}
\Xi^S_{1,3}(p,0)=\pi\,\Xi_{1,3}(p),\qquad \Xi^L_{0,2}(p,0)=\pi\,p\,\Xi_{0,2}(p),\qquad \Xi^R_{0,2}(p,0)=0,
\end{equation}
which we confirmed numerically (relative deviation $<10^{-6}$ at $p=1.3$), so that the SOI results below reduce to those of Sec.~\ref{sec:noise} for $\Gamma_m\to0$ (replace $\kappa_N\Xi_n\to\Sigma[\Xi_n]$, $P_{0,2}\to\mathcal X_{0,2}/\pi$, $\Xi_{1,3}\to\Xi^S_{1,3}/\pi$). The odd functions enter only through the combination
\begin{equation}
\Sigma[F]\equiv\frac{\sin2\pi N}{\pi}\Big[\frac{r_p^2\ell_p}{p}F_L(p,q)+\frac{r_q^2\ell_q}{q}F_R(p,q)\Big],
\end{equation}
with $\Sigma_0=\Sigma[\Xi_0]$, $\Sigma_1=\Sigma[\mathcal X_1]$, $\Sigma_2=\Sigma[\Xi_2]$ and $\mathcal X_1\equiv(\mathcal X_{1L},\mathcal X_{1R})$ of Sec.~\ref{sec:SOI}; $\Sigma_1$ is the combination that appears in $L_1=g_LT^2\Sigma_1/(6\pi\EC)$.
Their limits are collected in Table~\ref{tab:xiS}.
\begin{table}[h]
\centering
\begin{tabular}{lcc}
\toprule
 & $p,q\ll1$ & $p,q\gg1$\\
\midrule
$\Xi^S_1$ & $4\pi^4$ & $\dfrac{72\pi^4}{5pq}$\\[2mm]
$\Xi^S_3$ & $56\pi^6$ & $\dfrac{1872\pi^6}{7pq}$\\[2mm]
$\Xi^{L}_0,\ \Xi^R_0$ & $\pi p\,[12-14\zeta(3)],\ \ \pi q\,[12-14\zeta(3)]$ & $-\dfrac{6\pi^4}{5pq}$ (both)\\[2mm]
$\Xi^{L}_2,\ \Xi^R_2$ & $3\pi^3p\,[4-14\zeta(3)],\ \ 3\pi^3q\,[4-14\zeta(3)]$ & $-\dfrac{468\pi^6}{35pq}$ (both)\\
\bottomrule
\end{tabular}
\caption{Limits of the SOI noise scaling functions ($\mathcal X_0\to\pi^4,\ \frac{3\pi^4}{pq}$, $\mathcal X_2\to3\pi^6,\ \frac{12\pi^6}{pq}$, $\mathcal X_{1L,1R}\to\frac{16\pi^3}{3}(p,q),\ \frac{3\pi^6}{2pq}$ for comparison). The large-argument coefficients were obtained from $J_0(p,z)\simeq2\pi/(p\cosh z)$ and confirmed numerically at $p=q=30$ (within the $O(1/p^2)$ corrections of 1--2\%).}
\label{tab:xiS}
\end{table}

\subsection{Results}
\paragraph{Voltage bias} ($eV\ll T$):
\begin{align}
\Delta\mathcal S&=eV\,\frac{G_LT}{\pi\EC}\,\Sigma_0,\qquad
\langle I_Q\rangle=eV\,\frac{G_LT^2}{6\pi e^2\EC}\,\Sigma_1\ (=eV L_1),\\
\Delta\mathcal S_Q&=eV\,\frac{G_LT^3}{6\pi e^2\EC}\,\big[8\Sigma_1+\Sigma_2\big],\qquad
\Delta\mathcal S_M=eV\,\frac{G_LT^2}{e\gamma\EC}\Big[\frac{\mathcal X_0}{2\pi}-\frac{\Xi^S_1}{12\pi}\Big].
\end{align}
\paragraph{Temperature bias} ($\Delta T\ll T$):
\begin{align}
\langle I\rangle&=-\Delta T\,\frac{G_LT}{6\pi e\EC}\,\Sigma_1,\qquad
\langle I_Q\rangle=-\Delta T\,\frac{G_LT^2}{48\pi e^2\gamma\EC}\,\mathcal X_2,\\
\Delta\mathcal S&=\Delta T\,\frac{G_LT}{12\pi\gamma\EC}\,\Xi^S_1,\qquad
\Delta\mathcal S_Q=\Delta T\,\frac{G_LT^3}{120\pi e^2\gamma\EC}\,\Xi^S_3,\\
\Delta\mathcal S_M&=-\Delta T\,\frac{G_LT^2}{6\pi e\EC}\,\Sigma_2.
\end{align}
The currents reproduce $G_T=-eL_1/T$ and $G_H=L_2/T$ of Sec.~\ref{sec:SOI}. As in the single-site circuit, the charge noise under voltage bias, the Peltier current and the mixed noise under $\Delta T$ are odd in the particle--hole asymmetry ($\propto\sin2\pi N$), whereas $\Delta\mathcal S_{\Delta T}$, $\Delta\mathcal S_{Q,\Delta T}$ are not.

\subsection{Fano factors and universal ratios}
With $F=\Delta\mathcal S/(2e\langle I\rangle)$ and $F_Q=\Delta\mathcal S_Q/(T\langle I_Q\rangle)$ (signed, as in Sec.~\ref{sec:noise}),
\begin{align}
F(V)&=4\gamma\,\frac{\Sigma_0}{\mathcal X_0},\qquad F(\Delta T)=-\frac{\Xi^S_1}{4\gamma\,\Sigma_1},\qquad
F(V)F(\Delta T)=-\frac{\Sigma_0\,\Xi^S_1}{\mathcal X_0\,\Sigma_1},\label{ns:F}\\
F_Q^{(a)}(V)&=8,\quad F_Q^{(b)}(V)=\frac{\Sigma_2}{\Sigma_1},\quad F_Q(\Delta T)=-\frac25\frac{\Xi^S_3}{\mathcal X_2}.\label{ns:FQ}
\end{align}
In contrast to the single-site circuit, the product $F(V)F(\Delta T)$ is \emph{not} independent of the reflection amplitudes in general, because $\Sigma_0/\Sigma_1$ weights the two terms with different functions and different coefficients $a_p,a_q$. It becomes parameter-free (i) for $\Gamma_m\to0$ (where it reduces to Eq.~(\ref{noise:FF})), (ii) for $p,q\ll1$, where it equals $3[14\zeta(3)-12]/(4\pi^2)\simeq0.367$, and (iii) for $p,q\gg1$, where the ratios $\Xi^L_0/\mathcal X_{1L}\to-4/(5\pi^2)$ and $\Xi^{S}_1/\mathcal X_0\to24/5$ give
\begin{equation}
\begin{split}
&F(V)F(\Delta T)\to\frac{96}{25\pi^2}\simeq0.389,\\
&F_Q^{(b)}(V)\to-\frac{312}{35},\qquad F_Q(V)\to-\frac{32}{35},\qquad F_Q(\Delta T)\to-\frac{312}{35}.
\end{split}
\end{equation}
(For $p,q\ll1$: $F_Q^{(b)}(V)\to\frac94-\frac{63}8\zeta(3)\simeq-7.216$, $F_Q(\Delta T)\to-\frac{112}{15}$.) The two quantities that involve only the even kernel are parameter-free for all $(p,q)$:
\begin{equation}
\mathcal R_S\equiv\frac{\Delta\mathcal S(\Delta T)}{G\,\Delta T}=\frac23\frac{\Xi^S_1}{\mathcal X_0},\qquad
\mathcal R_Q\equiv\frac{\Delta\mathcal S_Q(\Delta T)}{T\,G_H\,\Delta T}=\frac25\frac{\Xi^S_3}{\mathcal X_2},
\label{ns:ratios}
\end{equation}
which interpolate monotonically between the limits in Table~\ref{tab:RSRQ}.

\paragraph{Closed form for a kernel $\propto\cosh^{-2/\alpha}z$.}
When $K^{(0)}\propto\cosh^{-m}z$ with $m=2/\alpha$ (the regimes of Sec.~\ref{sec:SOI}: $m=1,2,3$ for zero, one and two gapped Majorana modes), $J_0(p,z)J_0(q,z)\propto s^{m-1}$ and the integrals in (\ref{ns:ratios}) follow from $\int\!\ud z\,\cosh^{-n}z$ and $\int\!\ud z\,z\tanh z\cosh^{-n}z=\frac1n\int\!\ud z\,\cosh^{-n}z$. The result is, with $n=m+2$,
\begin{equation}
\mathcal R_S=\frac{4(m+1)}{m+2}=\frac{2(\alpha+2)}{\alpha+1},\qquad
\mathcal R_Q=\frac{4(3m+4)(m+3)}{(m+2)(m+4)}=\frac{2(2\alpha+3)(3\alpha+2)}{(\alpha+1)(2\alpha+1)},
\label{ns:magic}
\end{equation}
the noise counterparts of the magic Lorenz ratios $R_{\alpha,\infty}=3(\alpha+2)/(3\alpha+2)$ of Sec.~\ref{sec:lorenz}:
\begin{table}[h]
\centering
\begin{tabular}{ccccc}
\toprule
regime & $\alpha$ & $R_{\alpha,\infty}$ & $\mathcal R_S$ & $\mathcal R_Q$\\
\midrule
$p,q\ll1$ & $2$ & $\frac32$ & $\frac83$ & $\frac{112}{15}$\\
one of $p,q\gg1$ & $1$ & $\frac95$ & $3$ & $\frac{25}{3}$\\
$p,q\gg1$ & $\frac23$ & $2$ & $\frac{16}{5}$ & $\frac{312}{35}$\\
non-interacting (constant $\nu$) & $\infty$ & $1$ & $2$ & $6$\\
\bottomrule
\end{tabular}
\caption{Universal ratios of the $\Delta T$ noise to the conductances, Eq.~(\ref{ns:magic}), for the three regimes of the SOI circuit; the first two rows are also the Coulomb peak and valley of the circuit without SOI (Sec.~\ref{sec:noise}).}
\label{tab:RSRQ}
\end{table}

Numerically, for equal widths $p=q$ (Eq.~(\ref{ns:ratios}) evaluated from (\ref{ns:Xi1S}), (\ref{ns:Xi3S})):
\begin{center}
\begin{tabular}{rcc}
\toprule
$p=q$ & $\mathcal R_S$ & $\mathcal R_Q$\\
\midrule
0.01 & 2.669 & 7.471\\
0.3 & 2.724 & 7.598\\
1 & 2.828 & 7.847\\
3 & 2.993 & 8.277\\
10 & 3.147 & 8.735\\
30 & 3.192 & 8.886\\
100 & 3.199 & 8.912\\
\bottomrule
\end{tabular}
\end{center}
and for $p=30$, $q=0.01$ they are $2.995$ and $8.315$, i.e.\ close to the one-gapped-mode values $3$ and $25/3$.

\subsection{Discussion}
(i) The interband width provides a second tuning parameter of the noise: sweeping $\Gamma_m/T$ at large $\Gamma/T$ moves $\mathcal R_S$ from $3$ to $16/5$ and $\mathcal R_Q$ from $25/3$ to $312/35$, all differing from the non-interacting values $2$ and $6$, so a measurement of the $\Delta T$ noise together with $G$ and $G_H$ identifies the number of ungapped Majorana modes.
(ii) The charge Fano factors $F(V)$ and $F(\Delta T)$ depend on the ratio $r_p^2\ell_p/(r_q^2\ell_q)$ in the intermediate regimes. They are the SOI analogue of the vanishing/diverging Fano factors of Sec.~\ref{sec:noise}: $F(V)\propto\sin2\pi N$ and $F(\Delta T)\propto1/\sin2\pi N$.
(iii) For both widths large the heat Fano factors $F_Q^{(b)}(V)$ and $F_Q(\Delta T)$ coincide, $-312/35$, as in the single-site circuit ($-25/3$).
(iv) All results inherit the validity range of Sec.~\ref{sec:valid} and the normalisation of $K^{(0)}_{\rm SOI}$ (Eq.~(\ref{soi:K0})). If the normalisation $\Gamma\Gamma_m/4\pi^2$ of Ref.~\cite{NK15} were used, all even-sector quantities ($G$, $G_H$, $\Delta\mathcal S_{\Delta T}$, $\Delta\mathcal S_{Q,\Delta T}$) would be reduced by a factor $4$ relative to the odd-sector ones; the ratios $\mathcal R_{S,Q}$ and $F_Q^{(a)}=8$ are independent of this normalisation.

%=====================================================================
\section{Noise across a tunnel contact between two circuits}
\label{sec:noiseNN}
%=====================================================================
We now consider the noise of the tunnel contact between two non-Fermi-liquid charge Kondo circuits (NFL--NFL, Fig.~\ref{fig:setups}, right), each described by the kernel of Sec.~\ref{sec:model} with its own parameters $(E_{C,j},N_j,|r_j|,\Gamma_j)$, $j=L,R$, and density of states $\nu_j$ given by Eqs.~(\ref{D:nue}), (\ref{D:nuo}). The setup is the symmetrised one: the left circuit has chemical potential $+V/2$ and temperature $T+\Delta T/2$, the right one $-V/2$ and $T-\Delta T/2$, and the Johnson--Nyquist noise is subtracted at the mean temperature $T$ (see also \cite{PavKis2027a,PavKis2027b,Nguyen2027b} for more details).

\subsection{General expressions}
With $l=0,1,2$ labelling charge, mixed and heat noise, and $f_{L,R}$ the Fermi functions of the two circuits,
\begin{equation}
\mathcal S_l=4\pi|t|^2\!\int\!\ud\epsilon\,\Big(\epsilon-\frac V2\Big)^{l}\nu_L\Big(\epsilon-\frac V2\Big)\nu_R\Big(\epsilon+\frac V2\Big)\big[f_R(1-f_R)+f_L(1-f_L)+(f_R-f_L)^2\big].
\label{nn:S}
\end{equation}
Here $t$ is the tunnelling amplitude of the central barrier and $\nu_{L,R}=\nu_{0L,R}\bar\nu_{L,R}$ are the full densities of states. In this and the next section we put the electron charge $e=1$, so that $G=L_0$ and the conductance of the central barrier for non-interacting islands is $G_C=2\pi\nu_{0L}\nu_{0R}|t|^2$ ($=g_C$ of Sec.~\ref{sec:DSCK}). With the prefactor $4\pi|t|^2$, Eq.~(\ref{nn:S}) is the symmetrised noise of Sec.~\ref{sec:noise}: its equilibrium value is $\mathcal S_l^{\rm JN}=4TL_l$, with the transport integrals $L_n=\frac{2\pi|t|^2}{4T}\int\!\ud\epsilon\,\epsilon^n\nu_L\nu_R/\cosh^2\frac\epsilon{2T}$ of Eq.~(\ref{Ln}), and $V$ is $-V$ of Sec.~\ref{sec:noise}. Expanding to first order in $V$ and $\Delta T$ and introducing the Wronskians
\begin{equation}
W_\epsilon[\nu_L,\nu_R]=\nu_L\partial_\epsilon\nu_R-\nu_R\partial_\epsilon\nu_L,\qquad W_T[\nu_L,\nu_R]=\nu_L\partial_T\nu_R-\nu_R\partial_T\nu_L,
\end{equation}
($\partial_T$ at fixed $\epsilon$), the excess noises $\Delta\mathcal S_l=\mathcal S_l-\mathcal S_l^{\rm JN}$ are
\begin{align}
\Delta\mathcal S_l^V&=V\big(\mathcal W_l^V-2l\,T\,L_{l-1}\big),&\mathcal W_l^V&=\pi|t|^2\!\int\!\ud\epsilon\,\frac{\epsilon^l}{\cosh^2\frac\epsilon{2T}}\,W_\epsilon[\nu_L,\nu_R],\label{nn:V}\\
\Delta\mathcal S_l^{\Delta T}&=-\Delta T\,\mathcal W_l^T,&\mathcal W_l^T&=\pi|t|^2\!\int\!\ud\epsilon\,\frac{\epsilon^l}{\cosh^2\frac\epsilon{2T}}\,W_T[\nu_L,\nu_R].\label{nn:T}
\end{align}
The derivatives of the Fermi functions drop out at this order in the symmetrised setup, so that all the bias dependence comes from the Wronskians.

\subsection{Wronskian invariance and local-in-time form}
Write $\nu_j(\epsilon)=\cosh\frac{\epsilon}{2T}\,u_j(\epsilon)$ with $u_j(\epsilon)=T\!\int\!\ud t\,e^{\ri\epsilon t}Q_j(t)$, $Q_j(t)=K_j(\frac1{2T}+\ri t)/\cosh\pi Tt$ (Eq.~(\ref{DoS})). The factor $\cosh\frac\epsilon{2T}$ is common to both sides and cancels in a Wronskian, $W[\nu_L,\nu_R]=\cosh^2\frac\epsilon{2T}\,W[u_L,u_R]$, so that the thermal weight $1/\cosh^2$ of Eqs.~(\ref{nn:V}), (\ref{nn:T}) disappears and the energy integrals become polynomial moments, which are local in time. With $z=\pi Tt$, $Q_j(z)=K_j/\cosh z$ and primes denoting derivatives with respect to the argument (evaluated at $z_L=z$, $z_R=-z$),
\begin{align}
L_0&=\pi|t|^2\nu_{0L}\nu_{0R}\!\int\!\ud z\,Q_L(z)Q_R(-z),\qquad \mathcal W_l^V=\pi|t|^2\nu_{0L}\nu_{0R}\,T^lI_l,\\
I_0&=-\frac{4\ri}{\pi}\!\int\!\ud z\,zQ_L(z)Q_R(-z),\qquad I_1=2\!\int\!\ud z\,z\big[Q_L'Q_R+Q_LQ_R'\big],\\
I_2&=\ri\pi\!\int\!\ud z\,z\big[Q_L''Q_R+2Q_L'Q_R'+Q_LQ_R''\big].
\end{align}
For the temperature bias the same steps give $\mathcal W_l^T=\pi|t|^2\nu_{0L}\nu_{0R}\,T^lJ_l$ with
\begin{equation}
\begin{split}
J_l&=2\!\int\!\!\ud z\,\big(\ri\pi D\big)^l\big[Q_L\,\hat\tau Q_R-Q_R\,\hat\tau Q_L\big]+\frac{4\ri}{\pi}\!\int\!\ud z\,z\,(\ri\pi D)^{l+1}\big[Q_LQ_R\big],\\
D&=\tfrac12(\partial_{z_L}+\partial_{z_R}),
\end{split}
\end{equation}
where $\hat\tau=T\partial_T$ acts at fixed $z$ on the dependence of $Q_j$ on $T$ through $\Gamma_j/T$ and the prefactors. We verified these local forms against the energy-space expressions below (agreement to $10^{-13}$ for $l=0$ and to the numerical differentiation error $10^{-5}$ for $l=1,2$).

The same steps turn every energy moment of the product of two densities of states into a time integral. With
\begin{gather*}
A_j(t)=\frac{K_j(\frac1{2T}+\ri t)}{\cosh\pi Tt},\qquad \nu_j=\nu_{0j}T\cosh\frac\epsilon{2T}\int\!\ud t\,e^{\ri\epsilon t}A_j(t),\\
\int\!\ud\epsilon\,\epsilon^ne^{\ri\epsilon x}=2\pi(-\ri)^n\delta^{(n)}(x),
\end{gather*}
\begin{equation}
\begin{split}
2\!\int\!\ud\epsilon\,\epsilon^nf(1-f)\,\nu_L\nu_R&=\pi\nu_{0L}\nu_{0R}T^2\,\ri^n\!\int\!\ud t\,A_L(t)\,A_R^{(n)}(-t)\\
&=\pi\nu_{0L}\nu_{0R}T^2\,(-\ri)^n\!\int\!\ud t\,A_L(t)\,\frac{\ud^n}{\ud t^n}\big[A_R(-t)\big],
\end{split}
\label{nn:moment}
\end{equation}
where $A_R^{(n)}(-t)$ is the $n$th derivative of $A_R$ evaluated at $-t$; the two forms differ by $(-1)^n$, which fixes the sign of the odd moments. The voltage- and temperature-driven noises are the moments of the Wronskians $W_\epsilon$ and $W_T$ and follow in the same way. For $W_T$ the temperature derivative of $A_j$ must include the explicit temperature dependence of the kernel (its prefactor, $\Gamma_j/T$ and the logarithm $\ln[E_{C,j}/T(1+p_j)]$), not only the dependence through the argument $\frac1{2T}+\ri t$. In the variable $z=\pi Tt$ this derivative splits into $\hat\tau$ at fixed $z$ and the second term of $J_l$, which comes from the temperature dependence of $z$ itself.

\subsection{Noise spectral functions}
Inserting the closed forms of Appendix~\ref{app:D}, $\bar\nu_j=\frac{T}{\gamma E_{C,j}}\,n_j(\varepsilon,p_j)$ with
\begin{equation}
n_j=a(\varepsilon,p_j)+\lambda_j\,b(\varepsilon,p_j),\qquad\lambda_j=-\frac{4\gamma}{\pi}|r_j|^2\sin(2\pi N_j)\ln\frac{E_{C,j}}{T(1+p_j)},
\label{nn:n}
\end{equation}
$a=p\psi(\frac12+z)+\pi-\mathrm{Re}[(p+\ri\varepsilon)\psi(1+w)]$, $b=\varepsilon[1+\psi(\frac12+z)]-\mathrm{Im}[(p+\ri\varepsilon)\psi(1+w)]$, $z=\frac p{2\pi}$, $w=\frac{p+\ri\varepsilon}{2\pi}$, $\varepsilon=\epsilon/T$, $p_j=\Gamma_j/T$, all noise functions are explicit integrals over $\varepsilon$ of digamma and trigamma functions. We use the derivatives $a_\varepsilon=\mathrm{Im}X$, $b_\varepsilon=1+\psi(\frac12+z)-\mathrm{Re}X$, $a_p=\psi(\frac12+z)+z\psi^{(1)}(\frac12+z)-\mathrm{Re}X$, $b_p=\frac{\varepsilon}{2\pi}\psi^{(1)}(\frac12+z)-\mathrm{Im}X$, $X=\psi(1+w)+w\psi^{(1)}(1+w)$ (Appendix~\ref{app:D}). The temperature derivative at fixed $\epsilon$ is $\hat\tau n_j=-\varepsilon\partial_\varepsilon n_j-p_j\partial_{p_j}n_j+\dot\lambda_jb_j$ with $\dot\lambda_j=T\partial_T\lambda_j=\frac{4\gamma}{\pi}|r_j|^2\sin(2\pi N_j)/(1+p_j)$. Let
\begin{equation}
\Pi_0=\frac{\pi|t|^2\nu_{0L}\nu_{0R}\,T^2}{\gamma^2E_{C,L}E_{C,R}}=\frac{G_CT^2}{2\gamma^2E_{C,L}E_{C,R}},\qquad p=\frac{\Gamma_L}{T},\ q=\frac{\Gamma_R}{T}.
\end{equation}
Then, with $n_L=n(\varepsilon,p)$ and $n_R=n(\varepsilon,q)$,
\begin{align}
\Delta\mathcal S_l^V&=V\,\Pi_0T^l\Big[\mathbb W_l-l\,\mathbb L_{l-1}\Big],\\
\mathbb W_l&=\int\!\ud\varepsilon\,\frac{\varepsilon^l}{\cosh^2\frac\varepsilon2}\big(n_L\partial_\varepsilon n_R-n_R\partial_\varepsilon n_L\big),&\mathbb L_n&=\int\!\ud\varepsilon\,\frac{\varepsilon^n}{\cosh^2\frac\varepsilon2}\,n_Ln_R,\label{nn:VV}\\
\Delta\mathcal S_l^{\Delta T}&=-\Delta T\,\Pi_0T^l\,\mathbb T_l,\notag\\
\mathbb T_l&=\int\!\ud\varepsilon\,\frac{\varepsilon^l}{\cosh^2\frac\varepsilon2}\big(n_L\hat\tau n_R-n_R\hat\tau n_L\big).\label{nn:TT}
\end{align}
\paragraph{Parity decomposition.} To first order in the particle--hole asymmetry parameters $\lambda_j\propto|r_j|^2$ (the terms $\propto\lambda^2\sim|r|^4$ are dropped), parity in $\varepsilon$ splits the six noises into two groups.
\emph{Even group} (independent of $\lambda$; no particle--hole asymmetry needed):
\begin{align}
\Delta\mathcal S_1^V&=V\Pi_0T\int\!\ud\varepsilon\,\frac{\varepsilon\,(a_pa_{q,\varepsilon}-a_qa_{p,\varepsilon})}{\cosh^2\frac\varepsilon2}-2V\,T\,L_0,\qquad L_0=\frac{\Pi_0}2\!\int\!\ud\varepsilon\,\frac{a_pa_q}{\cosh^2\frac\varepsilon2},\\
\Delta\mathcal S_{l}^{\Delta T}&=-\Delta T\,\Pi_0T^l\!\int\!\ud\varepsilon\,\frac{\varepsilon^l}{\cosh^2\frac\varepsilon2}\big(a_p\hat\tau^{(0)}a_q-a_q\hat\tau^{(0)}a_p\big),\qquad l=0,2,
\end{align}
with $a_p\equiv a(\varepsilon,p)$, $a_q\equiv a(\varepsilon,q)$ and $\hat\tau^{(0)}f=-\varepsilon f_\varepsilon-pf_p$ (subscripts $\varepsilon$ denote derivatives, and $\hat\tau^{(0)}$ acts on the argument $p$ or $q$ of the respective function).
\emph{Odd group} ($\propto\lambda_L,\lambda_R$; they vanish for particle--hole symmetric circuits):
\begin{align}
\frac{\Delta\mathcal S_0^V}{V\Pi_0}&=\lambda_L\mathcal V_0^{L}+\lambda_R\mathcal V_0^{R},\notag\\
\mathcal V_0^{L}&=\int\!\frac{\ud\varepsilon}{\cosh^2\frac\varepsilon2}\,(b_pa_{q,\varepsilon}-a_qb_{p,\varepsilon}),\qquad
\mathcal V_0^{R}=\int\!\frac{\ud\varepsilon}{\cosh^2\frac\varepsilon2}\,(a_pb_{q,\varepsilon}-b_qa_{p,\varepsilon}),\\
\frac{\Delta\mathcal S_2^V}{V\Pi_0T^2}&=\lambda_L\mathcal V_2^{L}+\lambda_R\mathcal V_2^{R},\notag\\
\mathcal V_2^{L}&=\int\!\frac{\ud\varepsilon\,[\varepsilon^2(b_pa_{q,\varepsilon}-a_qb_{p,\varepsilon})-2\varepsilon\,b_pa_q]}{\cosh^2\frac\varepsilon2},\\
\mathcal V_2^{R}&=\int\!\frac{\ud\varepsilon\,[\varepsilon^2(a_pb_{q,\varepsilon}-b_qa_{p,\varepsilon})-2\varepsilon\,a_pb_q]}{\cosh^2\frac\varepsilon2},\\
-\frac{\Delta\mathcal S_1^{\Delta T}}{\Delta T\,\Pi_0T}&=\lambda_L\mathcal T_1^{L}+\lambda_R\mathcal T_1^{R}+\dot\lambda_L\dot{\mathcal T}_1^{L}+\dot\lambda_R\dot{\mathcal T}_1^{R},
\end{align}
with $\mathcal T_1^{L}=\int\!\frac{\ud\varepsilon\,\varepsilon}{\cosh^2\frac\varepsilon2}\big(b_p\hat\tau^{(0)}a_q-a_q\hat\tau^{(0)}b_p\big)$, $\mathcal T_1^{R}=\int\!\frac{\ud\varepsilon\,\varepsilon}{\cosh^2\frac\varepsilon2}\big(a_p\hat\tau^{(0)}b_q-b_q\hat\tau^{(0)}a_p\big)$, $\dot{\mathcal T}_1^{L}=-\int\!\frac{\ud\varepsilon\,\varepsilon}{\cosh^2\frac\varepsilon2}\,a_qb_p$, $\dot{\mathcal T}_1^{R}=\int\!\frac{\ud\varepsilon\,\varepsilon}{\cosh^2\frac\varepsilon2}\,a_pb_q$. The three even noises are controlled by the particle--hole symmetric part of the density of states, the three odd ones by its energy-odd part, as for the single-site circuit (Sec.~\ref{sec:noise}); the logarithmic dependence of $\lambda_j$ on $T/E_{C,j}$ gives the NFL logarithms.

\paragraph{Double-width representation.} The noise functions can also be written as double-width integrals with the same weights as the thermoelectric functions. The closed-form densities of states are convolutions,
\begin{equation}
\mathcal A_j(\varepsilon)\equiv\frac{2n_j(\varepsilon)}{\cosh\frac\varepsilon2}=\int\!\ud u\,\ell_j(u)\,F(\varepsilon+u),\qquad
\ell_j=L_{p_j}+\lambda_jM_{p_j},
\label{nn:Aconv}
\end{equation}
with $L_p(u)=p/[(u^2+p^2)\cosh\frac u2]$, $M_p(u)=u/[(u^2+p^2)\cosh\frac u2]$ and $F(x)=x/\sinh\frac x2$. The factors $\cosh\frac\varepsilon2$ cancel in Eqs.~(\ref{nn:VV}), (\ref{nn:TT}), and
\begin{equation}
\mathbb L_n=\frac14\!\iint\!\ud u\,\ud v\,\ell_L(u)\ell_R(v)\,\Phi_n(u,v),\qquad
\mathbb W_l=\frac14\!\iint\!\ud u\,\ud v\,\ell_L(u)\ell_R(v)\,\Psi_l(u,v),
\label{nn:double}
\end{equation}
where $\Phi_n(u,v)=\int\ud\varepsilon\,\varepsilon^nF(\varepsilon+u)F(\varepsilon+v)$ depends on $\sigma=\frac{u+v}2$ and $w=u-v$ as
\begin{equation}
\begin{gathered}
\Phi_0=R_0(w),\qquad \Phi_1=-\sigma R_0(w),\qquad \Phi_2=R_2(w)+\sigma^2R_0(w),\\
R_0=\frac{w(w^2+4\pi^2)}{3\sinh\frac w2},\qquad R_2=\frac{(w^2+4\pi^2)(w^2+16\pi^2)}{60}\,\frac{w}{\sinh\frac w2}.
\end{gathered}
\end{equation}
Integration by parts gives $\Psi_l=-2\partial_w\Phi_l|_\sigma$: $\Psi_0=-2R_0'$, $\Psi_1=2\sigma R_0'$, $\Psi_2=-2(R_2'+\sigma^2R_0')$, $\Psi_3=2(\sigma^3R_0'+3\sigma R_2')$. The operator $\hat\tau$ acts on the widths ($\hat\tau\to-D_{p_j}$), on $\lambda_j$, and on the energy scale. The last action turns $\mathbb T_l$ into $-\mathbb W_{l+1}$, so
\begin{equation}
\mathbb T_l=-\mathbb W_{l+1}+\big(D_p-D_q\big)\mathbb L_l\big|_{\lambda}+\frac{\dot\lambda_R}{4}\!\iint\!L_pM_q\,\Phi_l-\frac{\dot\lambda_L}{4}\!\iint\!M_pL_q\,\Phi_l .
\label{nn:Tdouble}
\end{equation}
In this notation $F_0=\frac32\iint\ell_L\ell_R\Phi_0$ and $Y_1=\frac32\iint\ell_L\ell_R\Psi_1$. We checked Eqs.~(\ref{nn:double}), (\ref{nn:Tdouble}) against a direct energy-space calculation of Eq.~(\ref{nn:S}) with the full temperature dependence of the densities of states (for $T/E_C=0.1$, $\Gamma_{L,R}/E_C=0.07,0.23$, $|r_{L,R}|^2=0.10,0.08$ and $N_{L,R}=0.42,0.30$). $\mathbb L_n$ agree exactly, the voltage-driven noises to four to five digits, and the thermal noises to $10^{-6}$ to $3\times10^{-3}$, limited by the grid cut-off.

\subsection{Properties}
(i) The Wronskian-type functions are antisymmetric under the exchange of the two circuits, $\mathbb W_l[n_L,n_R]=-\mathbb W_l[n_R,n_L]$ and likewise $\mathbb T_l$. For identical circuits ($p=q$, $\lambda_L=\lambda_R$) the $\Delta T$ noises and $\Delta\mathcal S^V_0$ therefore vanish identically, and only the equilibrium-like terms survive, $\Delta\mathcal S_1^V=-2VTL_0$, $\Delta\mathcal S_2^V=-4VTL_1$. All the effects discussed below require the two circuits to differ (in $\Gamma_j$, i.e.\ in $N_j$, $|r_j|$ or $E_{C,j}$, or in the number of channels).
(ii) For a non-interacting lead on the left ($\nu_L=\mathrm{const}$) Eqs.~(\ref{nn:VV}), (\ref{nn:TT}) reduce to the lead--circuit noises of Sec.~\ref{sec:noise}: the three voltage-driven and the three $\Delta T$ results of Eqs.~(\ref{noise:SV})--(\ref{noise:SMdT}) are reproduced, after taking into account $V\to-V$ and the subtraction of the Johnson--Nyquist term at the mean instead of the reference temperature, $\Delta\mathcal S_l^{\rm here}=\Delta\mathcal S_l^{\rm Sec.\,8}-2\Delta T\,\partial_T(TL_l)$. The numerical agreement is $10^{-13}$ for the voltage-driven and $10^{-6}$ to $10^{-13}$ for the temperature-driven noises, and tests the temperature derivative with the logarithmic factor $\dot\lambda$ (which cancels in this limit) only partially.
(iii) As an independent check we evaluated Eq.~(\ref{nn:S}) directly with finite $V$ and $\Delta T$ and the closed-form densities of states for two different circuits ($|r_L|^2=0.10$, $|r_R|^2=0.08$, $N_L=0.42$, $N_R=0.30$, $T/E_C=0.2$). The slopes $\Delta\mathcal S_l^V/V$ agree with Eq.~(\ref{nn:VV}) to seven digits for $l=0,1,2$. The slopes in $\Delta T$ converge linearly in $\Delta T/T$ and, extrapolated to $\Delta T\to0$ (Richardson), agree with Eq.~(\ref{nn:TT}) to four digits: $(\Delta\mathcal S_0^{\Delta T},\Delta\mathcal S_1^{\Delta T},\Delta\mathcal S_2^{\Delta T})/\Delta T=(-18.53,\,4.642,\,-3.752)\times10^{-3}$ in both calculations ($G_C=1$, $E_C=1$). This also tests the $\dot\lambda$ terms. These numbers are obtained with the full densities of states $n_j=a+\lambda_jb$, i.e.\ they keep the $O(\lambda_L\lambda_R)\propto|r|^4$ terms of the even group; to first order in $\lambda_j$ (the scaling functions of Sec.~\ref{sec:nnsf}) the same parameters give $(-18.40,\,4.642,\,-3.634)\times10^{-3}$, the odd noise $\Delta\mathcal S_1^{\Delta T}$ being unchanged.

\subsection{Noise scaling functions}
\label{sec:nnsf}
Inserting the kernel (\ref{Kernel}) of each circuit into the local forms gives the six noises as single $z$-integrals, in the same way as $F_0$, $F_2$ and $F_{1L}$ of Sec.~\ref{sec:DSCK}. We write $Q_j=\frac{\pi T}{2\gamma E_{C,j}}\,[g_{p_j}(z)+\ri c_j\,k_{p_j}(z)]$ with
\begin{equation}
\begin{split}
&g_p(z)=\frac{J_0(p,z)}{\cosh^2z},\qquad k_p(z)=\frac{\partial_zJ_0(p,z)}{\cosh^2z},\\
&c_j=\frac{4\gamma\kappa_j}{p_j},\qquad \kappa_j=|r_j|^2\sin(2\pi N_j)\ln\frac{E_{C,j}}{T(1+p_j)},
\end{split}
\label{nn:gk}
\end{equation}
so that $g_p$ is even and $k_p$ odd in $z$, and $c_j=-\pi\lambda_j/p_j$ with $\lambda_j$ of Eq.~(\ref{nn:n}). At fixed $z$ the operator $\hat\tau$ acts as $\hat\tau g_p=-p\partial_pg_p$, $\hat\tau k_p=-p\partial_pk_p$ and $\hat\tau c_j=c_j+4\gamma\dot\kappa_j/p_j$, with $\dot\kappa_j=T\partial_T\kappa_j=-|r_j|^2\sin(2\pi N_j)/(1+p_j)$. After setting $z_R=-z$ the operator $D$ becomes a difference of derivatives acting on the two circuits, and integrations by parts leave at most second derivatives of $g_p$ and $k_p$. In this notation the transport functions of Sec.~\ref{sec:DSCK} read $F_0=3\pi^2\!\int\!g_pg_q$, $F_2=\frac12\!\int\!g_p'g_q'$, $F_{1L}(p,q)=3\pi^4\!\int\!k_pg_q'$, $F_{1R}(p,q)=F_{1L}(q,p)$ (all integrals over $z$, a prime is $\partial_z$), and the noise requires four further functions:
\begin{align}
Y_1(p,q)&=3\pi^2\!\int\!\ud z\,z\big[g_p'g_q-g_pg_q'\big],& Y_2(p,q)&=3\pi^4\!\int\!\ud z\,z\big[g_p'g_q''-g_p''g_q'\big],\label{nn:Y}\\
Z_0(p,q)&=3\pi^4\!\int\!\ud z\,z\,k_p\,g_q,& Z_2(p,q)&=3\pi^4\!\int\!\ud z\,z\big[k_p''g_q-2k_p'g_q'+k_pg_q''\big].\label{nn:Z}
\end{align}
$Y_{1,2}$ are antisymmetric, $Y_n(q,p)=-Y_n(p,q)$, and vanish for $p=q$; $Z_{0,2}$ have no symmetry, and the functions of the right circuit are $Z_n(q,p)$. All of them are evaluated with the pole series (\ref{J0series}) or the dual form (\ref{dual:J0}) of $J_0$.

\paragraph{Even group.} With $D_p\equiv p\partial_p$ and the conductance $G=L_0=G_CT^2F_0/(24\gamma^2E_{C,L}E_{C,R})$,
\begin{equation}
\begin{split}
&\frac{\Delta\mathcal S_1^V}{V\,T\,L_0}=2\Big[\frac{Y_1}{F_0}-1\Big],\qquad
\frac{\Delta\mathcal S_0^{\Delta T}}{\Delta T\,L_0}=2\,\frac{Y_1+(D_q-D_p)F_0}{F_0},\\
&\frac{\Delta\mathcal S_2^{\Delta T}}{\Delta T\,T^2L_0}=-2\,\frac{Y_2+6\pi^4(D_p-D_q)F_2}{F_0}.
\end{split}
\label{nn:even}
\end{equation}
The overall factor $2$ is that of the symmetrised noise, $\mathcal S_l^{\rm JN}=4TL_l$. The $\Delta T$ noises thus contain the logarithmic derivatives of the transport functions: they measure how differently the conductance and the heat conductance of the two circuits scale with temperature (in the same notation the Lorenz ratio is $R=18\pi^2F_2/F_0$). For $p=q$ all three reduce to property (i). At the plateaus $g_p\propto\cosh^{-\eta}z$ and $D_pg_p=(2-\eta)g_p$, and Eq.~(\ref{nn:even}) gives Eq.~(\ref{nn:plateau}).

\paragraph{Odd group.} To first order in $\kappa_j$,
\begin{align}
\frac{\Delta\mathcal S_0^V}{V\,L_0}&=\frac{16\gamma}{\pi^3F_0}\Big[\frac{\kappa_L}{p}Z_0(p,q)-\frac{\kappa_R}{q}Z_0(q,p)\Big],\label{nn:odd}\\
\frac{\Delta\mathcal S_2^V}{V\,T^2L_0}&=-\frac{4\gamma}{\pi F_0}\Big[\frac{\kappa_L}{p}\big(Z_2(p,q)+4F_{1L}\big)-\frac{\kappa_R}{q}\big(Z_2(q,p)-4F_{1R}\big)\Big],\notag\\
\frac{\Delta\mathcal S_1^{\Delta T}}{\Delta T\,T\,L_0}&=-\frac{4\gamma}{\pi F_0}\Big[\frac{\kappa_L}{p}\big(2(D_p-D_q-1)F_{1L}+Z_2(p,q)\big)\notag\\
&\qquad\qquad+\frac{\kappa_R}{q}\big(2(D_p-D_q+1)F_{1R}-Z_2(q,p)\big)
-\frac{2\dot\kappa_L}{p}F_{1L}+\frac{2\dot\kappa_R}{q}F_{1R}\Big],\notag
\end{align}
where $D_{p,q}$ act on $F_{1L}$, $F_{1R}$ and $Z_2$ only (not on $\kappa_j/p_j$), and $L_1/(TL_0)=\frac{4\gamma}{\pi F_0}\big[\frac{\kappa_L}{p}F_{1L}+\frac{\kappa_R}{q}F_{1R}\big]$ as in Sec.~\ref{sec:DSCK}. The terms in $\dot\kappa_j$, which come from the temperature dependence of the NFL logarithm, are fixed by the thermoelectric coefficient: they equal $2(\dot\kappa_L\partial_{\kappa_L}-\dot\kappa_R\partial_{\kappa_R})\,L_1/(TL_0)$. Eqs.~(\ref{nn:even}), (\ref{nn:odd}) agree with the energy-space expressions (\ref{nn:VV}), (\ref{nn:TT}) to $10^{-6}$ (e.g.\ at $(p,q)=(0.7,2.3)$, for the even group and separately for the coefficients of $\kappa_L$, $\kappa_R$, $\dot\kappa_L$, $\dot\kappa_R$), and with the absolute values quoted in property (iii) and in Sec.~\ref{sec:nngate} once the $O(|r|^4)$ terms are dropped there.

\paragraph{Limits.} (a) Both circuits at a peak ($p,q\to0$): the even group tends to $(-2,0,0)$, and with $\partial_zJ_0\simeq-\frac{2p}\pi\mathrm{gd}(z)$ the odd group per unit $\kappa$ is
$\Delta\mathcal S_0^V/(VL_0)=-0.514\,(\kappa_L-\kappa_R)$, $\Delta\mathcal S_2^V/(VT^2L_0)=-11.43\,\kappa_L-4.598\,\kappa_R$, $\Delta\mathcal S_1^{\Delta T}/(\Delta T\,TL_0)=-3.413\,(\kappa_L-\kappa_R)+\frac{9\gamma}{4}(\dot\kappa_L-\dot\kappa_R)$, with $L_1/(TL_0)=\frac{9\gamma}8(\kappa_L+\kappa_R)=2.003\,(\kappa_L+\kappa_R)$; the sum of the two $\Delta\mathcal S_2^V$ coefficients is $-8\cdot\frac{9\gamma}8=-9\gamma$, as property (i) requires. (b) Both circuits in a valley ($p,q\gg1$): $k_p\simeq g_p'/3$, the even group again tends to $(-2,0,0)$ and
\begin{equation}
\begin{split}
&\frac{\Delta\mathcal S_0^V}{VL_0}\to-\frac{8\gamma}{3\pi}\Big(\frac{\kappa_L}{p}-\frac{\kappa_R}{q}\Big),\qquad
\frac{\Delta\mathcal S_2^V}{VT^2L_0}\to-\frac{24\pi\gamma}{7}\Big(\frac{3\kappa_L}{p}+\frac{\kappa_R}{q}\Big),\\
&\frac{L_1}{TL_0}\to\frac{12\pi\gamma}{7}\Big(\frac{\kappa_L}{p}+\frac{\kappa_R}{q}\Big),
\end{split}
\end{equation}
while $\Delta\mathcal S_1^{\Delta T}=O(p^{-2},q^{-2})$. (c) One circuit at a peak, the other in a valley: the even group tends to the $(2,3)$ plateau of Table~\ref{tab:nnplateau} and the odd group to the FL--NFL values of Sec.~\ref{sec:flnflnoise} with the roles of the two circuits exchanged. Table~\ref{tab:nnsf} gives the even group across the crossover.
\begin{table}[h]
\centering
\begin{tabular}{rrcccc}
\toprule
$p$ & $q$ & $\Delta\mathcal S_1^V/(VTL_0)$ & $\Delta\mathcal S_0^{\Delta T}/(\Delta TL_0)$ & $\Delta\mathcal S_2^{\Delta T}/(\Delta TT^2L_0)$ & $R$\\
\midrule
0.01 & 1 & $-1.906$ & $-0.512$ & $-2.602$ & 2.539\\
0.01 & 10 & $-1.652$ & $-1.454$ & $-8.734$ & 2.919\\
0.01 & 40 & $-1.606$ & $-1.582$ & $-9.988$ & 2.995\\
1 & 3 & $-1.880$ & $-0.504$ & $-2.892$ & 2.875\\
1 & 10 & $-1.744$ & $-0.946$ & $-6.148$ & 3.098\\
3 & 10 & $-1.862$ & $-0.444$ & $-3.294$ & 3.331\\
10 & 40 & $-1.948$ & $-0.132$ & $-1.372$ & 3.720\\
\bottomrule
\end{tabular}
\caption{Even noise group of the NFL--NFL contact, Eq.~(\ref{nn:even}), with the Lorenz ratio $R=18\pi^2F_2/F_0$ for comparison. Exchanging $p\leftrightarrow q$ flips the sign of the $\Delta T$ noises and replaces $2(Y_1/F_0-1)$ by $-2(Y_1/F_0+1)$. For $(p,q)\to(0,\infty)$ the values approach $(-\frac85,-\frac85,-\frac{36\pi^2}{35}=-10.15)$ and $R\to3$.}
\label{tab:nnsf}
\end{table}

\subsection{FL--NFL contact: closed forms}
\label{sec:flnflnoise}
For the contact between a Fermi-liquid (one-channel) circuit on the left and an NFL circuit of width $p$ on the right (Sec.~\ref{sec:DSCK}), the left kernel is $Q_L\propto T^2\cosh^{-3}z$, i.e.\ $g_q\to h\equiv\cosh^{-3}z$ with $\hat\tau h=h$ (one more power of $T$), which is the limit $q\to\infty$ of the NFL--NFL functions. All integrals then contain $J_0(p,z)$ times elementary functions of $z$. With the Fourier transforms $\int\!\ud z\,e^{\ri uz/\pi}\cosh^{-n}z$ of Sec.~\ref{sec:DSCK} and $\int\!\ud z\,e^{\ri uz/\pi}z\tanh z\cosh^{-n}z=\frac1n\partial_u\big[u\int\!\ud z\,e^{\ri uz/\pi}\cosh^{-n}z\big]$ they reduce, exactly as $Q_{0,1,2}$, to trigamma and tetragamma functions. Besides $Q_0$, $Q_1$, $Q_2$ (and $24\pi^3\!\int\!h'g_p'=Q_2/5\pi^2$, $24\pi^3\!\int\!h'k_p=3pQ_1/5\pi^2$) we need
\begin{align}
Q_3&=24\pi^3\!\int\!\ud z\,z\big[h'g_p-hg_p'\big],& Q_4&=24\pi^3\!\int\!\ud z\,z\big[h'g_p''-h''g_p'\big],\notag\\
Q_5&=\frac{24\pi^3}{p}\!\int\!\ud z\,z\,h\,k_p,& Q_6&=\frac{24\pi^3}{p}\!\int\!\ud z\,z\big[k_p''h-2k_p'h'+k_ph''\big],
\end{align}
which are, with $\psi^{(n)}\equiv\psi^{(n)}\big(\frac{p+\pi}{2\pi}\big)$,
\begin{align}
Q_3&=\frac{88p^3}{5}-\frac{1264\pi^2p}{15}-\Big(\frac{10p^4}{\pi}-52\pi p^2+\frac{18\pi^3}{5}\Big)\psi^{(1)}-\Big(\frac{3p^5}{5\pi^2}-6p^3+\frac{27\pi^2p}{5}\Big)\psi^{(2)},\notag\\
Q_4&=\frac{352p^5}{35\pi^2}-\frac{2272p^3}{21}+\frac{19672\pi^2p}{75}-\Big(\frac{28p^6}{5\pi^3}-\frac{62p^4}{\pi}+\frac{792\pi p^2}{5}-\frac{306\pi^3}{35}\Big)\psi^{(1)}\notag\\
&\quad-\Big(\frac{2p^7}{7\pi^4}-\frac{23p^5}{5\pi^2}+20p^3-\frac{549\pi^2p}{35}\Big)\psi^{(2)},\notag\\
Q_5&=\frac{190\pi^2}{3}-14p^2+\Big(\frac{8p^3}{\pi}-40\pi p\Big)\psi^{(1)}+\Big(\frac{p^4}{2\pi^2}-5p^2+\frac{9\pi^2}{2}\Big)\psi^{(2)},\notag\\
Q_6&=-\frac{7016\pi^2}{25}+\frac{952p^2}{5}-\frac{128p^4}{5\pi^2}+\Big(\frac{72p^5}{5\pi^3}-\frac{112p^3}{\pi}+\frac{872\pi p}{5}\Big)\psi^{(1)}\notag\\
&\quad+\Big(\frac{4p^6}{5\pi^4}-\frac{10p^4}{\pi^2}+\frac{136p^2}{5}-18\pi^2\Big)\psi^{(2)}.
\end{align}
The noises are
\begin{align}
\frac{\Delta\mathcal S_1^V}{VTL_0}&=2\Big[\frac{Q_3}{Q_0}-1\Big],\qquad
\frac{\Delta\mathcal S_0^{\Delta T}}{\Delta T\,L_0}=2\Big[\frac{Q_3}{Q_0}+1+D_p\ln Q_0\Big],\notag\\
\frac{\Delta\mathcal S_2^{\Delta T}}{\Delta T\,T^2L_0}&=-2\,\frac{\pi^2Q_4-\frac15(1+D_p)Q_2}{Q_0},\label{fn:even}\\
\frac{\Delta\mathcal S_0^V}{VL_0}&=-\frac{16\gamma\kappa}{\pi}\frac{Q_5}{Q_0},\qquad
\frac{\Delta\mathcal S_2^V}{VT^2L_0}=4\pi\gamma\kappa\,\frac{Q_6-\frac{12}{5\pi^2}Q_1}{Q_0},\notag\\
\frac{\Delta\mathcal S_1^{\Delta T}}{\Delta T\,TL_0}&=4\pi\gamma\,\frac{\kappa\big[Q_6+\frac{6}{5\pi^2}(1+D_p)Q_1\big]-\frac{6}{5\pi^2}\dot\kappa\,Q_1}{Q_0},\label{fn:odd}
\end{align}
with $L_0$, $L_1$ of Eqs.~(\ref{L0FLNFL}), (\ref{L1FLNFL}), so that $L_1/(TL_0)=\frac{12\gamma\kappa}{5\pi}Q_1/Q_0$, and
\[
\kappa=|r_2|^2\sin(2\pi N_2)\ln\frac{E_{C2}}{T(1+p)},\qquad\dot\kappa=-\frac{|r_2|^2\sin(2\pi N_2)}{1+p}.
\]
We verified all closed forms against the $z$-integrals (nine digits) and Eqs.~(\ref{fn:even}), (\ref{fn:odd}) against an energy-space calculation with $\nu_{\rm FL}\propto\epsilon^2+\pi^2T^2$ (six digits). At a Coulomb peak of the NFL circuit ($p\to0$), $Q_3=-\frac{9\pi^5}5$, $Q_4=\frac{153\pi^5}{35}$, $Q_5=\pi^2\big(\frac{190}3-63\zeta(3)\big)$, $Q_6=\pi^2\big(252\zeta(3)-\frac{7016}{25}\big)$, and
\begin{align}
&\Big(\frac{\Delta\mathcal S_1^V}{VTL_0},\frac{\Delta\mathcal S_0^{\Delta T}}{\Delta TL_0},\frac{\Delta\mathcal S_2^{\Delta T}}{\Delta TT^2L_0}\Big)\to\Big(-\frac{12}5,\frac85,\frac{36\pi^2}{35}\Big),\notag\\
&\frac{\Delta\mathcal S_0^V}{VL_0}\to\frac{16\gamma}{9\pi^4}\Big(63\zeta(3)-\frac{190}3\Big)\kappa\simeq0.4030\,\kappa,\notag\\
&\frac{\Delta\mathcal S_2^V}{VT^2L_0}\to\frac{4\gamma}{9\pi^2}\Big(252\zeta(3)-\frac{10088}{25}\Big)\kappa\simeq-8.069\,\kappa,\notag\\
&\frac{\Delta\mathcal S_1^{\Delta T}}{\Delta T\,TL_0}\to\frac{4\gamma}{9\pi^2}\Big[\Big(252\zeta(3)-\frac{5480}{25}\Big)\kappa-\frac{1536}{25}\dot\kappa\Big],
\end{align}
the last being $6.715\,\kappa-4.928\,\dot\kappa$, with $L_1/(TL_0)\to\frac{1024\gamma}{75\pi^2}\kappa\simeq2.464\,\kappa$. In a valley ($p\gg1$) the even group tends to $(-2,0,0)$, $\Delta\mathcal S_0^V/(VL_0)\to\frac{8\gamma\kappa}{3\pi p}$, $\Delta\mathcal S_2^V/(VT^2L_0)\to-\frac{24\pi\gamma\kappa}{7p}=-2L_1/(TL_0)$ and $\Delta\mathcal S_1^{\Delta T}=O(p^{-2})$. (The closed forms lose accuracy by cancellation for $p\gtrsim100$; there the $z$-integrals or these asymptotics are used.) Table~\ref{tab:flnfl} gives the crossover.
\begin{table}[h]
\centering
\begin{tabular}{rccccccc}
\toprule
$p$ & $\frac{\Delta\mathcal S_1^V}{VTL_0}$ & $\frac{\Delta\mathcal S_0^{\Delta T}}{\Delta TL_0}$ & $\frac{\Delta\mathcal S_2^{\Delta T}}{\Delta TT^2L_0}$ & $\frac{\Delta\mathcal S_0^V}{\kappa VL_0}$ & $\frac{\Delta\mathcal S_2^V}{\kappa VT^2L_0}$ & $\frac{\Delta\mathcal S_1^{\Delta T}}{\kappa\Delta TTL_0}$ & $\frac{L_1}{\kappa TL_0}$\\
\midrule
0.01 & $-2.399$ & 1.593 & 10.12 & 0.4022 & $-8.050$ & 6.683 & 2.460\\
0.3 & $-2.370$ & 1.413 & 9.229 & 0.3838 & $-7.540$ & 5.840 & 2.351\\
1 & $-2.309$ & 1.086 & 7.567 & 0.3440 & $-6.487$ & 4.317 & 2.117\\
3 & $-2.193$ & 0.586 & 4.764 & 0.2602 & $-4.454$ & 2.060 & 1.616\\
10 & $-2.056$ & 0.143 & 1.519 & 0.1300 & $-1.865$ & 0.329 & 0.818\\
30 & $-2.009$ & 0.021 & 0.256 & 0.0492 & $-0.641$ & 0.021 & 0.312\\
100 & $-2.001$ & 0.002 & 0.033 & 0.0150 & $-0.192$ & 0.001 & 0.096\\
\bottomrule
\end{tabular}
\caption{Noise of the FL--NFL contact, Eqs.~(\ref{fn:even}), (\ref{fn:odd}), versus $p=\Gamma_2/T$; the odd noises are given per unit $\kappa$ (at $\dot\kappa=0$; the $\dot\kappa$ term of $\Delta\mathcal S_1^{\Delta T}$ is $-2\dot\kappa$ times the last column).}
\label{tab:flnfl}
\end{table}

\subsection{Reduction to single-width scaling functions}
\label{sec:nnsingle}
When one of the two widths is small or large, the two-width functions (\ref{nn:Y}), (\ref{nn:Z}) reduce to functions of one argument, in the same way as $F_0$, $F_2$, $F_{1L}$ reduce to $N_n$ and $Q_n$ (Sec.~\ref{sec:DSCK}). By the antisymmetry $Y_n(q,p)=-Y_n(p,q)$ and the exchange of $Z_n(p,q)$ and $Z_n(q,p)$ it is enough to take the second width, $q=\Gamma_R/T$, small or large; $p$ is arbitrary.

\paragraph{Right circuit in a valley, $q\gg1$.} Here $J_0(q,z)\to2\pi/(q\cosh z)$, i.e.\ $g_q\to\frac{2\pi}q h$ and $k_q\to\frac{2\pi}{3q}h'$ with $h=\cosh^{-3}z$, which is the Fermi-liquid kernel of Sec.~\ref{sec:flnflnoise}. To leading order in $1/q$
\begin{gather}
F_0\to\frac{Q_0}{4q},\quad F_2\to\frac{Q_2}{120\pi^4q},\quad F_{1L}\to\frac{3pQ_1}{20q},\quad F_{1R}\to\frac{Q_2}{60q},\notag\\
Y_1\to-\frac{Q_3}{4q},\quad Y_2\to-\frac{\pi^2Q_4}{4q},\quad Z_0(p,q)\to\frac{\pi^2pQ_5}{4q},\quad Z_2(p,q)\to\frac{\pi^2pQ_6}{4q},\notag\\
Z_0(q,p)\to\frac{\pi^2(Q_3-Q_0)}{24q},\quad Z_2(q,p)\to\frac{\pi^2Q_7}{12q},
\label{red:valley}
\end{gather}
with the functions $Q_n(p)$ of Sec.~\ref{sec:flnflnoise} and one further closed form, $Q_7=24\pi^3\!\int\!\ud z\,z\big[h'''g_p-2h''g_p'+h'g_p''\big]$,
\begin{align}
Q_7&=\frac{816p^5}{35\pi^2}-\frac{27032p^3}{105}+\frac{48616\pi^2p}{75}-\Big(\frac{64p^6}{5\pi^3}-\frac{144p^4}{\pi}+\frac{1856\pi p^2}{5}-\frac{1872\pi^3}{35}\Big)\psi^{(1)}\notag\\
&\quad-\Big(\frac{4p^7}{7\pi^4}-\frac{46p^5}{5\pi^2}+40p^3-\frac{1098\pi^2p}{35}\Big)\psi^{(2)},\qquad Q_7(0)=\frac{936\pi^5}{35},
\end{align}
($\psi^{(n)}$ at $\frac{p+\pi}{2\pi}$). Since $D_q$ acts on the factor $1/q$ as $-1$, Eqs.~(\ref{nn:even}), (\ref{nn:odd}) become, for the left circuit, exactly the FL--NFL results (\ref{fn:even}), (\ref{fn:odd}) with the two circuits exchanged; the terms of the right circuit carry an extra factor $\kappa_R/q\propto T/\Gamma_R$ and vanish in the valley. Eq.~(\ref{red:valley}) agrees with the two-width integrals to $5\times10^{-4}$ at $q=300$. In the double-width form (\ref{nn:double}) the same reduction follows from $L_q(v)\to\mathrm{sech}(v/2)/q$ and $\int\ud v\,\mathrm{sech}\frac v2\,F(\varepsilon+v)=(\varepsilon^2+\pi^2)/\cosh\frac\varepsilon2$. The remaining energy integrals are exact, $\int\ud\varepsilon\,\varepsilon^nF(\varepsilon+u)(\varepsilon^2+\pi^2)/\cosh\frac\varepsilon2=\mathcal P_n(u)\,\mathrm{sech}\frac u2$, with $\mathcal P_0=\frac16(u^2+\pi^2)(u^2+9\pi^2)$, $\mathcal P_1=-\frac u{10}(u^2+\pi^2)(u^2+9\pi^2)$, $\mathcal P_2=\frac1{30}(u^2+\pi^2)(u^2+9\pi^2)(2u^2+5\pi^2)$ and $\mathcal P_3=-\frac u{210}(u^2+\pi^2)(u^2+9\pi^2)(10u^2+61\pi^2)$. The $u$-integrals against $L_p$, $M_p$ then give the closed forms in $\psi^{(1)}$, $\psi^{(2)}$ directly, e.g.\ $\int\ud u\,L_p\mathcal P_0\,\mathrm{sech}\frac u2=Q_0/6$.

\paragraph{Right circuit at a Coulomb peak, $q\to0$.} Here $J_0(q,z)\to\pi$, i.e.\ $g_q\to\pi s(z)$ with $s=\cosh^{-2}z$, and the particle--hole odd part of the right kernel stays finite, $\frac{\kappa_R}{q}\,\partial_zJ_0(q,z)\to-\frac{2\kappa_R}{\pi}\,\mathrm{gd}(z)$ with the Gudermannian $\mathrm{gd}(z)=2\arctan\tanh\frac z2$ (Appendix~\ref{app:C}). Besides $F_0(p,0)=\pi N_0(p)$, $F_2(p,0)=N_2(p)/120\pi^3$ and $F_{1L}(p,0)=\frac{\pi p}2N_1(p)$, the noise then requires the single-width functions
\begin{align}
\mathcal Y_1(p)&=Y_1(p,0)=3\pi^3\!\int\!\ud z\,z\big[g_p's-g_ps'\big],\notag\\
\mathcal Y_2(p)&=Y_2(p,0)=3\pi^5\!\int\!\ud z\,z\big[g_p's''-g_p''s'\big],\notag\\
\zeta_0^L(p)&=\frac{Z_0(p,0)}p=\frac{3\pi^5}p\!\int\!\ud z\,z\,k_p\,s,\notag\\
\zeta_2^L(p)&=\frac{Z_2(p,0)}p=\frac{3\pi^5}p\!\int\!\ud z\,z\big[k_p''s-2k_p's'+k_ps''\big],\notag\\
\zeta_0^R(p)&=\lim_{q\to0}\frac{Z_0(q,p)}q=-6\pi^3\!\int\!\ud z\,z\,\sigma\,g_p,\notag\\
\zeta_2^R(p)&=\lim_{q\to0}\frac{Z_2(q,p)}q=-6\pi^3\!\int\!\ud z\,z\big[\sigma''g_p-2\sigma'g_p'+\sigma g_p''\big],\notag\\
\varphi^R(p)&=\lim_{q\to0}\frac{F_{1R}(p,q)}q=-6\pi^3\!\int\!\ud z\,\sigma\,g_p',\qquad\sigma(z)=\mathrm{gd}(z)\,s(z),
\label{red:peak}
\end{align}
in terms of which, with $D_p=p\partial_p$ (and $D_q\to0$ on $F_0$, $F_2$, $F_{1L}$, $D_q\to1$ on the functions $\propto q$),
\begin{align}
\frac{\Delta\mathcal S_1^V}{VTL_0}&=2\Big[\frac{\mathcal Y_1}{\pi N_0}-1\Big],\qquad
\frac{\Delta\mathcal S_0^{\Delta T}}{\Delta T\,L_0}=2\,\frac{\mathcal Y_1-\pi D_pN_0}{\pi N_0},\notag\\
\frac{\Delta\mathcal S_2^{\Delta T}}{\Delta T\,T^2L_0}&=-2\,\frac{\mathcal Y_2+\frac\pi{20}D_pN_2}{\pi N_0},\qquad
\frac{\Delta\mathcal S_0^V}{VL_0}=\frac{16\gamma}{\pi^4N_0}\big[\kappa_L\zeta_0^L-\kappa_R\zeta_0^R\big],\notag\\
\frac{\Delta\mathcal S_2^V}{VT^2L_0}&=-\frac{4\gamma}{\pi^2N_0}\big[\kappa_L(\zeta_2^L+2\pi N_1)-\kappa_R(\zeta_2^R-4\varphi^R)\big],\notag\\
\frac{\Delta\mathcal S_1^{\Delta T}}{\Delta T\,TL_0}&=-\frac{4\gamma}{\pi^2N_0}\big[\kappa_L(\pi D_pN_1+\zeta_2^L)+\kappa_R(2D_p\varphi^R-\zeta_2^R)-\pi N_1\dot\kappa_L+2\varphi^R\dot\kappa_R\big],\notag\\
\frac{L_1}{TL_0}&=\frac{4\gamma}{\pi^2N_0}\Big[\frac{\pi N_1}2\kappa_L+\varphi^R\kappa_R\Big].
\label{red:peakratios}
\end{align}
These formulas agree with the two-width expressions at $q=2\times10^{-4}$ to $10^{-3}$. The functions (\ref{red:peak}) are single integrals of $J_0(p,z)$ against elementary and Gudermannian weights, evaluated like $N_n$; their limits follow from those of $J_0$:
\begin{itemize}
\item both circuits at a peak ($p\to0$): $\mathcal Y_1\simeq-22.06\,p$, $\mathcal Y_2\simeq371.1\,p$ (both vanish, as $Y_n(p,p)=0$), $\zeta_0^L=\zeta_0^R\to-217.7$, $\zeta_2^L=\zeta_2^R\to586.7$, $\varphi^R\to\frac\pi2N_1(0)=\frac{9\pi^5}8$, which give the peak--peak values of Sec.~\ref{sec:nnsf};
\item left circuit in a valley ($p\gg1$): $\mathcal Y_1\to-\frac{9\pi^5}{20p}$, $\mathcal Y_2\to\frac{153\pi^7}{140p}$ (the $(3,2)$ plateau of Table~\ref{tab:nnplateau}), $\zeta^R_0\to\frac{\pi^4}{4p}\big(\frac{190}3-63\zeta(3)\big)$, $\zeta_2^R\to\frac{\pi^4}{4p}\big(252\zeta(3)-\frac{7016}{25}\big)$, $\varphi^R\to\frac{192\pi^4}{25p}$, i.e.\ $\frac{\pi^2}4Q_{5,6}(0)/p$ and $\frac3{20}Q_1(0)/p$, the FL--NFL values at the peak of the NFL circuit; $\zeta^L_{0,2}=O(p^{-2})$.
\end{itemize}
\paragraph{Closed forms at the peak.} The even and left-odd functions of Eq.~(\ref{red:peak}) are elementary. In the double-width form $\ell_R\to\pi\delta(v)$, so they are $u$-integrals of $L_p$ and $M_p$ against $\Phi_n(u,0)$ and $\Psi_l(u,0)$. These are combinations of $X=u/\sinh u$ and $Y=u^2/\sinh^2\frac u2$, and
\begin{equation}
\int\!\frac{X\,\ud u}{u^2+p^2}=\frac\pi p-\Delta\psi,\qquad
\int\!\frac{Y\,\ud u}{u^2+p^2}=\frac1p\Big(4\pi-4p+\frac{2p^2}\pi\psi'_1\Big),
\end{equation}
with $\Delta\psi=\psi(1+\frac p{2\pi})-\psi(\frac12+\frac p{2\pi})=2\Phi(-1,1,1+\frac p\pi)$ and $\psi'_1=\psi^{(1)}(1+\frac p{2\pi})$. This reproduces $N_0$ of Sec.~\ref{sec:DSCK} and gives
\begin{align}
\mathcal Y_1&=-\frac{\pi p\,(6p^2+12\pi p-29\pi^2)}{6}+\frac{p^2(p^2-4\pi^2)}{2}\,\psi'_1+\pi p\,(3p^2-4\pi^2)\,\Delta\psi,\qquad \zeta_0^L=\frac{\pi^2}{p}\,\mathcal Y_1,\notag\\
\mathcal Y_2&=-\frac{\pi p\,(240p^4+660\pi p^3-2690\pi^2p^2-3600\pi^3p+7257\pi^4)}{600}+\frac{p^2(p^2-4\pi^2)(p^2-6\pi^2)}{5}\,\psi'_1\notag\\
&\quad+\frac{\pi p\,(15p^4-100\pi^2p^2+96\pi^4)}{10}\,\Delta\psi,\notag\\
\zeta_2^L&=-\frac{\pi(90p^4+210\pi p^3-690\pi^2p^2-600\pi^3p+1187\pi^4)}{75}+\frac{p\,(p^2-4\pi^2)(3p^2-8\pi^2)}{5}\,\psi'_1\notag\\
&\quad+\frac{4\pi(5p^4-20\pi^2p^2+16\pi^4)}{5}\,\Delta\psi .
\label{red:peakclosed}
\end{align}
They reproduce the limits above, e.g.\ $\mathcal Y_1\simeq[\frac{29\pi^3}6-8\pi^3\ln2]\,p=-22.06\,p$, and the entries of Table~\ref{tab:peakfun}. The identity $\zeta_0^L=\pi^2\mathcal Y_1/p$ shows that one function fixes both $\Delta\mathcal S_1^V$ and the left part of $\Delta\mathcal S_0^V$. Only the functions of the narrow right circuit, $\zeta^R_{0,2}$ and $\varphi^R$, which contain the Gudermannian, are not elementary.

Table~\ref{tab:peakfun} gives the crossover. Together with Eq.~(\ref{red:valley}), every noise of the NFL--NFL contact with one circuit at a Coulomb peak or in a valley is thus a function of the single variable $p=\Gamma_L/T$.
\begin{table}[h]
\centering
\begin{tabular}{rrrrrrrr}
\toprule
$p$ & $\mathcal Y_1$ & $\mathcal Y_2$ & $\zeta_0^L$ & $\zeta_2^L$ & $\zeta_0^R$ & $\zeta_2^R$ & $\varphi^R$\\
\midrule
0.01 & $-0.219$ & 3.695 & $-216.6$ & 584.5 & $-216.8$ & 584.1 & 343.1\\
0.3 & $-5.602$ & 96.43 & $-184.3$ & 519.2 & $-190.7$ & 510.3 & 312.3\\
1 & $-13.15$ & 237.0 & $-129.7$ & 399.0 & $-145.4$ & 381.4 & 255.5\\
3 & $-17.81$ & 352.4 & $-58.60$ & 212.8 & $-82.11$ & 200.9 & 164.7\\
10 & $-11.35$ & 254.9 & $-11.20$ & 50.14 & $-29.56$ & 60.62 & 69.02\\
30 & $-4.468$ & 105.9 & $-1.470$ & 7.155 & $-10.04$ & 18.50 & 24.66\\
100 & $-1.374$ & 32.89 & $-0.136$ & 0.670 & $-3.018$ & 5.437 & 7.473\\
\bottomrule
\end{tabular}
\caption{Single-width noise scaling functions (\ref{red:peak}) of the NFL--NFL contact with the right circuit at a Coulomb peak, versus $p=\Gamma_L/T$.}
\label{tab:peakfun}
\end{table}

\subsection{Universal ratios at the plateaus}
When both densities of states are in a power-law regime, $K_j\propto T^{m_j}\cosh^{-m_j}z$ with $m_j=2/\alpha_j$ ($\alpha_j=2$ at a Coulomb peak, $\alpha_j=1$ in a valley, $\alpha_j=2/3$ if both Majorana modes are gapped, $\alpha_j=\infty$ for a non-interacting lead), the kernel of Eqs.~(\ref{nn:VV}), (\ref{nn:TT}) in the time domain is $Q_j\propto T^{m_j}\cosh^{-\eta_j}z$ with $\eta_j=1+2/\alpha_j$ ($\eta=1$ for the lead). The local forms above reduce to moments of $\cosh^{-(\eta_L+\eta_R)}z$ and give closed forms for the even group, normalised to the conductance $G=L_0$:
\begin{align}
\frac{\Delta\mathcal S_1^V}{V\,T\,L_0}&=-\frac{4\eta_L}{\eta_L+\eta_R},\qquad
\frac{\Delta\mathcal S_0^{\Delta T}}{\Delta T\,L_0}=\frac{2(\eta_L-\eta_R)(\eta_L+\eta_R-1)}{\eta_L+\eta_R},\label{nn:plateau}\\
\frac{\Delta\mathcal S_2^{\Delta T}}{\Delta T\,T^2L_0}&=\frac{2\pi^2\eta_L\eta_R(\eta_L-\eta_R)(\eta_L+\eta_R-2)}{(\eta_L+\eta_R)(\eta_L+\eta_R+2)},
\end{align}
and $\Delta\mathcal S_0^V=\Delta\mathcal S_2^V=\Delta\mathcal S_1^{\Delta T}=0$ for the particle--hole symmetric plateau kernels. For a lead on the left ($\eta_L=1$) they reproduce the results of Sec.~\ref{sec:genWF} (e.g.\ $\Delta\mathcal S^{\Delta T}_0/(\Delta TL_0)=-2\eta_R(\eta_R-1)/(\eta_R+1)$ and $\Delta\mathcal S_2^{\Delta T}/(\Delta T\,T^2L_0)=-2\pi^2(\eta_R-1)^2\eta_R/((\eta_R+1)(\eta_R+3))$, equal to the single-site values after the convention shift of property (ii)). Table~\ref{tab:nnplateau} gives the cases realised by the circuits of this paper.
\begin{table}[h]
\centering
\begin{tabular}{lcccc}
\toprule
$(L,R)$ & $(\eta_L,\eta_R)$ & $\dfrac{\Delta\mathcal S_1^V}{VTL_0}$ & $\dfrac{\Delta\mathcal S_0^{\Delta T}}{\Delta TL_0}$ & $\dfrac{\Delta\mathcal S_2^{\Delta T}}{\Delta TT^2L_0}$\\[3mm]
\midrule
peak, peak / valley, valley & $(2,2)$ / $(3,3)$ & $-2$ & $0$ & $0$\\
peak, valley & $(2,3)$ & $-\frac85$ & $-\frac85$ & $-\frac{36\pi^2}{35}$\\
valley, peak & $(3,2)$ & $-\frac{12}5$ & $\frac85$ & $\frac{36\pi^2}{35}$\\
lead, peak & $(1,2)$ & $-\frac43$ & $-\frac43$ & $-\frac{4\pi^2}{15}$\\
lead, valley & $(1,3)$ & $-1$ & $-3$ & $-\pi^2$\\
\bottomrule
\end{tabular}
\caption{Plateau values of the even noise group of the contact between two circuits (Eq.~(\ref{nn:plateau})). Exchanging $L\leftrightarrow R$ flips the sign of the $\Delta T$ noises. Numerically, for $(p,q)=(0.05,40)$ the three ratios are $-1.610$, $-1.555$, $-9.86$, within $3\%$ of the plateau values $-\frac85,-\frac85,-10.15$ for $(2,3)$.}
\label{tab:nnplateau}
\end{table}
The ratios depend only on the exponents $\eta_j$, i.e.\ on the number of channels of the two circuits, and vanish for equal circuits; the sign tells which circuit has the larger $\eta$ (the more Fermi-liquid-like one).

\subsection{Gate-voltage dependence}
\label{sec:nngate}
\begin{figure}[h]
\centering
\includegraphics[width=\textwidth]{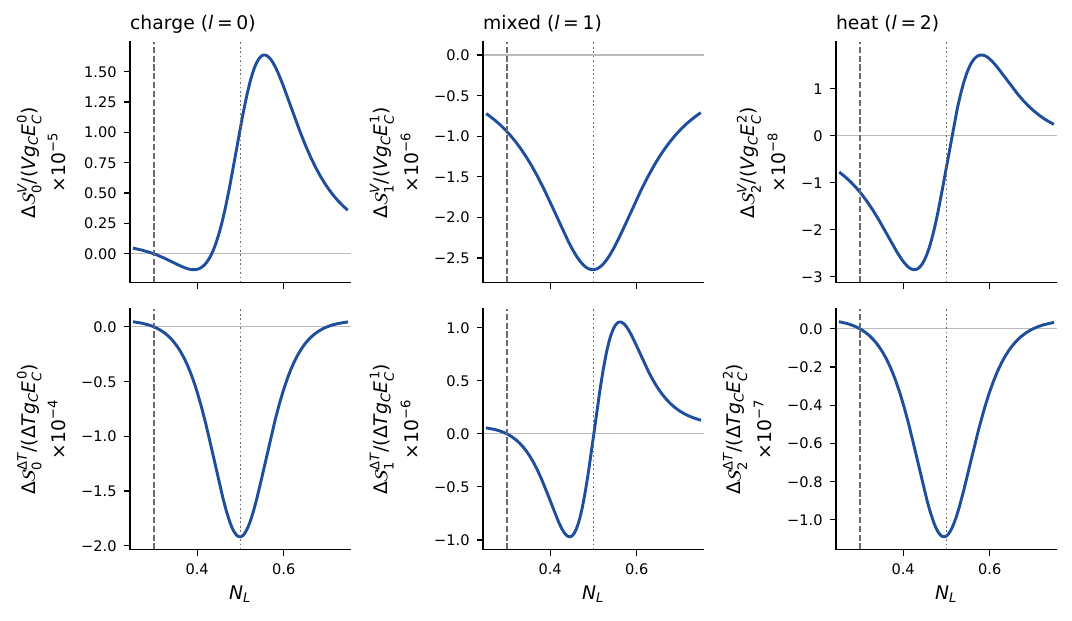}
\caption{Noise spectral functions of the NFL--NFL contact (Eqs.~(\ref{nn:VV}), (\ref{nn:TT})) versus the gate voltage $N_L$ of the left circuit, at $T/E_C=0.01$, $|r_L|^2=|r_R|^2=0.1$, $N_R=0.30$ (dashed line); the dotted line marks the Coulomb peak of the left circuit. Top: voltage-driven noises $\Delta\mathcal S_l^V/(VG_CE_C^l)$; bottom: $\Delta T$ noises $\Delta\mathcal S_l^{\Delta T}/(\Delta TG_CE_C^l)$, $l=0,1,2$ (charge, mixed, heat); symmetrised noise, Eq.~(\ref{nn:S}), with the full densities of states, $G_C=2\pi\nu_{0L}\nu_{0R}|t|^2$, $e=1$.}
\label{fig:noiseNN}
\end{figure}

Figure~\ref{fig:noiseNN} shows the six noise functions for $T/E_C=0.01$, $|r_L|^2=|r_R|^2=0.1$ with the right circuit at $N_R=0.30$ and $N_L$ swept through the Coulomb peak. The three odd functions $\Delta\mathcal S_{0,2}^V$ and $\Delta\mathcal S_1^{\Delta T}$ vanish at $N_L=N_R$ (identical circuits); $\Delta\mathcal S_2^V$ and $\Delta\mathcal S_1^{\Delta T}$ change sign at the particle--hole symmetric point $N_L=\frac12$ of the left circuit in the way of its thermoelectric coefficient, while $\Delta\mathcal S_0^V$, which near the peak is dominated by the term of the right circuit ($\propto\kappa_R$), changes sign between $N_R$ and $\frac12$, while the even functions $\Delta\mathcal S_1^V$, $\Delta\mathcal S_0^{\Delta T}$ and $\Delta\mathcal S_2^{\Delta T}$ have a single extremum at the peak of the left circuit, where $\Gamma_L\to0$ and the mismatch with the right circuit is largest. At the peak $\Delta\mathcal S_0^{\Delta T}$ and $\Delta\mathcal S_2^{\Delta T}$ are negative: the left circuit is more non-Fermi-liquid-like, $\eta_L<\eta_R$. For $N_L=0.46$ one finds $(\Delta\mathcal S_0^V,\Delta\mathcal S_1^V,\Delta\mathcal S_2^V)/(VG_CE_C^l)=(2.97,-2.47,-0.0239)\times10^{-6}$ and $(\Delta\mathcal S_0^{\Delta T},\Delta\mathcal S_1^{\Delta T},\Delta\mathcal S_2^{\Delta T})/(\Delta TG_CE_C^l)=(-1.57\times10^{-4},-9.02\times10^{-7},-9.40\times10^{-8})$. These values, like the figure, use the full densities of states; to first order in $\lambda_j$ (Sec.~\ref{sec:nnsf}) they are $(2.97,-2.46,-0.0239)\times10^{-6}$ and $(-1.55\times10^{-4},-9.02\times10^{-7},-8.93\times10^{-8})$, the difference being the $O(|r|^4)$ terms of the even group.

%=====================================================================
\section{Double-site spin--orbit circuit: thermoelectrics and noise}
\label{sec:DSSOI}
%=====================================================================
We finally consider the tunnel contact between two circuits that both have spin--orbit interaction (Fig.~\ref{fig:setups}, right, with SOI in both QPCs). Circuit $j=L,R$ has the charging energy $E_{C,j}$, gate parameter $N_j$ ($\mathsf s_j=\sin2\pi N_j$), reflection products $r_{pj}^2=|r_+r_-|_j$, $r_{qj}^2=|r_\pm r_\mp|_j$, and the two widths $p_j=\Gamma_j/T$, $q_j=\Gamma_{m,j}/T$ of Eqs.~(\ref{soi:Gamma}), (\ref{soi:Gammam}). Each side is described by the kernel of Sec.~\ref{sec:SOI}, so every quantity of this paper is a function of \emph{four} widths $(p_L,q_L;p_R,q_R)$.

\subsection{Kernel and transport integrals}
With $J_j\equiv J_0(p_j,z)$, $\tilde J_j\equiv J_0(q_j,z)$ and $a_{pj}=r_{pj}^2\ell_{pj}/p_j$, $a_{qj}=r_{qj}^2\ell_{qj}/q_j$, $\ell_{pj}=\ln\frac{E_{C,j}}{T(1+p_j)}$, the dimensionless kernel $Q_j(z)=K_j/\cosh z$ of circuit $j$ is
\begin{align}
Q_j&=\frac{T}{2\gamma E_{C,j}}\,\tilde\rho_j(z),\qquad\tilde\rho_j=\frac{P_j+4\ri\gamma\,\mathsf s_jR_j}{\cosh^2z},\label{ds:rho}\\
P_j&=J_0(p_j,z)J_0(q_j,z),\notag\\
R_j&=a_{pj}\,\partial_zJ_0(p_j,z)\,J_0(q_j,z)+a_{qj}\,J_0(p_j,z)\,\partial_zJ_0(q_j,z),
\end{align}
with $P_j$ even and $R_j$ odd in $z$ (Eqs.~(\ref{soi:K0z}), (\ref{soi:K1z})). With the local-in-time formulas of Sec.~\ref{sec:noiseNN},
\begin{equation}
\begin{split}
&L_n=\frac{G_CT^{n+2}}{8\gamma^2E_{C,L}E_{C,R}}\,\mathfrak L_n,\qquad G_C=2\pi\nu_{0L}\nu_{0R}|t|^2,\\
&\mathfrak L_n=\int\!\ud z\,(\ri\pi D)^n\big[\tilde\rho_L(z_L)\,\tilde\rho_R(z_R)\big]_{z_L=z,\,z_R=-z},\quad D=\tfrac12(\partial_{z_L}+\partial_{z_R}),
\end{split}
\end{equation}
\begin{equation}
G=e^2L_0,\quad G_T=-\frac{eL_1}{T},\quad G_H=\frac{L_2}{T},\quad S=-\frac1e\frac{\mathfrak L_1}{\mathfrak L_0},\quad R=\frac{3}{\pi^2}\Big[\frac{\mathfrak L_2}{\mathfrak L_0}-\Big(\frac{\mathfrak L_1}{\mathfrak L_0}\Big)^2\Big].
\label{ds:L}
\end{equation}
Explicitly, the even functions are (a prime is $\partial_z$)
\begin{equation*}
\begin{split}
\mathfrak L_0&=\int\!\ud z\,\cosh^{-4}z\,P_LP_R,\\
\mathfrak L_2&=\pi^2\!\int\!\ud z\,\big[P_L'P_R'\cosh^{-4}z+(6\cosh^{-2}z-4)\cosh^{-4}z\,P_LP_R\big],
\end{split}
\end{equation*}
and the odd one, which carries the thermoelectric response,
\begin{equation}
\mathfrak L_1=4\pi\gamma\Big[\mathsf s_L\!\int\!\ud z\,\frac{R_L}{\cosh^2z}\,\partial_z\frac{P_R}{\cosh^2z}+\mathsf s_R\!\int\!\ud z\,\Big(\partial_z\frac{P_L}{\cosh^2z}\Big)\frac{R_R}{\cosh^2z}\Big],
\end{equation}
which is linear in the four particle--hole parameters $a_{pj},a_{qj}$ (the combination $G_T$ has the structure $\mathsf s_L[a_{pL}\xi_{pL}+a_{qL}\xi_{qL}]+\mathsf s_R[a_{pR}\xi_{pR}+a_{qR}\xi_{qR}]$ with four four-width scaling functions $\xi$ that follow from the expression above). For $q_L,q_R\to0$ and $r_{q}\to0$, $J_0(q,z)\to\pi$ and these functions reduce to the NFL--NFL functions $F_0,F_{1L},F_{1R},F_2$ of Sec.~\ref{sec:DSCK}; the explicit expression for $\mathfrak L_1$ was checked against the general local form (to $10^{-13}$) and the reduction against the energy-space NFL--NFL results (Sec.~\ref{sec:noiseNN}) to $10^{-6}$.

\subsection{Noise spectral functions}
The six (symmetrised) noises follow from the same kernels. With
\[
\Pi_1=\frac{\pi|t|^2\nu_{0L}\nu_{0R}T^2}{4\gamma^2E_{C,L}E_{C,R}}=\frac{G_CT^2}{8\gamma^2E_{C,L}E_{C,R}},
\]
\begin{align}
\Delta\mathcal S_l^V&=V\,\Pi_1T^l\big[\mathfrak i_l-2l\,\mathfrak L_{l-1}\big],\qquad\mathfrak i_l=-\frac{4\ri}{\pi}\!\int\!\ud z\,z\,(\ri\pi D)^l\big[\tilde\rho_L\tilde\rho_R\big],\\
\Delta\mathcal S_l^{\Delta T}&=-\Delta T\,\Pi_1T^l\,\mathfrak j_l,\notag\\
\mathfrak j_l&=2\!\int\!\ud z\,(\ri\pi D)^l\big[\tilde\rho_L\hat\tau\tilde\rho_R-\tilde\rho_R\hat\tau\tilde\rho_L\big]+\frac{4\ri}{\pi}\!\int\!\ud z\,z\,(\ri\pi D)^{l+1}\big[\tilde\rho_L\tilde\rho_R\big],
\end{align}
where $\hat\tau=T\partial_T$ acts at fixed $z$ on $p_j=\Gamma_j/T$, $q_j=\Gamma_{m,j}/T$ and on $a_{pj}$, $a_{qj}$ ($\hat\tau a_{pj}=a_{pj}-r_{pj}^2/[p_j(1+p_j)]$, and likewise for $q$). As in Sec.~\ref{sec:noiseNN}, parity splits them: $\Delta\mathcal S_1^V$, $\Delta\mathcal S_0^{\Delta T}$ and $\Delta\mathcal S_2^{\Delta T}$ are even (no particle--hole asymmetry needed) and $\Delta\mathcal S_0^V$, $\Delta\mathcal S_2^V$ and $\Delta\mathcal S_1^{\Delta T}$ are linear in $\mathsf s_ja_{pj}$, $\mathsf s_ja_{qj}$. All Wronskian-type functions are antisymmetric under $L\leftrightarrow R$ and vanish for identical circuits. We evaluated these integrals numerically (pole series for $J_0$, fourth-order differentiation) and verified them against the energy-space NFL--NFL calculation, which was itself checked against a direct evaluation of Eq.~(\ref{nn:S}). The reduction of Sec.~\ref{sec:nnsf} applies unchanged: the even group is given by Eq.~(\ref{nn:even}) with $g_{p_j}\to P_j/(\pi\cosh^2z)$ in $F_0$, $F_2$, $Y_1$, $Y_2$ and $D_p\to p_j\partial_{p_j}+q_j\partial_{q_j}$ for circuit $j$; e.g.\ $(p_L,q_L;p_R,q_R)=(0.01,0.01;40,40)$ gives $(-1.342,-3.292,-25.89)$ against the plateau values $(-\frac43,-\frac{10}3,-\frac{8\pi^2}3=-26.32)$ of Table~\ref{tab:dsplateau} (the difference is the $O(1/p)$ correction). The odd group follows from Eq.~(\ref{nn:odd}) with $\pi c_jk_{p_j}\to4\gamma\mathsf s_jR_j/\cosh^2z$.

\subsection{Plateau regimes}
Each circuit is, at the plateaus, a power law with exponent $m_j=1+n_j$, where $n_j=0,1,2$ is the number of gapped Majorana modes of circuit $j$ (widths $\gg T$), i.e.\ in the time domain $Q_j\propto\cosh^{-\eta_j}z$ with $\eta_j=2+n_j$ (the lead has $\eta=1$). The even functions then depend only on $\eta_L,\eta_R$; with $M=\eta_L+\eta_R$:
\begin{align}
R_L&=\frac{3\,\eta_L\eta_R}{M+1},\qquad \frac{\Delta\mathcal S_1^V}{VTL_0}=-\frac{4\eta_L}{M},\qquad
\frac{\Delta\mathcal S_0^{\Delta T}}{\Delta T\,L_0}=\frac{2(\eta_L-\eta_R)(M-1)}{M},\label{ds:plateau}\\
\frac{\Delta\mathcal S_2^{\Delta T}}{\Delta T\,T^2L_0}&=\frac{2\pi^2\eta_L\eta_R(\eta_L-\eta_R)(M-2)}{M(M+2)},
\end{align}
and $\Delta\mathcal S_{0,2}^V=\Delta\mathcal S_1^{\Delta T}=0$ for the symmetric kernels. They extend Eq.~(\ref{nn:plateau}) and Sec.~\ref{sec:lorenz} to the four-width circuit: $R_L$ takes the values $\frac{12}5,3,\frac{24}7,\frac{27}7,\frac92,\frac{16}3$ for $(\eta_L,\eta_R)=(2,2),(2,3),(2,4),(3,3),(3,4),(4,4)$, and for $\eta_L\neq\eta_R$ the noise ratios of Eq.~(\ref{ds:plateau}) are those of Table~\ref{tab:dsplateau}. We tested Eq.~(\ref{ds:plateau}) numerically for nine combinations of small and large widths ($0.01$ and $40$): the numbers agree to $1$--$3\%$, the deviation being the $O(1/p^2)$ correction of finite $p=40$.
\begin{table}[h]
\centering
\begin{tabular}{ccccc}
\toprule
$(\eta_L,\eta_R)$ & $R_L$ & $\Delta\mathcal S_1^V/(VTL_0)$ & $\Delta\mathcal S_0^{\Delta T}/(\Delta TL_0)$ & $\Delta\mathcal S_2^{\Delta T}/(\Delta TT^2L_0)$\\
\midrule
$(2,2)$, $(3,3)$, $(4,4)$ & $\frac{12}5,\frac{27}7,\frac{16}3$ & $-2$ & $0$ & $0$\\
$(2,3)$ & $3$ & $-\frac85$ & $-\frac85$ & $-\frac{36\pi^2}{35}$\\
$(2,4)$ & $\frac{24}7$ & $-\frac43$ & $-\frac{10}3$ & $-\frac{8\pi^2}{3}$\\
$(3,4)$ & $\frac92$ & $-\frac{12}7$ & $-\frac{12}7$ & $-\frac{40\pi^2}{21}$\\
\bottomrule
\end{tabular}
\caption{Plateau values of the even group for two circuits with spin--orbit interaction; $\eta_j=2+n_j$ with $n_j$ the number of gapped Majorana modes. Exchanging $L\leftrightarrow R$ flips the sign of the $\Delta T$ noises and replaces $\eta_L\to\eta_R$ in $\Delta\mathcal S_1^V$.}
\label{tab:dsplateau}
\end{table}

\paragraph{Fully gapped circuits: thermopower and odd noises.} When both Majorana modes of both circuits are gapped ($p_j,q_j\gg1$) the kernels become $Q_j\propto\cosh^{-4}z\,(1-\ri c_j\tanh z)$ with $c_j=4\gamma\mathsf s_j(a_{pj}+a_{qj})$ and all integrals are elementary. To first order in the particle--hole asymmetry,
\begin{align}
\frac{\mathfrak L_1}{\mathfrak L_0}&=\frac{4\pi}{9}(c_L+c_R),\qquad\frac{\mathfrak L_2}{\mathfrak L_0}=\frac{16\pi^2}{9},\qquad R_L=\frac{16}3,\\
S&=-\frac{16\pi\gamma}{9e}\sum_{j=L,R}\mathsf s_j\Big[\frac{r_{pj}^2\ell_{pj}}{p_j}+\frac{r_{qj}^2\ell_{qj}}{q_j}\Big],\label{ds:S}\\
\frac{\Delta\mathcal S_0^V}{VL_0}&=-\frac{c_L-c_R}{2\pi},\quad\frac{\Delta\mathcal S_1^V}{VTL_0}=-2,\quad\frac{\Delta\mathcal S_2^V}{VT^2L_0}=-\frac{8\pi}{9}\,(3c_L+c_R),
\end{align}
and the $\Delta T$ noises vanish at leading order (they are $O(1/p)$). The thermopower is linear in $T$ (since $1/p_j=T/\Gamma_j$), the Fermi-liquid behaviour of Ref.~\cite{NK15} (regime D). For a lead instead of one circuit the same method gives $S=-\frac{2\pi\gamma}{3e}\mathsf s\,(a_p+a_q)$, the single-site result of Sec.~\ref{sec:SOI}. Numerically ($p_j,q_j\in[35,55]$, different $r$'s and $\mathsf s_j$) the analytic values are reproduced to $1\%$ ($S$: $0.005726$ versus $0.005785$; $R_L$: $5.288$ versus $5.333$; $\Delta\mathcal S_2^V/(VT^2L_0)$: $0.1026$ versus $0.1044$).

\subsection{Four-width representation and single-width scaling functions}
\label{sec:dsfour}
In energy space each circuit with two Majorana widths has the density of states of Eq.~(\ref{nn:Aconv}) with a double convolution, $\mathcal A_j(\varepsilon)=\pi^{-1}\iint\ud u\,\ud v\,\ell_{p_j}(u)\ell_{q_j}(v)F(\varepsilon+u+v)$. This follows because the product $J_0(p_j,z)J_0(q_j,z)$ in Eq.~(\ref{ds:rho}) is the Fourier transform of a convolution. All transport integrals and noises are therefore four-width integrals with the \emph{same} weights $\Phi_n$, $\Psi_l$ as in Eq.~(\ref{nn:double}), taken at the summed arguments $u_j+v_j$. In the thermal functions $D_p$ is replaced by $D_{p_j}+D_{q_j}$, and each of the four modes carries its own asymmetry parameter (Appendix~\ref{app:dsred}).

A Majorana mode whose width is small or large compared with $T$ can be integrated out exactly. A narrow mode ($w\to0$) acts as $\pi\delta(v)$ and its asymmetry enters through a principal-value transform. A gapped mode ($w\gg1$) acts as $\mathrm{sech}(v/2)/w$, and its asymmetry simply multiplies the density of states of its circuit by $1+c_w\varepsilon/(w\eta_j)$, with $\eta_j=2+n_j$ the plateau exponent of that circuit. This is the energy-space form of the fully gapped kernel $\cosh^{-4}z\,(1-\ri c\tanh z)$ used above. Keeping one width finite and sending the other three to $0$ or $\infty$ leaves six single-width configurations. Two of them are the NFL--NFL reductions of Sec.~\ref{sec:nnsingle}, and four are new. In all six the scaling functions are elementary: closed forms in $\psi^{(1)},\psi^{(2)}$ at $\frac12+\frac p{2\pi}$, or in $\psi(1+\frac p{2\pi})-\psi(\frac12+\frac p{2\pi})$ and $\psi^{(1)}(1+\frac p{2\pi})$ (Appendix~\ref{app:dsred}). The only exceptions are the asymmetry functions of narrow modes, which contain the Gudermannian. The asymmetry of a gapped mode needs no new functions: multiplication by $\varepsilon$ shifts the moment index, so its coefficients are combinations of the even ones. For a gapped right mode the thermopower coefficient is even proportional to the even part of the Lorenz ratio, $L_1/(TL_0)=\frac{g_4\pi^2}{3\eta_R}\,\frac{3\mathfrak L_2}{\pi^2\mathfrak L_0}$ per unit $\kappa_w/w$, $g_4=4\gamma/\pi$, to leading order in $1/w$. With the finite width in the right circuit, exchanging $L\leftrightarrow R$ leaves $L_n$ invariant and changes the sign of $\mathfrak i_l$ and $\mathfrak j_l$.

The closed forms reproduce Eq.~(\ref{ds:plateau}) in all twelve plateau limits ($p\to0$ and $p\to\infty$ for each configuration). They also reproduce the fully gapped odd results above to seven digits: $\mathfrak L_1/\mathfrak L_0$, $\Delta\mathcal S_0^V$ and $\Delta\mathcal S_2^V$. A direct four-width calculation with finite gapped widths $q_L=q_R=80$ agrees with the reduced forms to better than $1\%$, consistent with the $O(1/w)$ corrections.

\paragraph{Remarks.} (i) In the mixed regimes (some modes gapped, some not) the odd functions associated with the narrow modes contain the Gudermannian $\mathrm{gd}(z)$ of $\partial_zJ_0$ at small width and are not elementary; those of the finite and of the gapped modes are elementary (Sec.~\ref{sec:dsfour} and Appendix~\ref{app:dsred}). (ii) The two interband widths give two extra independent tuning parameters: for given gate voltages one can reach $R_L$ values up to $16/3>27/7$ (the maximum for two circuits without spin--orbit interaction) and, through $\eta_{L,R}$, a ladder of noise ratios.

\begin{table}[h]
\centering
\small
\setlength{\tabcolsep}{4pt}
\renewcommand{\arraystretch}{1.45}
\begin{tabular}{>{\raggedright\arraybackslash}p{0.17\textwidth}>{\raggedright\arraybackslash}p{0.20\textwidth}>{\raggedright\arraybackslash}p{0.29\textwidth}>{\raggedright\arraybackslash}p{0.26\textwidth}}
\toprule
Setup & Integral & Function & Peak ($\to0$) / valley ($\to\infty$)\\
\midrule
lead--SSCK & $L_0,L_1,L_2$ & $P_0,P_1,P_2$, Eqs.~(\ref{P0})--(\ref{P2}) & $\pi^3,\frac{16\pi^2}{3},3\pi^5$ / $\frac{16\pi^2}{3x},\frac{16\pi^4}{5x^2},\frac{96\pi^4}{5x}$\\
FL--NFL & $L_0,L_1,L_2$ & $Q_0,Q_1,Q_2$ & $9\pi^5,\frac{256\pi^4}{5},45\pi^7$ / $\frac{256\pi^4}{5p},-,\frac{2304\pi^6}{7p}$\\
NFL--NFL, $q=0$ & $L_0,L_1,L_2$ & $N_0,N_1,N_2$ & $4\pi^3,\frac{9\pi^4}{4},64\pi^5$\\
NFL--NFL, $q\gg1$ & $L_0,L_{1L},L_{1R},L_2$ & $\frac{Q_0}{4q},\frac{3p}{20q}Q_1,\frac{Q_2}{60q},\frac{Q_2}{q}$ & see text\\
NFL--NFL, $p,q\gg1$ & $L_0,L_1,L_2$ & $\frac{64\pi^4}{5pq},\frac{192\pi^6}{35pq},\frac{2304\pi^6}{7pq}$ & --\\
lead--SSCK noise & $\Delta\mathcal S,\Delta\mathcal S_Q,\Delta\mathcal S_M$ & $\Xi_0,\Xi_1,\Xi_2,\Xi_3$, Eqs.~(\ref{Xi0c})--(\ref{Xi3c}) & Table~\ref{tab:xi}\\
SOI noise & $\Delta\mathcal S,\Delta\mathcal S_Q,\Delta\mathcal S_M$ & $\Xi^S_{1,3},\Xi^{L,R}_{0,2}$, Eqs.~(\ref{ns:Xi1S})--(\ref{ns:Xi2L}) & Table~\ref{tab:xiS}\\
NFL--NFL noise & $\Delta\mathcal S_l^V,\Delta\mathcal S_l^{\Delta T}$ & $\mathbb W_l,\mathbb L_n,\mathbb T_l$, Eqs.~(\ref{nn:VV}), (\ref{nn:TT}) & Table~\ref{tab:nnplateau}\\
NFL--NFL noise & even / odd group & $Y_1,Y_2$; $Z_0,Z_2$ with $F_0,F_2,F_{1L,1R}$, Eqs.~(\ref{nn:even}), (\ref{nn:odd}) & Sec.~\ref{sec:nnsf}, Table~\ref{tab:nnsf}\\
FL--NFL noise & even / odd group & $Q_3,Q_4,Q_5,Q_6$ (closed forms), Eqs.~(\ref{fn:even}), (\ref{fn:odd}) & Table~\ref{tab:flnfl}\\
NFL--NFL noise, $q\to0$ / $q\gg1$ & even / odd group & $\mathcal Y_{1,2},\zeta^{L,R}_{0,2},\varphi^R$; $Q_0,\dots,Q_7$, Eqs.~(\ref{red:valley})--(\ref{red:peakratios}) & Table~\ref{tab:peakfun}\\
double-site SOI & $L_n,\Delta\mathcal S_l^V,\Delta\mathcal S_l^{\Delta T}$ & $\mathfrak L_n,\mathfrak i_l,\mathfrak j_l$, Eqs.~(\ref{ds:L}), Sec.~\ref{sec:DSSOI} & Table~\ref{tab:dsplateau}\\
all setups & $S/S_{\rm GCM}$ & $\mathcal C$, $\mathcal C_{\rm FL\text{--}NFL}$, $\mathcal C_{L,R}$, $\mathcal C_{p,q}$, Eqs.~(\ref{cm:C1})--(\ref{cm:CNN}) & Table~\ref{tab:CM}\\
\bottomrule
\end{tabular}
\caption{Summary of the scaling functions and their asymptotics.}
\label{tab:summary}
\end{table}

%=====================================================================
\section{Applications: universal Lorenz-ratio oscillations}
\label{sec:lorenz}
%=====================================================================
\subsection{Tunnel contact between two multichannel Kondo circuits at the peaks}
\label{sec:magic}
\paragraph{Generalised Wiedemann--Franz law.} The Wiedemann--Franz law $K/(GT)=\mathcal L_0$ is never exact in a strongly correlated circuit, and its ``violation'' is not by itself informative. Violations of the law have been predicted for mesoscopic conductors and single-electron transistors~\cite{VavilovStone05,Kubala08} (the latter tested by a combined measurement of the charge and heat conductances of a single-electron transistor~\cite{Dutta17}) and observed at quantum critical points~\cite{Tanatar07,Dong13}. Following Ref.~\cite{Kiselev23} we adopt a more general definition: the generalised Wiedemann--Franz law holds if there is a parametric region of temperatures and gate voltages in which the Lorenz ratio $R_L=K/(\mathcal L_0GT)$ is given by a universal constant and the non-universal corrections to it are controllably small. The question is then not whether the law is violated, but which universal value $R_L$ takes and what it tells about the circuit. For a tunnel contact between an $N$-channel and an $M$-channel charge Kondo circuit ($N$ and $M$ are the numbers of QPCs attached to the two islands, Fig.~\ref{fig:setups}, right) this region is $\Gamma_{1,2}\ll T\ll E_{C,1},E_{C,2}$, i.e.\ close to the Coulomb peaks of both islands~\cite{FurusakiMatveev95,Kiselev23}.

\paragraph{Kernels and transport integrals.} Only the charge mode $\phi_c=M^{-1/2}\sum_\alpha\phi_\alpha(0)$ enters the Coulomb term of Eq.~(\ref{model:HR}), so that the particle--hole symmetric part of the kernel of an $M$-channel circuit follows from the one-channel result by the rescaling $E_C\to ME_C$, $n_\tau\to n_\tau/\sqrt M$~\cite{FurusakiMatveev95,Kiselev23}. For $|r|\to0$ the Matsubara sum gives $\ln K(\tau)=\frac2M\ln\big[\pi^2T/(\gamma ME_C|\sin\pi T\tau|)\big]$ for $\tau\gg E_C^{-1}$, i.e.\ after the rotation $\tau\to\frac1{2T}+\ri t$,
\begin{equation}
K(z)\big|_{r=0}=\frac{A_M(T)}{\ch^{2/M}z},\qquad A_M(T)=\Big(\frac{\pi^2T}{\gamma\EC M}\Big)^{2/M}.
\label{magic:K}
\end{equation}
Inserted in Eqs.~(\ref{L0DS}), (\ref{L2DS}), with $K_1'K_2'=\frac{4}{N M}\frac{\sinh^2z}{\cosh^2z}K_1K_2$, this gives
\begin{align}
L_0&=A_N A_M\,\frac{g_C}{2}\,\frac{\sqrt\pi\,\Gamma\!\big(1+\frac1N+\frac1M\big)}{\Gamma\!\big(\frac32+\frac1N+\frac1M\big)},\notag\\
\frac{L_2}{(\pi T)^2}&=A_N A_M\,\frac{g_C}{2}\,\frac{\sqrt\pi\,(N+2)(M+2)\,\Gamma\!\big(1+\frac1N+\frac1M\big)}{2N M\,\Gamma\!\big(\frac52+\frac1N+\frac1M\big)},\notag\\
R_{N,M}&=\frac{3}{(\pi T)^2}\frac{L_2}{L_0}=\frac{3(M+2)(N+2)}{3N M+2(N+M)}.
\label{RNM}
\end{align}
The prefactors $A_N A_M$ cancel, and the thermopower term of the Lorenz ratio, Eq.~(\ref{Rssck}), vanishes as $T\to0$: for a lead--circuit contact $S_{\max}\propto T/E_C$ for $M=1$, $\propto\sqrt{T/E_C}\ln(E_C/T)$ for $M=2$~\cite{AndreevMatveev01} and $\propto(T/E_C)^{1/3}\ln(E_C/T)$ for $M\geq3$~\cite{NK20}. Since the amplitude of the mesoscopic Coulomb-blockade oscillations is $\propto|r|$~\cite{AleinerGlazman98}, the limit $|r|\to0$ also removes the gate-voltage dependence, and $R_L(T\to0)=\Rnm$. Equivalently, with $a=2/N$, $b=2/M$, $\int\!\ud z\,\cosh^{-n}z=\sqrt\pi\,\Gamma(\frac n2)/\Gamma(\frac{n+1}2)$ and the recursion $\int\cosh^{-n-2}=\frac{n}{n+1}\int\cosh^{-n}$, $R_{N,M}=3(a+1)(b+1)/(a+b+3)$. Special cases are $R_{N,\infty}=\frac{3(N+2)}{3N+2}$ and $R_{N,N}=\frac{3(N+2)^2}{N(3N+4)}$; with the scaling dimension $\Delta=2/(2+N)$ of the leading irrelevant operator,
\begin{equation}
\begin{split}
&R_{N,\infty}=\frac{3}{3-2\Delta},\qquad R_{N,N}=\frac{3}{(3-\Delta)(1-\Delta)},\\
&R_{N,M}=\frac{3}{3+\Delta_L\Delta_R-2(\Delta_L+\Delta_R)}.
\end{split}
\end{equation}

\paragraph{Orthogonality catastrophe.} The power law (\ref{magic:K}) is the Anderson orthogonality catastrophe~\cite{Anderson67,Mahan67} of the Matveev--Furusaki argument~\cite{FurusakiMatveev95} (for the related threshold singularities in tunnelling through a localised level see Ref.~\cite{MatveevLarkin92}), generalised in Ref.~\cite{Kiselev23} to any number of channels. When an electron tunnels into an $M$-channel island, the charging energy is lowered by moving one electron charge out of the island through its $M$ identical QPCs, so that each channel transfers a charge $\pm e/M$ and, by the Friedel sum rule, acquires a phase shift $\delta=\pm\pi/M$. The sudden change of the boundary condition creates many electron--hole pairs, and the new state is almost orthogonal to the old one. The tunnelling density of states is suppressed as $\nu(\epsilon)\propto\epsilon^{\chi}$ with $\chi=\sum(\delta/\pi)^2$ over the $2M$ modes (the $M$ modes of the island and the $M$ modes of its lead), i.e.
\begin{equation}
\chi_M=\frac{2M}{M^2}=\frac2M,\qquad \mathcal T(\epsilon)\propto\epsilon^{\chi_N+\chi_M},\qquad
L_0\propto T^{\chi_N+\chi_M},\quad L_2\propto T^{2+\chi_N+\chi_M},
\label{magic:chi}
\end{equation}
in agreement with $K\propto\cosh^{-\chi}z$. The magic Lorenz ratio is a function of the two orthogonality exponents alone,
\begin{equation}
R_L=\frac{3(1+\chi_L)(1+\chi_R)}{3+\chi_L+\chi_R},
\label{magic:RL}
\end{equation}
and therefore provides a transport measure of the orthogonality catastrophe, in the same way as the Wilson ratio $R_W=(\delta\chi/\chi)/(\delta C/C)$ ($R_W=1$ for free fermions, $R_W=2$ for the one-channel Kondo impurity~\cite{NozieresBlandin}) measures the strength of correlations in thermodynamics~\cite{Kiselev23}. Table~\ref{tab:magic} lists the values for $N,M=1,2,3,\infty$.
\begin{table}[h]
\centering
\begin{tabular}{cccccc}
\toprule
$N$ & $M$ & $\chi_N+\chi_M$ & $R_L$ & $L_0\propto$ & $L_2\propto$\\
\midrule
1 & 1 & 4 & $\frac{27}{7}$ & $T^4$ & $T^6$\\
1 & 2 & 3 & $3$ & $T^3$ & $T^5$\\
1 & 3 & $\frac83$ & $\frac{45}{17}$ & $T^{8/3}$ & $T^{14/3}$\\
1 & $\infty$ & 2 & $\frac95$ & $T^2$ & $T^4$\\
2 & 2 & 2 & $\frac{12}{5}$ & $T^2$ & $T^4$\\
2 & 3 & $\frac53$ & $\frac{15}{7}$ & $T^{5/3}$ & $T^{11/3}$\\
2 & $\infty$ & 1 & $\frac32$ & $T$ & $T^3$\\
3 & 3 & $\frac43$ & $\frac{25}{13}$ & $T^{4/3}$ & $T^{10/3}$\\
3 & $\infty$ & $\frac23$ & $\frac{15}{11}$ & $T^{2/3}$ & $T^{8/3}$\\
$\infty$ & $\infty$ & 0 & 1 & $T^0$ & $T^2$\\
\bottomrule
\end{tabular}
\caption{Magic Lorenz ratios $R_{N,M}$, Eq.~(\ref{RNM}), of the tunnel contact between an $N$- and an $M$-channel charge Kondo circuit ($M=\infty$: normal lead), with the orthogonality exponent of the transmission coefficient and the temperature scaling of $L_0$ and $L_2$ (cf.\ Ref.~\cite{Kiselev23}). The values $\frac95$ and $\frac32$ for a normal lead agree with Ref.~\cite{Karki20a}; the setup of Ref.~\cite{Kiselev23} with three QPCs on one island and two on the other has $R_{3,2}=\frac{15}{7}$.}
\label{tab:magic}
\end{table}

\paragraph{Properties.} (i) $R_{N,M}$ decreases monotonically with $N$ and $M$. For integer channel numbers it lies between $R=1$ ($N,M\to\infty$, conventional Wiedemann--Franz law) and $R_{\max}=R_{1,1}=\frac{27}{7}$, reached when the orthogonality catastrophe suppresses the density of states most strongly (both islands in the one-channel Fermi-liquid regime with $\nu\propto\epsilon^2+(\pi T)^2$). This is close to, and below, the upper bound $\frac{21}5$ of scattering theory for a transmission coefficient that depends on energy only~\cite{Karki20b}; here the transmission coefficient also scales with temperature, $\mathcal T\propto T^{\chi_N+\chi_M}f_{N M}(\epsilon/T)$~\cite{Kiselev23}. (ii) The Lorenz ratio distinguishes circuits that the temperature scaling does not: $(N,M)=(1,\infty)$ and $(2,2)$ both give $L_0\propto T^2$ and $L_2\propto T^4$, but $R=\frac95$ and $\frac{12}5$. Only the two exponents together, not their sum, fix $R_L$. (iii) A universal $R_L\neq1$ requires that $G$ and $K/T$ vanish as $T\to0$. When both stay finite, which happens in Fermi- as well as non-Fermi-liquid regimes, the law holds with $R_L=1$ for non-interacting leads, and the non-analytic corrections near a non-Fermi-liquid fixed point only give vanishing corrections~\cite{vanDalum20,KarkiK20c}; the orthogonality catastrophe is what makes $R_L$ universal even though $G$ and $K/T$ vanish~\cite{Kiselev23}. (iv) Interactions in the leads, such as the Luttinger liquid formed at the QPCs, change the orthogonality exponents and hence the Lorenz ratio~\cite{NK20CiP,ParafiloNK22,NguyenPNK23}, in the same way as interactions change the scaling of the impurity backscattering in Kane--Fisher theory~\cite{KaneFisher92a,KaneFisher92b,MatveevYG93,YueGM94}. Even without backscattering, interactions in a quantum wire violate the Wiedemann--Franz law, because energy, unlike charge, is carried by plasmons that scatter on smooth inhomogeneities~\cite{FazioHK98}; interaction corrections violate it in disordered metals as well~\cite{CatelaniAleiner05}; related non-Fermi-liquid enhancements of the thermoelectric response occur in the fractional quantum Hall regime~\cite{RouraBasAF18a}. (v) The spin--orbit circuits of Secs.~\ref{sec:SOI} and \ref{sec:DSSOI} extend Eq.~(\ref{magic:RL}) beyond integer channel numbers. A circuit with $n$ gapped Majorana modes has $\chi=1+n$ (Sec.~\ref{sec:DSSOI}, $\eta=1+\chi$), so that $n=0,1$ reproduce $M=2,1$ while $n=2$ gives $\chi=3$, the effective value $N_{\rm eff}=\frac23$, which no single-mode charge Kondo circuit reaches. Equation~(\ref{magic:RL}) with $\eta=1+\chi$ is the formula $R_L=3\eta_L\eta_R/(\eta_L+\eta_R+1)$ of Sec.~\ref{sec:DSSOI}, and two fully gapped spin--orbit circuits give $R_L=\frac{16}3$, above both $\frac{27}7$ and the scattering-theory bound $\frac{21}5$.

\paragraph{Experimental protocol.} The magic values are reached at $T\ll E_C$ close to the Coulomb peaks, where the Majorana width $\Gamma(N)\propto|r|^2E_C\cos^2\pi N$ vanishes; away from them the condition $\Gamma(N)\ll T\ll E_C$ must be met~\cite{FurusakiMatveev95,Kiselev23}. The channels must also be symmetric: an asymmetry of the reflection amplitudes, e.g.\ from a residual in-plane field, gaps the width at the peaks, $\Gamma\geq\Gamma_{\min}$, and the NFL values require $T\gg T_{\min}$ (Sec.~\ref{sec:scales})~\cite{NKK10}. The ratio requires the electric and the electronic thermal conductance of the same tunnel contact at fixed gate voltages, contains no fit parameter, and can be measured in the two-island devices of Ref.~\cite{Pouse21}, operated with a weak central tunnel barrier. The crossover away from the peaks, in which $R_L$ becomes a universal function of $\Gamma/T$, is the subject of the following subsections.

\subsection{Single-site circuit}
The Wiedemann--Franz law states that charge and heat are carried by the same quasiparticles, $K/(GT)=\mathcal L_0=\pi^2/3$. The Lorenz ratio is
\begin{equation}
R(T,N)=\frac{3}{(\pi T)^2}\Big[\frac{L_2}{L_0}-\Big(\frac{L_1}{L_0}\Big)^2\Big]=\frac{1}{2\pi^2}\frac{P_2}{P_0}-\frac{3}{\pi^2}S^2 .
\label{Rssck}
\end{equation}
Neglecting the thermopower term (Sec.~\ref{sec:valid}) $R$ depends on $T$ and $N$ only through $x=\Gamma/T$, and oscillates between the lower bound
$R\to3/2=R_{2,\infty}$ at the Coulomb peaks ($x\to0$) and the upper bound $R\to9/5=R_{1,\infty}$ in the valleys ($x\to\infty$).
Physically the circuit is in the two-channel NFL state at a peak and is a one-channel Fermi liquid in a valley.
For SSCK with SOI the Lorenz ratio takes the values $3/2$, $9/5$ and $2=R_{2/3,\infty}$ (Sec.~\ref{sec:SOI}).

\subsection{Double-site circuits}
\begin{figure}[h]
\centering
\includegraphics[width=0.8\textwidth]{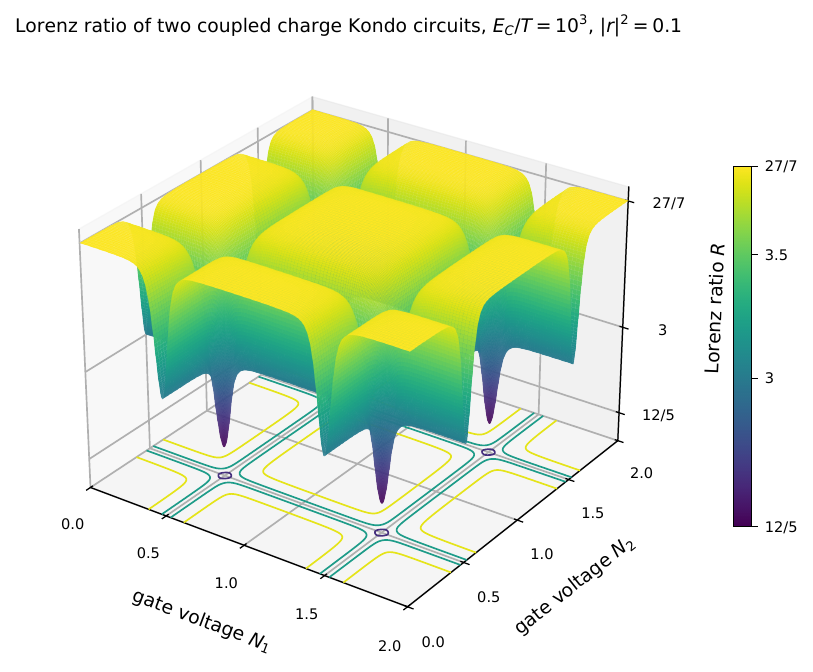}
\caption{Lorenz ratio $R$ of the tunnel contact between two two-channel charge Kondo circuits (NFL--NFL) as a function of the gate voltages $N_1$, $N_2$, for $E_C/T=10^3$ and $|r_1|^2=|r_2|^2=0.1$ ($\Gamma_{\max}/T=144$), thermopower included. The values at the valley--valley, peak--valley and peak--peak points are $3.855$, $2.999$ and $2.400$, close to the magic values $\frac{27}7$, $3$ and $\frac{12}5$. Contours are projected on the base plane.}
\label{fig:LR_DSCK}
\end{figure}

For the FL--NFL contact
\begin{equation}
R=\frac{3}{5\pi^2}\frac{Q_2}{Q_0}-\frac{3}{\pi^2}S^2\ \longrightarrow\ 3=R_{2,1}\ (p\ll1),\quad \frac{27}{7}=R_{1,1}\ (p\gg1).
\label{RFLNFL}
\end{equation}
For the NFL--NFL contact
\begin{equation}
R=18\pi^2\frac{F_2}{F_0}-\frac{3}{\pi^2}S^2=\frac{3}{20\pi^2}\frac{\tilde F_2}{F_0}-\frac3{\pi^2}S^2,
\end{equation}
and in the limit $T\to0$, neglecting the thermopower, $R\to\frac{12}{5}=R_{2,2}$ ($p,q\ll1$), $3=R_{1,2}$ ($p\ll1,q\gg1$), and $\frac{27}{7}=R_{1,1}$ ($p,q\gg1$).
Figure~\ref{fig:LR_DSCK} shows the resulting Lorenz ratio as a function of both gate voltages, with $p_j=(\Gamma_{\max}/T)\cos^2\pi N_j$ and the thermopower included. The gate plane is covered by plateaus at $R\simeq\frac{27}{7}$ (both islands in a valley), crossed by troughs at $R\simeq3$ along the lines where one island is at a Coulomb peak; the troughs meet in sharp wells at $R=\frac{12}{5}$, where both islands are at a peak.

\subsection{Crossover and gate-voltage dependence}
The closed forms give the full crossover. Numerical values (thermopower neglected) computed from Eqs.~(\ref{P0}), (\ref{P2}), $Q_{0,2}$ and the double integral for $F_{0},F_2$ are in Table~\ref{tab:cross}; all curves increase monotonically in $p$.
\begin{table}[h]
\centering
\begin{tabular}{rcc@{\qquad}rc}
\toprule
$p$ & lead--SSCK & FL--NFL & $p=q$ & NFL--NFL\\
\midrule
0.01 & 1.501 & 3.002 & 0.3 & 2.494\\
0.3 & 1.524 & 3.063 & 0.5 & 2.552\\
1 & 1.573 & 3.189 & 1 & 2.686\\
2 & 1.625 & 3.329 & 2 & 2.909\\
3 & 1.662 & 3.433 & 4 & 3.218\\
5 & 1.711 & 3.573 & 8 & 3.532\\
10 & 1.762 & 3.731 & 20 & 3.775\\
30 & 1.794 & 3.837 & 60 & 3.847\\
100 & 1.799 & 3.855 & -- & --\\
\bottomrule
\end{tabular}
\caption{Lorenz ratio $R$ versus $p=\Gamma/T$.}
\label{tab:cross}
\end{table}

Because $\Gamma=\Gamma_{\max}\cos^2(\pi N)$, $p(N)=(\Gamma_{\max}/T)\cos^2\pi N$. (i) The peak region has width $\delta N\approx\sqrt{T/\Gamma_{\max}}/\pi$ around each half-integer $N$, so peaks sharpen as $T$ decreases and $R(N)$ approaches a rectangular wave between the lower and upper magic values. (ii) For $\Gamma_{\max}<T\ll\EC$ the Majorana width is negligible at every $N$ and $R$ stays at its lower value; the amplitude of the oscillation, $\Delta R(T)=R(\Gamma_{\max}/T)-R(0)$, vanishes at high $T$ and saturates at $3/10$, $6/7$ and $51/35$ (lead--SSCK, FL--NFL, NFL--NFL) for $T\ll\Gamma_{\max}$. Universal oscillations therefore require $T\lesssim\Gamma_{\max}\simeq(8\gamma/\pi^2)|r|^2\EC$.

\subsection{Validity and thermopower correction}
\label{sec:valid}
The kernel is derived for $|r|^2\ll1$, $T,\Gamma\ll\EC$ and channel-symmetric QPCs. The second term in (\ref{Rssck}) is suppressed as $T\to0$ but not negligible at finite $T$: from (\ref{Sres}), in a valley $P_1/P_0\simeq3\pi^2/(5x)$, hence $S\propto T$, and at a peak $\sin2\pi N\to0$. The maximum is reached where $\Gamma\sim T$. For $T\lesssim\Gamma_{\max}$ this is at $|\delta N|\sim\delta N^*$, with $S\sim|r|\sqrt{T/\EC}\ln(\EC/T)$ (Sec.~\ref{sec:asymS}). The correction to $R$ is therefore of order $|r|^2(T/\EC)\ln^2(\EC/T)\lesssim|r|^4\ln^2(\EC/T)$, and it lowers $R$. Channel asymmetry (Eq.~(\ref{model:Gammaasym})), e.g.\ induced by a Zeeman field, leaves a finite $\Gamma_{\min}$ at all gate voltages. For $T\ll T_{\min}$ the circuit is a Fermi liquid everywhere and $R$ stays at its Fermi-liquid value ($\frac95$ for lead--SSCK). The lower magic value is reached only if $\Gamma_{\min}\ll T$, i.e.\ for $B\ll B_C\sqrt{T/\EC}/|r_0|$. The tunnel barrier between two circuits is treated to lowest order in $|t_{12}|^2$, so the DSCK results describe the weak-tunnelling regime; the strong-coupling critical point of Ref.~\cite{Pouse21} requires a separate treatment. The quasiballistic phase diagram of two coupled 2CK critical points has been obtained in Ref.~\cite{KarkiM26}: it hosts NFL phases with continuously tunable transport exponents, and stronger inter-site coupling eventually produces a screened Fermi liquid. An experiment must measure the electronic thermal conductance at fixed gate voltage with controlled $\Delta T$, subtracting phonon and photon heat channels; the plateau values $R_{\alpha,M}$ contain no fit parameter.

\subsection{Generalised Wiedemann--Franz laws and universal noise relations}
\label{sec:genWF}
The Lorenz ratio and the noise ratios of the previous sections are special cases of the universal relations that Pavlov and Kiselev established for transport through a tunnel contact between a metallic lead and an arbitrary system~\cite{PK26}, and applied to the noise of a charged Sachdev--Ye--Kitaev dot in Ref.~\cite{PK26b}. We summarise the relations and show that the closed forms of this paper reproduce them.

\paragraph{Framework.} The contact is characterised by the transmission coefficient $\mathcal T(\epsilon)=2\pi|\lambda|^2\rho_L(\epsilon)\rho_S(\epsilon)$. Besides the transport integrals $L_n$, $n=0,1,2$, of Eq.~(\ref{Ln}) one defines the noise coefficients
\begin{equation}
N_n=\frac{1}{4T}\int\!\ud\epsilon\,\frac{\epsilon^n\tanh\frac{\epsilon}{2T}}{\cosh^2\frac{\epsilon}{2T}}\,\mathcal T(\epsilon),\qquad n=0,1,2,3,
\end{equation}
(our moments $\mathcal N_k$ of Eq.~(\ref{ns:moments}) up to normalisation), and in linear response each noise has an equilibrium (Johnson--Nyquist) part and a shot-noise part (voltage bias) and a $\Delta T$-noise part (temperature bias), e.g.\ $S_c=2TL_0+N_0\Delta V+TN_1\Delta T$~\cite{PK26}. The coefficients $L_0,L_2,N_1,N_3$ are determined by the particle--hole symmetric part of $\mathcal T(\epsilon)$ and $L_1,N_0,N_2$ by the antisymmetric part. Only four of the nine noises are independent, because of the reciprocity relations
\begin{equation}
\delta\mathcal S^{\rm SN}_m=T\,\delta\mathcal S^{\Delta T}_c-\mathcal S^{\rm JN}_c,\qquad \delta\mathcal S^{\rm SN}_h=T\,\delta\mathcal S^{\Delta T}_m-2\mathcal S^{\rm JN}_m,
\label{gwf:recip}
\end{equation}
which extend the Onsager relations~\cite{Onsager31a,Onsager31b} to noise (the sign depends on the convention for the voltage bias). The results of Sec.~\ref{sec:noise} satisfy them exactly: with our sign convention, $\Delta\mathcal S_M^{V}/V+T\Delta\mathcal S^{\Delta T}/\Delta T=4TG$ and $\Delta\mathcal S_Q^{V}/V+T\Delta\mathcal S_M^{\Delta T}/\Delta T=-8T^2G_T$ (Eqs.~(70), (71) of Ref.~\cite{NRMK26}), which follows from Eqs.~(\ref{noise:SMV}), (\ref{noise:SdT}), (\ref{noise:SQV}), (\ref{noise:SMdT}) and (\ref{L0res}), (\ref{L1res}) by direct substitution. The equilibrium noises are fixed by the transport coefficients, $\mathcal S_c^{\rm eq}=4TG$, $\mathcal S_Q^{\rm eq}=4T^2G_H$, $\mathcal S_M^{\rm eq}=-4T^2G_T$, so that the Lorenz ratio can be written through thermal noises only,
\begin{equation}
R=\frac{3}{\pi^2T^2}\Big[\frac{\mathcal S_Q^{\rm eq}}{\mathcal S_c^{\rm eq}}-\Big(\frac{\mathcal S_M^{\rm eq}}{\mathcal S_c^{\rm eq}}\Big)^2\Big].
\end{equation}

\paragraph{Generalised Wiedemann--Franz law.} The law $L_2/(T^2L_0)=\mathcal L_0R_L$ ($\mathcal L_0=\pi^2/3$) holds with a universal constant $R_L$ (the Lorenz ratio; $R_L=1$ for a Fermi liquid) as long as the transmission coefficient depends on the temperature through a single parameter. Writing the time-domain function $\mathcal T(\frac{1}{2T}+\ri t)\propto\cosh^{-\varkappa}(\pi Tt)$,
\begin{equation}
R_L=\frac{6\int\!\ud t\,\cosh^{-3}(\pi Tt)\,\mathcal T(\frac1{2T}+\ri t)}{\int\!\ud t\,\cosh^{-1}(\pi Tt)\,\mathcal T(\frac1{2T}+\ri t)}-3\ \longrightarrow\ R_L=\frac{3\varkappa}{2+\varkappa}.
\label{gwf:RL}
\end{equation}
The exponent is $\varkappa=1$ for a Fermi liquid, $\varkappa=1+2/\alpha\in[1,3]$ for an $\alpha$-channel Kondo or quantum Hall simulator, $\varkappa=\frac12$ for the conformal Sachdev--Ye--Kitaev dot ($R_L=3/5$), and $\varkappa=2/q$ for the double-scaled SYK model, for which $R_L\to0$ at $q\to\infty$~\cite{PK26,PK26b,PK21,Chowdhury22,KitaevSuh18,BerkoozMamroud25}. The kernel $K\propto\cosh^{-2/\alpha}z$ of Sec.~\ref{sec:lorenz} is exactly of this form, with $\mathcal T(\frac1{2T}+\ri t)\propto K/\cosh(\pi Tt)$, so that Eq.~(\ref{gwf:RL}) reproduces $R_{\alpha,\infty}=3(\alpha+2)/(3\alpha+2)$. For the Kondo and quantum Hall devices $R_L>1$ is a manifestation of the Anderson orthogonality catastrophe~\cite{Kiselev23,Anderson67,Mahan67,Staebler23}; for the Majorana circuit the three plateau values $3/2$ ($\varkappa=2$), $9/5$ ($\varkappa=3$) and $2$ ($\varkappa=4$) of Secs.~\ref{sec:SOI} and \ref{sec:lorenz} are the exponents of the peak, valley and gapped regimes. Generalised Wiedemann--Franz laws for non-Fermi liquids were also discussed in Refs.~\cite{vanDalum20,KarkiK20c,Karki20a,Karki20b,Kiselev23,NK22CiP,NK26}. An interplay of several energy scales, here $T$ and $\Gamma$, breaks the universality: $R_L$ is then a function of $p=\Gamma/T$ that interpolates between plateaus, as in the crossovers of Sec.~\ref{sec:lorenz} (Table~\ref{tab:cross}) and in the RLM (Sec.~\ref{sec:RLM}).

\paragraph{Extended Lorenz numbers and noise ratios.} As long as the single-parameter form holds, all coefficients are related. One defines the extended Lorenz numbers $\mathcal L_0=\pi^2/3$, $\mathcal L_1=1$, $\mathcal L_2=\pi^2$, $\mathcal L_3=\frac13$, $\mathcal L_4=(12+\pi^2)/9$ for the Fermi liquid, and the deviations $R_C^{\Delta T}$, $R_H^{\Delta T}$, $R_C^{V}$, $R_H^{V}$ from them, so that there are five independent ratios (including the Wiedemann--Franz law). The symmetric ones are
\begin{equation}
\begin{split}
&\frac{\delta\mathcal S_c^{\Delta T}}{G}=\frac{N_1}{TL_0}=\mathcal L_1R_C^{\Delta T},\qquad
\frac{\delta\mathcal S_h^{\Delta T}}{T^2G}\propto\frac{N_3}{L_0}=\mathcal L_2R_H^{\Delta T},\\
&R_C^{\Delta T}=\frac{2\varkappa}{1+\varkappa},\qquad R_H^{\Delta T}=\frac{2\varkappa+6\varkappa^2}{3+4\varkappa+\varkappa^2},
\end{split}
\label{gwf:RCH}
\end{equation}
and the antisymmetric ones ($\delta\mathcal S_c^{\rm SN}/G_T=TN_0/L_1=\mathcal L_3R_C^V$ and $N_2/(TL_1)=\mathcal L_4R_H^V$) involve the hypergeometric function ${}_4F_3$; for example
\begin{equation}
R_C^V=\frac{6}{\pi^2}\,\frac{\int\!\ud x\,x^2\cosh^{-1-\varkappa}x}{\int\!\ud x\,x\sinh x\,\cosh^{-2-\varkappa}x},
\label{gwf:RCV}
\end{equation}
which is $1$ for $\varkappa=1$. They imply universal relations between the Fano factors $F_c^{\rm SN}=\delta\mathcal S_c^{\rm SN}/G$ and $F_c^{\Delta T}=\delta\mathcal S_c^{\Delta T}/G_T$,
\begin{equation}
F_c^{\rm SN}F_c^{\Delta T}=\frac{N_1N_0}{L_0L_1}=\mathcal L_1\mathcal L_3R_C^{\Delta T}R_C^{V}=\text{const},\qquad S=\frac{G_T}{G}=\frac{F_c^{\rm SN}}{\mathcal L_3R_C^V},
\label{gwf:Fano}
\end{equation}
so that a suppressed shot-noise Fano factor goes together with an enhanced $\Delta T$-noise Fano factor~\cite{PK26,NRMK26}.

\paragraph{Comparison with the closed forms of this paper.} For the lead--circuit contact the exponent is $\varkappa=1+2/\alpha$, and the closed forms of Secs.~\ref{sec:SOI}, \ref{sec:noiseSOI} are exactly the universal ratios of Eqs.~(\ref{gwf:RL}) and (\ref{gwf:RCH}) (in our normalisation the noise is twice that of Ref.~\cite{PK26}, and $G_H=(\pi^2T/3)R_LG$):
\begin{equation}
\begin{split}
&R_{\alpha,\infty}=R_L(\varkappa),\qquad
\mathcal R_S=2R_C^{\Delta T}(\varkappa)=\frac{2(\alpha+2)}{\alpha+1},\\
&\mathcal R_Q=\frac{6R_H^{\Delta T}(\varkappa)}{R_L(\varkappa)}=\frac{2(2\alpha+3)(3\alpha+2)}{(\alpha+1)(2\alpha+1)} .
\end{split}
\end{equation}
\begin{table}[h]
\centering
\begin{tabular}{ccccccc}
\toprule
regime & $\alpha$ & $\varkappa$ & $R_L$ & $R_C^{\Delta T}$ & $R_H^{\Delta T}$ & ($\mathcal R_S,\ \mathcal R_Q$)\\
\midrule
$p,q\ll1$ & $2$ & $2$ & $\frac32$ & $\frac43$ & $\frac{28}{15}$ & $(\frac83,\ \frac{112}{15})$\\
one of $p,q\gg1$ & $1$ & $3$ & $\frac95$ & $\frac32$ & $\frac52$ & $(3,\ \frac{25}{3})$\\
$p,q\gg1$ & $\frac23$ & $4$ & $2$ & $\frac85$ & $\frac{104}{35}$ & $(\frac{16}{5},\ \frac{312}{35})$\\
non-interacting & $\infty$ & $1$ & $1$ & $1$ & $1$ & $(2,\ 6)$\\
\bottomrule
\end{tabular}
\caption{Universal ratios of Ref.~\cite{PK26} for the exponents $\varkappa=1+2/\alpha$ realised by the circuits of this paper, and the corresponding noise-to-conductance ratios $\mathcal R_S$, $\mathcal R_Q$ of Eq.~(\ref{ns:magic}).}
\label{tab:PKmap}
\end{table}
The identities hold for all $\alpha$ and were checked numerically for $\alpha=2,1,\frac23$. The symmetric ratios $R_L,R_C^{\Delta T},R_H^{\Delta T}$ depend only on the even part of the density of states and are exact for our kernels. The antisymmetric ratios, in contrast, are obtained in Ref.~\cite{PK26} by approximating the odd part of the transmission coefficient by $\ri\mathcal E t/\cosh^\varkappa(\pi Tt)$ ($\mathcal E$ is the spectral asymmetry); for the Kondo kernel, whose odd part is $\propto\partial_zJ_0$, this is an estimate. Accordingly the Fano product (\ref{gwf:Fano}) with (\ref{gwf:RCV}) gives $0.379$ ($\varkappa=2$) and $0.392$ ($\varkappa=3$), within $3\%$ of the exact values $0.367$ and $0.380$ of Eq.~(\ref{noise:FF}), $3[14\zeta(3)-12]/4\pi^2$ and $15/4\pi^2$, in agreement with Ref.~\cite{NRMK26}. The relations derived here for the circuit with spin--orbit interaction (Sec.~\ref{sec:noiseSOI}) show the same structure for $\varkappa=1,2,3,4$ (zero to two gapped Majorana modes plus the lead) and the same $\mathcal R_S,\mathcal R_Q$.

%=====================================================================
\section{Applications: generalised Cutler--Mott relations}
\label{sec:CM}
%=====================================================================
The Lorenz ratio of Sec.~\ref{sec:lorenz} compares the heat and the charge conductances. A second classic benchmark of Fermi-liquid transport relates the thermopower to the charge conductance alone: the Cutler--Mott (Mott) relation~\cite{CutlerMott69,MottJones36,ZlaticMonnier14,BenentiCSW17}
\begin{equation}
S_{\rm CM}=-\frac{\pi^2}{3}\frac{T}{e}\,\frac{\partial\ln G(\mu)}{\partial\mu}\bigg|_{\mu=E_F}.
\label{cm:CM}
\end{equation}
It follows from the Sommerfeld expansion of $L_1/L_0$ in Eq.~(\ref{SK}) and holds whenever the transmission coefficient $\mathcal T(\epsilon)$ is a smooth function of energy on the scale of $T$ and does not depend on temperature. In metals and weakly interacting quantum dots it is a standard diagnostic of the electronic structure, but it is known to fail in strongly correlated nanostructures: in the cotunnelling regime of single-electron transistors~\cite{TurekMatveev02,AleinerG96}, in Kondo-correlated and few-electron quantum dots~\cite{Scheibner05,Scheibner07,CostiZlatic10} and in open dots in the charge Kondo regime~\cite{AndreevMatveev01}. For the charge Kondo circuit Andreev and Matveev found that in the Fermi-liquid regime $T\ll\Gamma$ the thermopower keeps the form of a logarithmic derivative of the conductance with respect to the gate voltage, but with a prefactor enhanced by the large logarithm $\ln(E_C/\Gamma)$; in the NFL regime $\Gamma\ll T$ no relation of the form (\ref{cm:CM}) exists~\cite{AndreevMatveev01}. A Zeeman field, through the asymmetry of the reflection amplitudes $|r_\uparrow|\neq|r_\downarrow|$, restores the Fermi-liquid regime of the two-channel circuit at all gate voltages below $T_{\min}=\Gamma_{\min}$. The thermopower then becomes linear in $T$ but non-sinusoidal in $N$, with an effective Fermi energy $E_0\propto\EC B/B_C$ that vanishes as $B\to0$ (Eq.~(\ref{Smaxasym}))~\cite{NKK10}, and in the presence of spin--orbit interaction a deviation from Eq.~(\ref{cm:CM}) in the Fermi-liquid regime at finite in-plane field signals the proximity of the NFL fixed point~\cite{NK15}. A generalised Cutler--Mott (GCM) relation that holds in both regimes was proposed for the two-site circuit in Ref.~\cite{NK26}. In this section we formulate the GCM relation in terms of the scaling functions of these Lecture Notes and show that the ratio between the exact thermopower and its GCM value is itself a universal scaling function of $\Gamma/T$.

\subsection{Gate voltage as the energy variable}
In a charge Kondo circuit the energy variable of Eq.~(\ref{cm:CM}) is controlled by the gate: a change $\delta N_j$ of the dimensionless gate voltage of island $j$ shifts the energy of an added electron by $2E_{C,j}\,\delta N_j$, so that $\partial/\partial\mu\to(2E_{C,j})^{-1}\partial/\partial N_j$, and for two islands the contributions of both gates add~\cite{NK26}. With the sign chosen such that $S_{\rm CM}$ and $S$ of Eq.~(\ref{SK}) agree in sign in the Fermi-liquid limit,
\begin{equation}
\begin{split}
&S_{\rm CM}=-\frac{\pi^2T}{6e}\sum_j\frac{1}{E_{C,j}}\frac{\partial\ln G}{\partial N_j},\qquad
S_{\rm GCM}=-\frac{\pi^2T}{6e}\sum_j\frac{\ell_j}{E_{C,j}}\frac{\partial\ln G}{\partial N_j},\\
&\ell_j=\ln\frac{E_{C,j}}{T+\Gamma_j}.
\end{split}
\label{cm:GCM}
\end{equation}
The GCM relation~\cite{NK26} differs from the plain one only by the NFL logarithm $\ell_j$ of each island. Its origin is clear from Sec.~\ref{sec:model}: the particle--hole asymmetry is generated by the odd kernel $K^{(1)}$ of Eq.~(\ref{model:K1}), whose prefactor $|r|^2\sin2\pi N\,\ln[E_C/T(1+p)]$ collects the energies between $T+\Gamma$ and $E_C$. This logarithm is invisible in the conductance, which is controlled by the even kernel $K^{(0)}$ alone, and therefore cannot be produced by any derivative of $G$.

The conductance depends on the gate voltages only through the widths $p_j=\Gamma_j/T$, and Eq.~(\ref{model:Gamma}) gives
\begin{equation}
\frac{\partial p_j}{\partial N_j}=-\frac{8\gamma E_{C,j}}{\pi T}\,|r_j|^2\sin(2\pi N_j).
\end{equation}
Writing $G\propto\mathcal G(p_1,p_2)$, where $\mathcal G$ is the conductance scaling function of the setup ($P_0$, $Q_0$, $F_0$ or $\mathcal X_0$), Eq.~(\ref{cm:GCM}) becomes
\begin{equation}
S_{\rm GCM}=\frac{4\pi\gamma}{3e}\sum_j\kappa_j\,\frac{\partial\ln\mathcal G}{\partial p_j},\qquad
\kappa_j=|r_j|^2\sin(2\pi N_j)\,\ell_j ,
\label{cm:GCMscaling}
\end{equation}
with the same $\kappa_j$ as in the exact thermopower. Both $S$ and $S_{\rm GCM}$ are therefore linear in the particle--hole parameters $\kappa_j$, and for each island the ratio of the coefficients of $\kappa_j$, which we call the Cutler--Mott ratio $\mathcal C_j$, depends only on the widths:
\begin{equation}
S=\frac{4\pi\gamma}{3e}\sum_j\mathcal C_j\,\kappa_j\,\frac{\partial\ln\mathcal G}{\partial p_j}.
\label{cm:ratio}
\end{equation}
The plain Cutler--Mott relation holds if $\mathcal C_j\ell_j=1$, and the GCM relation holds exactly if $\mathcal C_j=1$.

\subsection{Cutler--Mott ratio as a scaling function}
\paragraph{Lead--SSCK contact.} With $L_1/(TL_0)=\frac{4\gamma}{3\pi}\kappa_NP_1/P_0$ (Eqs.~(\ref{L0res}), (\ref{L1res})) and $\mathcal G=P_0$,
\begin{equation}
\mathcal C(p)=-\frac{P_1(p)}{\pi^2P_0'(p)}=\frac{pP_0(p)-\frac{16\pi^2}{3}}{\pi^2P_0'(p)},\qquad
P_0'(p)=4-\frac{4p}{\pi}\psig+\Big(1-\frac{p^2}{\pi^2}\Big)\psi^{(2)},
\label{cm:C1}
\end{equation}
with $\psi^{(n)}$ at $\frac12+\frac p{2\pi}$, where we used the exact identity $P_1=\frac{16\pi^2}3-pP_0$ of Appendix~\ref{app:G}. The ratio is a closed form in trigamma and tetragamma functions and increases monotonically between
\begin{equation}
\mathcal C(0)=\frac{16}{3[14\zeta(3)-4]}\simeq0.416\quad(\text{Coulomb peak}),\qquad
\mathcal C(\infty)=\frac35\quad(\text{valley}).
\label{cm:C1lim}
\end{equation}
In the valley $P_0'/P_0\to-1/p$, and with Eq.~(\ref{model:Gamma})
\begin{equation}
S_{\rm CM}=-\frac{\pi^3}{3e}\frac{T}{E_C}\tan\pi N,\qquad
S=\frac35\,S_{\rm GCM}=-\frac{\pi^3}{5e}\frac{T}{E_C}\ln\frac{E_C}{\Gamma}\,\tan\pi N\qquad(T\ll\Gamma),
\label{cm:valley}
\end{equation}
which is the Andreev--Matveev result~\cite{AndreevMatveev01}: the plain Cutler--Mott law misses the factor $\frac35\ln(E_C/\Gamma)$. The factor $\frac35\neq1$ has a simple meaning. In the valley the density of states is $\nu\propto\epsilon^2+(\pi T)^2$ (Appendix~\ref{app:D}), i.e.\ the transmission coefficient varies on the scale of $T$ itself, and the Sommerfeld expansion behind Eq.~(\ref{cm:CM}) does not apply even though the circuit is a Fermi liquid. At a Coulomb peak the GCM relation reproduces the NFL scaling $S\propto|r|^2\ln(E_C/T)\sin2\pi N$ with the coefficient reduced by $\mathcal C(0)\simeq0.416$.

\paragraph{FL--NFL contact.} With $L_1/(TL_0)=\frac{12\gamma\kappa}{5\pi}Q_1/Q_0$ (Sec.~\ref{sec:flnflnoise}) and $\mathcal G=Q_0$,
\begin{equation}
\begin{split}
&\mathcal C_{\rm FL\text{--}NFL}(p)=-\frac{9\,Q_1(p)}{5\pi^2Q_0'(p)},\\
&\mathcal C_{\rm FL\text{--}NFL}(0)=\frac{2304}{25\,[126\zeta(3)-\frac{124}{3}]}\simeq0.837,\qquad
\mathcal C_{\rm FL\text{--}NFL}(\infty)=\frac97 .
\end{split}
\label{cm:CFN}
\end{equation}

\paragraph{NFL--NFL contact.} With $L_1/(TL_0)$ of Sec.~\ref{sec:nnsf} and $\mathcal G=F_0$, the ratio of the left circuit is
\begin{equation}
\mathcal C_L(p,q)=-\frac{3}{\pi^2}\,\frac{F_{1L}(p,q)/p}{\partial_pF_0(p,q)},\qquad \mathcal C_R(p,q)=\mathcal C_L(q,p),
\label{cm:CNN}
\end{equation}
with the limits (left circuit first)
\begin{equation}
\begin{split}
&\mathcal C_L\to\frac{27}{4(16\ln2-1)}\simeq0.669\ \ (\text{peak, peak}),\qquad
\mathcal C_L\to0.837\ \ (\text{peak, valley}),\\
&\mathcal C_L\to1\ \ (\text{valley, peak}),\qquad
\mathcal C_L\to\frac97\ \ (\text{valley, valley}).
\end{split}
\end{equation}
The first value follows from $F_{1L}(p,0)/p\to\frac{9\pi^5}8$ and $\partial_pF_0\to-\frac{\pi^3}2(16\ln2-1)$ (Sec.~\ref{sec:DSCK}); the second is the FL--NFL value (\ref{cm:CFN}), since a circuit in its valley acts as a Fermi-liquid partner (Sec.~\ref{sec:nnsingle}); the last two were obtained numerically ($1.000$ and $1.2857$ at width $600$).

\paragraph{Spin--orbit circuit.} Here $\mathcal G=\mathcal X_0(p,q)$, and both widths depend on the gate voltage, $\partial_N\Gamma=-\frac{8\gamma E_C}{\pi}r_p^2\sin2\pi N$ and $\partial_N\Gamma_m=-\frac{8\gamma E_C}{\pi}r_q^2\sin2\pi N$ (Eqs.~(\ref{soi:Gamma}), (\ref{soi:Gammam})). The GCM relation keeps a separate logarithm for each Majorana mode, $\kappa_p=r_p^2\sin(2\pi N)\ell_p$ and $\kappa_q=r_q^2\sin(2\pi N)\ell_q$, and Eq.~(\ref{soi:S}) gives
\begin{equation}
\mathcal C_p(p,q)=-\frac{1}{\pi^2}\,\frac{\mathcal X_{1L}(p,q)/p}{\partial_p\mathcal X_0(p,q)},\qquad \mathcal C_q(p,q)=\mathcal C_p(q,p),
\end{equation}
with $\mathcal C_p\to0.416$ ($p,q\ll1$), $\frac35$ ($q\ll1\ll p$), $\frac{27}{16(8\ln2-\frac12)}\simeq0.335$ ($p\ll1\ll q$) and $\frac12$ ($p,q\gg1$). The value for $p\ll1\ll q$ follows from $\mathcal X_{1L}/p\to\frac{9\pi^4}{4q}$ and $\mathcal X_0\to\frac{4}{3q}N_0(p)$ (Sec.~\ref{sec:SOI}).

This makes the test of the Mott--Cutler law proposed in Ref.~\cite{NK15} quantitative. In the Fermi-liquid regime $p,q\gg1$, $\mathcal X_0\to3\pi^4/pq$ and Eq.~(\ref{cm:ratio}) with $\mathcal C_p=\mathcal C_q=\frac12$ gives
\begin{equation}
S=-\frac{2\pi\gamma T}{3e}\sin(2\pi N)\Big[\frac{r_p^2\ell_p}{\Gamma}+\frac{r_q^2\ell_q}{\Gamma_m}\Big],\qquad
\frac{S}{S_{\rm CM}}=\frac12\,\frac{r_p^2\ell_p/\Gamma+r_q^2\ell_q/\Gamma_m}{r_p^2/\Gamma+r_q^2/\Gamma_m},
\label{cm:SOI}
\end{equation}
in agreement with Sec.~\ref{sec:SOI}. The ratio $S/S_{\rm CM}$ is a weighted average of two different logarithms, with weights set by the intra- and interband reflection amplitudes, which depend on the strength and orientation of the in-plane magnetic field. The plain Cutler--Mott law therefore fails in a non-universal, field-dependent way even in the Fermi-liquid regime, as anticipated in Ref.~\cite{NK15}, whereas the GCM relation with the channel-resolved logarithms holds with the universal factor $\frac12$.

\begin{figure}[h]
\centering
\includegraphics[width=0.75\textwidth]{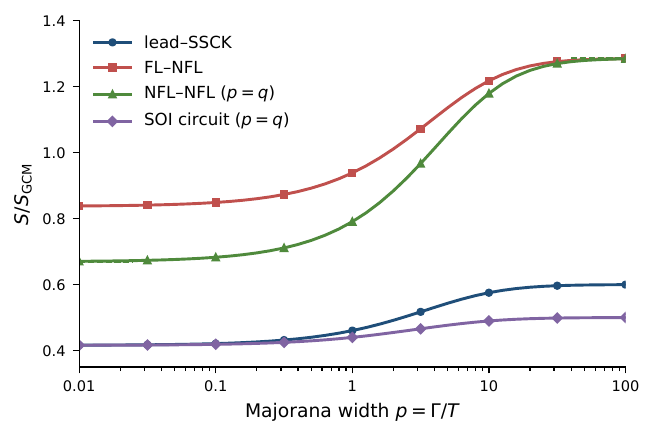}
\caption{Cutler--Mott ratio $S/S_{\rm GCM}$, Eqs.~(\ref{cm:C1}), (\ref{cm:CFN}), (\ref{cm:CNN}) and its spin--orbit analogue, versus the Majorana width $p=\Gamma/T$, for the lead--SSCK and FL--NFL contacts, the NFL--NFL contact with $p=q$ and the spin--orbit circuit with $p=q$ (for equal widths both channels have the same ratio). Short dashed lines mark the analytic limits $p\to0$ and $p\to\infty$.}
\label{fig:CM}
\end{figure}

\paragraph{Crossover.} Figure~\ref{fig:CM} and Table~\ref{tab:CM} show the ratios across the crossover. In all setups $\mathcal C$ is of order unity, varies monotonically and by less than a factor of two between the plateau values, and depends on the gate voltages and the temperature only through $\Gamma_j/T$. The GCM relation~\cite{NK26} thus reproduces the thermopower up to a universal factor of order one in both the NFL and the Fermi-liquid regimes, while the plain Cutler--Mott relation misses the NFL logarithm; the order-one numerical factors observed in Ref.~\cite{NK26} are these universal functions.
\begin{table}[h]
\centering
\begin{tabular}{rcccc}
\toprule
$p$ & lead--SSCK & FL--NFL & NFL--NFL ($p=q$) & SOI ($p=q$)\\
\midrule
$0.01$ & 0.416 & 0.838 & 0.670 & 0.416\\
$0.32$ & 0.432 & 0.873 & 0.711 & 0.425\\
$1$ & 0.460 & 0.938 & 0.790 & 0.440\\
$3.2$ & 0.517 & 1.072 & 0.967 & 0.466\\
$10$ & 0.575 & 1.218 & 1.179 & 0.490\\
$32$ & 0.596 & 1.276 & 1.270 & 0.498\\
$100$ & 0.600 & 1.285 & 1.284 & 0.500\\
\midrule
limits & $0.416\to\frac35$ & $0.837\to\frac97$ & $0.669\to\frac97$ & $0.416\to\frac12$\\
\bottomrule
\end{tabular}
\caption{Cutler--Mott ratio $S/S_{\rm GCM}$ across the crossover (Fig.~\ref{fig:CM}).}
\label{tab:CM}
\end{table}

\subsection{Figure of merit}
The Lorenz ratio of Sec.~\ref{sec:lorenz} already contains the thermopower correction, $R=K/(\mathcal L_0GT)$, so that the figure of merit is $ZT=S^2GT/K=3S^2/(\pi^2R)$ (in units $e=k_B=1$)~\cite{BenentiCSW17,NK26}. Combined with Eq.~(\ref{cm:ratio}),
\begin{equation}
ZT=\frac{3\,\mathcal C^2S_{\rm GCM}^2}{\pi^2R},
\label{cm:ZT}
\end{equation}
where for a single dominant channel $\mathcal C$ is the ratio of Table~\ref{tab:CM}. For two circuits at their Coulomb peaks $R=\frac{12}5$ and $ZT=5S^2/(4\pi^2)$~\cite{NK26}. Since $S\sim|r|^2\ln(E_C/T)$ at the peaks and $S\propto T/E_C$ in the valleys, the figure of merit of charge Kondo circuits remains small, $ZT\lesssim|r|^4\ln^2(E_C/T)$; its value is nevertheless a parameter-free function of $\Gamma/T$ once $G$ and $\kappa_j$ are known, which makes the GCM relation a convenient tool for analysing thermoelectric performance.

\subsection{Discussion}
(i) The GCM relation is not exact: $\mathcal C_j$ ranges between $0.33$ and $1.29$ across the setups studied here. It is, however, accurate up to a universal factor of order one, which the scaling functions give in closed form for the single-width contacts. (ii) In all setups the deviation from the plain Cutler--Mott law has two sources: the NFL logarithm $\ell_j$, which is absent from the conductance, and the ratio $\mathcal C_j\neq1$, which reflects the temperature dependence of the transmission coefficient on the scale $T$ (orthogonality catastrophe at the peaks, $\nu\propto\epsilon^2+(\pi T)^2$ in the valleys). (iii) For a non-interacting resonant level (Sec.~\ref{sec:RLM}) detuned from the Fermi energy the transmission is energy dependent only on the scale $\Gamma$, and for $\Gamma\gg T$ the Sommerfeld expansion gives $\mathcal C=1$ with no logarithm. The values $\frac35$, $\frac97$ and $\frac12$ in the valleys are therefore a fingerprint of the Coulomb-blockade correlations even in the Fermi-liquid regime. (iv) The relations require only the conductance as a function of gate voltage, the charging energies and the reflection amplitudes, all of which are measured routinely in charge Kondo circuits~\cite{Iftikhar15,Iftikhar18,Pouse21}; a measurement of $S$ together with $\partial G/\partial N$ therefore gives direct access to the NFL logarithm $\ell_j$.

%=====================================================================
\section{Conclusions}
\label{sec:concl}
%=====================================================================
We have derived the linear-response charge, thermoelectric and heat transport coefficients of single-site and double-site charge Kondo circuits in the non-Fermi-liquid regime, for a normal lead coupled to a single circuit (with and without SOI) and for a tunnel contact between two circuits. All coefficients reduce to a small set of universal scaling functions of the dimensionless Majorana widths $p=\Gamma/T$ and $q=\Gamma_m/T$ (or $\Gamma_2/T$ for a second circuit). For lead--SSCK and FL--NFL contacts these are closed forms in terms of trigamma functions ($P_{0,1,2}$, $Q_{0,1,2}$); for the NFL--NFL contact at a Coulomb peak they involve Lerch functions ($N_{0,1,2}$), and the general case is given by two-dimensional integrals whose asymptotics we derived. We checked the closed forms and limits numerically.

As an application we showed that the Wiedemann--Franz law is violated in a universal way: the Lorenz ratio oscillates with gate voltage between the values $R_{N,M}=3(M+2)(N+2)/(3N M+2(N+M))$ set by the number of channels of the two terminals, namely $3/2\leftrightarrow9/5$ for lead--SSCK, $3\leftrightarrow27/7$ for FL--NFL, and $12/5\leftrightarrow27/7$ for NFL--NFL (with $3$ in the mixed case). The oscillations require $T\lesssim\Gamma_{\max}$, weak reflection and symmetric channels ($T\gg T_{\min}$), and the thermopower correction is of order $|r|^2(T/\EC)\ln^2(\EC/T)\lesssim|r|^4\ln^2(\EC/T)$. An asymmetry of the reflection coefficients, $|r_\uparrow|\neq|r_\downarrow|$, induced by an in-plane Zeeman field enters only through the gapped width (\ref{model:Gammaasym}) and the odd prefactor $|r_\uparrow r_\downarrow|$. It stabilises the Fermi-liquid state at all gate voltages below $T_{\min}\propto(B/B_C)^2$, where the thermopower is linear in $T$ with the field-dependent scale $E_0\propto\EC B/B_C$ (Eq.~(\ref{Smaxasym})), and so drives the crossover from the two-channel to the single-channel Kondo universality class~\cite{NKK10}.

We also showed that the zero-frequency charge, heat and mixed noise, both under voltage and temperature bias, are controlled by four additional closed-form functions $\Xi_n(p)$; the Fano factors satisfy a parameter-free relation (Eq.~(\ref{noise:FF})), and the $\Delta T$-noise-to-conductance ratios interpolate between $8/3$ and $3$ (charge) and $112/15$ and $25/3$ (heat) between peak and valley. For the circuit with spin--orbit interaction the noise is governed by two widths; the $\Delta T$-noise-to-conductance ratios take the closed forms $2(\alpha+2)/(\alpha+1)$ (charge) and $2(2\alpha+3)(3\alpha+2)/[(\alpha+1)(2\alpha+1)]$ (heat) for a kernel $\propto\cosh^{-2/\alpha}z$ (Eq.~(\ref{ns:magic})) (the index $\alpha$ need no longer be an integer). For the contact between two non-Fermi-liquid circuits, the voltage- and temperature-driven charge, mixed and heat noises are expressed through Wronskians of the two densities of states; they vanish for identical circuits and have universal plateau ratios fixed by the numbers of channels (Eq.~(\ref{nn:plateau})). Using the time-domain (kernel) representation of the energy moments we reduced them to single-integral scaling functions: the even noises are fixed by two new antisymmetric functions $Y_{1,2}$ and by the logarithmic temperature derivatives of the transport functions $F_0$, $F_2$, and the odd ones by $Z_{0,2}$ and $F_{1L,1R}$; for the FL--NFL contact all of them are closed forms in trigamma and tetragamma functions (Eqs.~(\ref{fn:even}), (\ref{fn:odd})). The scaling functions of the resonant level model, $R_L^{\rm RLM}(p)=\frac{3p}{\pi^2}[\frac{2\pi}{\psig}-p]$ and the corresponding noise ratios, provide the non-interacting reference to which the Majorana circuit is compared (Sec.~\ref{sec:RLM}), and our closed forms coincide with the generalised Wiedemann--Franz law and the universal noise relations of Ref.~\cite{PK26} with exponent $\varkappa=1+2/\alpha$ (Sec.~\ref{sec:genWF}). Finally, we formulated generalised Cutler--Mott relations between the thermopower and the gate-voltage derivative of the conductance and showed that the ratio of the exact thermopower to its generalised Cutler--Mott value is a universal function of $\Gamma/T$ of order one, between $0.416$ and $\frac35$ for the lead--circuit contact (Sec.~\ref{sec:CM}). Natural extensions are three-channel (Fibonacci-anyon) circuits, two-site and triangular circuits hosting $\mathbb{Z}_3$ parafermions, the effect of channel asymmetry beyond the single-site circuit (on the two-site and noise plateaus) and finite $\Delta T$, the nonlinear regime, and the strong-tunnelling regime between the circuits~\cite{KarkiM26}. Our results give parameter-free predictions for thermal-transport measurements on charge Kondo devices.

\section*{Acknowledgements}
The Author is grateful to Thanh Nguyen, Deepak Karki, J\'er\^ome Rech and Thierry Martin for collaboration on different parts of the Charge Kondo project.  The Author thanks Andrei Pavlov for numerous fruitful discussions and for a careful reading of the manuscript, which resulted in many useful suggestions.This research was supported in part by grant NSF PHY-2309135 to the Kavli Institute for Theoretical Physics (KITP) and in part at the Aspen Center for Physics, which is supported by a grant from the Simons Foundation (1161654, Troyer).  Claude Sonnet 5.5 and, in the final stage of preparing these Lecture Notes, Claude Opus 5.5 were used to check the consistency of the analytical forms of the scaling functions, including numerical checks, and to help write the manuscript. The Author takes full responsibility for correctness of the results. 

%=====================================================================
\appendix
\section{Derivation of scaling functions for SSCK and FL--NFL junctions}
\label{app:A}
\begin{figure}[h]
\centering
\includegraphics[width=0.8\textwidth]{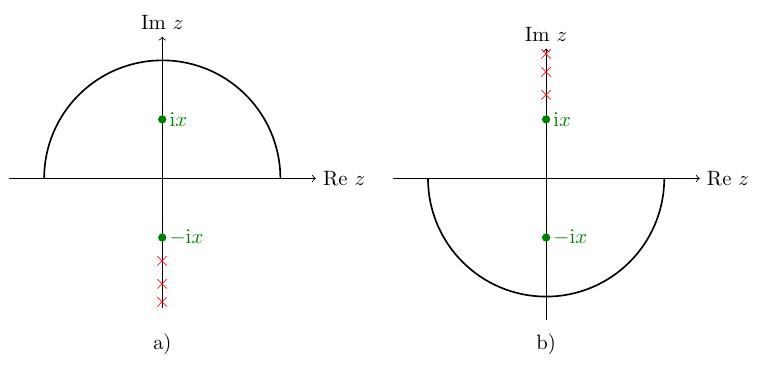}
\caption{Contours of integration. Red crosses: poles of the trigamma function $\psig(\frac12-\frac{\ri z}{2\pi})$ (left panel) and $\psig(\frac12+\frac{\ri z}{2\pi})$ (right panel). Green circles: poles of the Lorentzian $x/(z^2+x^2)$.}
\label{fig:A1}
\end{figure}

%=====================================================================
Define $\mathcal M_n(x)=\int\!\ud z\,\frac{1}{\ch^2(z/2)}\frac{z^{2n}}{x^2+z^2}$ and $b_n=\int\!\ud z\,\frac{z^{2n}}{\ch^2(z/2)}$, so that $b_0=4$, $b_1=\frac{4\pi^2}{3}$, $b_2=\frac{28\pi^4}{15}$, $b_3=\frac{124\pi^6}{21}$ ($b_n=8(-1)^{n+1}(2^{2n-1}-1)\pi^{2n}B_{2n}$; generating function $\int\cos(az)/\ch^2(z/2)\,\ud z=4\pi a/\sinh\pi a$). Since $z^{2n}=(z^{2n}-(-x^2)^n)+(-x^2)^n$, we have the recursion
\begin{equation}
\mathcal M_n(x)=b_{n-1}-x^2\mathcal M_{n-1}(x).
\end{equation}
Use the reflection identity of the trigamma function
\begin{equation}
\psig\Big(\frac12+\frac{\ri z}{2\pi}\Big)+\psig\Big(\frac12-\frac{\ri z}{2\pi}\Big)=\frac{\pi^2}{\ch^2(z/2)},
\end{equation}
which follows by differentiating $\psi(\frac12+\frac{\ri z}{2\pi})-\psi(\frac12-\frac{\ri z}{2\pi})=\ri\pi\tanh\frac z2$ (or from the Matsubara sum $1/\ch^2z=-\sum_k[z+\pi\ri(k+\frac12)]^{-2}$). Then
\begin{equation}
\mathcal M_0(x)=\frac1{\pi^2}\int\!\ud z\,\frac{\psig(\frac12+\frac{\ri z}{2\pi})+\psig(\frac12-\frac{\ri z}{2\pi})}{(x+\ri z)(x-\ri z)}.
\end{equation}
Close the contour in the lower half plane for the first term (no poles there) and in the upper half plane for the second (Fig.~\ref{fig:A1}); only the pole at $z=\mp\ri x$ contributes:
\begin{equation}
\mathcal M_0(x)=\frac{2}{\pi x}\psig\Big(\frac12+\frac{x}{2\pi}\Big),\qquad
x\mathcal M_0=\pi-\frac{14\zeta(3)}{\pi^2}x+\frac{\pi}{4}x^2-\dots
\end{equation}
An alternative duality identity is $x\mathcal M_0(x)=4\pi\int_0^\infty\frac{t\,e^{-xt}}{\sinh\pi t}\ud t$.
Now $P_0=x(\pi^2\mathcal M_0+\mathcal M_1)$, $P_1=\pi^2\mathcal M_1+\mathcal M_2$, $P_2=x(3\pi^4\mathcal M_0+4\pi^2\mathcal M_1+\mathcal M_2)$ with $\mathcal M_1=4-x^2\mathcal M_0$, $\mathcal M_2=\frac{4\pi^2}{3}-x^2\mathcal M_1$ give Eqs.~(\ref{P0})--(\ref{P2}).

\paragraph{Expansions to all orders.} In the dual representation of Appendix~\ref{app:G}, $P_0(x)=\int_0^\infty\!\ud\tau\,e^{-x\tau}\mathcal K_0(\tau)$ with $\mathcal K_0(\tau)=8\pi^2\big[\cosh\pi\tau/\sinh^2\pi\tau-\pi\tau/\sinh^3\pi\tau\big]$, so the Taylor coefficients at small $x$ are the Laplace moments $a_k=(-1)^k m_k/k!$, $m_k=\int_0^\infty\!\tau^k\mathcal K_0\,\ud\tau$. Using $\psi^{(n)}(\frac12)=(-1)^{n+1}n!\,(2^{n+1}-1)\zeta(n+1)$ in Eq.~(\ref{P0}) they are given in closed form by Riemann zeta values,
\begin{align}
P_0(x)&=\sum_{k\ge0}a_kx^k,\qquad a_0=\pi^3,\quad a_1=4-14\zeta(3),\notag\\
a_k&=\frac{(-1)^k}{(2\pi)^{k-1}}\Big[(k+1)(2^{k+2}-1)\zeta(k+2)-4(k-1)(2^k-1)\zeta(k)\Big],\quad k\ge2,\label{A:P0tay}
\end{align}
and, since $P_1(x)=\frac{16\pi^2}{3}-xP_0(x)$ (Appendix~\ref{app:G}), $P_1(x)=\frac{16\pi^2}3-\sum_{k\ge0}a_kx^{k+1}$. The series converge for $|x|<\pi$ (nearest singularity at $x=-\pi$). The first terms are
\begin{align}
P_0(x\ll1)&=\pi^3+x\big[4+\psi^{(2)}(\tfrac12)\big]+\frac{\pi^3-4\pi}{4}\,x^2-\frac{31\zeta(5)-14\zeta(3)}{\pi^2}\,x^3+O(x^4),\\
P_1(x\ll1)&=\frac{16\pi^2}{3}-\pi^3x-x^2\big[4+\psi^{(2)}(\tfrac12)\big]-\frac{\pi^3-4\pi}{4}\,x^3+O(x^4),
\end{align}
with $\psi^{(2)}(\frac12)=-14\zeta(3)$. The coefficients up to $k=8$ were checked against numerical Taylor expansion and the moments $m_{0,1,2}$ against direct integration of $\mathcal K_0$ (agreement to 12 digits). For large $x$ only small $\tau$ contribute (Watson's lemma), or equivalently the asymptotic series $\psi^{(1)}(z+\frac12)\sim\frac1z+\sum_{m\ge1}B_{2m}(\frac12)z^{-2m-1}$, $B_{2m}(\frac12)=-(1-2^{1-2m})B_{2m}$, gives
\begin{equation}
P_0(x)\sim\sum_{j\ge0}4(2\pi)^{2j}\Big[\pi^2B_{2j}(\tfrac12)-4\pi^2B_{2j+2}(\tfrac12)\Big]x^{-2j-1}=\frac{16\pi^2}{3x}-\frac{16\pi^4}{5x^3}+\dots,
\label{A:P0asy}
\end{equation}
and $P_1(x)=\frac{16\pi^2}{3}-xP_0(x)\sim\frac{16\pi^4}{5x^2}-\dots$, reproducing the leading terms $16\pi^2/3x$ and $16\pi^4/5x^2$ of Eqs.~(\ref{A:P0asy}) and of Sec.~\ref{sec:SSCK} (checked numerically at $x=10,30$).

The $Q$ functions of Sec.~\ref{sec:DSCK} are obtained identically, with the polynomial weights expanded in $b_n$ and the analogous recursion for $\int\frac{x^{2n}}{x^2+p^2}\ch^{-2}(x/2)\ud x$. Their expansions are
$Q_0(p\ll1)=9\pi^5+p[\frac{124\pi^2}{3}+9\pi^2\psi^{(2)}(\frac12)\,]$, $Q_2(p\ll1)=45\pi^7+p[\frac{4636\pi^4}{15}+45\pi^4\psi^{(2)}(\frac12)]$ (the first-order coefficients were verified numerically).

%=====================================================================
\section{Derivation of scaling functions for the NFL--NFL junction}
\label{app:B}
%=====================================================================
Define $\mathcal L_n(x)=\int\!\ud z\,\frac{z^{2n}}{z^2+x^2}\frac{z}{\sinh z}$, $c_n=\int\!\ud z\,\frac{z^{2n+1}}{\sinh z}$ with $c_0=\frac{\pi^2}2$, $c_1=\frac{\pi^4}4$, $c_2=\frac{\pi^6}2$ (generating function $\int\sin(az)/\sinh z\,\ud z=\pi\tanh\frac{\pi a}2$). Then $\mathcal L_n=c_{n-1}-x^2\mathcal L_{n-1}$, and using $1/\sinh z=1/z+2z\sum_{k\ge1}(-1)^k/(\pi^2k^2+z^2)$ and contour integration
\begin{equation}
\mathcal L_0(x)=\frac{\pi}{x}\Big[1-\frac{2x}{\pi}\Phi\Big(-1,1,1+\frac x\pi\Big)\Big],\qquad
x\mathcal L_0\big|_{x\ll1}=\pi-2x\ln2+\frac{\pi x^2}6-\dots
\end{equation}
The functions $N_0,N_1,N_2$ then follow:
\begin{equation}
N_0=x\big[4\pi^2\mathcal L_0+\mathcal L_1\big],\quad N_1=4\pi^2\mathcal L_1+\mathcal L_2,\quad N_2=x\big[64\pi^4\mathcal L_0+40\pi^2\mathcal L_1+6\mathcal L_2\big],
\end{equation}
giving the closed forms of Sec.~\ref{sec:DSCK}. Expansions:
\begin{align}
N_0(x\ll1)&=4\pi^3+x\Big(\frac{\pi^2}{2}-8\pi^2\ln2\Big)+O(x^2),\\
N_1(x\ll1)&=\frac{9\pi^4}{4}-4\pi^3x+O(x^2),\\
N_2(x\ll1)&=64\pi^5+x\Big(\frac{43\pi^4}2-128\pi^4\ln2\Big)+O(x^2).
\end{align}

%=====================================================================
\section{Scaling function for the interaction kernel}
\label{app:C}
%=====================================================================
In the dual representation (Appendix~\ref{app:G})
\begin{equation}
\begin{split}
&J_0(p,z)=\pi\int_0^\infty\!\ud t\,e^{-tp}\Big[\frac1{\ch(z+\pi t)}+\frac1{\ch(z-\pi t)}\Big],\\
&J_0(0,z)=\pi,\qquad J_0(p,0)=\psi\Big(\frac{p}{4\pi}+\frac34\Big)-\psi\Big(\frac{p}{4\pi}+\frac14\Big),
\end{split}
\end{equation}
and in terms of hypergeometric functions
\begin{equation}
\begin{split}
J_0(p,z)=\frac{2\pi}{p+\pi}\Big[&e^{-z}\,{}_2F_1\!\Big(1,\frac{p+\pi}{2\pi};\frac{p}{2\pi}+\frac32;-e^{-2z}\Big)\\
&+e^{z}\,{}_2F_1\!\Big(1,\frac{p+\pi}{2\pi};\frac{p}{2\pi}+\frac32;-e^{2z}\Big)\Big],
\end{split}
\end{equation}
which is Eq.~(\ref{J0hyp}) of Sec.~\ref{sec:SSCK}; we verified it numerically against the pole series (\ref{J0series}) to $10^{-15}$.
For $p\ll1$, $J_0=\pi-\frac{2p}{\pi}\mathrm{Im}[\mathrm{Li}_2(\ri e^{-z})+\mathrm{Li}_2(\ri e^{z})]+O(p^2)$ and $\partial_zJ_0=-\frac{2p}{\pi}\mathrm{gd}(z)$, with the Gudermannian $\mathrm{gd}(z)=2\arctan\tanh(z/2)$; for $p\gg1$, $J_0=\frac{2\pi}{p\ch z}+O(p^{-2})$.

%=====================================================================
\section{Asymptotic equations for the density of states}
\label{app:D}
%=====================================================================
For the $M=1$ Fermi-liquid circuit $W_0(\varepsilon)=(\pi^2T/\gamma\EC)^2(\varepsilon^2+\pi^2)/(2\pi\ch\frac\varepsilon2)$, i.e. $\nu/\nu_0\propto[(\pi T)^2+\epsilon^2]/\EC^2$. For the $M=2$ circuit the even and odd parts of $W=\int\!\ud z\,e^{\ri\varepsilon z/\pi}K(z)/\cosh z$ are
\begin{align}
W_{\rm even}&=\frac{\pi T}{2\gamma\EC}\,A_p(\varepsilon),&
W_{\rm odd}&=-\frac{2T}{\EC}|r|^2\sin(2\pi N)\ln\frac{\EC}{T(1+p)}\,B_p(\varepsilon),\label{D:W}
\end{align}
with $A_p,B_p$ the integrals of Eq.~(\ref{noise:dos}), $\bar\nu=\nu/\nu_0=\frac{\cosh(\varepsilon/2)}{\pi}(W_{\rm even}+W_{\rm odd})$ and $\varepsilon=\epsilon/T$, $p=\Gamma/T$:
\begin{equation}
\begin{Bmatrix}A_p(\varepsilon)\\ B_p(\varepsilon)\end{Bmatrix}=\int\!\ud x\,\frac{1}{\ch\frac x2}\begin{Bmatrix}\dfrac{p}{x^2+p^2}\\[2mm] \dfrac{x}{x^2+p^2}\end{Bmatrix}\frac{x+\varepsilon}{\sinh\frac{x+\varepsilon}2}.
\end{equation}

\paragraph{Closed forms from the dual representation.} Using Eq.~(\ref{dual:laplace}),
\[
A_p=\mathrm{Re}\int_0^\infty\!\ud\tau\,e^{-p\tau}F(\tau,\varepsilon),\qquad B_p=\mathrm{Im}\int_0^\infty\!\ud\tau\,e^{-p\tau}F(\tau,\varepsilon),
\]
where $F(\tau,\varepsilon)=\int\!\ud x\,e^{\ri x\tau}\frac{x+\varepsilon}{\ch(x/2)\sinh((x+\varepsilon)/2)}$ is elementary: closing the contour on the poles $x=\ri\pi(2k+1)$ and $x=-\varepsilon+2\pi\ri n$ ($n\ge1$; $n=0$ is cancelled by the numerator),
\begin{equation}
F(\tau,\varepsilon)=\frac{2\pi}{\cosh\frac\varepsilon2\,\sinh^2\pi\tau}\Big[\pi\cosh\pi\tau-\pi e^{-\ri\varepsilon\tau}-\ri\varepsilon\sinh\pi\tau\Big].
\end{equation}
Hence
\begin{equation}
\begin{split}
A_p&=\frac{2\pi^2}{\cosh\frac\varepsilon2}\int_0^\infty\!\ud\tau\,e^{-p\tau}\frac{\cosh\pi\tau-\cos\varepsilon\tau}{\sinh^2\pi\tau},\\
B_p&=\frac{2\pi}{\cosh\frac\varepsilon2}\int_0^\infty\!\ud\tau\,e^{-p\tau}\frac{\pi\sin\varepsilon\tau-\varepsilon\sinh\pi\tau}{\sinh^2\pi\tau},
\end{split}
\end{equation}
and expanding $1/\sinh^2\pi\tau=4\sum_{m\ge1}me^{-2\pi m\tau}$, $1/\sinh\pi\tau=2\sum_{k\ge0}e^{-(2k+1)\pi\tau}$ and summing with $\sum_{m\ge1}\big[\frac1{m+a}-\frac1{m+b}\big]=\psi(1+b)-\psi(1+a)$ one obtains, with $z=p/2\pi$ and $w=(p+\ri\varepsilon)/2\pi$,
\begin{align}
A_p(\varepsilon)&=\frac{2\pi}{\cosh\frac\varepsilon2}\Big\{\frac p\pi\,\psi\big(\tfrac12+z\big)+1-\frac1\pi\,\mathrm{Re}\big[(p+\ri\varepsilon)\,\psi(1+w)\big]\Big\},\label{D:A}\\
B_p(\varepsilon)&=\frac{2}{\cosh\frac\varepsilon2}\Big\{\varepsilon\big[1+\psi\big(\tfrac12+z\big)\big]-\mathrm{Im}\big[(p+\ri\varepsilon)\,\psi(1+w)\big]\Big\},\label{D:B}
\end{align}
where $\psi$ is the digamma function. (The sums for $B_p$ are only logarithmically convergent in the combination; the finite term $\varepsilon$ comes from the exact $\tau$-integral and is not produced by a naive sharp truncation of the series.) Equations~(\ref{D:A}), (\ref{D:B}) were verified against direct numerical integration to $10^{-17}$ and $10^{-19}$ for several $(p,\varepsilon)$. The factor $\cosh(\varepsilon/2)$ of $\bar\nu$ cancels, so that the density of states is an explicit, analytic function of $\epsilon$ and $\Gamma$ in terms of digamma functions only:
\begin{align}
\frac{\nu_{\rm even}}{\nu_0}&=\frac{T}{\gamma\EC}\Big\{p\,\psi\big(\tfrac12+z\big)+\pi-\mathrm{Re}\big[(p+\ri\varepsilon)\psi(1+w)\big]\Big\},\label{D:nue}\\
\frac{\nu_{\rm odd}}{\nu_0}&=-\frac{4T\kappa_N}{\pi\EC}\Big\{\varepsilon\big[1+\psi\big(\tfrac12+z\big)\big]-\mathrm{Im}\big[(p+\ri\varepsilon)\psi(1+w)\big]\Big\},\label{D:nuo}
\end{align}
with $\kappa_N=|r|^2\sin2\pi N\,\ln[\EC/T(1+p)]$ as in Eq.~(\ref{noise:dos}).
Derivatives follow from $\partial_\varepsilon\psi(1+w)=\frac{\ri}{2\pi}\psi^{(1)}(1+w)$:
\begin{align}
\partial_\varepsilon\frac{\nu_{\rm even}}{\nu_0}&=\frac{T}{\gamma\EC}\,\mathrm{Im}\big[\psi(1+w)+w\,\psi^{(1)}(1+w)\big],\notag\\
\partial_\varepsilon\frac{\nu_{\rm odd}}{\nu_0}&=-\frac{4T\kappa_N}{\pi\EC}\Big\{1+\psi\big(\tfrac12+z\big)-\mathrm{Re}\big[\psi(1+w)+w\,\psi^{(1)}(1+w)\big]\Big\},\\
\partial_p\frac{\nu_{\rm even}}{\nu_0}&=\frac{T}{\gamma\EC}\Big\{\psi\big(\tfrac12+z\big)+z\,\psi^{(1)}\big(\tfrac12+z\big)-\mathrm{Re}\big[\psi(1+w)+w\,\psi^{(1)}(1+w)\big]\Big\}\notag
\end{align}
(checked numerically). The two limits discussed in the text follow exactly. At a Coulomb peak ($p\to0$, $\Gamma\ll T$), using $\mathrm{Im}\,\psi(1+\ri y)=-\frac1{2y}+\frac\pi2\coth\pi y$,
\begin{equation}
\frac{\nu_{\rm even}}{\nu_0}\to\frac{\pi}{2\gamma}\frac{\epsilon}{\EC}\coth\frac{\epsilon}{2T},\qquad
\frac{\nu_{\rm odd}}{\nu_0}\simeq\frac{4(2\ln2-1)}{\pi}\,\kappa_N\frac{\epsilon}{\EC}\quad(\epsilon\ll T),
\end{equation}
so the density of states vanishes linearly in $|\epsilon|$ for $T\to0$ (orthogonality catastrophe) and $\kappa_N\propto|r|^2\delta N\ln(1/|r\delta N|)$ near the peak. Away from the peaks ($p\gg1$) the asymptotics of $\psi$ give the Fermi-liquid forms
\begin{equation}
\frac{\nu_{\rm even}}{\nu_0}\to\frac{\epsilon^2+(\pi T)^2}{2\gamma\EC\,\Gamma},\qquad
\frac{\nu_{\rm odd}}{\nu_0}\to\frac{2\kappa_N}{3\pi\EC}\frac{\epsilon\,[\epsilon^2+(\pi T)^2]}{\Gamma^2},
\end{equation}
confirmed numerically ($\nu_{\rm even}$ to $10^{-4}$ at $p=300$).

\paragraph{Low-energy asymptotics at the Coulomb peaks.} At the Coulomb peaks, $\Gamma\to0$, the kernel of an $M$-channel circuit reduces to its $|r|=0$ form, Eq.~(\ref{magic:K}), $K(z)=A_M(T)/\cosh^{2/M}z$ with $z=\pi Tt$ (for $M=2$ this is $J_0(p\to0,z)=\pi$). Inserting it in Eq.~(\ref{model:dos}) and using $\int\!\ud z\,e^{\ri kz}\cosh^{-a}z=2^{a-1}|\Gamma(\frac{a+\ri k}{2})|^2/\Gamma(a)$ with $a=1+\frac2M$ gives the density of states in closed form,
\begin{equation}
\begin{split}
&\frac{\nu_M(T,\epsilon)}{\nu_{0}}=A_M(T)\,\varphi_M(x),\qquad x=\frac{\epsilon}{T},\\
&\varphi_M(x)=\frac{2^{2/M}}{\pi\,\Gamma\big(1+\frac2M\big)}\,\cosh\frac x2\,\Big|\Gamma\Big(\frac12+\frac1M+\ri\frac{x}{2\pi}\Big)\Big|^2,
\end{split}
\label{D:nuM}
\end{equation}
For $M=2$, $|\Gamma(1+\ri y)|^2=\pi y/\sinh\pi y$ gives $\nu_2/\nu_0=\frac{\pi}{2\gamma}\frac{\epsilon}{\EC}\coth\frac{\epsilon}{2T}$, the $p\to0$ limit above; for $M=1$, $\nu_1/\nu_0=\frac{\pi^2[\epsilon^2+(\pi T)^2]}{2\gamma^2\EC^2}$, the Fermi-liquid form; and for $M\to\infty$ (a normal lead) $\varphi_\infty=A_\infty=1$. The transmission coefficient of the tunnel contact between an $N$- and an $M$-channel circuit, Eq.~(\ref{Ln}), then takes the scaling form
\begin{equation}
\mathcal T(T,\epsilon)\big|_{r=0}=2\pi|t_{12}|^2\nu_{0,1}\nu_{0,2}\,A_N(T)A_M(T)\,f_{N,M}\Big(\frac\epsilon T\Big),\qquad f_{N,M}(x)=\varphi_N(x)\,\varphi_M(x),
\label{D:fNM}
\end{equation}
with $A_NA_M\propto T^{2/N+2/M}$.\footnote{Asymptotic of $f_{N,M}(x)=\mathrm{const}(N,M)+O(x^2)$ for $x\ll1$ can be obtained by Taylor expansion in Eq.~(\ref{D:fNM}). The asymptotic of the transmission coefficient at $\epsilon\gg T$ (or, equivalently, $x\gg1$) is $\mathcal T(T,\epsilon)|_{r=0}\propto\epsilon^{2/N+2/M}$ due to the orthogonality catastrophe.} The two limits are explicit:
\begin{itemize}
\item $x\ll1$ ($\epsilon\ll T$): $\varphi_M$ is even in $x$, and with $\ln|\Gamma(a+\ri y)|^2=2\ln\Gamma(a)-\psi^{(1)}(a)\,y^2+O(y^4)$,
\begin{equation}
\varphi_M(x)=\frac{2^{2/M}\Gamma^2\big(\frac12+\frac1M\big)}{\pi\,\Gamma\big(1+\frac2M\big)}\Big[1+\Big(\frac18-\frac{\psi^{(1)}(\frac12+\frac1M)}{4\pi^2}\Big)x^2+O(x^4)\Big],
\end{equation}
so that $\nu_M\propto T^{2/M}$ at the Fermi level. The coefficient of $x^2$ is $\frac1{12}$ for $M=2$ and vanishes for $M\to\infty$;
\item $x\gg1$ ($T\ll\epsilon\ll\EC$): Stirling's formula $|\Gamma(a+\ri y)|^2\simeq2\pi y^{2a-1}e^{-\pi y}$ gives $\varphi_M\simeq(x/\pi)^{2/M}/\Gamma(1+\frac2M)$, and the temperature drops out,
\begin{equation}
\frac{\nu_M(\epsilon)}{\nu_0}\simeq\frac{1}{\Gamma\big(1+\frac2M\big)}\Big(\frac{\pi|\epsilon|}{\gamma M\EC}\Big)^{2/M},\qquad
\mathcal T(\epsilon)\propto|\epsilon|^{2/N+2/M}.
\end{equation}
\end{itemize}
The power $2/M$ is the orthogonality exponent $\chi_M$ of Eq.~(\ref{magic:chi}). Equation~(\ref{D:nuM}) and both asymptotics were checked against direct numerical integration of Eq.~(\ref{model:dos}) with the kernel (\ref{magic:K}) for $M=1,\dots,4$ (agreement to 12 digits; the large-$x$ form to $3\times10^{-3}$ at $x=60$).

\paragraph{Density of states of the spin--orbit circuit.} For the circuit with spin--orbit interaction (Sec.~\ref{sec:SOI}) the kernel $K_{\rm SOI}=K^{(0)}_{\rm SOI}+K^{(1)}_{\rm SOI}$ of Eqs.~(\ref{soi:K0z}), (\ref{soi:K1z}) depends on two widths, $p=\Gamma/T$ and $q=\Gamma_m/T$. Inserting it in $\bar\nu=\frac{\cosh(\varepsilon/2)}{\pi}\int\!\ud z\,e^{\ri\varepsilon z/\pi}K_{\rm SOI}/\cosh z$ gives, with $\mathsf s=\sin2\pi N$, $a_p=r_p^2\ell_p/p$, $a_q=r_q^2\ell_q/q$,
\begin{align}
\bar\nu_{\rm even}&=\frac{T}{\gamma\EC}\,n_e(\varepsilon;p,q),\qquad n_e=\frac{\cosh\frac\varepsilon2}{2\pi}\int\!\ud z\,\frac{\cos\frac{\varepsilon z}{\pi}\,J_0(p,z)J_0(q,z)}{\cosh^2z},\label{D:soiE}\\
\bar\nu_{\rm odd}&=-\frac{2T\mathsf s}{\pi\EC}\big[a_p\,\mathfrak B(\varepsilon;p,q)+a_q\,\mathfrak B(\varepsilon;q,p)\big],\label{D:soiO}\\
\mathfrak B(\varepsilon;p,q)&=\cosh\tfrac\varepsilon2\int\!\ud z\,\frac{\sin\frac{\varepsilon z}{\pi}\,\partial_zJ_0(p,z)\,J_0(q,z)}{\cosh^2z}.\notag
\end{align}
These are the two-width analogues of $A_p,B_p$. The functions $n_e,\mathfrak B$ were verified against the energy-space expressions (Appendix~\ref{app:E}) and the dependence on the interband width is as follows.
\begin{itemize}
\item \emph{Exact reductions.} $J_0(0,z)=\pi$ gives $n_e(\varepsilon;p,0)=a(\varepsilon,p)$, i.e.\ for $\Gamma_m\to0$ the even density of states is exactly Eq.~(\ref{D:nue}); likewise the intraband odd term reduces to Eq.~(\ref{D:nuo}) with $|r|^2\to r_p^2$. To first order in $p,q$ the even part is additive in the two widths, $n_e\simeq a(\varepsilon,p)+a(\varepsilon,q)-a(\varepsilon,0)$ (relative error $10^{-3}$ at $p=0.03,q=0.05$), which is a closed form in digamma functions.
\item \emph{Convolution form.} With $L_p(u)=\frac{p}{(p^2+u^2)\cosh(u/2)}$ and $\int\!\ud z\,e^{\ri xz/\pi}/\cosh^2z=x/\sinh(x/2)$,
\begin{equation}
n_e=\frac{\cosh\frac\varepsilon2}{2\pi}\!\int\!\ud s\,\mathcal C(s)\,\frac{\varepsilon+s}{\sinh\frac{\varepsilon+s}2},\quad
\mathfrak B(\varepsilon;p,q)=\frac{\cosh\frac\varepsilon2}{\pi}\!\int\!\ud s\,\mathcal C_u(s)\,\frac{\varepsilon+s}{\sinh\frac{\varepsilon+s}2},
\end{equation}
$\mathcal C(s)=\int\!\ud u\,L_p(u)L_q(s-u)$, $\mathcal C_u(s)=\int\!\ud u\,u\,L_p(u)L_q(s-u)$, which reduces the double integral over the two Lorentzians to a single integral.
\item \emph{Closed forms for $\mathcal C$ and $\mathcal C_u$.} The identity $\frac{1}{\cosh\frac u2\cosh\frac{s-u}2}=\frac{\tanh\frac u2+\tanh\frac{s-u}2}{\sinh\frac s2}$ turns $\mathcal C$ into integrals of a rational function times $\tanh$. Using $\int\!\ud u\,\tanh\frac u2\,\big[\frac{1}{u-c}-\frac{1}{u-c'}\big]=2\big[\psi(\tfrac12\mp\tfrac{\ri c'}{2\pi})-\psi(\tfrac12\mp\tfrac{\ri c}{2\pi})\big]$ (upper sign for $\mathrm{Im}\,c,c'>0$, lower for $\mathrm{Im}\,c,c'<0$; mixed signs follow from the regularised $\int\!\ud u\,\tanh\frac u2/(u-c)=-2\psi(\tfrac12\mp\tfrac{\ri c}{2\pi})+\mathrm{const}$) and partial fractions, with $\psi_p=\psi(\frac12+\frac p{2\pi})$, $\psi_\pm=\psi(\frac12+\frac{q\pm\ri s}{2\pi})$,
\begin{align}
\mathcal C(s)&=\frac{\mathcal T(p,q;s)+\mathcal T(q,p;s)}{\sinh(s/2)},\notag\\
\mathcal C_u(s)&=\frac{\mathcal T_u(p,q;s)+s\,\mathcal T(q,p;s)-\mathcal T_u(q,p;s)}{\sinh(s/2)},\\
\mathcal T(p,q;s)&=-\frac12\Big\{\frac{\psi_--\psi_p}{-s+\ri(p-q)}-\frac{\psi_+-\psi_p}{-s+\ri(p+q)}\notag\\
&\qquad\qquad-\frac{\psi_--\psi_p}{-s-\ri(p+q)}+\frac{\psi_+-\psi_p}{-s-\ri(p-q)}\Big\},\\
\mathcal T_u(p,q;s)&=-\frac14\sum_{\sigma,\sigma'=\pm}\frac{\sigma\sigma'\,\big[a_\sigma G_a-b_{\sigma'}G_{b,\sigma'}\big]}{a_\sigma-b_{\sigma'}},
\end{align}
with $a_\pm=\pm\ri p$, $b_\pm=s\pm\ri q$, $G_a=-2\psi_p$, $G_{b,+}=-2\psi_-$, $G_{b,-}=-2\psi_+$. Both closed forms agree with direct numerical convolution to ten digits (e.g.\ $\mathcal C(0.8)=0.897345389$ for $p=0.7,q=1.9$). In terms of these functions the density of states is an explicit one-dimensional integral of digamma functions of complex argument, which agrees with the $z$-space expressions (\ref{D:soiE}), (\ref{D:soiO}) to $10^{-9}$.
\item \emph{General $p,q$.} Carrying out the remaining $s$-integral by residues leads to double series of digamma values (poles of $\psi_\pm$ and of the two hyperbolic functions), for which we find no finite closed form; the single integral above is the exact result.
\item \emph{Limit $q\gg1$ (interband mode gapped), $p$ arbitrary.} With $J_0(q,z)\simeq2\pi/(q\cosh z)$ and $\psi_\pm^\varepsilon=\psi\big(\frac12+\frac{p\pm\ri\varepsilon}{2\pi}\big)$ the integrals are done in closed form (same method), to leading order in $1/q$:
\begin{align}
n_e&\simeq\frac{\coth\frac\varepsilon2}{\pi q}\Big\{\varepsilon p\big[1+2\psi_p-2\,\mathrm{Re}\,\psi_+^\varepsilon\big]+(\varepsilon^2+\pi^2-p^2)\,\mathrm{Im}\,\psi_+^\varepsilon\Big\},\\
\mathfrak B(\varepsilon;p,q)&\simeq\frac{\coth\frac\varepsilon2}{\pi q}\Big\{3p\varepsilon^2+2p(\varepsilon^2+\pi^2-p^2)\big[\psi_p-\mathrm{Re}\,\psi_+^\varepsilon\big]-4\varepsilon p^2\,\mathrm{Im}\,\psi_+^\varepsilon\Big\},
\end{align}
and $a_q\mathfrak B(\varepsilon;q,p)=O(q^{-2})$ is negligible. For $p\to0$, $\mathrm{Im}\,\psi(\frac12+\frac{\ri\varepsilon}{2\pi})=\frac\pi2\tanh\frac\varepsilon2$ gives $\bar\nu_{\rm even}\to\frac{\epsilon^2+(\pi T)^2}{2\gamma\EC\Gamma_m}$, the Fermi-liquid form with the interband width. For $p\gg1$ the leading terms $\propto\psi_p-\mathrm{Re}\,\psi_+^\varepsilon$ cancel and one recovers the result below. Checked numerically at $q=300,600$ (agreement $10^{-4}$, the neglected $O(q^{-2})$ corrections).
\item \emph{Both widths large, $p,q\gg1$ (both Majorana modes gapped).} With $J_0\simeq2\pi/(\cdot\cosh z)$ and $\int\!\ud z\,e^{\ri xz/\pi}/\cosh^4z=x(x^2+4\pi^2)/(6\pi^2\sinh\frac x2)$,
\begin{align}
\bar\nu_{\rm even}&\to\frac{\epsilon\,(\epsilon^2+4\pi^2T^2)\coth\frac{\epsilon}{2T}}{3\pi\gamma\EC\,\Gamma\Gamma_m},\\
\bar\nu_{\rm odd}&\to\frac{\mathsf s\,\epsilon^2(\epsilon^2+4\pi^2T^2)\coth\frac{\epsilon}{2T}}{3\pi^2\EC}\Big[\frac{r_p^2\ell_p}{\Gamma^2\Gamma_m}+\frac{r_q^2\ell_q}{\Gamma\Gamma_m^2}\Big],
\end{align}
so the density of states grows as $|\epsilon|^3$ at $T\to0$ (and the odd part as $\epsilon^3|\epsilon|$): each gapped Majorana mode adds one power of $|\epsilon|$ to the $|\epsilon|$ of the peak, consistent with the exponents $m=1,2,3$ of Secs.~\ref{sec:SOI} and \ref{sec:noiseSOI}. Checked numerically at $p=q=80,150$.
\item \emph{Both widths small.} $\bar\nu_{\rm even}\to\frac{\pi}{2\gamma}\frac{\epsilon}{\EC}\coth\frac\epsilon{2T}$ as in the single-site circuit; the odd part is given to first order by the sum of the two single-site-like terms ($J_0\to\pi$, $a_p\partial_zJ_0(p)\simeq-\frac{2}{\pi}r_p^2\ell_p\,\mathrm{gd}(z)$ and likewise for $q$).
\end{itemize}

%=====================================================================
\section{Single-width reduction of the double-site spin--orbit noise}
\label{app:dsred}
This appendix collects the formulas behind Sec.~\ref{sec:dsfour}. We use the energy-space notation of Eqs.~(\ref{nn:Aconv})--(\ref{nn:Tdouble}) and the $\Delta T$ convention of Sec.~\ref{sec:noiseNN}.

\paragraph{Four-width integrals.} For circuit $j$ with widths $p_j,q_j$,
\begin{equation}
\mathcal A_j(\varepsilon)=\frac1\pi\iint\!\ud u\,\ud v\,\ell_{p_j}(u)\,\ell_{q_j}(v)\,F(\varepsilon+u+v),\qquad \ell_w=L_w-c_wM_w,\qquad c_w=\frac{4\gamma}{\pi}\kappa_w,
\label{app:dsA}
\end{equation}
with $\kappa_w=r_w^2\mathsf s_j\ln\frac{E_{C,j}}{T(1+w)}$ and $\dot\kappa_w=-r_w^2\mathsf s_j/(1+w)$. The limit $q_j\to0$ ($L_{q_j}\to\pi\delta$) returns the single-site form. Then
\begin{equation}
\Lambda_n\equiv4\mathbb L_n=\frac1{\pi^2}\int\!\ud^4u\;\ell_{p_L}\ell_{q_L}\ell_{p_R}\ell_{q_R}\,\Phi_n(u_L+v_L,u_R+v_R),
\end{equation}
and likewise $\mathcal W_l\equiv4\mathbb W_l$ with $\Psi_l$. The thermal function is
\begin{equation}
\mathcal T_l\equiv4\mathbb T_l=-\mathcal W_{l+1}+(\mathcal D_L-\mathcal D_R)\Lambda_l\big|_c+\sum_{w\in R}\tfrac{4\gamma}\pi\dot\kappa_wX_{l,w}-\sum_{w\in L}\tfrac{4\gamma}\pi\dot\kappa_wX_{l,w},
\end{equation}
with $\mathcal D_j=p_j\partial_{p_j}+q_j\partial_{q_j}$ and $X_{l,w}=\partial\Lambda_l/\partial c_w$. In the notation of Sec.~\ref{sec:DSSOI}, $\mathfrak L_n=\Lambda_n/2$, $\mathfrak i_l=\mathcal W_l$ and $\mathfrak j_l=\mathcal T_l$.

\paragraph{Narrow and gapped modes.} For $w\to0$, $\ell_w(v)\to\pi\delta(v)-c_w\,\mathrm{PV}[v\cosh\frac v2]^{-1}$. For $w\gg1$, $\ell_w(v)\to\frac1w\,\mathrm{sech}\frac v2\,(1-\frac{c_w}wv)$. The convolutions with $F$ are
\begin{equation}
\begin{gathered}
\int\!\ud v\,\mathrm{sech}\frac v2\,F(x+v)=G(x)\equiv\frac{x^2+\pi^2}{\cosh\frac x2},\qquad
\int\!\ud v\,v\,\mathrm{sech}\frac v2\,F(x+v)=-\frac{xG(x)}3,\\
\iint\!\ud v_1\ud v_2\,\mathrm{sech}\frac{v_1}2\mathrm{sech}\frac{v_2}2\,F(x+v_1+v_2)=2R_0(x),\\
\iint\!\ud v_1\ud v_2\,v_1\,\mathrm{sech}\frac{v_1}2\mathrm{sech}\frac{v_2}2\,F(x+v_1+v_2)=-\frac{xR_0(x)}2.
\end{gathered}
\end{equation}
With $d_w=c_w/w$, a circuit without a finite width therefore has
\begin{equation}
\begin{aligned}
(0,0):&\ \mathcal A=\pi F(\varepsilon)-(c_p+c_q)H(\varepsilon),\\
(0,\infty):&\ \mathcal A=\frac1q\Big[G(\varepsilon)\Big(1+\frac{d_q\varepsilon}3\Big)-\frac{c_p}\pi H_G(\varepsilon)\Big],\\
(\infty,\infty):&\ \mathcal A=\frac{2R_0(\varepsilon)}{\pi pq}\Big(1+\frac{(d_p+d_q)\varepsilon}4\Big),
\end{aligned}
\label{app:dsthree}
\end{equation}
with the non-elementary principal-value transforms $H(x)=\mathrm{PV}\!\int\ud v\,F(x+v)/[v\cosh\frac v2]$ and $H_G$ (the same with $G$).

\paragraph{The six configurations.} Let $p=p_L$ be the finite width. Write the even densities of states as $\mathcal A_L=f_A\int\ud u\,\ell_p(u)A(\varepsilon+u)$ and $\mathcal A_R=f_BB(\varepsilon)$, and let $k_L,k_R$ count the factors $1/w$ in $f_A,f_B$:
\begin{itemize}
\item $\mathsf C_1$: $q_L\to0$, $(p_R,q_R)=(0,0)$; $A=F$, $f_A=1$; $B=F$, $f_B=\pi$; $(k_L,k_R)=(0,0)$; plateaus $(\eta_L,\eta_R)=(2,2)\to(3,2)$.
\item $\mathsf C_2$: $q_L\to0$, $(0,\infty)$; $A=F$; $B=G$, $f_B=1/q_R$; $(0,1)$; $(2,3)\to(3,3)$.
\item $\mathsf C_3$: $q_L\to0$, $(\infty,\infty)$; $A=F$; $B=R_0$, $f_B=2/(\pi p_Rq_R)$; $(0,2)$; $(2,4)\to(3,4)$.
\item $\mathsf C_4$: $q_L\to\infty$, $(0,0)$; $A=G$, $f_A=1/(\pi q_L)$; $B=F$, $f_B=\pi$; $(1,0)$; $(3,2)\to(4,2)$.
\item $\mathsf C_5$: $q_L\to\infty$, $(0,\infty)$; $A=G$; $B=G$; $(1,1)$; $(3,3)\to(4,3)$.
\item $\mathsf C_6$: $q_L\to\infty$, $(\infty,\infty)$; $A=G$; $B=R_0$; $(1,2)$; $(3,4)\to(4,4)$.
\end{itemize}
$\mathsf C_1$ and $\mathsf C_2$ are the NFL--NFL reductions at a peak and in a valley of Sec.~\ref{sec:nnsingle}. With
\begin{equation}
\Theta_n(u)=\int\!\ud\varepsilon\,\varepsilon^nA(\varepsilon+u)B(\varepsilon),\qquad \Upsilon_l=-l\,\Theta_{l-1}-2\Theta_l',
\end{equation}
and $\vartheta_n=\int L_p\Theta_n$, $\vartheta^M_n=\int M_p\Theta_n$, $\varpi_l=\int L_p\Upsilon_l$, $\varpi^M_l=\int M_p\Upsilon_l$, one has $\Lambda_n=f_Af_B\vartheta_n$ and $\mathcal W_l=f_Af_B\varpi_l$. Here $\Theta_n=\mathcal P_n(u)\,\mathrm{sech}\frac u2$ for $\mathsf C_{2,4,6}$ and $\Theta_n=\mathcal P_n(u)/\sinh\frac u2$ for $\mathsf C_{1,3,5}$, with
\begin{align}
&\mathcal P^{\mathsf C_1}_{0,1,2,3}:\ \frac{u(u^2+4\pi^2)}{3},\ -\frac{u^2(u^2+4\pi^2)}{6},\notag\\&\hspace{1.6cm}\frac{u(u^2+4\pi^2)(3u^2+8\pi^2)}{30},\ -\frac{u^2(u^2+4\pi^2)(u^2+6\pi^2)}{15},\notag\\
&\mathcal P^{\mathsf C_2}_{0,1,2,3}:\ \frac{(u^2+\pi^2)(u^2+9\pi^2)}{6},\ -\frac{u(u^2+\pi^2)(u^2+9\pi^2)}{10},\notag\\&\hspace{1.6cm}\frac{(u^2+\pi^2)(u^2+9\pi^2)(2u^2+5\pi^2)}{30},\ -\frac{u(u^2+\pi^2)(u^2+9\pi^2)(10u^2+61\pi^2)}{210},\notag\\
&\mathcal P^{\mathsf C_3}_{0,1,2,3}:\ \frac{u(u^2+4\pi^2)(u^2+16\pi^2)}{30},\ -\frac{u^2(u^2+4\pi^2)(u^2+16\pi^2)}{45},\notag\\&\hspace{1.6cm}\frac{u(u^2+4\pi^2)(u^2+16\pi^2)(5u^2+12\pi^2)}{315},\ -\frac{u^2(u^2+4\pi^2)(u^2+16\pi^2)(15u^2+92\pi^2)}{1260},\notag\\
&\mathcal P^{\mathsf C_4}_{0,1,2,3}:\ \frac{(u^2+\pi^2)(u^2+9\pi^2)}{6},\ -\frac{u(u^2+\pi^2)(u^2+9\pi^2)}{15},\notag\\&\hspace{1.6cm}\frac{(u^2+\pi^2)(u^2+5\pi^2)(u^2+9\pi^2)}{30},\ -\frac{2u(u^2+\pi^2)(u^2+9\pi^2)(u^2+11\pi^2)}{105},\notag\\
&\mathcal P^{\mathsf C_5}_{0,1,2,3}:\ \frac{u(u^2+4\pi^2)(u^2+16\pi^2)}{15},\ -\frac{u^2(u^2+4\pi^2)(u^2+16\pi^2)}{30},\notag\\&\hspace{1.6cm}\frac{u(u^2+4\pi^2)(u^2+16\pi^2)(2u^2+9\pi^2)}{105},\ -\frac{u^2(u^2+4\pi^2)(u^2+16\pi^2)(5u^2+54\pi^2)}{420},\notag\\
&\mathcal P^{\mathsf C_6}_{0,1,2,3}:\ \frac{(u^2+\pi^2)(u^2+9\pi^2)(u^2+25\pi^2)}{90},\ -\frac{2u(u^2+\pi^2)(u^2+9\pi^2)(u^2+25\pi^2)}{315},\notag\\&\hspace{1.6cm}\frac{(u^2+\pi^2)(u^2+9\pi^2)(u^2+25\pi^2)(5u^2+21\pi^2)}{1260},\notag\\
&\hspace{1.6cm}-\frac{u(u^2+\pi^2)(u^2+9\pi^2)(u^2+25\pi^2)(5u^2+53\pi^2)}{1890}.
\end{align}
$\Theta_0$, the conductance kernel, depends only on the total number of gapped modes: $\mathcal P_0^{\mathsf C_2}=\mathcal P_0^{\mathsf C_4}$ and $\mathcal P_0^{\mathsf C_5}=2\mathcal P_0^{\mathsf C_3}$.

\paragraph{Closed forms.} After division by $u^2+p^2$ the $u$-integrals need only the moments and the four integrals of Sec.~\ref{sec:nnsingle}. With $\psi_k=\psi^{(k)}(\frac12+\frac p{2\pi})$, $\Delta\psi=\psi(1+\frac p{2\pi})-\psi(\frac12+\frac p{2\pi})$ and $\psi'_1=\psi^{(1)}(1+\frac p{2\pi})$, the functions of $\mathsf C_1$ and $\mathsf C_2$ are those of Eqs.~(\ref{red:peakclosed}) and (\ref{red:valley}) (e.g.\ $\vartheta_0^{\mathsf C_2}=Q_0/6$ and $\pi\vartheta_0^{\mathsf C_1}=\frac{2\pi}3N_0$). For the four new configurations:
{\small\allowdisplaybreaks
\begin{align}
\vartheta_0^{\mathsf{C}_3}&=\frac{\pi (4 p^{4} - 2 \pi p^{3} - 80 \pi^{2} p^{2} + 41 \pi^{3} p + 256 \pi^{4})}{60}\nonumber\\&\quad - \frac{p (p - 4 \pi) (p - 2 \pi) (p + 2 \pi) (p + 4 \pi)}{15}\,\Delta\psi\\
\vartheta_2^{\mathsf{C}_3}&=- \frac{\pi (20 p^{6} - 10 \pi p^{5} - 448 \pi^{2} p^{4} + 229 \pi^{3} p^{3} + 2240 \pi^{4} p^{2} - 1242 \pi^{5} p - 3072 \pi^{6})}{630}\nonumber\\&\quad+\frac{2 p (p - 4 \pi) (p - 2 \pi) (p + 2 \pi) (p + 4 \pi) (5 p^{2} - 12 \pi^{2})}{315}\,\Delta\psi\\
\vartheta^{M,\mathsf{C}_3}_1&=\frac{\pi (4 p^{5} - 2 \pi p^{4} - 80 \pi^{2} p^{3} + 41 \pi^{3} p^{2} + 256 \pi^{4} p - 150 \pi^{5})}{90}\nonumber\\&\quad - \frac{2 p^{2} (p - 4 \pi) (p - 2 \pi) (p + 2 \pi) (p + 4 \pi)}{45}\,\Delta\psi\\
\varpi_1^{\mathsf{C}_3}&=\frac{240 p^{5} + 1020 \pi p^{4} - 5270 \pi^{2} p^{3} - 10800 \pi^{3} p^{2} + 20147 \pi^{4} p + 3840 \pi^{5}}{2700}\nonumber\\&\quad - \frac{p (21 p^{4} - 260 \pi^{2} p^{2} + 320 \pi^{4})}{45}\,\Delta\psi\nonumber\\&\quad - \frac{2 p^{2} (p - 4 \pi) (p - 2 \pi) (p + 2 \pi) (p + 4 \pi)}{45 \pi}\,\psi'_1\\
\varpi_3^{\mathsf{C}_3}&=- \frac{3150 p^{7} + 15750 \pi p^{6} - 89670 \pi^{2} p^{5} - 270480 \pi^{3} p^{4}}{66150}\nonumber\\&\quad-\frac{712565 \pi^{4} p^{3} + 1058400 \pi^{5} p^{2} - 1716626 \pi^{6} p - 268800 \pi^{7}}{66150}\nonumber\\&\quad+\frac{2 p (45 p^{6} - 840 \pi^{2} p^{4} + 3920 \pi^{4} p^{2} - 3584 \pi^{6})}{315}\,\Delta\psi\nonumber\\&\quad+\frac{p^{2} (p - 4 \pi) (p - 2 \pi) (p + 2 \pi) (p + 4 \pi) (15 p^{2} - 92 \pi^{2})}{630 \pi}\,\psi'_1\\
\varpi^{M,\mathsf{C}_3}_0&=- \frac{60 p^{4} + 240 \pi p^{3} - 1310 \pi^{2} p^{2} - 2400 \pi^{3} p + 4883 \pi^{4}}{450}\nonumber\\&\quad+\frac{2 (5 p^{4} - 60 \pi^{2} p^{2} + 64 \pi^{4})}{15}\,\Delta\psi\nonumber\\&\quad+\frac{p (p - 4 \pi) (p - 2 \pi) (p + 2 \pi) (p + 4 \pi)}{15 \pi}\,\psi'_1\\
\varpi^{M,\mathsf{C}_3}_2&=\frac{4 (525 p^{6} + 2415 \pi p^{5} - 12880 \pi^{2} p^{4} - 32340 \pi^{3} p^{3} + 73465 \pi^{4} p^{2} + 70560 \pi^{5} p - 111543 \pi^{6})}{33075}\nonumber\\&\quad - \frac{16 (7 p^{6} - 105 \pi^{2} p^{4} + 308 \pi^{4} p^{2} - 192 \pi^{6})}{315}\,\Delta\psi\nonumber\\&\quad - \frac{2 p (p - 4 \pi) (p - 2 \pi) (p + 2 \pi) (p + 4 \pi) (5 p^{2} - 12 \pi^{2})}{315 \pi}\,\psi'_1\label{app:cf-C3}
\end{align}
\begin{align}
\vartheta_0^{\mathsf{C}_4}&=- \frac{2 p (3 p^{2} - 31 \pi^{2})}{9}+\frac{(p - 3 \pi) (p - \pi) (p + \pi) (p + 3 \pi)}{3 \pi}\,\psi_1\\
\vartheta_2^{\mathsf{C}_4}&=\frac{2 p (15 p^{4} - 230 \pi^{2} p^{2} + 967 \pi^{4})}{225} - \frac{(p - 3 \pi) (p - \pi) (p + \pi) (p + 3 \pi) (p^{2} - 5 \pi^{2})}{15 \pi}\,\psi_1\\
\vartheta^{M,\mathsf{C}_4}_1&=- \frac{4 (15 p^{4} - 155 \pi^{2} p^{2} + 192 \pi^{4})}{225}+\frac{2 p (p - 3 \pi) (p - \pi) (p + \pi) (p + 3 \pi)}{15 \pi}\,\psi_1\\
\varpi_1^{\mathsf{C}_4}&=- \frac{2 p (13 p^{2} - 53 \pi^{2})}{15}+\frac{15 p^{4} - 70 \pi^{2} p^{2} - 9 \pi^{4}}{15 \pi}\,\psi_1\nonumber\\&\quad+\frac{p (p - 3 \pi) (p - \pi) (p + \pi) (p + 3 \pi)}{15 \pi^{2}}\,\psi_2\\
\varpi_3^{\mathsf{C}_4}&=\frac{2 p (93 p^{4} - 1346 \pi^{2} p^{2} + 3717 \pi^{4})}{315} - \frac{35 p^{6} - 525 \pi^{2} p^{4} + 1617 \pi^{4} p^{2} + 153 \pi^{6}}{105 \pi}\,\psi_1\nonumber\\&\quad - \frac{2 p (p - 3 \pi) (p - \pi) (p + \pi) (p + 3 \pi) (p^{2} - 11 \pi^{2})}{105 \pi^{2}}\,\psi_2\\
\varpi^{M,\mathsf{C}_4}_0&=\frac{2 (21 p^{2} - 95 \pi^{2})}{9} - \frac{8 p (p^{2} - 5 \pi^{2})}{3 \pi}\,\psi_1 - \frac{(p - 3 \pi) (p - \pi) (p + \pi) (p + 3 \pi)}{6 \pi^{2}}\,\psi_2\\
\varpi^{M,\mathsf{C}_4}_2&=- \frac{2 (105 p^{4} - 1000 \pi^{2} p^{2} + 2311 \pi^{4})}{225}+\frac{8 p (p^{2} - 5 \pi^{2})^{2}}{15 \pi}\,\psi_1\nonumber\\&\quad+\frac{(p - 3 \pi) (p - \pi) (p + \pi) (p + 3 \pi) (p^{2} - 5 \pi^{2})}{30 \pi^{2}}\,\psi_2\label{app:cf-C4}
\end{align}
\begin{align}
\vartheta_0^{\mathsf{C}_5}&=\frac{\pi (4 p^{4} - 2 \pi p^{3} - 80 \pi^{2} p^{2} + 41 \pi^{3} p + 256 \pi^{4})}{30}\nonumber\\&\quad - \frac{2 p (p - 4 \pi) (p - 2 \pi) (p + 2 \pi) (p + 4 \pi)}{15}\,\Delta\psi\\
\vartheta_2^{\mathsf{C}_5}&=- \frac{\pi (8 p^{6} - 4 \pi p^{5} - 196 \pi^{2} p^{4} + 100 \pi^{3} p^{3} + 1232 \pi^{4} p^{2} - 669 \pi^{5} p - 2304 \pi^{6})}{210}\nonumber\\&\quad+\frac{2 p (p - 4 \pi) (p - 2 \pi) (p + 2 \pi) (p + 4 \pi) (2 p^{2} - 9 \pi^{2})}{105}\,\Delta\psi\\
\vartheta^{M,\mathsf{C}_5}_1&=\frac{\pi (4 p^{5} - 2 \pi p^{4} - 80 \pi^{2} p^{3} + 41 \pi^{3} p^{2} + 256 \pi^{4} p - 150 \pi^{5})}{60}\nonumber\\&\quad - \frac{p^{2} (p - 4 \pi) (p - 2 \pi) (p + 2 \pi) (p + 4 \pi)}{15}\,\Delta\psi\\
\varpi_1^{\mathsf{C}_5}&=\frac{p (60 p^{4} + 240 \pi p^{3} - 1310 \pi^{2} p^{2} - 2400 \pi^{3} p + 4883 \pi^{4})}{450}\nonumber\\&\quad - \frac{2 p (5 p^{4} - 60 \pi^{2} p^{2} + 64 \pi^{4})}{15}\,\Delta\psi\nonumber\\&\quad - \frac{p^{2} (p - 4 \pi) (p - 2 \pi) (p + 2 \pi) (p + 4 \pi)}{15 \pi}\,\psi'_1\\
\varpi_3^{\mathsf{C}_5}&=- \frac{p (1050 p^{6} + 4830 \pi p^{5} - 34580 \pi^{2} p^{4} - 99960 \pi^{3} p^{3} + 339500 \pi^{4} p^{2} + 493920 \pi^{5} p - 940887 \pi^{6})}{22050}\nonumber\\&\quad+\frac{2 p (14 p^{6} - 315 \pi^{2} p^{4} + 1876 \pi^{4} p^{2} - 1728 \pi^{6})}{105}\,\Delta\psi\nonumber\\&\quad+\frac{p^{2} (p - 4 \pi) (p - 2 \pi) (p + 2 \pi) (p + 4 \pi) (5 p^{2} - 54 \pi^{2})}{210 \pi}\,\psi'_1\\
\varpi^{M,\mathsf{C}_5}_0&=- \frac{60 p^{4} + 240 \pi p^{3} - 1310 \pi^{2} p^{2} - 2400 \pi^{3} p + 4883 \pi^{4}}{225}\nonumber\\&\quad+\frac{4 (5 p^{4} - 60 \pi^{2} p^{2} + 64 \pi^{4})}{15}\,\Delta\psi\nonumber\\&\quad+\frac{2 p (p - 4 \pi) (p - 2 \pi) (p + 2 \pi) (p + 4 \pi)}{15 \pi}\,\psi'_1\\
\varpi^{M,\mathsf{C}_5}_2&=\frac{1680 p^{6} + 7140 \pi p^{5} - 44450 \pi^{2} p^{4} - 105840 \pi^{3} p^{3} + 306089 \pi^{4} p^{2} + 329280 \pi^{5} p - 622008 \pi^{6}}{22050}\nonumber\\&\quad - \frac{2 (21 p^{6} - 350 \pi^{2} p^{4} + 1400 \pi^{4} p^{2} - 1152 \pi^{6})}{105}\,\Delta\psi\nonumber\\&\quad - \frac{2 p (p - 4 \pi) (p - 2 \pi) (p + 2 \pi) (p + 4 \pi) (2 p^{2} - 9 \pi^{2})}{105 \pi}\,\psi'_1\label{app:cf-C5}
\end{align}
\begin{align}
\vartheta_0^{\mathsf{C}_6}&=\frac{2 p (15 p^{4} - 530 \pi^{2} p^{2} + 4067 \pi^{4})}{675}\nonumber\\&\quad - \frac{(p - 5 \pi) (p - 3 \pi) (p - \pi) (p + \pi) (p + 3 \pi) (p + 5 \pi)}{45 \pi}\,\psi_1\\
\vartheta_2^{\mathsf{C}_6}&=- \frac{p (525 p^{6} - 20755 \pi^{2} p^{4} + 220255 \pi^{4} p^{2} - 770649 \pi^{6})}{33075}\nonumber\\&\quad+\frac{(p - 5 \pi) (p - 3 \pi) (p - \pi) (p + \pi) (p + 3 \pi) (p + 5 \pi) (5 p^{2} - 21 \pi^{2})}{630 \pi}\,\psi_1\\
\vartheta^{M,\mathsf{C}_6}_1&=\frac{8 (105 p^{6} - 3710 \pi^{2} p^{4} + 28469 \pi^{4} p^{2} - 34560 \pi^{6})}{33075}\nonumber\\&\quad - \frac{4 p (p - 5 \pi) (p - 3 \pi) (p - \pi) (p + \pi) (p + 3 \pi) (p + 5 \pi)}{315 \pi}\,\psi_1\\
\varpi_1^{\mathsf{C}_6}&=\frac{2 p (675 p^{4} - 15410 \pi^{2} p^{2} + 54383 \pi^{4})}{4725}\nonumber\\&\quad - \frac{49 p^{6} - 1155 \pi^{2} p^{4} + 4403 \pi^{4} p^{2} - 225 \pi^{6}}{315 \pi}\,\psi_1\nonumber\\&\quad - \frac{2 p (p - 5 \pi) (p - 3 \pi) (p - \pi) (p + \pi) (p + 3 \pi) (p + 5 \pi)}{315 \pi^{2}}\,\psi_2\\
\varpi_3^{\mathsf{C}_6}&=- \frac{p (2625 p^{6} - 88179 \pi^{2} p^{4} + 830627 \pi^{4} p^{2} - 2084081 \pi^{6})}{19845}\nonumber\\&\quad+\frac{45 p^{8} - 1540 \pi^{2} p^{6} + 14910 \pi^{4} p^{4} - 39716 \pi^{6} p^{2} + 1725 \pi^{8}}{630 \pi}\,\psi_1\nonumber\\&\quad+\frac{p (p - 5 \pi) (p - 3 \pi) (p - \pi) (p + \pi) (p + 3 \pi) (p + 5 \pi) (5 p^{2} - 53 \pi^{2})}{1890 \pi^{2}}\,\psi_2\\
\varpi^{M,\mathsf{C}_6}_0&=- \frac{2 (55 p^{4} - 1240 \pi^{2} p^{2} + 4193 \pi^{4})}{225}\nonumber\\&\quad+\frac{4 p (3 p^{4} - 70 \pi^{2} p^{2} + 259 \pi^{4})}{45 \pi}\,\psi_1\nonumber\\&\quad+\frac{(p - 5 \pi) (p - 3 \pi) (p - \pi) (p + \pi) (p + 3 \pi) (p + 5 \pi)}{90 \pi^{2}}\,\psi_2\\
\varpi^{M,\mathsf{C}_6}_2&=\frac{6195 p^{6} - 169295 \pi^{2} p^{4} + 1100981 \pi^{4} p^{2} - 1944153 \pi^{6}}{33075}\nonumber\\&\quad - \frac{32 p (p^{6} - 28 \pi^{2} p^{4} + 189 \pi^{4} p^{2} - 354 \pi^{6})}{315 \pi}\,\psi_1\nonumber\\&\quad - \frac{(p - 5 \pi) (p - 3 \pi) (p - \pi) (p + \pi) (p + 3 \pi) (p + 5 \pi) (5 p^{2} - 21 \pi^{2})}{1260 \pi^{2}}\,\psi_2\label{app:cf-C6}
\end{align}

}
$\mathcal D_p$ follows by the chain rule, $\partial_p\psi^{(k)}(x+\frac p{2\pi})=\psi^{(k+1)}/(2\pi)$. All these forms were checked against direct quadrature, to 11--12 digits at $p=1.7$.

\paragraph{Scaling functions.} With $\Delta k=k_R-k_L$, $g_4=4\gamma/\pi$, and per unit $\kappa_{p_L}$ for the odd functions,
\begin{equation}
\begin{gathered}
\frac{\Delta\mathcal S_1^V}{VTL_0}=\frac{2(\varpi_1-\vartheta_0)}{\vartheta_0},\qquad\frac{3\mathfrak L_2}{\pi^2\mathfrak L_0}=\frac{3\vartheta_2}{\pi^2\vartheta_0},\\
\frac{\Delta\mathcal S_0^{\Delta T}}{\Delta T\,L_0}=\frac{2(\varpi_1-\mathcal D_p\vartheta_0-\Delta k\,\vartheta_0)}{\vartheta_0},\\
\frac{\Delta\mathcal S_2^{\Delta T}}{\Delta T\,T^2L_0}=\frac{2(\varpi_3-\mathcal D_p\vartheta_2-\Delta k\,\vartheta_2)}{\vartheta_0},\\
\frac{L_1}{TL_0}=-g_4\frac{\vartheta^M_1}{\vartheta_0},\quad
\frac{\Delta\mathcal S_0^V}{VL_0}=-2g_4\frac{\varpi^M_0}{\vartheta_0},\\
\frac{\Delta\mathcal S_2^V}{VT^2L_0}=-2g_4\frac{\varpi^M_2-2\vartheta^M_1}{\vartheta_0},\\
\frac{\Delta\mathcal S_1^{\Delta T}}{\Delta T\,TL_0}=-2g_4\frac{\varpi^M_2-\mathcal D_p\vartheta^M_1-\Delta k\,\vartheta^M_1}{\vartheta_0}\\-2g_4\frac{\dot\kappa_{p_L}}{\kappa_{p_L}}\frac{\vartheta^M_1}{\vartheta_0}.
\end{gathered}
\end{equation}
Any other mode $w$ contributes $\Lambda_l\supset-c_wf_Af_B\mu^{(w)}_l$ and $\mathcal W_l\supset-c_wf_Af_B\nu^{(w)}_l$. The same formulas then hold with $\vartheta^M\to\mu$, $\varpi^M\to\nu$ and $\Delta k\to\Delta k_w$, where $\Delta k_w$ counts the powers of $1/w$ of that term. The sign of the $\dot\kappa$ term is reversed for a mode of the right circuit. For gapped modes, per unit $\kappa_w/w$,
\begin{equation}
\begin{aligned}
q_L\ (\mathsf C_{4\text{--}6}):&\ \mu_n=-\tfrac13(\vartheta_{n+1}+p\vartheta^M_n),\ \ \nu_l=-\tfrac13(\varpi_{l+1}-\vartheta_l+p\varpi^M_l),\ \ \Delta k_w=k_R-2,\\
q_R\ (\mathsf C_{2,5}):&\ \mu_n=-\tfrac13\vartheta_{n+1},\ \ \nu_l=-\tfrac13(\varpi_{l+1}+\vartheta_l),\ \ \Delta k_w=2-k_L,\\
p_R,q_R\ (\mathsf C_{3,6}):&\ \mu_n=-\tfrac14\vartheta_{n+1},\ \ \nu_l=-\tfrac14(\varpi_{l+1}+\vartheta_l),\ \ \Delta k_w=3-k_L,
\end{aligned}
\end{equation}
where in $\mathsf C_{3,6}$ the right modes enter as $\kappa_{p_R}/p_R+\kappa_{q_R}/q_R$. For narrow modes, per unit $\kappa_w$, $\mu_n=\frac1\pi\int\ud u\,L_p\int\ud\varepsilon\,\varepsilon^n\,X$ with $X=H(\varepsilon+u)B(\varepsilon)$ ($q_L\to0$, $\mathsf C_{1\text{--}3}$, $\Delta k_w=k_R$), $A(\varepsilon+u)H(\varepsilon)$ ($p_R,q_R\to0$, $\mathsf C_{1,4}$, $\Delta k_w=-k_L$) or $A(\varepsilon+u)H_G(\varepsilon)$ ($p_R\to0$, $\mathsf C_{2,5}$, $\Delta k_w=1-k_L$), and likewise $\nu_l$ with $\Upsilon_l$. These are evaluated numerically. For $\mathsf C_1$ they reproduce $\zeta^R_{0,2}$ and $\varphi^R$ of Sec.~\ref{sec:nnsingle}.

%=====================================================================
\section{Exact representations of the two-width integrals}
\label{app:E}
%=====================================================================
For general $p,q$ the functions $X_n$, $F_0$, $F_2$ have no known closed form in terms of standard special functions
(polygamma, Lerch, ${}_2F_1$). They do, however, admit the following exact representations, which are much easier to evaluate
than the double integrals and from which all asymptotics can be derived.

\paragraph{Reduction to a single integral.}
Both weights have exact Fourier representations,
\begin{equation}
\begin{split}
\frac{s^2+\pi^2}{\ch\frac s2}&=2\pi\!\int\!\ud z\,\frac{e^{\ri sz/\pi}}{\ch^3z},\\
\frac{(s^2+\pi^2)(s^2+3\pi^2)}{\ch\frac s2}&=12\pi^3\!\int\!\ud z\,e^{\ri sz/\pi}\Big[\frac{2}{\ch^5z}-\frac1{\ch^3z}\Big].
\end{split}
\end{equation}
The double integral then factorises, because $\int\!\ud u\,\frac{p}{p^2+u^2}\frac{e^{\ri uz/\pi}}{\ch(u/2)}=J_0(p,z)$ (Eq.~(\ref{J0J1})):
\begin{align}
X_0(p,q)&=2\pi\int\!\ud z\,\frac{J_0(p,z)J_0(q,z)}{\ch^3z},\label{X0z}\\
X_2(p,q)&=12\pi^3\int\!\ud z\,J_0(p,z)J_0(q,z)\Big[\frac{2}{\ch^5z}-\frac1{\ch^3z}\Big],\label{X2z}\\
F_0(p,q)&=3\pi^2\int\!\ud z\,\frac{J_0(p,z)J_0(q,z)}{\ch^4z},\label{F0z}\\
F_2(p,q)&=\frac12\int\!\ud z\,\Big\{\frac{(6-4\ch^2z)\,J_0(p,z)J_0(q,z)}{\ch^6z}+\frac{\partial_zJ_0(p,z)\,\partial_zJ_0(q,z)}{\ch^4z}\Big\}.\label{F2z}
\end{align}
Check: $J_0(0,z)=\pi$ gives $X_0(0,0)=\pi^4$, $F_0(0,0)=4\pi^4$, $F_2(0,0)=8\pi^2/15$. Eqs.~(\ref{X0z}) and (\ref{F0z}), (\ref{F2z}) were verified numerically against the double integrals (e.g.\ $X_0(1,2)=35.8656$, $F_0(1,1)=193.606$, $F_2(1,1)=2.9271$).

\paragraph{Pole series for $J_0$.}
Closing the contour on the Lorentzian pole $u=\ri p$ and on the poles $u=\ri\pi(2k+1)$ of $1/\ch(u/2)$ gives, for $z>0$ ($J_0$ is even in $z$),
\begin{equation}
J_0(p,z)=\frac{\pi\,e^{-pz/\pi}}{\cos(p/2)}+4\pi p\sum_{k=0}^{\infty}\frac{(-1)^k\,e^{-(2k+1)z}}{p^2-\pi^2(2k+1)^2}.
\label{J0series}
\end{equation}
The poles at $p=\pi(2k+1)$ cancel between the first term and the series. For $p\to0$ it gives $J_0\to\pi$; for $p\gg1$ it gives $2\pi/(p\ch z)$.
Eq.~(\ref{J0series}) was checked against direct quadrature to machine precision.

\paragraph{Double series.}
Inserting Eq.~(\ref{J0series}) for both $J_0(p,z)$ and $J_0(q,z)$ in Eqs.~(\ref{X0z})--(\ref{F2z}) reduces every term to
$\int_0^\infty\!\ud z\,e^{-az}/\ch^mz$, with $a\in\{(p+q)/\pi,\ p/\pi+2l+1,\ q/\pi+2k+1,\ 2k+2l+2\}$ and $m=3,4,5,6$. These are Lerch-type
(${}_2F_1$ at argument $-1$) functions, so $X_n$, $F_0$, $F_2$ are given exactly by double sums of such terms with rational weights
$\big[p^2-\pi^2(2k+1)^2\big]^{-1}\big[q^2-\pi^2(2l+1)^2\big]^{-1}$. The $z$-integral and the pole sum cannot be done in closed form
for general $p,q$, which is why the two-width functions are left in the integral or series form.

\paragraph{Where closed forms exist.} $q=0$ gives $X_0(p,0)=\pi P_0(p)$, $X_2(p,0)=\pi P_2(p)$ (trigamma); $q\to0$ in $F_0,F_2$ gives $\pi N_0$ and $\pi N_2/(120\pi^4)$ (Lerch); $q\gg1$ gives $Q$- and $N_0$-type functions (Secs.~\ref{sec:SOI}, \ref{sec:DSCK}); and $p,q\ll1$ gives the first-order expansions quoted there.

%=====================================================================
\section{Derivation of the noise expressions}
\label{app:F}
%=====================================================================
\paragraph{Keldysh expansion.}
To second order in $t_\alpha$, with $G^{\pm\mp}$ the Keldysh Green functions of the lead and of the dot and
$\sum_{\mathbf k}G^{+-}_{\mathbf k}(\epsilon)=2\pi\ri\nu_1f_L$, $G^{+-}_\alpha=2\pi\ri\nu_2f_R$, $\sum_{\mathbf k}G^{-+}_{\mathbf k}=-2\pi\ri\nu_1(1-f_L)$, $G^{-+}_\alpha=-2\pi\ri\nu_2(1-f_R)$,
\begin{align}
\langle I\rangle&=-e\sum|t_\alpha|^2\!\int\!\frac{\ud\epsilon}{2\pi}\big[G^{+-}_{\mathbf k}G^{-+}_\alpha-G^{+-}_\alpha G^{-+}_{\mathbf k}\big],\\
\mathcal S&=2e^2\sum|t_\alpha|^2\!\int\!\frac{\ud\epsilon}{2\pi}\big[G^{+-}_{\mathbf k}G^{-+}_\alpha+G^{+-}_\alpha G^{-+}_{\mathbf k}\big],
\end{align}
and for $I_Q$ and mixed noise an extra factor $(\epsilon-\mu_L)/e$ (once or twice) appears since $\epsilon_{\mathbf k}G_{\mathbf k}^{\pm\mp}(\epsilon)=\epsilon\,G_{\mathbf k}^{\pm\mp}(\epsilon)$ for a free lead.
Replacing $\nu_1\to\nu_{01}$ and using $G_L$ gives Eqs.~(\ref{noise:avg})--(\ref{noise:SM}).

\paragraph{Basic integrals.}
Let $F(u)=u/\sinh(u/2)$ and $\mathcal J_n(x)=\int\!\ud\varepsilon\,F(x+\varepsilon)\,w_n(\varepsilon)$ with
$w_1=\frac1{\ch(\varepsilon/2)}$, $w_2=\frac{\sinh(\varepsilon/2)}{\ch^2(\varepsilon/2)}$, $w_{3}=\varepsilon w_1$, $w_4=\varepsilon w_2$, $w_5=\varepsilon^2w_1$, $w_6=\varepsilon^2w_2$, $w_7=\varepsilon^3w_1$, $w_8=\varepsilon^3w_2$.
Writing $y=x+\varepsilon$, $\mathcal J_1=\int\!\ud y\,\frac{y}{\sinh(y/2)\ch((y-x)/2)}$ is elementary (G\&R 3.419), the odd-weight ones follow by $\mathcal J_{2k}=2\,\partial_x[\cdots]$-type relations ($\mathcal J_2=2\mathcal J_1'$, $\mathcal J_4=2(\mathcal J_3+x\mathcal J_1)'-x\mathcal J_2$, \dots). With $T=\tanh\frac x2$, $c=\ch\frac x2$:
\begin{align}
\mathcal J_1&=\frac{\pi^2+x^2}{c},&\mathcal J_2&=\frac{4x-T(\pi^2+x^2)}{c},\\
\mathcal J_3&=-\frac{x(\pi^2+x^2)}{3c},&\mathcal J_4&=\frac{4\pi^2+x(\pi^2+x^2)T}{3c},\\
\mathcal J_5&=\frac{(\pi^2+x^2)(3\pi^2+x^2)}{6c},&\mathcal J_6&=\frac{8\pi^2x-(3\pi^4+4\pi^2x^2+x^4)T}{6c},\\
\mathcal J_7&=-\frac{x(\pi^2+x^2)(17\pi^2+3x^2)}{30c},&\mathcal J_8&=\frac{56\pi^4+x(17\pi^4+20\pi^2x^2+3x^4)T}{30c}.
\end{align}
All eight were verified numerically (relative error $\lesssim10^{-16}$). Inserting $\bar\nu$ of Eq.~(\ref{noise:dos}), the factor $\ch\frac\varepsilon2$ of $\bar\nu$ cancels one power of $\ch\frac\varepsilon2$ in the thermal weights, and each quantity becomes $\int\!\ud x\,\mathrm{Lor}(x)\,\mathcal J_n(x)/\ch\frac x2$, with
\begin{itemize}
\item $\mathcal J_1\to P_0$ and $\mathcal J_5\to P_2/6$ (with $A_p$: $G$, $G_H$);
\item $\mathcal J_3\to-P_1/3$ (with $B_p$: Peltier and thermoelectric currents);
\item for the noise, $\mathcal J_2\to\Xi_0$ and $\mathcal J_6\to\Xi_2/6$ (with $B_p$), $\mathcal J_4\to\Xi_1/3$ and $\mathcal J_8\to\Xi_3/30$ (with $A_p$).
\end{itemize}

\paragraph{Closed forms.}
Define $\mathcal M_k(p)$ as in Appendix~\ref{app:A}, $B_k=\int\!\ud x\,x^{2k}/\ch^2\frac x2$ ($B_0=4$, $B_1=4\pi^2/3$), and
\begin{equation}
\mathcal U_k(p)=\int\!\ud x\,\frac{x^{2k+1}}{x^2+p^2}\frac{\sinh\frac x2}{\ch^3\frac x2},\qquad
\mathcal U_{k+1}=C_k-p^2\,\mathcal U_k,\quad C_0=4,\ C_1=4\pi^2,
\end{equation}
with $\mathcal U_0(p)=-\psi^{(2)}\!\big(\tfrac12+\tfrac p{2\pi}\big)/\pi^2$ (obtained like $\mathcal M_0$ by writing
$\sinh/\ch^3=-\partial_x\ch^{-2}=\tfrac{\ri}{\pi^3}[\psi^{(2)}\ldots]$ and closing the contour on the Lorentzian pole). Then
\begin{align}
\Xi_0&=4B_0-C_0-4p^2\mathcal M_0+(p^2-\pi^2)\mathcal U_0,\\
\Xi_1&=p\big[4\pi^2\mathcal M_0+C_0+(\pi^2-p^2)\mathcal U_0\big],\\
\Xi_2&=8\pi^2\mathcal M_1-3\pi^4\mathcal U_0-4\pi^2\mathcal U_1-\mathcal U_2,\\
\Xi_3&=p\big[56\pi^4\mathcal M_0+17\pi^4\mathcal U_0+20\pi^2\mathcal U_1+3\mathcal U_2\big],
\end{align}
which with $\mathcal M_0=\frac{2}{\pi p}\psig$ give Eqs.~(\ref{Xi0c})--(\ref{Xi3c}) (checked at $p=1.7$ against direct integration).
Large-$p$ limits follow from $x/(x^2+p^2)\to x/p^2$ and $p/(x^2+p^2)\to1/p$, e.g.\ $p\,\Xi_1\to\int\!\ud x\,[4\pi^2+x(\pi^2+x^2)\tanh\tfrac x2]/\ch^2\tfrac x2=24\pi^2$.

%=====================================================================
\section{Dual (Laplace-transform) representation of the scaling functions}
\label{app:G}
%=====================================================================
All scaling functions of this paper are integrals of a smooth weight against Lorentzians in the Majorana width. Because a Lorentzian is the Fourier transform of an exponential,
\begin{equation}
\frac{p}{x^2+p^2}=\frac12\!\int\!\ud\tau\,e^{-p|\tau|}e^{\ri x\tau},\qquad
\frac{x}{x^2+p^2}=\frac1{2\ri}\!\int\!\ud\tau\,\mathrm{sgn}\,\tau\;e^{-p|\tau|}e^{\ri x\tau},
\label{dual:lor}
\end{equation}
a one-width scaling function is a \emph{Laplace transform} in $p$ of the Fourier transform of its weight $g(x)$ (``dual'' or time-domain representation):
\begin{equation}
\begin{split}
\int\!\ud x\,g(x)\frac{p}{x^2+p^2}&=\int_0^\infty\!\ud\tau\,e^{-p\tau}\!\int\!\ud x\,g(x)\cos x\tau\qquad(g\ \text{even}),\\
\int\!\ud x\,g(x)\frac{x}{x^2+p^2}&=\int_0^\infty\!\ud\tau\,e^{-p\tau}\!\int\!\ud x\,g(x)\sin x\tau\qquad(g\ \text{odd}).
\end{split}
\label{dual:laplace}
\end{equation}
The weights of this paper are polynomials times $\cosh^{-2}(x/2)$, $\tanh(x/2)\cosh^{-2}(x/2)$ or $x/\sinh x$, and their transforms are elementary:
\begin{align}
\int\!\ud x\,\frac{\cos x\tau}{\cosh^2\frac x2}&=\frac{4\pi\tau}{\sinh\pi\tau},\qquad
\int\!\ud x\,\sin x\tau\,\frac{\sinh\frac x2}{\cosh^3\frac x2}=\frac{4\pi\tau^2}{\sinh\pi\tau},\notag\\
\int\!\ud x\,\frac{x\cos x\tau}{\sinh x}&=\frac{\pi^2}{2\cosh^2\frac{\pi\tau}{2}},
\label{dual:ft}
\end{align}
and a factor $x^{2k}$ in the weight becomes $(-\partial_\tau^2)^k$ acting on the transform.

\paragraph{Basic functions.} With the notation of Appendices~\ref{app:A}, \ref{app:B} and \ref{app:F}, Eqs.~(\ref{dual:laplace}), (\ref{dual:ft}) give
\begin{align}
p\,\mathcal M_0(p)&=4\pi\!\int_0^\infty\!\ud\tau\,\frac{\tau\,e^{-p\tau}}{\sinh\pi\tau},\qquad
\mathcal U_0(p)=4\pi\!\int_0^\infty\!\ud\tau\,\frac{\tau^2e^{-p\tau}}{\sinh\pi\tau},\notag\\
p\,\mathcal L_0(p)&=\frac{\pi^2}{2}\!\int_0^\infty\!\ud\tau\,\frac{e^{-p\tau}}{\cosh^2\frac{\pi\tau}2}.
\end{align}
Expanding $1/\sinh\pi\tau=2\sum_{n\ge0}e^{-(2n+1)\pi\tau}$ and using $\int_0^\infty\!\tau^ke^{-a\tau}\ud\tau=k!/a^{k+1}$,
\begin{equation}
\int_0^\infty\!\ud\tau\,\frac{\tau^k\,e^{-p\tau}}{\sinh\pi\tau}=\frac{2\,(-1)^{k+1}}{(2\pi)^{k+1}}\,\psi^{(k)}\!\Big(\frac12+\frac p{2\pi}\Big),
\label{dual:psik}
\end{equation}
so that $p\mathcal M_0=\frac2\pi\psig$ and $\mathcal U_0=-\psi^{(2)}/\pi^2$ follow in one line, without contour integration. In general every additional power of $\tau$ (that is, of $x$ in the weight) raises the order of the polygamma function, and the $x/\sinh x$ weights, whose transform has an alternating sum, give the Lerch function $\Phi(-1,1,\cdot)$ ($p\mathcal L_0=\pi[1-\frac{2p}{\pi}\Phi(-1,1,1+\frac p\pi)]$). This explains why the single-width functions $P_n,Q_n,\Xi_n$ are combinations of $\psig,\psi^{(2)}$ (and $\psi^{(3)},\dots$ for higher moments) and $N_n$ of $\Phi$.

\paragraph{Polynomial reduction.} Since $x^2/(x^2+p^2)=1-p^2/(x^2+p^2)$, all functions with polynomial weights reduce to the basic ones, for example
\begin{align}
P_0(p)&=4p+(\pi^2-p^2)\,p\mathcal M_0,\notag\\
P_1(p)&=\frac{16\pi^2}{3}-p\,P_0(p),\notag\\
P_2(p)&=p\Big(\frac{52\pi^2}{3}-4p^2\Big)+(p^2-\pi^2)(p^2-3\pi^2)\,p\mathcal M_0 .
\label{dual:red}
\end{align}
The identity $P_1=16\pi^2/3-pP_0$ is exact (it follows from $\mathcal M_{n+1}=b_n-p^2\mathcal M_n$) and was verified numerically to machine precision; it relates the thermoelectric function to the conductance function. $P_0$ itself has the direct dual form
\begin{equation}
P_0(p)=8\pi^2\!\int_0^\infty\!\ud\tau\,e^{-p\tau}\Big[\frac{\cosh\pi\tau}{\sinh^2\pi\tau}-\frac{\pi\tau}{\sinh^3\pi\tau}\Big],
\end{equation}
whose kernel tends to $\frac23\cdot8\pi^2=\frac{16\pi^2}{3}$ for $\tau\to0$ and decays as $e^{-\pi\tau}$ at large $\tau$ (checked against the closed form to $10^{-11}$).

\paragraph{Asymptotics.} Two features of (\ref{dual:laplace}) fix the asymptotic behaviour. (i) The kernel decays as $e^{-\pi\tau}$, so the transform is analytic at $p=0$ with radius of convergence $\pi$ and its Taylor coefficients are moments $\int\!\tau^k\hat g(\tau)\ud\tau$, which produce $\zeta(3),\zeta(5),\dots$ (e.g.\ $p\mathcal M_0=\pi-14\zeta(3)p/\pi^2+\dots$, Appendix~\ref{app:A}). (ii) For $p\gg1$ only small $\tau$ contribute and Watson's lemma gives the $1/p$ series from the Taylor expansion of the kernel, e.g.\ $P_0\to\frac23\cdot8\pi^2/p$, as found in Sec.~\ref{sec:SSCK}.

\paragraph{Two widths.} For two Majorana modes (Secs.~\ref{sec:SOI}, \ref{sec:DSCK}) the same idea applies to each Lorentzian. In the time domain the interaction kernel $J_0$ is itself a Laplace transform,
\begin{equation}
J_0(p,z)=\pi\!\int_0^\infty\!\ud\tau\,e^{-p\tau}\big[\mathrm{sech}(z+\pi\tau)+\mathrm{sech}(z-\pi\tau)\big]
\label{dual:J0}
\end{equation}
(equivalent to the hypergeometric form of Appendix~\ref{app:C} and to the pole series (\ref{J0series}); checked numerically). Inserting (\ref{dual:J0}) in the single-integral representations of Appendix~\ref{app:E} gives, for every two-width function $\mathcal F\in\{\mathcal X_0,\mathcal X_{1L},\mathcal X_2,\Xi^S_{1,3},\Xi^{L}_{0,2},F_0,F_2\}$, a \emph{double Laplace transform}
\begin{equation}
\begin{split}
\mathcal F(p,q)&=\int_0^\infty\!\!\int_0^\infty\!\ud\tau\,\ud\tau'\,e^{-p\tau-q\tau'}\,\mathcal D_{\mathcal F}(\tau,\tau'),\\
\mathcal D_{\mathcal F}&=\pi^2c_{\mathcal F}\!\int\!\ud z\,w_{\mathcal F}(z)\,\mathsf c(z,\tau)\,\mathsf c(z,\tau'),
\end{split}
\label{dual:2d}
\end{equation}
where $\mathsf c(z,\tau)=\mathrm{sech}(z+\pi\tau)+\mathrm{sech}(z-\pi\tau)$ (for the odd functions one factor is $\partial_z\mathsf c$), and $c_{\mathcal F}w_{\mathcal F}$ is the corresponding weight of Appendix~\ref{app:E}, e.g.\ $c\,w=2\pi\,\mathrm{sech}^3z$ for $\mathcal X_0$. This representation has the following uses:
\begin{itemize}
\item \emph{Small widths.} The Taylor coefficients in $p,q$ are moments of $\mathcal D$ (e.g.\ the first-order terms of $\mathcal X_0,\mathcal X_2$ quoted in Sec.~\ref{sec:SOI}).
\item \emph{Large widths.} Expanding $\mathsf c(z,\tau)=2\sum_k(\pi\tau)^{2k}\mathrm{sech}^{(2k)}(z)/(2k)!$ gives the systematic series
\begin{equation}
J_0(p,z)\sim2\pi\sum_{k\ge0}\frac{\pi^{2k}\,\mathrm{sech}^{(2k)}(z)}{p^{2k+1}}=\frac{2\pi}{p}\,\mathrm{sech}\,z+\frac{2\pi^3}{p^3}\,\mathrm{sech}\,z\,(2\tanh^2z-1)+\dots,
\end{equation}
from which the limits $\mathcal X_0\to3\pi^4/pq$, $\mathcal X_2\to12\pi^6/pq$, $\Xi^S_{1,3}$, $\Xi^{L}_{0,2}$ of Secs.~\ref{sec:SOI}, \ref{sec:noiseSOI} follow term by term. The relative corrections are $O(1/p^2,1/q^2)$ (not $O(1/p)$): $(3-\mathcal X_0pq/\pi^4)\,p^2\simeq35,\,38,\,39$ for $p=q=15,30,60$.
\item \emph{Reduction to one width.} For $q\to0$, $J_0(0,z)=\pi$ and (\ref{dual:2d}) collapses to the single Laplace transform (\ref{dual:laplace}); for $q\to\infty$ it gives the $Q$- and $N$-type functions (Eqs.~(\ref{dual:psik})).
\item \emph{Numerics.} The kernels decay exponentially in $\tau$ and $z$, so (\ref{dual:2d}) and the pole series (\ref{J0series}) converge much faster than the double energy integrals with Lorentzian tails.
\end{itemize}

%=====================================================================
\section{Special functions}
\label{app:H}
%=====================================================================
Table~\ref{tab:specfun} collects the special functions and constants used in these Lecture Notes, with their notation, name and definition, and Table~\ref{tab:specval} the special values, identities and asymptotic forms used in the derivations. Definitions follow Refs.~\cite{Abramovitz,Gradstein}. Note that $\Gamma(z)$ denotes Euler's gamma function only in Eq.~(\ref{RNM}); everywhere else $\Gamma$ (with or without index) is the Majorana resonance width, and $\gamma=e^{C_E}$ is not the Euler constant itself.

\begin{table}[h]
\centering
\small
\renewcommand{\arraystretch}{1.6}
\setlength{\tabcolsep}{4pt}
\begin{tabular}{>{\raggedright\arraybackslash}p{0.15\textwidth}>{\raggedright\arraybackslash}p{0.19\textwidth}>{\raggedright\arraybackslash}p{0.39\textwidth}>{\raggedright\arraybackslash}p{0.17\textwidth}}
\toprule
Notation & Name & Definition & Used in\\
\midrule
$C_E$, $\gamma$ & Euler(--Mascheroni) constant; $\gamma=e^{C_E}$ & $C_E=\lim_{n\to\infty}\big(\sum_{k=1}^n\frac1k-\ln n\big)\simeq0.5772$, $\gamma\simeq1.7811$ & kernel (\ref{Kernel}), all prefactors\\
$\Gamma(z)$ & Euler gamma function & $\Gamma(z)=\int_0^\infty t^{z-1}e^{-t}\,\ud t$, $\mathrm{Re}\,z>0$ & Eq.~(\ref{RNM})\\
$\psi(z)$ & digamma function & $\psi(z)=\frac{\ud}{\ud z}\ln\Gamma(z)=-C_E+\sum_{n\ge0}\Big[\frac1{n+1}-\frac1{n+z}\Big]$ & App.~\ref{app:D}, Sec.~\ref{sec:noiseNN}\\
$\psi^{(1)}(z)$ & trigamma function & $\psi^{(1)}(z)=\frac{\ud\psi}{\ud z}=\sum_{n\ge0}\frac{1}{(n+z)^2}$ & $P_n$, $Q_n$, $\Xi_n$, RLM\\
$\psi^{(2)}(z)$ & tetragamma function & $\psi^{(2)}(z)=\frac{\ud^2\psi}{\ud z^2}=-2\sum_{n\ge0}\frac{1}{(n+z)^3}$ & $\Xi_n$, $Q_{3,\dots,7}$, $\mathcal C$\\
$\psi^{(n)}(z)$ & polygamma function of order $n$ & $\psi^{(n)}(z)=\frac{\ud^n\psi}{\ud z^n}=(-1)^{n+1}n!\sum_{k\ge0}\frac{1}{(k+z)^{n+1}}$ & Eq.~(\ref{dual:psik})\\
$\zeta(s)$ & Riemann zeta function & $\zeta(s)=\sum_{n\ge1}n^{-s}$, $\mathrm{Re}\,s>1$; $\zeta(3)\simeq1.20206$ & limits at the peaks, App.~\ref{app:A}\\
$\Phi(r,s,z)$ & Lerch transcendent (Lerch zeta function) & $\Phi(r,s,z)=\sum_{n\ge0}\frac{r^n}{(n+z)^s}$, $|r|\le1$; here $r=-1$, $s=1$ & $N_n$, $\mathcal L_0$, App.~\ref{app:B}\\
${}_2F_1(a,b;c;x)$ & Gauss hypergeometric function & ${}_2F_1=\sum_{n\ge0}\frac{(a)_n(b)_n}{(c)_n}\frac{x^n}{n!}$, $(a)_n=\frac{\Gamma(a+n)}{\Gamma(a)}$; analytic continuation for $|x|\ge1$ & Eq.~(\ref{J0hyp}), App.~\ref{app:C}\\
${}_pF_q$ & generalised hypergeometric function & ${}_pF_q=\sum_{n\ge0}\frac{(a_1)_n\cdots(a_p)_n}{(b_1)_n\cdots(b_q)_n}\frac{x^n}{n!}$ & ${}_4F_3$ in Sec.~\ref{sec:genWF}\\
$\mathrm{Li}_2(x)$ & dilogarithm & $\mathrm{Li}_2(x)=\sum_{n\ge1}\frac{x^n}{n^2}=-\int_0^x\frac{\ln(1-t)}{t}\,\ud t$ & $J_0$ at $p\ll1$, App.~\ref{app:C}\\
$\mathrm{gd}(z)$ & Gudermannian function & $\mathrm{gd}(z)=\int_0^z\frac{\ud t}{\cosh t}=2\arctan\tanh\frac z2=\arcsin\tanh z$ & $\partial_zJ_0$ at $p\ll1$, Sec.~\ref{sec:nnsingle}\\
$B_n$, $B_n(x)$ & Bernoulli numbers and polynomials & $\frac{t\,e^{xt}}{e^t-1}=\sum_{n\ge0}B_n(x)\frac{t^n}{n!}$, $B_n=B_n(0)$ & App.~\ref{app:A}\\
\bottomrule
\end{tabular}
\caption{Special functions and constants used in the text.}
\label{tab:specfun}
\end{table}

\begin{table}[h]
\centering
\small
\renewcommand{\arraystretch}{1.6}
\begin{tabular}{>{\raggedright\arraybackslash}p{0.46\textwidth}>{\raggedright\arraybackslash}p{0.46\textwidth}}
\toprule
Relation & Use\\
\midrule
$\psi(\frac12)=-C_E-2\ln2$, \ $\psi^{(1)}(\frac12)=\frac{\pi^2}2$, \ $\psi^{(2)}(\frac12)=-14\zeta(3)$ & limits $p\to0$ (Coulomb peaks)\\
$\psi^{(n)}(\frac12)=(-1)^{n+1}n!\,(2^{n+1}-1)\,\zeta(n+1)$ & Taylor coefficients, Eq.~(\ref{A:P0tay})\\
$\psi^{(1)}\big(\frac12+\frac{\ri x}{2\pi}\big)+\psi^{(1)}\big(\frac12-\frac{\ri x}{2\pi}\big)=\frac{\pi^2}{\cosh^2(x/2)}$ & contour integration, App.~\ref{app:A}\\
$\mathrm{Im}\,\psi(\frac12+\ri y)=\frac\pi2\tanh\pi y$, \ $\mathrm{Im}\,\psi(1+\ri y)=-\frac1{2y}+\frac\pi2\coth\pi y$ & density of states, App.~\ref{app:D}\\
$\psi^{(1)}(z+\frac12)\sim\frac1z+\sum_{m\ge1}B_{2m}(\frac12)\,z^{-2m-1}$, \ $B_{2m}(\frac12)=-(1-2^{1-2m})B_{2m}$ & valley asymptotics, Eq.~(\ref{A:P0asy})\\
$\Phi(-1,1,z)=\frac12\big[\psi\big(\frac{z+1}2\big)-\psi\big(\frac z2\big)\big]$ & Lerch functions $N_n$ in terms of $\psi$\\
$\int_0^\infty\!\ud\tau\,\frac{\tau^k e^{-p\tau}}{\sinh\pi\tau}=\frac{2(-1)^{k+1}}{(2\pi)^{k+1}}\,\psi^{(k)}\big(\frac12+\frac p{2\pi}\big)$ & dual representation, Eq.~(\ref{dual:psik})\\
$\int\!\ud z\,\cosh^{-n}z=\sqrt\pi\,\Gamma(\frac n2)/\Gamma(\frac{n+1}2)$ & magic ratios, Eq.~(\ref{RNM})\\
\bottomrule
\end{tabular}
\caption{Special values, identities and asymptotic forms used in the derivations.}
\label{tab:specval}
\end{table}

\clearpage

\bibliography{Universal}

@book{Hewson,
  author        = {A. C. Hewson},
  title         = {{The Kondo Problem to Heavy Fermions}},
  publisher     = {Cambridge University Press},
  address       = {Cambridge},
  year          = {1993},
  doi           = {10.1017/CBO9780511470752}
}

@article{Kondo64,
  author        = {J. Kondo},
  title         = {{Resistance Minimum in Dilute Magnetic Alloys}},
  journal       = {Prog. Theor. Phys.},
  volume        = {32},
  number        = {1},
  pages         = {37},
  year          = {1964},
  doi           = {10.1143/PTP.32.37}
}

@article{NozieresBlandin,
  author        = {P. Nozi\`eres and A. Blandin},
  title         = {{Kondo effect in real metals}},
  journal       = {J. Phys.},
  volume        = {41},
  number        = {3},
  pages         = {193},
  year          = {1980},
  doi           = {10.1051/jphys:01980004103019300}
}

@article{TsvelikWiegmann,
  author        = {A. M. Tsvelik and P. B. Wiegmann},
  title         = {{Exact results in the theory of magnetic alloys}},
  journal       = {Adv. Phys.},
  volume        = {32},
  number        = {4},
  pages         = {453},
  year          = {1983},
  doi           = {10.1080/00018738300101581}
}

@article{AndreiFuruyaLowenstein,
  author        = {N. Andrei and K. Furuya and J. H. Lowenstein},
  title         = {{Solution of the Kondo problem}},
  journal       = {Rev. Mod. Phys.},
  volume        = {55},
  number        = {2},
  pages         = {331},
  year          = {1983},
  doi           = {10.1103/RevModPhys.55.331}
}

@article{AndreiDestri,
  author        = {N. Andrei and C. Destri},
  title         = {{Solution of the Multichannel Kondo Problem}},
  journal       = {Phys. Rev. Lett.},
  volume        = {52},
  number        = {5},
  pages         = {364},
  year          = {1984},
  doi           = {10.1103/PhysRevLett.52.364}
}

@article{AffleckLudwig,
  author        = {I. Affleck and A. W. W. Ludwig},
  title         = {{Exact conformal-field-theory results on the multichannel Kondo effect: Single-fermion Green's function, self-energy, and resistivity}},
  journal       = {Phys. Rev. B},
  volume        = {48},
  number        = {10},
  pages         = {7297},
  year          = {1993},
  doi           = {10.1103/PhysRevB.48.7297}
}

@article{KarkiK21,
  author        = {D. B. Karki and M. N. Kiselev},
  title         = {{Overscreened Kondo problem with large spin and large number of orbital channels: Two distinct semiclassical limits}},
  journal       = {Phys. Rev. B},
  volume        = {103},
  pages         = {L201402},
  year          = {2021},
  doi           = {10.1103/PhysRevB.103.L201402}
}

@article{GoldhaberGordon98,
  author        = {D. Goldhaber-Gordon and Hadas Shtrikman and D. Mahalu and David Abusch-Magder and U. Meirav and M. A. Kastner},
  title         = {{Kondo effect in a single-electron transistor}},
  journal       = {Nature},
  volume        = {391},
  number        = {6663},
  pages         = {156},
  year          = {1998},
  doi           = {10.1038/34373}
}

@article{Cronenwett98,
  author        = {S. M. Cronenwett and T. H. Oosterkamp and L. P. Kouwenhoven},
  title         = {{A Tunable Kondo Effect in Quantum Dots}},
  journal       = {Science},
  volume        = {281},
  number        = {5376},
  pages         = {540},
  year          = {1998},
  doi           = {10.1126/science.281.5376.540}
}

@article{FabrizioGogolinNozieres95,
  author        = {M. Fabrizio and A. O. Gogolin and P. Nozi\`eres},
  title         = {{Crossover from Non-Fermi-Liquid to Fermi-Liquid Behavior in the Two Channel Kondo Model with Channel Anisotropy}},
  journal       = {Phys. Rev. Lett.},
  volume        = {74},
  number        = {22},
  pages         = {4503},
  year          = {1995},
  doi           = {10.1103/PhysRevLett.74.4503}
}

@article{Potok07,
  author        = {R. M. Potok and I. G. Rau and H. Shtrikman and Y. Oreg and D. Goldhaber-Gordon},
  title         = {{Observation of the two-channel Kondo effect}},
  journal       = {Nature},
  volume        = {446},
  number        = {7132},
  pages         = {167},
  year          = {2007},
  doi           = {10.1038/nature05556}
}

@article{GlazmanMatveev90,
  author        = {L. I. Glazman and K. A. Matveev},
  title         = {{Lifting of the Coulomb blockade of one-electron tunneling by quantum fluctuations}},
  journal       = {Sov. Phys. JETP},
  volume        = {71},
  pages         = {1031},
  year          = {1990}
}

@article{Matveev91,
  author        = {K. A. Matveev},
  title         = {{Quantum fluctuations of the charge of a metal particle under the Coulomb blockade conditions}},
  journal       = {Sov. Phys. JETP},
  volume        = {72},
  pages         = {892},
  year          = {1991}
}

@article{Matveev94,
  author        = {K. A. Matveev},
  title         = {{Charge fluctuations under the Coulomb blockade conditions}},
  journal       = {Physica B},
  volume        = {203},
  pages         = {404},
  year          = {1994},
  doi           = {10.1016/0921-4526(94)90088-4}
}

@article{Flensberg93,
  author        = {K. Flensberg},
  title         = {{Capacitance and conductance of mesoscopic systems connected by quantum point contacts}},
  journal       = {Phys. Rev. B},
  volume        = {48},
  number        = {15},
  pages         = {11156},
  year          = {1993},
  doi           = {10.1103/PhysRevB.48.11156}
}

@article{Matveev95,
  author        = {K. A. Matveev},
  title         = {{Coulomb blockade at almost perfect transmission}},
  journal       = {Phys. Rev. B},
  volume        = {51},
  number        = {3},
  pages         = {1743},
  year          = {1995},
  doi           = {10.1103/PhysRevB.51.1743}
}

@article{FurusakiMatveev95,
  author        = {A. Furusaki and K. A. Matveev},
  title         = {{Theory of strong inelastic cotunneling}},
  journal       = {Phys. Rev. B},
  volume        = {52},
  number        = {23},
  pages         = {16676},
  year          = {1995},
  doi           = {10.1103/PhysRevB.52.16676}
}

@article{FurusakiMatveev95PRL,
  author        = {A. Furusaki and K. A. Matveev},
  title         = {{Coulomb Blockade Oscillations of Conductance in the Regime of Strong Tunneling}},
  journal       = {Phys. Rev. Lett.},
  volume        = {75},
  pages         = {709},
  year          = {1995},
  doi           = {10.1103/PhysRevLett.75.709}
}

@article{EmeryKivelson92,
  author        = {V. J. Emery and S. Kivelson},
  title         = {{Mapping of the two-channel Kondo problem to a resonant-level model}},
  journal       = {Phys. Rev. B},
  volume        = {46},
  number        = {17},
  pages         = {10812},
  year          = {1992},
  doi           = {10.1103/PhysRevB.46.10812}
}

@article{AndreevMatveev01,
  author        = {A. V. Andreev and K. A. Matveev},
  title         = {{Coulomb Blockade Oscillations in the Thermopower of Open Quantum Dots}},
  journal       = {Phys. Rev. Lett.},
  volume        = {86},
  number        = {2},
  pages         = {280},
  year          = {2001},
  doi           = {10.1103/PhysRevLett.86.280}
}

@article{Manaparambil25,
  author        = {A. Manaparambil and A. Weichselbaum and J. von Delft and I. Weymann},
  title         = {{Nonequilibrium steady-state thermoelectrics of Kondo-correlated quantum dots}},
  journal       = {Phys. Rev. B},
  volume        = {111},
  pages         = {035445},
  year          = {2025},
  doi           = {10.1103/PhysRevB.111.035445}
}

@article{KarkiK19b,
  author        = {D. B. Karki and M. N. Kiselev},
  title         = {{Effects of strong electron interactions and resonant scattering on power output of nano-devices}},
  journal       = {Phys. Rev. B},
  volume        = {100},
  pages         = {195425},
  year          = {2019},
  doi           = {10.1103/PhysRevB.100.195425}
}

@article{BoeseFazio01,
  author        = {D. Boese and R. Fazio},
  title         = {{Thermoelectric effects in Kondo-correlated quantum dots}},
  journal       = {Europhys. Lett.},
  volume        = {56},
  number        = {4},
  pages         = {576},
  year          = {2001},
  doi           = {10.1209/epl/i2001-00559-8}
}

@article{LeHurSeelig02,
  author        = {K. Le Hur and G. Seelig},
  title         = {{Capacitance of a quantum dot from the channel-anisotropic two-channel Kondo model}},
  journal       = {Phys. Rev. B},
  volume        = {65},
  number        = {16},
  pages         = {165338},
  year          = {2002},
  doi           = {10.1103/PhysRevB.65.165338}
}

@article{Scheibner05,
  author        = {R. Scheibner and H. Buhmann and D. Reuter and M. N. Kiselev and L. W. Molenkamp},
  title         = {{Thermopower of a Kondo Spin-Correlated Quantum Dot}},
  journal       = {Phys. Rev. Lett.},
  volume        = {95},
  number        = {17},
  pages         = {176602},
  year          = {2005},
  doi           = {10.1103/PhysRevLett.95.176602}
}

@article{NKK10,
  author        = {T. K. T. Nguyen and M. N. Kiselev and V. E. Kravtsov},
  title         = {{Thermoelectric transport through a quantum dot: Effects of asymmetry in Kondo channels}},
  journal       = {Phys. Rev. B},
  volume        = {82},
  number        = {11},
  pages         = {113306},
  year          = {2010},
  doi           = {10.1103/PhysRevB.82.113306}
}

@article{NK15,
  author        = {T. K. T. Nguyen and M. N. Kiselev},
  title         = {{Protection of a non-Fermi liquid by spin-orbit interaction}},
  journal       = {Phys. Rev. B},
  volume        = {92},
  number        = {4},
  pages         = {045125},
  year          = {2015},
  doi           = {10.1103/PhysRevB.92.045125}
}

@article{NK18,
  author        = {T. K. T. Nguyen and M. N. Kiselev},
  title         = {{Seebeck effect on a weak link between Fermi and non-Fermi liquids}},
  journal       = {Phys. Rev. B},
  volume        = {97},
  number        = {8},
  pages         = {085403},
  year          = {2018},
  doi           = {10.1103/PhysRevB.97.085403}
}

@article{KarkiKiselev17,
  author        = {D. B. Karki and M. N. Kiselev},
  title         = {{Thermoelectric transport through a SU(N) Kondo impurity}},
  journal       = {Phys. Rev. B},
  volume        = {96},
  number        = {12},
  pages         = {121403},
  year          = {2017},
  doi           = {10.1103/PhysRevB.96.121403}
}

@article{KarkiK19,
  author        = {D. B. Karki and M. N. Kiselev},
  title         = {{Nonlinear Seebeck effect of SU(N) Kondo impurity}},
  journal       = {Phys. Rev. B},
  volume        = {100},
  number        = {12},
  pages         = {125426},
  year          = {2019},
  doi           = {10.1103/PhysRevB.100.125426}
}

@article{KarkiK20c,
  author        = {D. B. Karki and M. N. Kiselev},
  title         = {{Quantum thermoelectric and heat transport in the overscreened Kondo regime: Exact conformal field theory results}},
  journal       = {Phys. Rev. B},
  volume        = {102},
  number        = {24},
  pages         = {241402},
  year          = {2020},
  doi           = {10.1103/PhysRevB.102.241402}
}

@article{NK20,
  author        = {T. K. T. Nguyen and M. N. Kiselev},
  title         = {{Thermoelectric Transport in a Three-Channel Charge Kondo Circuit}},
  journal       = {Phys. Rev. Lett.},
  volume        = {125},
  number        = {2},
  pages         = {026801},
  year          = {2020},
  doi           = {10.1103/PhysRevLett.125.026801}
}

@article{NK20CiP,
  author        = {T. K. T. Nguyen and M. N. Kiselev},
  title         = {{Quantum Transport Through a ``Charge" Kondo Circuit: Effects of Weak Repulsive Interaction in Luttinger Liquid}},
  journal       = {Commun. Phys. (Vietnam)},
  volume        = {30},
  number        = {1},
  pages         = {1},
  year          = {2020},
  doi           = {10.15625/0868-3166/30/1/14685}
}

@article{NK22CiP,
  author        = {T. K. T. Nguyen and M. N. Kiselev},
  title         = {{Heat Conductance Oscillations in Two Weakly Connected Charge Kondo Circuits}},
  journal       = {Commun. Phys. (Vietnam)},
  volume        = {32},
  number        = {4},
  pages         = {331},
  year          = {2022},
  doi           = {10.15625/0868-3166/17169}
}

@article{Karki20a,
  author        = {D. B. Karki},
  title         = {{Coulomb blockade oscillations of heat conductance in the charge Kondo regime}},
  journal       = {Phys. Rev. B},
  volume        = {102},
  number        = {24},
  pages         = {245430},
  year          = {2020},
  doi           = {10.1103/PhysRevB.102.245430}
}

@article{Karki20b,
  author        = {D. B. Karki},
  title         = {{Wiedemann-Franz law in scattering theory revisited}},
  journal       = {Phys. Rev. B},
  volume        = {102},
  number        = {11},
  pages         = {115423},
  year          = {2020},
  doi           = {10.1103/PhysRevB.102.115423}
}

@article{ParafiloNK22,
  author        = {A. V. Parafilo and T. K. T. Nguyen and M. N. Kiselev},
  title         = {{Thermoelectrics of a two-channel charge Kondo circuit: Role of electron-electron interactions in a quantum point contact}},
  journal       = {Phys. Rev. B},
  volume        = {105},
  number        = {12},
  pages         = {L121405},
  year          = {2022},
  doi           = {10.1103/PhysRevB.105.l121405}
}

@article{ParafiloN23,
  author        = {A. V. Parafilo and T. K. T. Nguyen},
  title         = {{Thermopower of a Luttinger-liquid-based Two-channel Charge Kondo Circuit: Nonperturbative Solution}},
  journal       = {Commun. Phys. (Vietnam)},
  volume        = {33},
  number        = {1},
  pages         = {1},
  year          = {2023},
  doi           = {10.15625/0868-3166/17705}
}

@article{NguyenPNK23,
  author        = {T. K. T. Nguyen and A. V. Parafilo and H. Q. Nguyen and M. N. Kiselev},
  title         = {{Charge Kondo circuit as a detector for electron-electron interactions in a Luttinger liquid}},
  journal       = {Phys. Rev. B},
  volume        = {107},
  number        = {20},
  pages         = {L201402},
  year          = {2023},
  doi           = {10.1103/PhysRevB.107.l201402}
}

@article{NHK24,
  author        = {T. K. T. Nguyen and H. Q. Nguyen and M. N. Kiselev},
  title         = {{Thermoelectric transport across a tunnel contact between two charge Kondo circuits: Beyond perturbation theory}},
  journal       = {Phys. Rev. B},
  volume        = {109},
  number        = {11},
  pages         = {115139},
  year          = {2024},
  doi           = {10.1103/PhysRevB.109.115139}
}

@article{NK26,
  author        = {T. K. T. Nguyen and M. N. Kiselev},
  title         = {{Generalized Cutler-Mott relation in a crossover between Fermi and non-Fermi liquid regimes of two-site charge Kondo simulators}},
  journal       = {Phys. Rev. B},
  volume        = {113},
  number        = {11},
  pages         = {115140},
  year          = {2026},
  doi           = {10.1103/5t1p-l36f}
}

@article{KarkiMvDK18,
  author        = {D. B. Karki and C. Mora and J. von Delft and M. N. Kiselev},
  title         = {{Two-color Fermi-liquid theory for transport through a multilevel Kondo impurity}},
  journal       = {Phys. Rev. B},
  volume        = {97},
  number        = {19},
  pages         = {195403},
  year          = {2018},
  doi           = {10.1103/PhysRevB.97.195403}
}

@article{KarkiK18,
  author        = {D. B. Karki and M. N. Kiselev},
  title         = {{Full counting statistics of the two-stage Kondo effect}},
  journal       = {Phys. Rev. B},
  volume        = {98},
  number        = {16},
  pages         = {165443},
  year          = {2018},
  doi           = {10.1103/PhysRevB.98.165443}
}

@article{Iftikhar15,
  author        = {Z. Iftikhar and S. Jezouin and A. Anthore and U. Gennser and F. D. Parmentier and A. Cavanna and F. Pierre},
  title         = {{Two-channel Kondo effect and renormalization flow with macroscopic quantum charge states}},
  journal       = {Nature},
  volume        = {526},
  number        = {7572},
  pages         = {233},
  year          = {2015},
  doi           = {10.1038/nature15384}
}

@article{Iftikhar18,
  author        = {Z. Iftikhar and A. Anthore and A. K. Mitchell and F. D. Parmentier and U. Gennser and A. Ouerghi and A. Cavanna and C. Mora and P. Simon and F. Pierre},
  title         = {{Tunable quantum criticality and super-ballistic transport in a ``charge'' Kondo circuit}},
  journal       = {Science},
  volume        = {360},
  number        = {6395},
  pages         = {1315},
  year          = {2018},
  doi           = {10.1126/science.aan5592}
}

@article{Pouse21,
  author        = {W. Pouse and L. Peeters and C. L. Hsueh and U. Gennser and A. Cavanna and M. A. Kastner and A. K. Mitchell and D. Goldhaber-Gordon},
  title         = {{Quantum simulation of an exotic quantum critical point in a two-site charge Kondo circuit}},
  journal       = {Nat. Phys.},
  volume        = {19},
  number        = {4},
  pages         = {492},
  year          = {2023},
  doi           = {10.1038/s41567-022-01905-4}
}

@article{MitchellLFS16,
  author        = {A. K. Mitchell and L. A. Landau and L. Fritz and E. Sela},
  title         = {{Universality and Scaling in a Charge Two-Channel Kondo Device}},
  journal       = {Phys. Rev. Lett.},
  volume        = {116},
  number        = {15},
  pages         = {157202},
  year          = {2016},
  doi           = {10.1103/PhysRevLett.116.157202}
}

@article{LandauCS18,
  author        = {L. A. Landau and E. Cornfeld and E. Sela},
  title         = {{Charge Fractionalization in the Two-Channel Kondo Effect}},
  journal       = {Phys. Rev. Lett.},
  volume        = {120},
  number        = {18},
  pages         = {186801},
  year          = {2018},
  doi           = {10.1103/PhysRevLett.120.186801}
}

@article{ParisDM26,
  author        = {N. Paris and N. Dupuis and C. Mora},
  title         = {{Universal Crossover in the Three-Channel Charge Kondo Model at High Transparency}},
  journal       = {Phys. Rev. Lett.},
  volume        = {136},
  number        = {6},
  pages         = {066501},
  year          = {2026},
  doi           = {10.1103/7h3l-5k99}
}

@article{MitchellLSA21,
  author        = {A. K. Mitchell and A. Liberman and E. Sela and I. Affleck},
  title         = {{SO(5) Non-Fermi Liquid in a Coulomb Box Device}},
  journal       = {Phys. Rev. Lett.},
  volume        = {126},
  number        = {14},
  pages         = {147702},
  year          = {2021},
  doi           = {10.1103/PhysRevLett.126.147702}
}

@article{LibermanMAS21,
  author        = {A. Liberman and A. K. Mitchell and I. Affleck and E. Sela},
  title         = {{SO(5) critical point in a spin-flavor Kondo device: Bosonization and refermionization solution}},
  journal       = {Phys. Rev. B},
  volume        = {103},
  number        = {19},
  pages         = {195131},
  year          = {2021},
  doi           = {10.1103/PhysRevB.103.195131}
}

@article{Karki23,
  author        = {D. B. Karki and E. Boulat and W. Pouse and D. Goldhaber-Gordon and A. K. Mitchell and C. Mora},
  title         = {{Z3 Parafermion in the Double Charge Kondo Model}},
  journal       = {Phys. Rev. Lett.},
  volume        = {130},
  number        = {14},
  pages         = {146201},
  year          = {2023},
  doi           = {10.1103/PhysRevLett.130.146201}
}

@article{KarkiBM22,
  author        = {D. B. Karki and E. Boulat and C. Mora},
  title         = {{Double-charge quantum island in the quasiballistic regime}},
  journal       = {Phys. Rev. B},
  volume        = {105},
  number        = {24},
  pages         = {245418},
  year          = {2022},
  doi           = {10.1103/PhysRevB.105.245418}
}

@article{Karki25,
  author        = {D. B. Karki},
  title         = {{Multimode Coulomb blockade oscillations}},
  journal       = {Phys. Rev. B},
  volume        = {111},
  number        = {3},
  pages         = {035426},
  year          = {2025},
  doi           = {10.1103/PhysRevB.111.035426}
}

@article{Parafilo23PRR,
  author        = {A. V. Parafilo},
  title         = {{Multiterminal open quantum dot circuit operating in the fractional quantum Hall regime}},
  journal       = {Phys. Rev. Research},
  volume        = {5},
  number        = {2},
  pages         = {023019},
  year          = {2023},
  doi           = {10.1103/PhysRevResearch.5.023019}
}

@article{ParafiloKS23,
  author        = {A. V. Parafilo and V. M. Kovalev and I. G. Savenko},
  title         = {{Probing Luttinger liquid properties in a multichannel two-site charge Kondo simulator}},
  journal       = {Phys. Rev. B},
  volume        = {108},
  number        = {20},
  pages         = {L201101},
  year          = {2023},
  doi           = {10.1103/PhysRevB.108.L201101}
}

@article{Parafilo24,
  author        = {A. V. Parafilo},
  title         = {{Manifestation of Luttinger liquid effects in a hybrid metal-semiconductor double-quantum dot device}},
  journal       = {Low Temp. Phys.},
  volume        = {50},
  number        = {12},
  pages         = {1180},
  year          = {2024},
  doi           = {10.1063/10.0034413}
}

@article{Parafilo26,
  author        = {A. V. Parafilo},
  title         = {{Heat Coulomb blockade in a double-island metal-semiconductor device}},
  journal       = {Phys. Rev. B},
  volume        = {113},
  number        = {8},
  pages         = {L081401},
  year          = {2026},
  doi           = {10.1103/8t3k-x27w}
}

@article{KarkiPRB24,
  author        = {D. B. Karki},
  title         = {{Quantum criticality in coupled hybrid metal-semiconductor islands}},
  journal       = {Phys. Rev. B},
  volume        = {110},
  number        = {24},
  pages         = {L241406},
  year          = {2024},
  doi           = {10.1103/PhysRevB.110.l241406}
}

@article{Karki26,
  author        = {D. B. Karki},
  title         = {{Tunneling in multisite mesoscopic quantum Hall circuits}},
  journal       = {Phys. Rev. B},
  volume        = {113},
  number        = {15},
  pages         = {155411},
  year          = {2026},
  doi           = {10.1103/h3ws-zx8f}
}

@article{KarkiM26,
  author        = {D. B. Karki and A. K. Mitchell},
  title         = {{Coupled quantum critical states in a circuit simulator}},
  journal       = {arXiv:2610.10048},
  year          = {2026},
  eprint        = {2610.10048},
  archivePrefix = {arXiv}
}

@article{HurvitzFS26,
  author        = {N. Hurvitz and G. Finkelstein and E. Sela},
  title         = {{Nonlocal Response in Arrays of Nanoscale Metallic Islands: Fractionalized Entropy and Anomalous Heat Transport}},
  journal       = {Phys. Rev. Lett.},
  volume        = {136},
  number        = {19},
  pages         = {196302},
  year          = {2026},
  doi           = {10.1103/y9qj-g447}
}

@article{MaHPS26,
  author        = {Z. Ma and C. Han and F. Pierre and E. Sela},
  title         = {{Localization transition in a charge-Kondo circuit}},
  journal       = {Phys. Rev. B},
  volume        = {113},
  number        = {23},
  pages         = {235402},
  year          = {2026},
  doi           = {10.1103/t96b-vyrh}
}

@article{SelaGAPO23,
  author        = {E. Sela and D. Goldhaber-Gordon and A. Anthore and F. Pierre and Y. Oreg},
  title         = {{Probing single electron scattering through a non-Fermi-liquid charge-Kondo device}},
  journal       = {Phys. Rev. B},
  volume        = {107},
  number        = {16},
  pages         = {L161108},
  year          = {2023},
  doi           = {10.1103/PhysRevB.107.l161108}
}

@article{FangGS22,
  author        = {T.-F. Fang and A.-M. Guo and Q.-F. Sun},
  title         = {{Strongly correlated electrons in superconducting islands with fluctuating Cooper pairs}},
  journal       = {Phys. Rev. B},
  volume        = {106},
  number        = {7},
  pages         = {075117},
  year          = {2022},
  doi           = {10.1103/PhysRevB.106.075117}
}

@article{GonfiantiniMB26,
  author        = {L. Gonfiantini and L. Maffi and M. Burrello},
  title         = {{Cooper pair charge Kondo effect in a hybrid quantum dot--superconductor device}},
  journal       = {arXiv:2609.30381},
  year          = {2026},
  eprint        = {2609.30381},
  archivePrefix = {arXiv}
}

@article{Xiao26,
  author        = {X. Xiao},
  title         = {{Chiral Majorana Charge Kondo Criticality}},
  journal       = {arXiv:2611.19595},
  year          = {2026},
  eprint        = {2611.19595},
  archivePrefix = {arXiv}
}

@article{KimSS21,
  author        = {D. Kim and J. Shim and H.-S. Sim},
  title         = {{Universal Thermal Entanglement of Multichannel Kondo Effects}},
  journal       = {Phys. Rev. Lett.},
  volume        = {127},
  number        = {22},
  pages         = {226801},
  year          = {2021},
  doi           = {10.1103/PhysRevLett.127.226801}
}

@article{ShimKS23,
  author        = {J. Shim and D. Kim and H.-S. Sim},
  title         = {{Hierarchical entanglement shells of multichannel Kondo clouds}},
  journal       = {Nat. Commun.},
  volume        = {14},
  number        = {1},
  pages         = {3521},
  year          = {2023},
  doi           = {10.1038/s41467-023-39234-6}
}

@article{Borzenets20,
  author        = {I. V. Borzenets and J. Shim and J. C. H. Chen and A. Ludwig and A. D. Wieck and S. Tarucha and H.-S. Sim and M. Yamamoto},
  title         = {{Observation of the Kondo screening cloud}},
  journal       = {Nature},
  volume        = {579},
  pages         = {210},
  year          = {2020},
  doi           = {10.1038/s41586-020-2058-6}
}

@article{LiOV23,
  author        = {G. Li and Y. Oreg and J. I. V\"ayrynen},
  title         = {{Multichannel Topological Kondo Effect}},
  journal       = {Phys. Rev. Lett.},
  volume        = {130},
  number        = {6},
  pages         = {066302},
  year          = {2023},
  doi           = {10.1103/PhysRevLett.130.066302}
}

@article{SenM24,
  author        = {S. Sen and A. K. Mitchell},
  title         = {{Many-Body Quantum Interference Route to the Two-Channel Kondo Effect: Inverse Design for Molecular Junctions and Quantum Dot Devices}},
  journal       = {Phys. Rev. Lett.},
  volume        = {133},
  number        = {7},
  pages         = {076501},
  year          = {2024},
  doi           = {10.1103/PhysRevLett.133.076501}
}

@article{LopesAS20,
  author        = {P. L. S. Lopes and I. Affleck and E. Sela},
  title         = {{Anyons in multichannel Kondo systems}},
  journal       = {Phys. Rev. B},
  volume        = {101},
  pages         = {085141},
  year          = {2020},
  doi           = {10.1103/PhysRevB.101.085141}
}

@article{Komijani20,
  author        = {Y. Komijani},
  title         = {{Isolating Kondo anyons for topological quantum computation}},
  journal       = {Phys. Rev. B},
  volume        = {101},
  pages         = {235131},
  year          = {2020},
  doi           = {10.1103/PhysRevB.101.235131}
}

@article{GabayHLAS22,
  author        = {D. Gabay and C. Han and P. L. S. Lopes and I. Affleck and E. Sela},
  title         = {{Multi-impurity chiral Kondo model: Correlation functions and anyon fusion rules}},
  journal       = {Phys. Rev. B},
  volume        = {105},
  number        = {3},
  pages         = {035151},
  year          = {2022},
  doi           = {10.1103/PhysRevB.105.035151}
}

@article{LotemSG22,
  author        = {M. Lotem and E. Sela and M. Goldstein},
  title         = {{Manipulating Non-Abelian Anyons in a Chiral Multichannel Kondo Model}},
  journal       = {Phys. Rev. Lett.},
  volume        = {129},
  number        = {22},
  pages         = {227703},
  year          = {2022},
  doi           = {10.1103/PhysRevLett.129.227703}
}

@book{GNT,
  author        = {A. O. Gogolin and A. A. Nersesyan and A. M. Tsvelik},
  title         = {{Bosonization and Strongly Correlated Systems}},
  publisher     = {Cambridge University Press},
  address       = {Cambridge},
  year          = {1998}
}

@article{KarkiM26b,
  author        = {D. B. Karki and A. K. Mitchell},
  title         = {{Emergent parafermions with tunable localization in a quantum circuit network}},
  journal       = {arXiv:2610.33815},
  eprint        = {2610.33815},
  archivePrefix = {arXiv},
  year          = {2026}
}

@article{SelaOPHLF19,
  author        = {E. Sela and Y. Oreg and S. Plugge and N. Hartman and S. L\"uscher and J. Folk},
  title         = {{Detecting the Universal Fractional Entropy of Majorana Zero Modes}},
  journal       = {Phys. Rev. Lett.},
  volume        = {123},
  number        = {14},
  pages         = {147702},
  year          = {2019},
  doi           = {10.1103/PhysRevLett.123.147702}
}

@article{HanEtAl22,
  author        = {C. Han and Z. Iftikhar and Y. Kleeorin and A. Anthore and F. Pierre and Y. Meir and A. K. Mitchell and E. Sela},
  title         = {{Fractional Entropy of Multichannel Kondo Systems from Conductance-Charge Relations}},
  journal       = {Phys. Rev. Lett.},
  volume        = {128},
  number        = {14},
  pages         = {146803},
  year          = {2022},
  doi           = {10.1103/PhysRevLett.128.146803}
}

@article{Child22,
  author        = {T. Child and O. Sheekey and S. L\"uscher and S. Fallahi and G. C. Gardner and M. Manfra and A. Mitchell and E. Sela and Y. Kleeorin and Y. Meir and J. Folk},
  title         = {{Entropy Measurement of a Strongly Coupled Quantum Dot}},
  journal       = {Phys. Rev. Lett.},
  volume        = {129},
  number        = {22},
  pages         = {227702},
  year          = {2022},
  doi           = {10.1103/PhysRevLett.129.227702}
}

@article{Piquard23,
  author        = {C. Piquard and P. Glidic and C. Han and A. Aassime and A. Cavanna and U. Gennser and Y. Meir and E. Sela and A. Anthore and F. Pierre},
  title         = {{Observing the universal screening of a Kondo impurity}},
  journal       = {Nat. Commun.},
  volume        = {14},
  number        = {1},
  pages         = {7263},
  year          = {2023},
  doi           = {10.1038/s41467-023-42857-4}
}

@article{Hartman18,
  author        = {N. Hartman and C. Olsen and S. L{\"u}scher and M. Samani and S. Fallahi and G. C. Gardner and M. Manfra and J. Folk},
  title         = {{Direct entropy measurement in a mesoscopic quantum system}},
  journal       = {Nat. Phys.},
  volume        = {14},
  pages         = {1083},
  year          = {2018},
  doi           = {10.1038/s41567-018-0250-5}
}

@article{Kleeorin19,
  author        = {Y. Kleeorin and H. Thierschmann and H. Buhmann and A. Georges and L. W. Molenkamp and Y. Meir},
  title         = {{How to measure the entropy of a mesoscopic system via thermoelectric transport}},
  journal       = {Nat. Commun.},
  volume        = {10},
  pages         = {5801},
  year          = {2019},
  doi           = {10.1038/s41467-019-13630-3}
}

@article{Child22b,
  author        = {T. Child and O. Sheekey and S. L{\"u}scher and S. Fallahi and G. C. Gardner and M. Manfra and J. Folk},
  title         = {{A Robust Protocol for Entropy Measurement in Mesoscopic Circuits}},
  journal       = {Entropy},
  volume        = {24},
  pages         = {417},
  year          = {2022},
  doi           = {10.3390/e24030417}
}

@article{Drayne26,
  author        = {J. Drayne and S. L{\"u}scher and W. Grant and V. Movahed and T. Child and S. Fallahi and G. C. Gardner and M. J. Manfra and Y. Kleeorin and Y. Meir and J. Folk},
  title         = {{Entropic signatures of the single-impurity Kondo state}},
  journal       = {arXiv:2607.27502},
  eprint        = {2607.27502},
  archivePrefix = {arXiv},
  year          = {2026}
}

@article{Sheekey26,
  author        = {O. Sheekey and T. Child and E. Cornick and S. Fallahi and G. C. Gardner and M. J. Manfra and E. Sela and Y. Kleeorin and Y. Meir and S. L{\"u}scher and J. Folk},
  title         = {{Remote entropy measurement in coupled quantum dots}},
  journal       = {arXiv:2605.03876},
  eprint        = {2605.03876},
  archivePrefix = {arXiv},
  year          = {2026}
}

@article{Piquard26,
  author        = {C. Piquard and A. Veillon and Y. Sato and F. Zanichelli and A. Aassime and A. Cavanna and U. Gennser and A. K. Mitchell and A. Anthore and F. Pierre},
  title         = {{Experimental Evidence of Fractional Entropy in Critical Kondo Systems}},
  journal       = {arXiv:2605.00669},
  eprint        = {2605.00669},
  archivePrefix = {arXiv},
  year          = {2026}
}

@article{PekolaKarimi21,
  author        = {J. P. Pekola and B. Karimi},
  title         = {{Colloquium: Quantum heat transport in condensed matter systems}},
  journal       = {Rev. Mod. Phys.},
  volume        = {93},
  pages         = {041001},
  year          = {2021},
  doi           = {10.1103/RevModPhys.93.041001}
}

@article{Anderson67,
  author        = {P. W. Anderson},
  title         = {{Infrared Catastrophe in Fermi Gases with Local Scattering Potentials}},
  journal       = {Phys. Rev. Lett.},
  volume        = {18},
  number        = {24},
  pages         = {1049},
  year          = {1967},
  doi           = {10.1103/PhysRevLett.18.1049}
}

@article{Mahan67,
  author        = {G. D. Mahan},
  title         = {{Excitons in Metals: Infinite Hole Mass}},
  journal       = {Phys. Rev.},
  volume        = {163},
  number        = {3},
  pages         = {612},
  year          = {1967},
  doi           = {10.1103/PhysRev.163.612}
}

@article{CutlerMott69,
  author        = {M. Cutler and N. F. Mott},
  title         = {{Observation of Anderson Localization in an Electron Gas}},
  journal       = {Phys. Rev.},
  volume        = {181},
  number        = {3},
  pages         = {1336},
  year          = {1969},
  doi           = {10.1103/PhysRev.181.1336}
}

@book{MottJones36,
  author        = {N. F. Mott and H. Jones},
  title         = {{The Theory of the Properties of Metals and Alloys}},
  publisher     = {Oxford University Press},
  address       = {Oxford},
  year          = {1936}
}

@article{Kiselev23,
  author        = {M. N. Kiselev},
  title         = {{Generalized Wiedemann-Franz law in a two-site charge Kondo circuit: Lorenz ratio as a manifestation of the orthogonality catastrophe}},
  journal       = {Phys. Rev. B},
  volume        = {108},
  number        = {8},
  pages         = {L081108},
  year          = {2023},
  doi           = {10.1103/PhysRevB.108.L081108}
}

@article{vanDalum20,
  author        = {G. A. R. van Dalum and A. K. Mitchell and L. Fritz},
  title         = {{Wiedemann-Franz law in a non-Fermi liquid and Majorana central charge: Thermoelectric transport in a two-channel Kondo system}},
  journal       = {Phys. Rev. B},
  volume        = {102},
  number        = {4},
  pages         = {041111},
  year          = {2020},
  doi           = {10.1103/PhysRevB.102.041111}
}

@article{PK26,
  author        = {A. I. Pavlov and M. N. Kiselev},
  title         = {{Universal Relations between Thermoelectrics and Noise in Mesoscopic Transport across a Tunnel Junction}},
  journal       = {Phys. Rev. Lett.},
  volume        = {136},
  number        = {4},
  pages         = {046301},
  year          = {2026},
  doi           = {10.1103/h5ty-45rf}
}

@article{MravljeGeorges16,
  author        = {J. Mravlje and A. Georges},
  title         = {{Thermopower and Entropy: Lessons from Sr$_2$RuO$_4$}},
  journal       = {Phys. Rev. Lett.},
  volume        = {117},
  pages         = {036401},
  year          = {2016},
  doi           = {10.1103/PhysRevLett.117.036401}
}

@article{Kruchkov20,
  author        = {A. Kruchkov and A. A. Patel and P. Kim and S. Sachdev},
  title         = {{Thermoelectric power of Sachdev-Ye-Kitaev islands: Probing Bekenstein-Hawking entropy in quantum matter experiments}},
  journal       = {Phys. Rev. B},
  volume        = {101},
  pages         = {205148},
  year          = {2020},
  doi           = {10.1103/PhysRevB.101.205148}
}

@article{Lumbroso18,
  author        = {O. S. Lumbroso and L. Simine and A. Nitzan and D. Segal and O. Tal},
  title         = {{Electronic noise due to temperature differences in atomic-scale junctions}},
  journal       = {Nature},
  volume        = {562},
  number        = {7726},
  pages         = {240},
  year          = {2018},
  doi           = {10.1038/s41586-018-0592-2}
}

@article{Sivre19,
  author        = {E. Sivre and H. Duprez and A. Anthore and A. Aassime and F. D. Parmentier and A. Cavanna and A. Ouerghi and U. Gennser and F. Pierre},
  title         = {{Electronic heat flow and thermal shot noise in quantum circuits}},
  journal       = {Nat. Commun.},
  volume        = {10},
  number        = {1},
  pages         = {5638},
  year          = {2019},
  doi           = {10.1038/s41467-019-13566-8}
}

@article{Larocque20,
  author        = {S. Larocque and E. Pinsolle and C. Lupien and B. Reulet},
  title         = {{Shot Noise of a Temperature-Biased Tunnel Junction}},
  journal       = {Phys. Rev. Lett.},
  volume        = {125},
  number        = {10},
  pages         = {106801},
  year          = {2020},
  doi           = {10.1103/PhysRevLett.125.106801}
}

@article{Rech20,
  author        = {J. Rech and T. Jonckheere and B. Gr\'emaud and T. Martin},
  title         = {{Negative Delta- T Noise in the Fractional Quantum Hall Effect}},
  journal       = {Phys. Rev. Lett.},
  volume        = {125},
  number        = {8},
  pages         = {086801},
  year          = {2020},
  doi           = {10.1103/PhysRevLett.125.086801}
}

@article{Rebora22,
  author        = {G. Rebora and J. Rech and D. Ferraro and T. Jonckheere and T. Martin and M. Sassetti},
  title         = {{Delta- T noise for fractional quantum Hall states at different filling factor}},
  journal       = {Phys. Rev. Research},
  volume        = {4},
  number        = {4},
  pages         = {043191},
  year          = {2022},
  doi           = {10.1103/PhysRevResearch.4.043191}
}

@article{Zhang22,
  author        = {G. Zhang and I. V. Gornyi and C. Sp\"anslatt},
  title         = {{Delta- T noise for weak tunneling in one-dimensional systems: Interactions versus quantum statistics}},
  journal       = {Phys. Rev. B},
  volume        = {105},
  number        = {19},
  pages         = {195423},
  year          = {2022},
  doi           = {10.1103/PhysRevB.105.195423}
}

@article{Popoff22,
  author        = {A. Popoff and J. Rech and T. Jonckheere and L. Raymond and B. Gr\'emaud and S. Malherbe and T. Martin},
  title         = {{Scattering theory of non-equilibrium noise and delta T current fluctuations through a quantum dot}},
  journal       = {J. Phys.: Condens. Matter},
  volume        = {34},
  number        = {18},
  pages         = {185301},
  year          = {2022},
  doi           = {10.1088/1361-648x/ac5200}
}

@article{Hasegawa21,
  author        = {M. Hasegawa and K. Saito},
  title         = {{Delta- T noise in the Kondo regime}},
  journal       = {Phys. Rev. B},
  volume        = {103},
  number        = {4},
  pages         = {045409},
  year          = {2021},
  doi           = {10.1103/PhysRevB.103.045409}
}

@article{Iyer23,
  author        = {K. Iyer and J. Rech and T. Jonckheere and L. Raymond and B. Gr\'emaud and T. Martin},
  title         = {{Colored delta- T noise in fractional quantum Hall liquids}},
  journal       = {Phys. Rev. B},
  volume        = {108},
  number        = {24},
  pages         = {245427},
  year          = {2023},
  doi           = {10.1103/PhysRevB.108.245427}
}

@article{Acciai25,
  author        = {M. Acciai and G. Zhang and C. Sp\"anslatt},
  title         = {{Role of scaling dimensions in generalized noises in fractional quantum Hall tunneling due to a temperature bias}},
  journal       = {SciPost Phys.},
  volume        = {18},
  number        = {2},
  pages         = {058},
  year          = {2025},
  doi           = {10.21468/scipostphys.18.2.058}
}

@article{NK26CiP,
  author        = {T. K. T. Nguyen and H. Q. Nguyen and T. A. Chu and M. N. Kiselev},
  title         = {{Interaction-induced noise enhancement in a single-channel charge Kondo circuit}},
  journal       = {Commun. Phys. (Vietnam)},
  volume        = {36},
  number        = {4},
  pages         = {353},
  year          = {2026},
  doi           = {10.15625/0868-3166/24651}
}

@article{MatveevAndreev02,
  author        = {K. A. Matveev and A. V. Andreev},
  title         = {{Thermopower of a single-electron transistor in the regime of strong inelastic cotunneling}},
  journal       = {Phys. Rev. B},
  volume        = {66},
  pages         = {045301},
  year          = {2002},
  doi           = {10.1103/PhysRevB.66.045301}
}

@article{NRMK26,
  author        = {T. K. T. Nguyen and J. Rech and T. Martin and M. N. Kiselev},
  title         = {{Noises in a two-channel charge Kondo model}},
  journal       = {Phys. Rev. B},
  volume        = {113},
  number        = {7},
  pages         = {075430},
  year          = {2026},
  doi           = {10.1103/d25p-7jjq}
}

@article{LeHur01,
  author        = {K. Le Hur},
  title         = {{Zeeman smearing of the Coulomb blockade}},
  journal       = {Phys. Rev. B},
  volume        = {64},
  number        = {16},
  pages         = {161302},
  year          = {2001},
  doi           = {10.1103/PhysRevB.64.161302}
}

@article{YiKane98,
  author        = {H. Yi and C. L. Kane},
  title         = {{Quantum Brownian motion in a periodic potential and the multichannel Kondo problem}},
  journal       = {Phys. Rev. B},
  volume        = {57},
  number        = {10},
  pages         = {R5579},
  year          = {1998},
  doi           = {10.1103/PhysRevB.57.R5579}
}

@book{Thierry,
  author        = {T. Giamarchi},
  title         = {{Quantum Physics in One Dimension}},
  publisher     = {Oxford University Press},
  address       = {Oxford},
  year          = {2004},
  doi           = {10.1093/acprof:oso/9780198525004.001.0001}
}

@article{Onsager31a,
  author        = {L. Onsager},
  title         = {{Reciprocal Relations in Irreversible Processes. I.}},
  journal       = {Phys. Rev.},
  volume        = {37},
  pages         = {405},
  year          = {1931},
  doi           = {10.1103/PhysRev.37.405}
}

@article{Onsager31b,
  author        = {L. Onsager},
  title         = {{Reciprocal Relations in Irreversible Processes. II.}},
  journal       = {Phys. Rev.},
  volume        = {38},
  pages         = {2265},
  year          = {1931},
  doi           = {10.1103/PhysRev.38.2265}
}

@book{Abramovitz,
  author        = {M. Abramowitz and I. A. Stegun},
  title         = {{Handbook of Mathematical Functions with Formulas, Graphs, and Mathematical Tables}},
  publisher     = {Dover Publications},
  address       = {New York},
  year          = {1965}
}

@book{Gradstein,
  author        = {I. S. Gradshteyn and I. M. Ryzhik},
  title         = {{Table of Integrals, Series, and Products}},
  edition       = {7th},
  note          = {Translated from the Russian; translation edited and with a preface by A. Jeffrey and D. Zwillinger},
  publisher     = {Academic Press},
  address       = {Amsterdam},
  year          = {2007}
}

@article{Aristov07,
  author        = {D. N. Aristov},
  title         = {{Luttinger liquids with curvature: Density correlations and Coulomb drag effect}},
  journal       = {Phys. Rev. B},
  volume        = {76},
  number        = {8},
  pages         = {085327},
  year          = {2007},
  doi           = {10.1103/PhysRevB.76.085327}
}

@article{Anderson61,
  author        = {P. W. Anderson},
  title         = {{Localized Magnetic States in Metals}},
  journal       = {Phys. Rev.},
  volume        = {124},
  number        = {1},
  pages         = {41},
  year          = {1961},
  doi           = {10.1103/PhysRev.124.41}
}

@article{StoneLee85,
  author        = {A. D. Stone and P. A. Lee},
  title         = {{Effect of Inelastic Processes on Resonant Tunneling in One Dimension}},
  journal       = {Phys. Rev. Lett.},
  volume        = {54},
  number        = {11},
  pages         = {1196},
  year          = {1985},
  doi           = {10.1103/PhysRevLett.54.1196}
}

@article{Buttiker88,
  author        = {M. B\"uttiker},
  title         = {{Coherent and sequential tunneling in series barriers}},
  journal       = {IBM J. Res. Dev.},
  volume        = {32},
  number        = {1},
  pages         = {63},
  year          = {1988},
  doi           = {10.1147/rd.321.0063}
}

@article{MeirWingreen92,
  author        = {Y. Meir and N. S. Wingreen},
  title         = {{Landauer formula for the current through an interacting electron region}},
  journal       = {Phys. Rev. Lett.},
  volume        = {68},
  number        = {16},
  pages         = {2512},
  year          = {1992},
  doi           = {10.1103/PhysRevLett.68.2512}
}

@article{JauhoWM94,
  author        = {A.-P. Jauho and N. S. Wingreen and Y. Meir},
  title         = {{Time-dependent transport in interacting and noninteracting resonant-tunneling systems}},
  journal       = {Phys. Rev. B},
  volume        = {50},
  number        = {8},
  pages         = {5528},
  year          = {1994},
  doi           = {10.1103/PhysRevB.50.5528}
}

@article{BlanterButtiker00,
  author        = {Ya. M. Blanter and M. B\"uttiker},
  title         = {{Shot noise in mesoscopic conductors}},
  journal       = {Phys. Rep.},
  volume        = {336},
  number        = {1-2},
  pages         = {1},
  year          = {2000},
  doi           = {10.1016/s0370-1573(99)00123-4}
}

@article{WiegmannFinkelstein78,
  author        = {P. B. Wiegmann and A. M. Finkel'shtein},
  title         = {{Resonant-level model in the Kondo problem}},
  journal       = {Sov. Phys. JETP},
  volume        = {48},
  pages         = {102},
  year          = {1978}
}

@article{Schlottmann80,
  author        = {P. Schlottmann},
  title         = {{Simple spinless mixed-valence model. I. Coherent-hybridization states versus virtual-bound states}},
  journal       = {Phys. Rev. B},
  volume        = {22},
  number        = {2},
  pages         = {613},
  year          = {1980},
  doi           = {10.1103/PhysRevB.22.613}
}

@article{MehtaAndrei06,
  author        = {P. Mehta and N. Andrei},
  title         = {{Nonequilibrium Transport in Quantum Impurity Models: The Bethe Ansatz for Open Systems}},
  journal       = {Phys. Rev. Lett.},
  volume        = {96},
  number        = {21},
  pages         = {216802},
  year          = {2006},
  doi           = {10.1103/PhysRevLett.96.216802}
}

@article{Doyon07,
  author        = {B. Doyon},
  title         = {{New Method for Studying Steady States in Quantum Impurity Problems: The Interacting Resonant Level Model}},
  journal       = {Phys. Rev. Lett.},
  volume        = {99},
  number        = {7},
  pages         = {076806},
  year          = {2007},
  doi           = {10.1103/PhysRevLett.99.076806}
}

@article{BordaVZ07,
  author        = {L. Borda and K. Vlad\'ar and A. Zawadowski},
  title         = {{Theory of a resonant level coupled to several conduction-electron channels in equilibrium and out of equilibrium}},
  journal       = {Phys. Rev. B},
  volume        = {75},
  number        = {12},
  pages         = {125107},
  year          = {2007},
  doi           = {10.1103/PhysRevB.75.125107}
}

@article{BoulatSS08,
  author        = {E. Boulat and H. Saleur and P. Schmitteckert},
  title         = {{Twofold Advance in the Theoretical Understanding of Far-From-Equilibrium Properties of Interacting Nanostructures}},
  journal       = {Phys. Rev. Lett.},
  volume        = {101},
  number        = {14},
  pages         = {140601},
  year          = {2008},
  doi           = {10.1103/PhysRevLett.101.140601}
}

@article{KarraschPBM10,
  author        = {C. Karrasch and M. Pletyukhov and L. Borda and V. Meden},
  title         = {{Functional renormalization group study of the interacting resonant level model in and out of equilibrium}},
  journal       = {Phys. Rev. B},
  volume        = {81},
  number        = {12},
  pages         = {125122},
  year          = {2010},
  doi           = {10.1103/PhysRevB.81.125122}
}

@article{KennesMeden13,
  author        = {D. M. Kennes and V. Meden},
  title         = {{Interacting resonant-level model in nonequilibrium: Finite-temperature effects}},
  journal       = {Phys. Rev. B},
  volume        = {87},
  number        = {7},
  pages         = {075130},
  year          = {2013},
  doi           = {10.1103/PhysRevB.87.075130}
}

@article{FretonBoulat14,
  author        = {L. Freton and E. Boulat},
  title         = {{Out-of-Equilibrium Properties and Nonlinear Effects for Interacting Quantum Impurity Systems in the Strong-Coupling Regime}},
  journal       = {Phys. Rev. Lett.},
  volume        = {112},
  number        = {21},
  pages         = {216802},
  year          = {2014},
  doi           = {10.1103/PhysRevLett.112.216802}
}

@article{MahanSofo96,
  author        = {G. D. Mahan and J. O. Sofo},
  title         = {{The best thermoelectric.}},
  journal       = {Proc. Natl. Acad. Sci. USA},
  volume        = {93},
  number        = {15},
  pages         = {7436},
  year          = {1996},
  doi           = {10.1073/pnas.93.15.7436}
}

@article{EspositoLVdB09,
  author        = {M. Esposito and K. Lindenberg and C. Van den Broeck},
  title         = {{Thermoelectric efficiency at maximum power in a quantum dot}},
  journal       = {Europhys. Lett.},
  volume        = {85},
  number        = {6},
  pages         = {60010},
  year          = {2009},
  doi           = {10.1209/0295-5075/85/60010}
}

@incollection{Martin05,
  author        = {T. Martin},
  title         = {{Noise in mesoscopic physics}},
  booktitle     = {{Nanophysics: Coherence and Transport, Les Houches Session LXXXI}},
  editor        = {H. Bouchiat and Y. Gefen and S. Gu{\'e}ron and G. Montambaux and J. Dalibard},
  publisher     = {Elsevier},
  address       = {Amsterdam},
  pages         = {283--359},
  year          = {2005},
  doi           = {10.1016/S0924-8099(05)80047-2}
}

@article{Yamauchi11,
  author        = {Y. Yamauchi and K. Sekiguchi and K. Chida and T. Arakawa and S. Nakamura and K. Kobayashi and T. Ono and T. Fujii and R. Sakano},
  title         = {{Evolution of the Kondo Effect in a Quantum Dot Probed by Shot Noise}},
  journal       = {Phys. Rev. Lett.},
  volume        = {106},
  pages         = {176601},
  year          = {2011},
  doi           = {10.1103/PhysRevLett.106.176601}
}

@article{Mora09,
  author        = {C. Mora and P. Vitushinsky and X. Leyronas and A. A. Clerk and K. Le Hur},
  title         = {{Theory of nonequilibrium transport in the SU(N) Kondo regime}},
  journal       = {Phys. Rev. B},
  volume        = {80},
  pages         = {155322},
  year          = {2009},
  doi           = {10.1103/PhysRevB.80.155322}
}

@article{Mora15,
  author        = {C. Mora and C. P. Moca and J. von Delft and G. Zar{\'a}nd},
  title         = {{Fermi-liquid theory for the single-impurity Anderson model}},
  journal       = {Phys. Rev. B},
  volume        = {92},
  pages         = {075120},
  year          = {2015},
  doi           = {10.1103/PhysRevB.92.075120}
}

@article{Schiller22,
  author        = {N. Schiller and Y. Oreg and K. Snizhko},
  title         = {{Extracting the scaling dimension of quantum Hall quasiparticles from current correlations}},
  journal       = {Phys. Rev. B},
  volume        = {105},
  number        = {16},
  pages         = {165150},
  year          = {2022},
  doi           = {10.1103/PhysRevB.105.165150}
}

@article{Ebisu22,
  author        = {H. Ebisu and N. Schiller and Y. Oreg},
  title         = {{Fluctuations in Heat Current and Scaling Dimension}},
  journal       = {Phys. Rev. Lett.},
  volume        = {128},
  number        = {21},
  pages         = {215901},
  year          = {2022},
  doi           = {10.1103/PhysRevLett.128.215901}
}

@article{Sanchez13,
  author        = {R. S\'anchez and B. Sothmann and A. N. Jordan and M. B\"uttiker},
  title         = {{Correlations of heat and charge currents in quantum-dot thermoelectric engines}},
  journal       = {New J. Phys.},
  volume        = {15},
  number        = {12},
  pages         = {125001},
  year          = {2013},
  doi           = {10.1088/1367-2630/15/12/125001}
}

@article{CrepieuxMichelini14,
  author        = {A. Cr\'epieux and F. Michelini},
  title         = {{Mixed, charge and heat noises in thermoelectric nanosystems}},
  journal       = {J. Phys.: Condens. Matter},
  volume        = {27},
  number        = {1},
  pages         = {015302},
  year          = {2014},
  doi           = {10.1088/0953-8984/27/1/015302}
}

@article{Eymeoud16,
  author        = {P. Eymeoud and A. Cr\'epieux},
  title         = {{Mixed electrical-heat noise spectrum in a quantum dot}},
  journal       = {Phys. Rev. B},
  volume        = {94},
  number        = {20},
  pages         = {205416},
  year          = {2016},
  doi           = {10.1103/PhysRevB.94.205416}
}

@article{SlobodeniukLS13,
  author        = {A. O. Slobodeniuk and I. P. Levkivskyi and E. V. Sukhorukov},
  title         = {{Equilibration of quantum Hall edge states by an Ohmic contact}},
  journal       = {Phys. Rev. B},
  volume        = {88},
  number        = {16},
  pages         = {165307},
  year          = {2013},
  doi           = {10.1103/PhysRevB.88.165307}
}

@article{IdrisovLS18,
  author        = {E. G. Idrisov and I. P. Levkivskyi and E. V. Sukhorukov},
  title         = {{Dephasing in a Mach-Zehnder Interferometer by an Ohmic Contact}},
  journal       = {Phys. Rev. Lett.},
  volume        = {121},
  number        = {2},
  pages         = {026802},
  year          = {2018},
  doi           = {10.1103/PhysRevLett.121.026802}
}

@article{IdrisovLS22,
  author        = {E. G. Idrisov and I. P. Levkivskyi and E. V. Sukhorukov},
  title         = {{Thermal drag effect in quantum Hall circuits}},
  journal       = {Phys. Rev. B},
  volume        = {106},
  number        = {12},
  pages         = {L121405},
  year          = {2022},
  doi           = {10.1103/PhysRevB.106.l121405}
}

@article{StaeblerS23,
  author        = {F. St\"abler and E. Sukhorukov},
  title         = {{Nonlocal transport of heat in equilibrium drift-diffusion systems}},
  journal       = {Phys. Rev. B},
  volume        = {107},
  number        = {4},
  pages         = {045403},
  year          = {2023},
  doi           = {10.1103/PhysRevB.107.045403}
}

@article{Staebler23,
  author        = {F. St\"abler and E. Sukhorukov},
  title         = {{Mesoscopic heat multiplier and fractionalizer}},
  journal       = {Phys. Rev. B},
  volume        = {108},
  number        = {23},
  pages         = {235405},
  year          = {2023},
  doi           = {10.1103/PhysRevB.108.235405}
}

@article{SpanslattSSS24,
  author        = {C. Spaansl\"att and F. St\"abler and E. V. Sukhorukov and J. Splettstoesser},
  title         = {{Impact of potential and temperature fluctuations on charge and heat transport in quantum Hall edges in the heat Coulomb blockade regime}},
  journal       = {Phys. Rev. B},
  volume        = {110},
  number        = {7},
  pages         = {075431},
  year          = {2024},
  doi           = {10.1103/PhysRevB.110.075431}
}

@article{StaeblerGS25,
  author        = {F. St\"abler and A. Gadiaga and E. V. Sukhorukov},
  title         = {{Giant heat flux effect in nonchiral transmission lines}},
  journal       = {Phys. Rev. Research},
  volume        = {7},
  number        = {3},
  pages         = {033228},
  year          = {2025},
  doi           = {10.1103/vw6r-2xcr}
}

@article{MoraLeHur10,
  author        = {C. Mora and K. Le Hur},
  title         = {{Universal resistances of the quantum resistance--capacitance circuit}},
  journal       = {Nat. Phys.},
  volume        = {6},
  number        = {9},
  pages         = {697},
  year          = {2010},
  doi           = {10.1038/nphys1690}
}

@article{Duprez21,
  author        = {H. Duprez and F. Pierre and E. Sivre and A. Aassime and F. D. Parmentier and A. Cavanna and A. Ouerghi and U. Gennser and I. Safi and C. Mora and A. Anthore},
  title         = {{Dynamical Coulomb blockade under a temperature bias}},
  journal       = {Phys. Rev. Research},
  volume        = {3},
  number        = {2},
  pages         = {023122},
  year          = {2021},
  doi           = {10.1103/PhysRevResearch.3.023122}
}

@article{Morel22,
  author        = {T. Morel and J.-Y. M. Lee and H.-S. Sim and C. Mora},
  title         = {{Fractionalization and anyonic statistics in the integer quantum Hall collider}},
  journal       = {Phys. Rev. B},
  volume        = {105},
  number        = {7},
  pages         = {075433},
  year          = {2022},
  doi           = {10.1103/PhysRevB.105.075433}
}

@article{VavilovStone05,
  author        = {M. G. Vavilov and A. D. Stone},
  title         = {{Failure of the Wiedemann-Franz law in mesoscopic conductors}},
  journal       = {Phys. Rev. B},
  volume        = {72},
  pages         = {205107},
  year          = {2005},
  doi           = {10.1103/PhysRevB.72.205107}
}

@article{Kubala08,
  author        = {B. Kubala and J. K{\"o}nig and J. Pekola},
  title         = {{Violation of the Wiedemann-Franz Law in a Single-Electron Transistor}},
  journal       = {Phys. Rev. Lett.},
  volume        = {100},
  pages         = {066801},
  year          = {2008},
  doi           = {10.1103/PhysRevLett.100.066801}
}

@article{Tanatar07,
  author        = {M. A. Tanatar and J. Paglione and C. Petrovic and L. Taillefer},
  title         = {{Anisotropic Violation of the Wiedemann-Franz Law at a Quantum Critical Point}},
  journal       = {Science},
  volume        = {316},
  pages         = {1320},
  year          = {2007},
  doi           = {10.1126/science.1140762}
}

@article{Dong13,
  author        = {J. K. Dong and Y. Tokiwa and S. L. Bud'ko and P. C. Canfield and P. Gegenwart},
  title         = {{Anomalous Reduction of the Lorenz Ratio at the Quantum Critical Point in YbAgGe}},
  journal       = {Phys. Rev. Lett.},
  volume        = {110},
  pages         = {176402},
  year          = {2013},
  doi           = {10.1103/PhysRevLett.110.176402}
}

@article{AleinerGlazman98,
  author        = {I. L. Aleiner and L. I. Glazman},
  title         = {{Mesoscopic charge quantization}},
  journal       = {Phys. Rev. B},
  volume        = {57},
  number        = {16},
  pages         = {9608},
  year          = {1998},
  doi           = {10.1103/PhysRevB.57.9608}
}

@article{PK26b,
  author        = {A. I. Pavlov and M. N. Kiselev},
  title         = {{Noise signatures of a charged Sachdev-Ye-Kitaev dot in mesoscopic transport}},
  journal       = {Phys. Rev. B},
  volume        = {113},
  pages         = {125148},
  year          = {2026},
  doi           = {10.1103/plh5-5plf}
}

@article{PK21,
  author        = {A. I. Pavlov and M. N. Kiselev},
  title         = {{Quantum thermal transport in the charged Sachdev-Ye-Kitaev model: Thermoelectric Coulomb blockade}},
  journal       = {Phys. Rev. B},
  volume        = {103},
  number        = {20},
  pages         = {L201107},
  year          = {2021},
  doi           = {10.1103/PhysRevB.103.l201107}
}

@article{Chowdhury22,
  author        = {D. Chowdhury and A. Georges and O. Parcollet and S. Sachdev},
  title         = {{Sachdev-Ye-Kitaev models and beyond: Window into non-Fermi liquids}},
  journal       = {Rev. Mod. Phys.},
  volume        = {94},
  pages         = {035004},
  year          = {2022},
  doi           = {10.1103/RevModPhys.94.035004}
}

@article{KitaevSuh18,
  author        = {A. Kitaev and S. J. Suh},
  title         = {{The soft mode in the Sachdev-Ye-Kitaev model and its gravity dual}},
  journal       = {J. High Energy Phys.},
  volume        = {05},
  number        = {5},
  pages         = {183},
  year          = {2018},
  doi           = {10.1007/JHEP05(2018)183}
}

@article{BerkoozMamroud25,
  author        = {M. Berkooz and O. Mamroud},
  title         = {{A cordial introduction to double scaled SYK}},
  journal       = {Rep. Prog. Phys.},
  volume        = {88},
  number        = {3},
  pages         = {036001},
  year          = {2025},
  doi           = {10.1088/1361-6633/ada889}
}

@book{ZlaticMonnier14,
  author        = {V. Zlati{\'c} and R. Monnier},
  title         = {{Modern Theory of Thermoelectricity}},
  publisher     = {Oxford University Press},
  address       = {Oxford},
  year          = {2014},
  doi           = {10.1093/acprof:oso/9780198705413.001.0001}
}

@article{BenentiCSW17,
  author        = {G. Benenti and G. Casati and K. Saito and R. S. Whitney},
  title         = {{Fundamental aspects of steady-state conversion of heat to work at the nanoscale}},
  journal       = {Phys. Rep.},
  volume        = {694},
  pages         = {1},
  year          = {2017},
  doi           = {10.1016/j.physrep.2017.05.008}
}

@article{TurekMatveev02,
  author        = {M. Turek and K. A. Matveev},
  title         = {{Cotunneling thermopower of single electron transistors}},
  journal       = {Phys. Rev. B},
  volume        = {65},
  number        = {11},
  pages         = {115332},
  year          = {2002},
  doi           = {10.1103/PhysRevB.65.115332}
}

@article{CostiZlatic10,
  author        = {T. A. Costi and V. Zlati\'c},
  title         = {{Thermoelectric transport through strongly correlated quantum dots}},
  journal       = {Phys. Rev. B},
  volume        = {81},
  number        = {23},
  pages         = {235127},
  year          = {2010},
  doi           = {10.1103/PhysRevB.81.235127}
}

@article{AffleckLPC92,
  author        = {I. Affleck and A. W. W. Ludwig and H.-B. Pang and D. L. Cox},
  title         = {{Relevance of anisotropy in the multichannel Kondo effect: Comparison of conformal field theory and numerical renormalization-group results}},
  journal       = {Phys. Rev. B},
  volume        = {45},
  pages         = {7918},
  year          = {1992},
  doi           = {10.1103/PhysRevB.45.7918}
}

@article{OregGG03,
  author        = {Y. Oreg and D. Goldhaber-Gordon},
  title         = {{Two-Channel Kondo Effect in a Modified Single Electron Transistor}},
  journal       = {Phys. Rev. Lett.},
  volume        = {90},
  pages         = {136602},
  year          = {2003},
  doi           = {10.1103/PhysRevLett.90.136602}
}

@article{MatveevLarkin92,
  author        = {K. A. Matveev and A. I. Larkin},
  title         = {{Interaction-induced threshold singularities in tunneling via localized levels}},
  journal       = {Phys. Rev. B},
  volume        = {46},
  pages         = {15337},
  year          = {1992},
  doi           = {10.1103/PhysRevB.46.15337}
}

@article{MeirGolub02,
  author        = {Y. Meir and A. Golub},
  title         = {{Shot Noise through a Quantum Dot in the Kondo Regime}},
  journal       = {Phys. Rev. Lett.},
  volume        = {88},
  pages         = {116802},
  year          = {2002},
  doi           = {10.1103/PhysRevLett.88.116802}
}

@article{SelaOvOK06,
  author        = {E. Sela and Y. Oreg and F. von Oppen and J. Koch},
  title         = {{Fractional Shot Noise in the Kondo Regime}},
  journal       = {Phys. Rev. Lett.},
  volume        = {97},
  pages         = {086601},
  year          = {2006},
  doi           = {10.1103/PhysRevLett.97.086601}
}

@article{GogolinKomnik06,
  author        = {A. O. Gogolin and A. Komnik},
  title         = {{Full Counting Statistics for the Kondo Dot in the Unitary Limit}},
  journal       = {Phys. Rev. Lett.},
  volume        = {97},
  pages         = {016602},
  year          = {2006},
  doi           = {10.1103/PhysRevLett.97.016602}
}

@article{Golub06,
  author        = {A. Golub},
  title         = {{Shot noise near the unitary limit of a Kondo quantum dot}},
  journal       = {Phys. Rev. B},
  volume        = {73},
  pages         = {233310},
  year          = {2006},
  doi           = {10.1103/PhysRevB.73.233310}
}

@article{VitushinskyCL08,
  author        = {P. Vitushinsky and A. A. Clerk and K. Le Hur},
  title         = {{Effects of Fermi Liquid Interactions on the Shot Noise of an SU(N) Kondo Quantum Dot}},
  journal       = {Phys. Rev. Lett.},
  volume        = {100},
  pages         = {036603},
  year          = {2008},
  doi           = {10.1103/PhysRevLett.100.036603}
}

@article{MoraLR08,
  author        = {C. Mora and X. Leyronas and N. Regnault},
  title         = {{Current Noise through a Kondo Quantum Dot in a SU(N) Fermi Liquid State}},
  journal       = {Phys. Rev. Lett.},
  volume        = {100},
  pages         = {036604},
  year          = {2008},
  doi           = {10.1103/PhysRevLett.100.036604}
}

@article{Zarchin08,
  author        = {O. Zarchin and M. Zaffalon and M. Heiblum and D. Mahalu and V. Umansky},
  title         = {{Two-electron bunching in transport through a quantum dot induced by Kondo correlations}},
  journal       = {Phys. Rev. B},
  volume        = {77},
  pages         = {241303},
  year          = {2008},
  doi           = {10.1103/PhysRevB.77.241303}
}

@article{Ferrier16,
  author        = {M. Ferrier and T. Arakawa and T. Hata and R. Fujiwara and R. Delagrange and R. Weil and R. Deblock and R. Sakano and A. Oguri and K. Kobayashi},
  title         = {{Universality of non-equilibrium fluctuations in strongly correlated quantum liquids}},
  journal       = {Nat. Phys.},
  volume        = {12},
  pages         = {230},
  year          = {2016},
  doi           = {10.1038/nphys3556}
}

@article{AleinerBG02,
  author        = {I. L. Aleiner and P. W. Brouwer and L. I. Glazman},
  title         = {{Quantum effects in Coulomb blockade}},
  journal       = {Phys. Rep.},
  volume        = {358},
  pages         = {309},
  year          = {2002},
  doi           = {10.1016/S0370-1573(01)00063-1}
}

@article{MatveevGB96a,
  author        = {K. A. Matveev and L. I. Glazman and H. U. Baranger},
  title         = {{Tunneling spectroscopy of quantum charge fluctuations in the Coulomb blockade}},
  journal       = {Phys. Rev. B},
  volume        = {53},
  pages         = {1034},
  year          = {1996},
  doi           = {10.1103/PhysRevB.53.1034}
}

@article{MatveevGB96b,
  author        = {K. A. Matveev and L. I. Glazman and H. U. Baranger},
  title         = {{Coulomb blockade of tunneling through a double quantum dot}},
  journal       = {Phys. Rev. B},
  volume        = {54},
  pages         = {5637},
  year          = {1996},
  doi           = {10.1103/PhysRevB.54.5637}
}

@article{PustilnikBGvD04,
  author        = {M. Pustilnik and L. Borda and L. I. Glazman and J. von Delft},
  title         = {{Quantum phase transition in a two-channel-Kondo quantum dot device}},
  journal       = {Phys. Rev. B},
  volume        = {69},
  pages         = {115316},
  year          = {2004},
  doi           = {10.1103/PhysRevB.69.115316}
}

@article{PustilnikG04,
  author        = {M. Pustilnik and L. I. Glazman},
  title         = {{Kondo effect in quantum dots}},
  journal       = {J. Phys.: Condens. Matter},
  volume        = {16},
  pages         = {R513},
  year          = {2004},
  doi           = {10.1088/0953-8984/16/16/R01}
}

@article{AleinerG96,
  author        = {I. L. Aleiner and L. I. Glazman},
  title         = {{Mesoscopic Fluctuations of Elastic Cotunneling}},
  journal       = {Phys. Rev. Lett.},
  volume        = {77},
  pages         = {2057},
  year          = {1996},
  doi           = {10.1103/PhysRevLett.77.2057}
}

@article{Molenkamp95,
  author        = {L. W. Molenkamp and K. Flensberg and M. Kemerink},
  title         = {{Scaling of the Coulomb Energy Due to Quantum Fluctuations in the Charge on a Quantum Dot}},
  journal       = {Phys. Rev. Lett.},
  volume        = {75},
  pages         = {4282},
  year          = {1995},
  doi           = {10.1103/PhysRevLett.75.4282}
}

@article{CronenwettMPM98,
  author        = {S. M. Cronenwett and S. M. Maurer and S. R. Patel and C. M. Marcus and C. I. Duru\"oz and J. S. Harris},
  title         = {{Mesoscopic Coulomb Blockade in One-Channel Quantum Dots}},
  journal       = {Phys. Rev. Lett.},
  volume        = {81},
  pages         = {5904},
  year          = {1998},
  doi           = {10.1103/PhysRevLett.81.5904}
}

@article{Berman99,
  author        = {D. Berman and N. B. Zhitenev and R. C. Ashoori and M. Shayegan},
  title         = {{Observation of Quantum Fluctuations of Charge on a Quantum Dot}},
  journal       = {Phys. Rev. Lett.},
  volume        = {82},
  pages         = {161},
  year          = {1999},
  doi           = {10.1103/PhysRevLett.82.161}
}

@article{Maurer99,
  author        = {S. M. Maurer and S. R. Patel and C. M. Marcus and C. I. Duru\"oz and J. S. Harris},
  title         = {{Coulomb Blockade Fluctuations in Strongly Coupled Quantum Dots}},
  journal       = {Phys. Rev. Lett.},
  volume        = {83},
  pages         = {1403},
  year          = {1999},
  doi           = {10.1103/PhysRevLett.83.1403}
}

@article{BrouwerLF05,
  author        = {P. W. Brouwer and A. Lamacraft and K. Flensberg},
  title         = {{Weak Coulomb Blockade Effect in Quantum Dots}},
  journal       = {Phys. Rev. Lett.},
  volume        = {94},
  pages         = {136801},
  year          = {2005},
  doi           = {10.1103/PhysRevLett.94.136801}
}

@article{BrouwerLF05b,
  author        = {P. W. Brouwer and A. Lamacraft and K. Flensberg},
  title         = {{Nonequilibrium theory of Coulomb blockade in open quantum dots}},
  journal       = {Phys. Rev. B},
  volume        = {72},
  pages         = {075316},
  year          = {2005},
  doi           = {10.1103/PhysRevB.72.075316}
}

@article{Amasha11,
  author        = {S. Amasha and I. G. Rau and M. Grobis and R. M. Potok and H. Shtrikman and D. Goldhaber-Gordon},
  title         = {{Coulomb Blockade in an Open Quantum Dot}},
  journal       = {Phys. Rev. Lett.},
  volume        = {107},
  pages         = {216804},
  year          = {2011},
  doi           = {10.1103/PhysRevLett.107.216804}
}

@article{Jezouin16,
  author        = {S. Jezouin and Z. Iftikhar and A. Anthore and F. D. Parmentier and U. Gennser and A. Cavanna and A. Ouerghi and I. P. Levkivskyi and E. Idrisov and E. V. Sukhorukov and L. I. Glazman and F. Pierre},
  title         = {{Controlling charge quantization with quantum fluctuations}},
  journal       = {Nature},
  volume        = {536},
  pages         = {58},
  year          = {2016},
  doi           = {10.1038/nature19072}
}

@article{PavKis2027a,
  author        = {Andrei I. Pavlov and Mikhail N. Kiselev},
  title         = {{Linear-response theory for general non-Fermi-liquid 
  noise through a tunnel junction}},
  journal       = {arXiv:},
  year          = {2027},
  eprint        = {},
  archivePrefix = {arXiv}
}

@article{PavKis2027b,
  author        = {Andrei I. Pavlov and Mikhail N. Kiselev},
  title         = {{Beyond linear response theory for general non-Fermi-liquid 
  noise through a tunnel junction}},
  journal       = {arXiv:},
  year          = {2027},
  eprint        = {},
  archivePrefix = {arXiv}
}

@article{Kis2027a,
  author        = {Mikhail N. Kiselev},
  title         = {{Effects of a finite-size tunneling area between chiral QPC 
  edges on mesoscopic Coulomb blockade conductance oscillations}},
  journal       = {arXiv:},
  year          = {2027},
  eprint        = {},
  archivePrefix = {arXiv}
}

@article{Nguyen2027a,
  author        = {{T. K. T. Nguyen, H. Q. Nguyen, T. A. Chu}},
  title         = {{Effects of electron–electron interactions on transport 
  at the weak link coupling two charge Kondo circuits}},
  journal       = {arXiv:},
  year          = {2027},
  eprint        = {},
  archivePrefix = {arXiv}
}

@article{Nguyen2027b,
  author        = {{T. K. T. Nguyen et al}},
  title         = {{Thermoelectric - Noise Universality in 
  Weakly Coupled Double Nanostructures}},
  journal       = {arXiv:},
  year          = {2027},
  eprint        = {},
  archivePrefix = {arXiv}
}

@article{KaneFisher92a,
  author        = {C. L. Kane and M. P. A. Fisher},
  title         = {{Transport in a one-channel Luttinger liquid}},
  journal       = {Phys. Rev. Lett.},
  volume        = {68},
  pages         = {1220},
  year          = {1992},
  doi           = {10.1103/PhysRevLett.68.1220}
}

@article{KaneFisher92b,
  author        = {C. L. Kane and M. P. A. Fisher},
  title         = {{Transmission through barriers and resonant tunneling in an interacting one-dimensional electron gas}},
  journal       = {Phys. Rev. B},
  volume        = {46},
  pages         = {15233},
  year          = {1992},
  doi           = {10.1103/PhysRevB.46.15233}
}

@article{KaneFisher92c,
  author        = {C. L. Kane and M. P. A. Fisher},
  title         = {{Resonant tunneling in an interacting one-dimensional electron gas}},
  journal       = {Phys. Rev. B},
  volume        = {46},
  pages         = {7268},
  year          = {1992},
  doi           = {10.1103/PhysRevB.46.7268}
}

@article{FurusakiNagaosa93,
  author        = {A. Furusaki and N. Nagaosa},
  title         = {{Single-barrier problem and Anderson localization in a one-dimensional interacting electron system}},
  journal       = {Phys. Rev. B},
  volume        = {47},
  pages         = {4631},
  year          = {1993},
  doi           = {10.1103/PhysRevB.47.4631}
}

@article{MatveevYG93,
  author        = {K. A. Matveev and D. Yue and L. I. Glazman},
  title         = {{Tunneling in one-dimensional non-Luttinger electron liquid}},
  journal       = {Phys. Rev. Lett.},
  volume        = {71},
  pages         = {3351},
  year          = {1993},
  doi           = {10.1103/PhysRevLett.71.3351}
}

@article{YueGM94,
  author        = {D. Yue and L. I. Glazman and K. A. Matveev},
  title         = {{Conduction of a weakly interacting one-dimensional electron gas through a single barrier}},
  journal       = {Phys. Rev. B},
  volume        = {49},
  pages         = {1966},
  year          = {1994},
  doi           = {10.1103/PhysRevB.49.1966}
}

@article{FendleyLS95a,
  author        = {P. Fendley and A. W. W. Ludwig and H. Saleur},
  title         = {{Exact Conductance through Point Contacts in the $\nu=1/3$ Fractional Quantum Hall Effect}},
  journal       = {Phys. Rev. Lett.},
  volume        = {74},
  pages         = {3005},
  year          = {1995},
  doi           = {10.1103/PhysRevLett.74.3005}
}

@article{FendleyLS95b,
  author        = {P. Fendley and A. W. W. Ludwig and H. Saleur},
  title         = {{Exact nonequilibrium transport through point contacts in quantum wires and fractional quantum Hall devices}},
  journal       = {Phys. Rev. B},
  volume        = {52},
  pages         = {8934},
  year          = {1995},
  doi           = {10.1103/PhysRevB.52.8934}
}

@article{KaneFisher94,
  author        = {C. L. Kane and M. P. A. Fisher},
  title         = {{Nonequilibrium noise and fractional charge in the quantum Hall effect}},
  journal       = {Phys. Rev. Lett.},
  volume        = {72},
  pages         = {724},
  year          = {1994},
  doi           = {10.1103/PhysRevLett.72.724}
}

@article{GlazmanLKS88,
  author        = {L. I. Glazman and G. B. Lesovik and D. E. Khmel'nitskii and R. I. Shekhter},
  title         = {{Reflectionless quantum transport and fundamental ballistic-resistance steps in microscopic constrictions}},
  journal       = {JETP Lett.},
  volume        = {48},
  pages         = {238},
  year          = {1988}
}

@article{GlazmanHL99,
  author        = {L. I. Glazman and F. W. J. Hekking and A. I. Larkin},
  title         = {{Spin-Charge Separation and the Kondo Effect in an Open Quantum Dot}},
  journal       = {Phys. Rev. Lett.},
  volume        = {83},
  pages         = {1830},
  year          = {1999},
  doi           = {10.1103/PhysRevLett.83.1830}
}

@article{FazioHK98,
  author        = {R. Fazio and F. W. J. Hekking and D. E. Khmelnitskii},
  title         = {{Anomalous Thermal Transport in Quantum Wires}},
  journal       = {Phys. Rev. Lett.},
  volume        = {80},
  pages         = {5611},
  year          = {1998},
  doi           = {10.1103/PhysRevLett.80.5611}
}

@article{ErdmanMBBFT17,
  author        = {P. A. Erdman and F. Mazza and R. Bosisio and G. Benenti and R. Fazio and F. Taddei},
  title         = {{Thermoelectric properties of an interacting quantum dot based heat engine}},
  journal       = {Phys. Rev. B},
  volume        = {95},
  pages         = {245432},
  year          = {2017},
  doi           = {10.1103/PhysRevB.95.245432}
}

@article{BhandariCEFT18,
  author        = {B. Bhandari and G. Chiriac\`o and P. A. Erdman and R. Fazio and F. Taddei},
  title         = {{Thermal drag in electronic conductors}},
  journal       = {Phys. Rev. B},
  volume        = {98},
  pages         = {035415},
  year          = {2018},
  doi           = {10.1103/PhysRevB.98.035415}
}

@article{AligiaPDAR20,
  author        = {A. A. Aligia and D. P\'erez Daroca and L. Arrachea and P. Roura-Bas},
  title         = {{Heat current across a capacitively coupled double quantum dot}},
  journal       = {Phys. Rev. B},
  volume        = {101},
  pages         = {075417},
  year          = {2020},
  doi           = {10.1103/PhysRevB.101.075417}
}

@article{RouraBasAF18a,
  author        = {P. Roura-Bas and L. Arrachea and E. Fradkin},
  title         = {{Enhanced thermoelectric response in the fractional quantum Hall effect}},
  journal       = {Phys. Rev. B},
  volume        = {97},
  pages         = {081104},
  year          = {2018},
  doi           = {10.1103/PhysRevB.97.081104}
}

@article{RouraBasAF18b,
  author        = {P. Roura-Bas and L. Arrachea and E. Fradkin},
  title         = {{Helical spin thermoelectrics controlled by a side-coupled magnetic quantum dot in the quantum spin Hall state}},
  journal       = {Phys. Rev. B},
  volume        = {98},
  pages         = {195429},
  year          = {2018},
  doi           = {10.1103/PhysRevB.98.195429}
}

@article{AitaANF13,
  author        = {H. Aita and L. Arrachea and C. Na\'on and E. Fradkin},
  title         = {{Heat transport through quantum Hall edge states: Tunneling versus capacitive coupling to reservoirs}},
  journal       = {Phys. Rev. B},
  volume        = {88},
  pages         = {085122},
  year          = {2013},
  doi           = {10.1103/PhysRevB.88.085122}
}

@article{ArracheaFradkin11,
  author        = {L. Arrachea and E. Fradkin},
  title         = {{Chiral heat transport in driven quantum Hall and quantum spin Hall edge states}},
  journal       = {Phys. Rev. B},
  volume        = {84},
  pages         = {235436},
  year          = {2011},
  doi           = {10.1103/PhysRevB.84.235436}
}

@article{GrestaRA19,
  author        = {D. Gresta and M. Real and L. Arrachea},
  title         = {{Optimal Thermoelectricity with Quantum Spin Hall Edge States}},
  journal       = {Phys. Rev. Lett.},
  volume        = {123},
  pages         = {186801},
  year          = {2019},
  doi           = {10.1103/PhysRevLett.123.186801}
}

@article{GruneiroAYA23,
  author        = {L. Gru\~neiro and M. Alvarado and A. Levy Yeyati and L. Arrachea},
  title         = {{Transport features of a topological superconducting nanowire with a quantum dot: Conductance and noise}},
  journal       = {Phys. Rev. B},
  volume        = {108},
  pages         = {045418},
  year          = {2023},
  doi           = {10.1103/PhysRevB.108.045418}
}

@article{CasoAL12,
  author        = {A. Caso and L. Arrachea and G. S. Lozano},
  title         = {{Defining the effective temperature of a quantum driven system from current-current correlation functions}},
  journal       = {Eur. Phys. J. B},
  volume        = {85},
  pages         = {266},
  year          = {2012},
  doi           = {10.1140/epjb/e2012-30303-0}
}

@article{CamjayiA12,
  author        = {A. Camjayi and L. Arrachea},
  title         = {{Conductance of a quantum dot in the Kondo regime connected to dirty wires}},
  journal       = {Phys. Rev. B},
  volume        = {86},
  pages         = {235143},
  year          = {2012},
  doi           = {10.1103/PhysRevB.86.235143}
}

@article{CamjayiA13,
  author        = {A. Camjayi and L. Arrachea},
  title         = {{Mesoscopic features in the transport properties of a Kondo-correlated quantum dot in a magnetic field}},
  journal       = {J. Phys.: Condens. Matter},
  volume        = {26},
  pages         = {035602},
  year          = {2014},
  doi           = {10.1088/0953-8984/26/3/035602}
}

@article{ArracheaNS08,
  author        = {L. Arrachea and C. Na\'on and M. Salvay},
  title         = {{Voltage profile and four-terminal resistance of an interacting quantum wire}},
  journal       = {Phys. Rev. B},
  volume        = {77},
  pages         = {233105},
  year          = {2008},
  doi           = {10.1103/PhysRevB.77.233105}
}

@article{ArracheaBBLLY25,
  author        = {L. Arrachea and A. Braggio and P. Burset and E. J. H. Lee and A. Levy Yeyati and R. S\'anchez},
  title         = {{Thermoelectric Processes of Quantum Normal-Superconductor Interfaces}},
  journal       = {Ann. Phys. (Berlin)},
  volume        = {537},
  pages         = {e00197},
  year          = {2025},
  doi           = {10.1002/andp.202500197}
}

@article{Arrachea23,
  author        = {L. Arrachea},
  title         = {{Energy dynamics, heat production and heat--work conversion with qubits: toward the development of quantum machines}},
  journal       = {Rep. Prog. Phys.},
  volume        = {86},
  pages         = {036501},
  year          = {2023},
  doi           = {10.1088/1361-6633/acb06b}
}

@article{RealGRWT20,
  author        = {M. Real and D. Gresta and C. Reichl and J. Weis and A. Tonina and P. Giudici and L. Arrachea and W. Wegscheider and W. Dietsche},
  title         = {{Thermoelectricity in Quantum Hall Corbino Structures}},
  journal       = {Phys. Rev. Applied},
  volume        = {14},
  pages         = {034019},
  year          = {2020},
  doi           = {10.1103/PhysRevApplied.14.034019}
}

@article{KulikShekhter75,
  author        = {I. O. Kulik and R. I. Shekhter},
  title         = {{Kinetic phenomena and charge discreteness effects in granulated media}},
  journal       = {Sov. Phys. JETP},
  volume        = {41},
  pages         = {308},
  year          = {1975}
}

@article{BrouwerAleiner99,
  author        = {P. W. Brouwer and I. L. Aleiner},
  title         = {{Effects of Electron-Electron Interaction on the Conductance of Open Quantum Dots}},
  journal       = {Phys. Rev. Lett.},
  volume        = {82},
  pages         = {390},
  year          = {1999},
  doi           = {10.1103/PhysRevLett.82.390}
}

@article{KurlandAA00,
  author        = {I. L. Kurland and I. L. Aleiner and B. L. Altshuler},
  title         = {{Mesoscopic magnetization fluctuations for metallic grains close to the Stoner instability}},
  journal       = {Phys. Rev. B},
  volume        = {62},
  pages         = {14886},
  year          = {2000},
  doi           = {10.1103/PhysRevB.62.14886}
}

@article{AleinerWM97,
  author        = {I. L. Aleiner and N. S. Wingreen and Y. Meir},
  title         = {{Dephasing and the Orthogonality Catastrophe in Tunneling through a Quantum Dot: The ``Which Path?'' Interferometer}},
  journal       = {Phys. Rev. Lett.},
  volume        = {79},
  pages         = {3740},
  year          = {1997},
  doi           = {10.1103/PhysRevLett.79.3740}
}

@article{AltshulerAronov79,
  author        = {B. L. Altshuler and A. G. Aronov},
  title         = {{Zero bias anomaly in tunnel resistance and electron-electron interaction}},
  journal       = {Solid State Commun.},
  volume        = {30},
  pages         = {115},
  year          = {1979},
  doi           = {10.1016/0038-1098(79)90967-0}
}

@article{AltshulerAL80,
  author        = {B. L. Altshuler and A. G. Aronov and P. A. Lee},
  title         = {{Interaction Effects in Disordered Fermi Systems in Two Dimensions}},
  journal       = {Phys. Rev. Lett.},
  volume        = {44},
  pages         = {1288},
  year          = {1980},
  doi           = {10.1103/PhysRevLett.44.1288}
}

@article{CatelaniAleiner05,
  author        = {G. Catelani and I. L. Aleiner},
  title         = {{Interaction corrections to thermal transport coefficients in disordered metals: The quantum kinetic equation approach}},
  journal       = {JETP},
  volume        = {100},
  pages         = {331},
  year          = {2005},
  doi           = {10.1134/1.1884675}
}

@article{LernerYY08,
  author        = {I. V. Lerner and V. I. Yudson and I. V. Yurkevich},
  title         = {{Quantum Wire Hybridized With a Single-Level Impurity}},
  journal       = {Phys. Rev. Lett.},
  volume        = {100},
  pages         = {256805},
  year          = {2008},
  doi           = {10.1103/PhysRevLett.100.256805}
}

@incollection{Senechal04,
  author        = {D. S\'en\'echal},
  title         = {{An Introduction to Bosonization}},
  booktitle     = {{Theoretical Methods for Strongly Correlated Electrons}},
  editor        = {D. S\'en\'echal and A.-M. Tremblay and C. Bourbonnais},
  series        = {CRM Series in Mathematical Physics},
  publisher     = {Springer},
  address       = {New York},
  pages         = {139--186},
  year          = {2004},
  doi           = {10.1007/0-387-21717-7_4},
  note          = {arXiv:cond-mat/9908262}
}

@misc{KaneBoulder05,
  author        = {C. L. Kane},
  title         = {{Lectures on Bosonization}},
  howpublished  = {Boulder School for Condensed Matter and Materials Physics, July 2005, \url{https://boulderschool.yale.edu/sites/default/files/files/Kane-lectures.pdf}},
  year          = {2005}
}

@article{Staring93,
  author        = {A. A. M. Staring and L. W. Molenkamp and B. W. Alphenaar and H. van Houten and O. J. A. Buyk and M. A. A. Mabesoone and C. W. J. Beenakker and C. T. Foxon},
  title         = {{Coulomb-Blockade Oscillations in the Thermopower of a Quantum Dot}},
  journal       = {Europhys. Lett.},
  volume        = {22},
  pages         = {57},
  year          = {1993},
  doi           = {10.1209/0295-5075/22/1/011}
}

@article{MollerBGM98,
  author        = {S. M{\"o}ller and H. Buhmann and S. F. Godijn and L. W. Molenkamp},
  title         = {{Charging Energy of a Chaotic Quantum Dot}},
  journal       = {Phys. Rev. Lett.},
  volume        = {81},
  pages         = {5197},
  year          = {1998},
  doi           = {10.1103/PhysRevLett.81.5197}
}

@article{BeenakkerStaring92,
  author        = {C. W. J. Beenakker and A. A. M. Staring},
  title         = {{Theory of the thermopower of a quantum dot}},
  journal       = {Phys. Rev. B},
  volume        = {46},
  pages         = {9667},
  year          = {1992},
  doi           = {10.1103/PhysRevB.46.9667}
}

@article{Molenkamp92,
  author        = {L. W. Molenkamp and Th. Gravier and H. van Houten and O. J. A. Buijk and M. A. A. Mabesoone and C. T. Foxon},
  title         = {{Peltier coefficient and thermal conductance of a quantum point contact}},
  journal       = {Phys. Rev. Lett.},
  volume        = {68},
  pages         = {3765},
  year          = {1992},
  doi           = {10.1103/PhysRevLett.68.3765}
}

@article{Scheibner07,
  author        = {R. Scheibner and E. G. Novik and T. Borzenko and M. K{\"o}nig and D. Reuter and A. D. Wieck and H. Buhmann and L. W. Molenkamp},
  title         = {{Sequential and cotunneling behavior in the temperature-dependent thermopower of few-electron quantum dots}},
  journal       = {Phys. Rev. B},
  volume        = {75},
  pages         = {041301},
  year          = {2007},
  doi           = {10.1103/PhysRevB.75.041301}
}

@article{Thierschmann15,
  author        = {H. Thierschmann and R. S{\'a}nchez and B. Sothmann and F. Arnold and C. Heyn and W. Hansen and H. Buhmann and L. W. Molenkamp},
  title         = {{Three-terminal energy harvester with coupled quantum dots}},
  journal       = {Nat. Nanotechnol.},
  volume        = {10},
  pages         = {854},
  year          = {2015},
  doi           = {10.1038/nnano.2015.176}
}

@article{Thierschmann13,
  author        = {H. Thierschmann and M. Henke and J. Knorr and L. Maier and C. Heyn and W. Hansen and H. Buhmann and L. W. Molenkamp},
  title         = {{Diffusion thermopower of a serial double quantum dot}},
  journal       = {New J. Phys.},
  volume        = {15},
  pages         = {123010},
  year          = {2013},
  doi           = {10.1088/1367-2630/15/12/123010}
}

@article{Scheibner08,
  author        = {R. Scheibner and M. K{\"o}nig and D. Reuter and A. D. Wieck and C. Gould and H. Buhmann and L. W. Molenkamp},
  title         = {{Quantum dot as thermal rectifier}},
  journal       = {New J. Phys.},
  volume        = {10},
  pages         = {083016},
  year          = {2008},
  doi           = {10.1088/1367-2630/10/8/083016}
}

@article{Dutta17,
  author        = {B. Dutta and J. T. Peltonen and D. S. Antonenko and M. Meschke and M. A. Skvortsov and B. Kubala and J. K{\"o}nig and C. B. Winkelmann and H. Courtois and J. P. Pekola},
  title         = {{Thermal Conductance of a Single-Electron Transistor}},
  journal       = {Phys. Rev. Lett.},
  volume        = {119},
  pages         = {077701},
  year          = {2017},
  doi           = {10.1103/PhysRevLett.119.077701}
}

@article{GiazottoHLSP06,
  author        = {F. Giazotto and T. T. Heikkil{\"a} and A. Luukanen and A. M. Savin and J. P. Pekola},
  title         = {{Opportunities for mesoscopics in thermometry and refrigeration: Physics and applications}},
  journal       = {Rev. Mod. Phys.},
  volume        = {78},
  pages         = {217},
  year          = {2006},
  doi           = {10.1103/RevModPhys.78.217}
}

@article{Pekola15,
  author        = {J. P. Pekola},
  title         = {{Towards quantum thermodynamics in electronic circuits}},
  journal       = {Nat. Phys.},
  volume        = {11},
  pages         = {118},
  year          = {2015},
  doi           = {10.1038/nphys3169}
}

@article{MeschkeGP06,
  author        = {M. Meschke and W. Guichard and J. P. Pekola},
  title         = {{Single-mode heat conduction by photons}},
  journal       = {Nature},
  volume        = {444},
  pages         = {187},
  year          = {2006},
  doi           = {10.1038/nature05276}
}

@article{DuttaMTLCW20,
  author        = {B. Dutta and D. Majidi and N. W. Talarico and N. Lo Gullo and H. Courtois and C. B. Winkelmann},
  title         = {{Single-Quantum-Dot Heat Valve}},
  journal       = {Phys. Rev. Lett.},
  volume        = {125},
  pages         = {237701},
  year          = {2020},
  doi           = {10.1103/PhysRevLett.125.237701}
}

@article{SairaMGSMP07,
  author        = {O.-P. Saira and M. Meschke and F. Giazotto and A. M. Savin and M. M{\"o}tt{\"o}nen and J. P. Pekola},
  title         = {{Heat Transistor: Demonstration of Gate-Controlled Electronic Refrigeration}},
  journal       = {Phys. Rev. Lett.},
  volume        = {99},
  pages         = {027203},
  year          = {2007},
  doi           = {10.1103/PhysRevLett.99.027203}
}

@article{FeshchenkoKP14,
  author        = {A. V. Feshchenko and J. V. Koski and J. P. Pekola},
  title         = {{Experimental realization of a Coulomb blockade refrigerator}},
  journal       = {Phys. Rev. B},
  volume        = {90},
  pages         = {201407},
  year          = {2014},
  doi           = {10.1103/PhysRevB.90.201407}
}

@article{AnthoreIBPCOGP18,
  author        = {A. Anthore and Z. Iftikhar and E. Boulat and F. D. Parmentier and A. Cavanna and A. Ouerghi and U. Gennser and F. Pierre},
  title         = {{Circuit Quantum Simulation of a Tomonaga-Luttinger Liquid with an Impurity}},
  journal       = {Phys. Rev. X},
  volume        = {8},
  pages         = {031075},
  year          = {2018},
  doi           = {10.1103/PhysRevX.8.031075}
}

@article{JezouinAPAGCSP13,
  author        = {S. Jezouin and M. Albert and F. D. Parmentier and A. Anthore and U. Gennser and A. Cavanna and I. Safi and F. Pierre},
  title         = {{Tomonaga--Luttinger physics in electronic quantum circuits}},
  journal       = {Nat. Commun.},
  volume        = {4},
  pages         = {1802},
  year          = {2013},
  doi           = {10.1038/ncomms2810}
}

@article{JezouinPAGCJP13,
  author        = {S. Jezouin and F. D. Parmentier and A. Anthore and U. Gennser and A. Cavanna and Y. Jin and F. Pierre},
  title         = {{Quantum Limit of Heat Flow Across a Single Electronic Channel}},
  journal       = {Science},
  volume        = {342},
  pages         = {601},
  year          = {2013},
  doi           = {10.1126/science.1241912}
}

@article{SivreAPCGOJP18,
  author        = {E. Sivre and A. Anthore and F. D. Parmentier and A. Cavanna and U. Gennser and A. Ouerghi and Y. Jin and F. Pierre},
  title         = {{Heat Coulomb blockade of one ballistic channel}},
  journal       = {Nat. Phys.},
  volume        = {14},
  pages         = {145},
  year          = {2018},
  doi           = {10.1038/nphys4280}
}

\end{document}